\documentclass[english,letterpaper,sort,aps,prd,reprint,nobibnotes,onecolumn,notitlepage,nofootinbib]{revtex4-1}
\usepackage[latin9]{inputenc}
\usepackage{amsmath}
\usepackage{amssymb}
\usepackage{graphicx}
\usepackage{geometry}
\makeatletter
\usepackage{url}
\usepackage{amsmath}
\usepackage{xcolor}
\usepackage{dsfont}
\usepackage{hyperref}
\hypersetup{colorlinks=true,citecolor=blue,linkcolor=blue,urlcolor=blue}

\usepackage{fancyheadings}
\usepackage{centernot}

\DeclareRobustCommand{\GRchapterline}[2]{%
  \makebox[2em][l]{\normalfont\bfseries #1\enspace\textbar}%
  {\normalfont\itshape #2}%
}

\renewcommand{\subsectionmark}[1]{}

\fancypagestyle{chaptertitle}{%
  \lhead{\emph{{\bf Lectures on Advanced General Relativity} --- {\rm LACES 2026}}}%
  \rhead{\emph{Grant N. Remmen}}%
}

\fancypagestyle{frontback}{%
  \lhead{\emph{{\bf Lectures on Advanced General Relativity}}}%
  \rhead{\emph{\rm LACES 2026}}%
}

\fancypagestyle{chapterbody}{%
  \lhead{\parbox[t]{0.48\textwidth}{%
    \raggedright\normalfont
    \makebox[\linewidth][l]{\strut\nouppercase{\leftmark}}\\
    \makebox[\linewidth][l]{\strut\nouppercase{\rightmark}}}}%
  \rhead{\parbox[t]{0.48\textwidth}{%
    \raggedleft\normalfont
    \makebox[\linewidth][r]{%
      \bfseries\strut Lectures on Advanced General Relativity}\\
    \makebox[\linewidth][r]{%
      \strut LACES 2026}}}%
}

\hypersetup{
  pdftitle={Lectures on Advanced General Relativity},
  pdfauthor={Grant N. Remmen}
}
\hypersetup{colorlinks=true,citecolor=black,linkcolor=black,urlcolor=black}
\usepackage{tcolorbox}
\usepackage{bbm}

\usepackage[T1]{fontenc}
\usepackage{lmodern}

\makeatletter
\def\@hangfrom@section#1#2#3{\@hangfrom{#1#2}#3}
\def\@hangfroms@section#1#2{#1#2}
\makeatother

\usepackage{titlesec}
\titleformat{\section}{\large\bfseries}{\thesection.}{1em}{}
\titleformat{\subsection}{\bfseries}{\thesubsection.}{1em}{}
\titleformat{\subsubsection}{\itshape}{\thesubsubsection.}{1em}{}

\usepackage{ragged2e}
\usepackage{etoolbox}

\pretocmd{\bibliography}{%
  \pagestyle{frontback}%
}{}{}

\apptocmd{\thebibliography}{%
  \justifying
  \markboth{References}{}%
  \thispagestyle{frontback}%
}{}{}

\makeatletter
\newcommand{\@subtitle}{}
\newcommand{\subtitle}[1]{\renewcommand{\@subtitle}{#1}}

\def\frontmatter@title@format{%
  \LARGE\bfseries\centering\parskip\z@skip
  \everypar{\let\@title@after\frontmatter@title@after}%
}
\def\frontmatter@title@after{%
  \ifx\@subtitle\@empty\else
    \par\vspace{0.3cm}%
    {\normalfont\Large\it\mdseries\@subtitle\par}%
  \fi
}
\makeatother

\makeatletter
\newcommand{\myfancyrule}{%
  \par
  \begingroup
    \baselineskip26\p@
    \let\addcontentsline\@gobblethree
    \bib@device{\textwidth}{0.5\textwidth}%
  \endgroup
  \par\addvspace{14pt}%
}
\makeatother

\makeatletter
\renewcommand{\thepart}{\arabic{part}}

\renewcommand{\part}[1]{%
  \refstepcounter{part}%
  \clearpage
  \phantomsection
  \addcontentsline{toc}{part}{\thepart. #1}%
  \begin{center}
    \normalfont\Large\bfseries
    \vphantom{1} \\ Chapter \thepart \\ #1 \\ \myfancyrule
  \end{center}
  \vspace{3ex}
  \markboth{\protect\GRchapterline{\thepart}{#1}}{}%
  \pagestyle{chapterbody}%
  \thispagestyle{chaptertitle}%
}
\makeatother

\counterwithin*{section}{part}
\counterwithin{equation}{part}

\makeatletter
\renewcommand{\p@section}{\thepart.}
\renewcommand{\p@subsection}{\thepart.\thesection.}
\renewcommand{\p@subsubsection}{\thepart.\thesection.\thesubsection.}
\makeatother

\makeatletter
\renewcommand*\l@part[2]{%
  \addpenalty{\@secpenalty}%
  \addvspace{1.15em plus\p@}%
  \setlength\@tempdima{1.5em}%
  \begingroup
    \parindent \z@
    \rightskip \@pnumwidth
    \parfillskip -\@pnumwidth
    {\leavevmode
      \large\bfseries
      \advance\leftskip\@tempdima
      \hskip -\leftskip
      #1\nobreak
      \hfil
      \nobreak\hb@xt@\@pnumwidth{\hss #2}\par}%
  \endgroup
}
\makeatother

\usepackage{slashed}
\usepackage{titletoc}

\makeatletter

\renewcommand{\tableofcontents}{%
  \pagestyle{frontback}%
  \addtocontents{toc}{\string\tocdepth@munge}%
  \begingroup
    \c@tocdepth=2\relax
    \let\l@subsubsection\@gobbletwo
    \patchcmd{\l@section}{3em}{4.5em}{}{}%
    \patchcmd{\l@subsection}{5em}{6.5em}{}{}%
    \section*{{\Large\contentsname}}%
    \thispagestyle{frontback}%
    \vspace{-1em}%
    \let\appendix\appendix@toc
    \@starttoc{toc}%
  \endgroup
  \addtocontents{toc}{\string\tocdepth@restore}%
}

\apptocmd{\part}{%
  \startcontents[chapters]%
  \begingroup
    \let\l@subsubsection\@gobbletwo
    \toc@pre
    \printcontents[chapters]{}{1}{\c@tocdepth=2\relax}%
    \toc@post
  \endgroup
  \par\addvspace{2ex}%
}{}{\PackageError{chaptertoc}{Could not patch \string\part}{}}

\makeatother

\contentsmargin{2.5em}

\titlecontents{section}[3em]
  {\addvspace{0.5ex}}
  {\contentslabel[\thecontentslabel.]{3em}}
  {\hspace*{-3em}}
  {\hfill\contentspage}

\titlecontents{subsection}[5em]
  {}
  {\contentslabel[\thecontentslabel.]{2em}}
  {\hspace*{-2em}}
  {\hfill\contentspage}

\let\unnumberedpart\part
\patchcmd{\unnumberedpart}{\thepart. #1}{#1}{}{}
\patchcmd{\unnumberedpart}{Chapter \thepart \\}{}{}{}
\patchcmd{\unnumberedpart}
  {\markboth{\protect\GRchapterline{\thepart}{#1}}{}}
  {\markboth{\protect\textit{#1}}{}}{}{}

\makeatletter
\renewcommand{\tableofcontents}{%
  \pagestyle{frontback}%
  \addtocontents{toc}{\string\tocdepth@munge}%
  \begingroup
    \c@tocdepth=2\relax
    \let\l@subsubsection\@gobbletwo
    \patchcmd{\l@section}{3em}{4.5em}{}{}%
    \patchcmd{\l@subsection}{5em}{6.5em}{}{}%
    \thispagestyle{frontback}%
    \begin{center}
      \normalfont\Large\bfseries
      \vphantom{1}\\
      \contentsname\\
      \par
      \begingroup
        \baselineskip26\p@
        \let\addcontentsline\@gobblethree
        \bib@device{\textwidth}{245.5\p@}%
      \endgroup
      \par
    \end{center}%
    \par
    \nobreak
    \addvspace{19\p@}%
    \linespread{1.05}\selectfont
    \patchcmd{\ttl@savel@part}
      {\addvspace{1.15em plus\p@}}
      {\addvspace{1.2075em plus1.14\p@}}
      {}{}%
    \let\appendix\appendix@toc
    \par
    \@afterheading
    \@starttoc{toc}%
  \endgroup
  \addtocontents{toc}{\string\tocdepth@restore}%
}
\makeatother

\makeatletter
\newif\ifGRchapterintrospace
\newcommand*\GRpatchchaptercontents[1]{%
  \patchcmd{#1}
    {\printcontents[chapters]{}{1}{\c@tocdepth=2\relax}}
    {\printcontents[chapters]{}{1}{%
       \c@tocdepth=2\relax
       \linespread{1.05}\selectfont}}
    {}{}%
  \pretocmd{#1}{\global\GRchapterintrospacefalse}{}{}%
  \apptocmd{#1}{\global\GRchapterintrospacetrue}{}{}%
}
\GRpatchchaptercontents{\part}
\GRpatchchaptercontents{\unnumberedpart}
\pretocmd{\section}{\global\GRchapterintrospacefalse}{}{}
\AddToHook{para/before}[GR/chapterintro]{%
  \ifGRchapterintrospace
    \ifinner
    \else
      \global\GRchapterintrospacefalse
      \vspace{\baselineskip}%
    \fi
  \fi
}
\makeatother

\makeatletter
\newcommand*\GRfixchaptertocstretch[1]{%
  \patchcmd{#1}
    {\linespread{1.05}\selectfont}
    {\linespread{1.05}\selectfont
     \parskip\z@skip
     \def\ttl@contentsstretch{\vskip\z@}}
    {}{}%
}
\GRfixchaptertocstretch{\part}
\GRfixchaptertocstretch{\unnumberedpart}
\makeatother

\apptocmd{\unnumberedpart}{%
  \global\GRchapterintrospacefalse
}{}{}

\AddToHook{cmd/@outputpage/before}{%
  \ifnum\value{page}=1\relax
    \thispagestyle{empty}%
  \fi
}

\makeatletter
\patchcmd{\tableofcontents}
  {\begingroup}
  {\begingroup\raggedbottom}
  {}{}
\makeatother

\newif\ifGRlecturenotes
\GRlecturenotesfalse

\newif\ifGRlecturebody
\GRlecturebodyfalse

\makeatletter
\ifGRlecturenotes

\usepackage{adjustbox}
\usepackage{letltxmacro}
\usepackage{xparse}

\DeclareMathSizes{14}{14}{10}{7}
\DeclareMathSizes{16}{16}{11}{8}

\newsavebox{\GR@mathbox}
\newsavebox{\GR@tagbox}
\newdimen\GR@tagspace
\newdimen\GR@mathlimit
\newdimen\GR@edge
\newcommand{\GR@fitdisplay}[1]{%
  \sbox{\GR@mathbox}{$\m@th\displaystyle #1$}%
  \GR@tagspace=\z@
  \if@eqnsw
    \sbox{\GR@tagbox}{\tagform@{\theequation}}%
    \GR@tagspace=\dimexpr\wd\GR@tagbox+1em\relax
  \else
    \ifx\df@tag\@empty
    \else
      \sbox{\GR@tagbox}{\df@tag}%
      \GR@tagspace=\dimexpr\wd\GR@tagbox+1em\relax
    \fi
  \fi
  \GR@mathlimit=\dimexpr
    \displaywidth-2\GR@tagspace\relax
  \ifdim\wd\GR@mathbox>\GR@mathlimit
    \ifdim\linewidth=\textwidth
      \displaywidth=\dimexpr
        \paperwidth-2\GR@edge\relax
      \displayindent=\dimexpr
        \GR@edge-1in-\hoffset-\oddsidemargin\relax
      \if@twoside
        \ifodd\c@page
        \else
          \displayindent=\dimexpr
            \GR@edge-1in-\hoffset-\evensidemargin\relax
        \fi
      \fi
      \GR@mathlimit=\dimexpr
        \displaywidth-2\GR@tagspace\relax
    \fi
    \maxsizebox{\GR@mathlimit}{!}{\usebox{\GR@mathbox}}%
  \else
    \usebox{\GR@mathbox}%
  \fi
}

\AddToHook{begindocument/end}{%
  \LetLtxMacro{\GR@normaloriginal}{\normalsize}%
  \LetLtxMacro{\GR@smalloriginal}{\small}%
  \LetLtxMacro{\GR@footoriginal}{\footnotesize}%
  \LetLtxMacro{\GR@largeoriginal}{\large}%
  \renewcommand{\normalsize}{%
    \GR@normaloriginal
    \ifGRlecturebody
      \fontsize{14}{18}\selectfont
    \fi
  }%
  \renewcommand{\small}{%
    \GR@smalloriginal
    \ifGRlecturebody
      \fontsize{12}{15}\selectfont
    \fi
  }%
  \renewcommand{\footnotesize}{%
    \GR@footoriginal
    \ifGRlecturebody
      \fontsize{12}{15}\selectfont 
    \fi
  }%
  \renewcommand{\large}{%
    \GR@largeoriginal
    \ifGRlecturebody
      \fontsize{16}{20}\selectfont
    \fi
  }%
  \pretocmd{\part}
    {\par\GRlecturebodyfalse\normalsize}{}{}%
  \apptocmd{\part}
    {\GRlecturebodytrue\normalsize}{}{}%
  \pretocmd{\unnumberedpart}
    {\par\GRlecturebodyfalse\normalsize}{}{}%
  \apptocmd{\unnumberedpart}
    {\GRlecturebodytrue\normalsize}{}{}%
  \patchcmd{\tableofcontents}
    {\begingroup}
    {\begingroup\GRlecturebodyfalse\normalsize}
    {}{}%
  \fancyhfinit{\GRlecturebodyfalse\normalsize}%
  \let\GR@equationoriginal\equation
  \let\GR@endequationoriginal\endequation
  \expandafter\let\expandafter\GR@equationstaroriginal
    \csname equation*\endcsname
  \expandafter\let\expandafter\GR@endequationstaroriginal
    \csname endequation*\endcsname
  \RenewDocumentEnvironment{equation}{+b}{%
    \GR@equationoriginal
    \ifGRlecturebody
      \GR@fitdisplay{#1}%
    \else
      #1%
    \fi
    \GR@endequationoriginal
  }{}%
  \RenewDocumentEnvironment{equation*}{+b}{%
    \GR@equationstaroriginal
    \ifGRlecturebody
      \GR@fitdisplay{#1}%
    \else
      #1%
    \fi
    \GR@endequationstaroriginal
  }{}%
}

\fi
\makeatother

\makeatletter
\patchcmd{\rightmark}
  {\saved@@firstmark}
  {\saved@@botmark}
  {}
  {\PackageError{GRheaders}
     {Unable to patch \string\rightmark}{}}
\makeatother

\makeatletter
\patchcmd{\frontmatter@title@produce}
  {\expandafter\@argswap@val\expandafter{\@title}{\addcontentsline{toc}{title}}}
  {\addcontentsline{toc}{title}{Lectures on Advanced General Relativity}}
  {}
  {\PackageError{GRbookmarks}{Unable to patch title bookmark}{}}
\makeatother

\makeatletter
\AtBeginDocument{%
  \def\ttl@Hy@refstepcounter#1{%
    \let\ttl@b\Hy@raisedlink
    \def\Hy@raisedlink##1{%
      \def\ttl@Hy@saveanchor{\Hy@raisedlink{##1}}%
    }%
    \refstepcounter{#1}%
    \let\Hy@raisedlink\ttl@b
  }%
}
\makeatother

\makeatother

\usepackage{babel}
\begin{document}
\vspace*{20mm}\title{{\huge Lectures on \\ Advanced General Relativity}\\[10mm]\vspace*{2mm}\mdseries\Large Grant N. Remmen \\\vspace*{1.5mm}\mdseries \large \it Center for the Fundamental Laws of Nature \\ Harvard University\\ Cambridge, MA, United States \\[10mm] \mdseries\Large {\bf LACES 2026} \\[1.5mm] \large\it Lezioni Avanzate di Campi e Stringhe \\ (Advanced Lectures on Fields and Strings) \\[1.5mm] Galileo Galilei Institute for Theoretical Physics \\ Florence, Italy\\[20mm]}
\author{\vspace{5mm}\myfancyrule\vspace{5mm}}
\begin{abstract}
\noindent These lectures comprise a course given at the Galileo Galilei
Institute for LACES 2026 (\emph{Lezioni Avanzate di Campi e Stringhe}
/ Advanced Lectures on Fields and Strings) and provide a review of
a series of advanced topics in general relativity. Covering as many
gravitational subjects as possible that are important for graduate
students in theoretical physics to know, with a wide-ranging scope
while retaining technical detail, the outlook of these lectures combines
aspects of mathematical relativity, scattering amplitudes and particle
physics, and holography. Topics covered include the geometry of geodesic
congruences and consequences, such as singularity theorems and the
black hole area theorem; derivation of black hole thermodynamics and
Hawking radiation; the calculation of holographic entropy and definition
of charges in general relativity, such as ADM, BMS, and quasilocal
energy; perturbative gravity and scattering amplitudes, including
spinor-helicity formalism and special field bases as well as Weinberg's
soft theorem and bootstrapping general relativity; gravity as an effective
field theory, including higher-derivative operators, field redefinitions,
and interactions with photons; differential forms and applications
such as torsion and fermions in curved spacetime; and various other
special topics including black holes in lower dimensions, compactification,
and black hole perturbation theory.
\end{abstract}
\maketitle
\newpage\tableofcontents

\part{Essential Ingredients}\label{sec:intro}

\section{Introduction}

Gravity is at once the most immediately obvious and yet mysterious
of the fundamental forces of nature. Despite our everyday experience
with gravity, it has over the centuries proven to be elusive and a
source of continual surprises. Since Isaac Newton's \emph{Philosophi{\usefont{T1}{cmr}{m}{it}\ae}
Naturalis Principia Mathematica} in 1687 expounding the law of universal
gravitation, the drive to understand gravity has pushed the development
of physics in new theoretical directions, incorporating and often
inventing new mathematical tools along the way, from calculus in Newton's
day, to the incorporation of Riemannian geometry with the work of
Einstein and Hilbert, to perturbative quantum gravity and the soft
theorems of Weinberg, to the ultraviolet completion of gravity in
string theory, and to modern research on understanding gravity as
an emergent phenomenon in holography and AdS/CFT.

All of these milestones in the development of gravity\textemdash signposts
in the development of physics generally, and one of the great success
stories of humankind's intellectual achievements\textemdash constitute
revolutions in the mathematical formulation of gravitation. Among
these, arguably the most qualitatively significant revolution in gravitation
was \emph{general relativity} (GR), proposed by Albert Einstein in
1915~\citep{Einstein:1915by,Einstein:1915ca,Einstein:1916vd} and
with major contributions from David Hilbert and others~\citep{Hilbert:1915tx,Eddington1918}.
No longer would gravity be a ``force,'' but instead the language
of geometry would reign supreme. (Nonetheless, as we will see in later
chapters on scattering amplitudes and the effective theory description
of GR, these two viewpoints are not incompatible, and one can indeed
understand quantum gravity in the perturbative regime using particle
physics tools.) By all experimental tests, ranging from Arthur Eddington's
celebrated 1919 observation of the bending of light by the sun, to
the latest LIGO observations of gravitational waves from colliding
black holes, GR has proven itself an accurate description of reality
over a breathtaking range of scales and phenomena. However, GR is
not the end of the story, nor is the story of GR complete: it leaves
many puzzles for us to understand, it plays a central role in many
crucial research efforts across the forefront of modern theoretical
physics, and it ultimately is still an effective theory, destined
to eventually be replaced by an even-better description of the world.
Such questions form the subject of this course.

This is an advanced GR course, as emphasized by the ``\emph{avanzate}''
in the LACES acronym, so we will assume throughout a background familiarity
with GR. However, in the subsequent sections of this chapter, we will
give a lightning review of a few essentials in order to set the stage
and establish conventions. After covering the basic elements of GR
(metric, connections, and curvature), we will describe classical gravity
as a variational principle in terms of the Einstein\textendash Hilbert
action, complete with its canonical Gibbons\textendash Hawking\textendash York
boundary term. The aim of the rest of this course is to provide graduate
students in theoretical physics with a familiarity with the many ways
in which gravity shows up in current research. The idea is to assemble
a toolkit filled with as many gravitational topics as possible\textemdash beyond
what is covered in an introductory GR course\textemdash with which
the young theorist should be familiar, ranging from topological results
like singularity theorems, to the modern scattering amplitudes program,
to effective field theory, to holography and more. As such, it is
necessarily a whirlwind tour, and a comprehensive treatment of each
subject is not practical. The text is as self-contained as possible,
with derivations worked out in full\textemdash including singularity
theorems, the S-matrix bootstrap of gravitational amplitudes, etc.\textemdash while
some ideas are presented in a results-first form, with the basic ideas
explained and a great many relevant references provided.\footnote{Excellent GR textbooks include those of Carroll~\cite{Sean};  Misner, Thorne, and Wheeler~\cite{MTW}; and Wald~\cite{Wald}.} 

The rest of these lectures are organized as follows:
\begin{itemize}
\item In Chapter~\ref{chap:geo}, we will explore the dynamics and topological
properties of geodesic congruences, including the celebrated Raychaudhuri
equation and its profound consequences for the structure of spacetime,
including the area theorem, singularity theorems for black holes and
the early universe, and more. 
\item In Chapter~\ref{chap:thermo}, we will turn to a variety of explicit
black hole geometries and explore their mechanics and thermodynamics,
including analytic extensions, near-horizon limits of extremal solutions,
and the calculation of the temperature of Hawking radiation. 
\item In Chapter~\ref{chap:EE}, we will push our understanding of gravitational
thermodynamics further in studying holographic entropy formulas computed
from geometry, as well as formalisms for energy and conserved charges
in GR. 
\item Shifting gears away from exact, nonperturbative solutions, in Chapter~\ref{chap:amps}
we will analyze the perturbation theory of GR and compute graviton
scattering amplitudes at tree level, including deriving Feynman rules,
the spinor-helicity formalism, Weinberg's soft theorem, bootstrapping
GR using amplitudes, alternative field bases, and the double copy. 
\item Building on this particle physics style of GR, in Chapter~\ref{chap:EFT}
we will study GR as an effective theory, constructing its higher-derivative
terms in both Einstein and Einstein\textendash Maxwell theory, with
applications including photon-graviton mixing, gravitational birefringence,
string theory, and the Weak Gravity Conjecture. 
\item In Chapter~\ref{chap:forms}, we will introduce the mathematical technology
of differential forms and explore some interesting cases where this
language is powerful, including fermions in curved spacetime, torsion,
the cosmological constant, and complex geometry. 
\item Finally, in Chapter~\ref{chap:misc}, we will dive into a series of
special topics, including lower-dimensional black holes, compactification,
bubbles of nothing, and black hole perturbation theory.
\end{itemize}
We conclude with various suggestions for further reading. With the
overall plan in place, let's embark on a voyage through the geometry
of space and time!

\section{General Relativity Basics}

GR describes the geometry and dynamics of \emph{spacetime}, the unification
of space and time as a pseudo-Riemannian manifold. The central object
is the \emph{metric}, a tensor $g_{\mu\nu}$ with two Lorentz indices,
which defines the length element of spacetime in coordinates $x^{\mu}$
as ${\rm d}s^{2}=g_{\mu\nu}{\rm d}x^{\mu}{\rm d}x^{\nu}$. Under a
change of coordinates $x\rightarrow x'$, the metric transforms as
required of a tensor,
\begin{equation}
g_{\mu\nu}'=\frac{\partial x^{\alpha}}{\partial x'{}^{\mu}}\frac{\partial x^{\beta}}{\partial x'{}^{\nu}}g_{\alpha\beta},
\end{equation}
leaving lengths\textemdash or any other object computed via a full
contraction of Lorentz indices\textemdash invariant. Throughout these
lectures, we will work in mostly-plus metric signature, so that ${\rm d}s^{2}<0$
describes a timelike interval, ${\rm d}s^{2}>0$ a spacelike one,
and ${\rm d}s^{2}=0$ a null (i.e., lightlike) one. The inverse metric
$g^{\mu\nu}$ is the matrix inverse of $g_{\mu\nu}$; together, $g^{\mu\nu}$
and $g_{\mu\nu}$ are used to raise, lower, and contract indices in
a way that respects the properties of tensors. For a vector field
$u^{\mu}(x)$, the partial derivative $\partial_{\mu}u^{\nu}$ will
not transform as a tensor unless we correct it using the \emph{connection}
$\Gamma_{\nu\rho}^{\mu}$ to define a \emph{covariant derivative}
via
\begin{equation}
\nabla_{\mu}u^{\nu}=\partial_{\mu}u^{\nu}+\Gamma_{\mu\rho}^{\nu}u^{\rho}.
\end{equation}
For tensors of various ranks, one has
\begin{equation}
\begin{aligned}\nabla_{\rho}u_{\;\;\;\;\;\;\;\;\,\;\;\nu_{1}\cdots\nu_{q}}^{\mu_{1}\cdots\mu_{p}}=\; & \partial_{\rho}u_{\;\;\;\;\;\;\;\,\;\;\;\nu_{1}\cdots\nu_{q}}^{\mu_{1}\cdots\mu_{p}}\\
 & +\Gamma_{\sigma\rho}^{\mu_{1}}u_{\,\;\;\;\;\;\;\;\;\;\;\;\;\nu_{1}\cdots\nu_{q}}^{\sigma\mu_{2}\cdots\mu_{p}}+\cdots+\Gamma_{\sigma\rho}^{\mu_{p}}u_{\;\;\;\;\;\;\;\;\;\;\;\;\;\;\;\;\;\nu_{1}\cdots\nu_{q}}^{\mu_{1}\cdots\mu_{p-1}\sigma}\\
 & -\Gamma_{\nu_{1}\rho}^{\sigma}u_{\;\;\;\;\;\,\,\;\;\;\;\sigma\nu_{2}\cdots\nu_{q}}^{\mu_{1}\cdots\mu_{p}}-\cdots-\Gamma_{\nu_{q}\rho}^{\sigma}u_{\;\;\;\;\;\;\,\;\;\;\;\nu_{1}\cdots\nu_{q-1}\sigma}^{\mu_{1}\cdots\mu_{p}},
\end{aligned}
\label{eq:CDgeneral}
\end{equation}
where one can think of the factors of $\Gamma_{\nu\rho}^{\mu}$ as
``correcting'' upper indices with a $+$ sign and lower indices
with a $-$ sign. We will keep the connection symmetric on its lower
indices, so $\Gamma_{(\nu\rho)}^{\mu}=\Gamma_{\nu\rho}^{\mu}$ and
$\Gamma_{[\nu\rho]}^{\mu}=0$, where the latter encodes torsion if
allowed to be nonzero; note that we will use round (square) brackets
for normalized (anti-)symmetrization of indices. We further will usually
want the connection to be metric-compatible, so that $\nabla_{\mu}g_{\nu\rho}=0$.
There is a single metric-compatible torsion-free connection, called
the \emph{Levi\textendash Civita connection}, the components of which
are the \emph{Christoffel symbols},
\begin{equation}
\Gamma_{\nu\rho}^{\mu}=\frac{1}{2}g^{\mu\sigma}\left(\partial_{\nu}g_{\rho\sigma}+\partial_{\rho}g_{\nu\sigma}-\partial_{\sigma}g_{\nu\rho}\right).
\end{equation}
We will also define the \emph{Levi\textendash Civita tensor} $\epsilon_{\mu\nu\cdots}$
as the fully antisymmetric tensor, in however many dimensions we are
working, that describes the Riemannian volume form. Note that we will
implicitly include the requisite factor of $\sqrt{-\det g}$ to make
$\epsilon_{\mu\nu\cdots}$ transform as a tensor, i.e., $\epsilon_{\mu\nu\cdots}=\sqrt{-\det g}\,\varepsilon_{\mu\nu\cdots}$,
where $\varepsilon$ is the \emph{Levi\textendash Civita symbol},
with entries $\pm1$ depending on whether the indices are an even
or odd permutation of $0,1,2,$ etc.

From the connection, we can define the \emph{Riemann tensor}, which
describes the curvature of the spacetime manifold,
\begin{equation}
R_{\;\;\nu\rho\sigma}^{\mu}=\partial_{\rho}\Gamma_{\sigma\nu}^{\mu}-\partial_{\sigma}\Gamma_{\rho\nu}^{\mu}+\Gamma_{\rho\alpha}^{\mu}\Gamma_{\sigma\nu}^{\alpha}-\Gamma_{\sigma\alpha}^{\mu}\Gamma_{\rho\nu}^{\alpha},\label{eq:Riemann}
\end{equation}
along with the Ricci tensor $R_{\mu\nu}=R_{\;\;\mu\rho\nu}^{\rho}$
and Ricci scalar $R=g^{\mu\nu}R_{\mu\nu}$. The Riemann tensor satisfies
the symmetries $R_{\mu\nu\rho\sigma}=-R_{\nu\mu\rho\sigma}=-R_{\mu\nu\sigma\rho}=R_{\rho\sigma\mu\nu}$
along with the \emph{Bianchi identities},
\begin{equation}
R_{[\mu\nu\rho]\sigma}=0\qquad\text{and}\qquad\nabla_{[\alpha}R_{\mu\nu]\rho\sigma}=0.\label{eq:Bianchi}
\end{equation}
We can think of the Riemann tensor as telling us about the failure
of covariant derivatives to commute,
\begin{equation}
\nabla_{\rho}\nabla_{\sigma}u^{\mu}-\nabla_{\sigma}\nabla_{\rho}u^{\mu}=R_{\;\;\nu\rho\sigma}^{\mu}u^{\nu}.
\end{equation}

The defining characteristic of GR is that it obeys general coordinate
invariance. All that means is that it is not beholden to any one particular
reference frame, or equivalently, that its equations of motion are
themselves tensors. In particular, the equation of motion for GR is
the \emph{Einstein equation},
\begin{equation}
R_{\mu\nu}-\frac{1}{2}Rg_{\mu\nu}+\Lambda g_{\mu\nu}=8\pi G\,T_{\mu\nu},\label{eq:Einstein}
\end{equation}
where $G$ is Newton's constant of gravitation and $T_{\mu\nu}$ is
the energy-momentum tensor (sometimes called the stress-energy tensor).
Notice that the contracted Bianchi identity,
\begin{equation}
\nabla^{\nu}R_{\mu\nu}=\frac{1}{2}\nabla_{\mu}R,\label{eq:contractedBianchi}
\end{equation}
implies via Eq.~\eqref{eq:Einstein} that energy-momentum is conserved,
$\nabla^{\nu}T_{\mu\nu}=0$. In a local Lorentz frame, $T_{00}$ corresponds
to the energy density, $T_{ii}$ to the pressure (where we use Latin
indices for spatial directions), $T_{0i}$ for momentum density, and
$T_{ij}$ for shear when $i\neq j$. The final term on the left-hand
side of Eq.~\eqref{eq:Einstein}, only sometimes included, is the
famed \emph{cosmological constant}. For a perfect fluid with density
$\rho$ and pressure $p$ in a rest frame with velocity $u^{\mu}$,
one has $T_{\mu\nu}=(\rho+p)u_{\mu}u_{\nu}+pg_{\mu\nu}$,\footnote{Throughout, we will work in particle physicist's units where the speed of light $c$, Planck's constant $\hbar$, and Boltzmann's constant $k_B$ are all set to $1$.}
so we can think of $\Lambda$ as corresponding to a perfect-fluid
contribution to $T_{\mu\nu}$ with $\rho=-p$.

\section{An Action Principle for Gravity}

\subsection{Einstein\textendash Hilbert action}

Of course, equations of motion are not really the most fundamental.
A better starting point is an action, written as a local Lagrangian
density over our spacetime manifold ${\cal M}$ (with the appropriate
volume element $\propto\sqrt{-\det g})$, which we can vary to derive
the equations of motion. This will be very useful in our later discussions
of perturbative gravity and gravitational effective theory. For GR,
this is the \emph{Einstein\textendash Hilbert action}, where the Lagrangian
is simply given by the Ricci scalar. Keeping the cosmological constant
and matter Lagrangian ${\cal L}_{{\rm m}}$ explicit, we write
\begin{equation}
S=\int_{{\cal M}}{\rm d}^{D}x\sqrt{-\det g}\left[\frac{1}{16\pi G}(R-2\Lambda)+{\cal L}_{{\rm m}}\right].\label{eq:SEH}
\end{equation}
It is worth seeing how the Einstein equations follow from variation
of the Einstein\textendash Hilbert action. First, we note that the
energy-momentum tensor is, by definition,
\begin{equation}
T_{\mu\nu}=-\frac{2}{\sqrt{-\det g}}\frac{\delta(\sqrt{-\det g}\,{\cal L}_{{\rm m}})}{\delta g^{\mu\nu}}.
\end{equation}
Next, by Jacobi's formula for the variation of a determinant, along
with the observation that $g^{\nu\rho}\delta g_{\mu\rho}+g_{\mu\rho}\delta g^{\nu\rho}=\delta(g_{\mu\rho}g^{\nu\rho})=\delta(\delta_{\mu}^{\nu})=0$
since the Kronecker delta function is constant, we have
\begin{equation}
\delta\det g=(\det g)g^{\mu\nu}\delta g_{\mu\nu}=-(\det g)g_{\mu\nu}\delta g^{\mu\nu}
\end{equation}
so
\begin{equation}
\frac{\delta\sqrt{-\det g}}{\delta g^{\mu\nu}}=-\frac{1}{2}\sqrt{-\det g}\,g_{\mu\nu}.
\end{equation}

Finally, we need to compute the variation of $R$ itself:
\begin{equation}
\delta R=\delta(g^{\mu\nu}R_{\mu\nu})=R_{\mu\nu}\delta g^{\mu\nu}+g^{\mu\nu}\delta R_{\mu\nu}.
\end{equation}
To compute the variation of $R_{\mu\nu}=R_{\;\;\mu\rho\nu}^{\rho}$,
we recall from Eq.~\eqref{eq:Riemann} that we can write the Riemann
tensor entirely as a function of the connection, rather than any explicit
metric. Importantly, a difference of two connections transforms as
a tensor, since given $\Gamma$ and $\Gamma'$, the difference of
covariant derivatives of an arbitrary vector is just $\nabla_{\mu}u^{\nu}-\nabla'_{\mu}u^{\nu}=(\Gamma_{\mu\rho}^{\nu}-\Gamma'{}_{\mu\rho}^{\nu})u^{\rho}$.
Since $\nabla_{\mu}u^{\nu}-\nabla'_{\mu}u^{\nu}$ is clearly a tensor,
and since this holds for arbitrary $u$, it must be that $\Gamma_{\mu\rho}^{\nu}-\Gamma'{}_{\mu\rho}^{\nu}$
is a tensor, too. Hence, varying $\Gamma$ via the tensor $\delta\Gamma_{\nu\rho}^{\mu}$,
the covariant derivative of $\delta\Gamma$ is well defined. It is
then a straightforward exercise to see that $\delta R_{\;\;\nu\rho\sigma}^{\mu}=\nabla_{\rho}(\delta\Gamma_{\sigma\nu}^{\mu})-\nabla_{\sigma}(\delta\Gamma_{\rho\nu}^{\mu})$.
Contracting two indices, one has the \emph{Palatini identity},
\begin{equation}
\delta R_{\mu\nu}=\nabla_{\rho}(\delta\Gamma_{\nu\mu}^{\rho})-\nabla_{\nu}(\delta\Gamma_{\rho\mu}^{\rho}),
\end{equation}
so using metric compatibility,
\begin{equation}
\delta R=R_{\mu\nu}\delta g^{\mu\nu}+\nabla_{\rho}(g^{\mu\nu}\delta\Gamma_{\nu\mu}^{\rho}-g^{\mu\rho}\delta\Gamma_{\nu\mu}^{\nu}).
\end{equation}
Putting this all together,
\begin{equation}
\begin{aligned}\delta S & =\frac{1}{16\pi G}\int_{{\cal M}}{\rm d}^{D}x\sqrt{-\det g}\left(R_{\mu\nu}-\frac{1}{2}Rg_{\mu\nu}+\Lambda g_{\mu\nu}-8\pi GT_{\mu\nu}\right)\delta g^{\mu\nu}\\
 & \;\;\;+\frac{1}{16\pi G}\int_{{\cal M}}{\rm d}^{D}x\sqrt{-\det g}\nabla_{\rho}(g^{\mu\nu}\delta\Gamma_{\nu\mu}^{\rho}-g^{\mu\rho}\delta\Gamma_{\nu\mu}^{\nu}).
\end{aligned}
\label{eq:dS}
\end{equation}
Now, the final term is clearly a boundary term, which cannot impact
physics in the bulk of ${\cal M}$, so we conclude that the term in
parentheses in the first line must vanish on the classical saddle
point of the path integral, which precisely gives us the Einstein
equations in Eq.~\eqref{eq:Einstein}.

\subsection{Gibbons\textendash Hawking\textendash York boundary term}

To be more rigorous, we should allow for the case where we have a
spacetime with a boundary $\partial{\cal M}\neq\varnothing$. In that
case, we add a boundary term to the Einstein\textendash Hilbert action
in Eq.~\eqref{eq:SEH}, the \emph{Gibbons\textendash Hawking\textendash York
(GHY) term}~\citep{Gibbons:1976ue,York:1972sj},
\begin{equation}
S_{{\rm GHY}}=\frac{1}{8\pi G}\int_{\partial{\cal M}}{\rm d}^{D-1}y\,n^{2}\sqrt{|\det h|}K.\label{eq:GHY}
\end{equation}
Let us break down the notation. For $\partial{\cal M}$ not null,
we define a unit vector $n^{\mu}$ orthogonal to the boundary, with
signature $n^{2}=n_{\mu}n^{\mu}=\pm1$ depending on whether (that
component of) $\partial{\cal M}$ is spacelike or timelike. The induced
metric on $\partial{\cal M}$ is then $h_{\mu\nu}=g_{\mu\nu}-n^{2}\,n_{\mu}n_{\nu}$,
and $K=\nabla_{\mu}n^{\mu}$ is the extrinsic curvature. The coordinates
$y$ lie within $\partial{\cal M}$, so that on the boundary, $g_{\mu\nu}{\rm d}x^{\mu}{\rm d}x^{\nu}=h_{\mu\nu}{\rm d}y^{\mu}{\rm d}y^{\nu}$.
Let us impose Dirichlet boundary conditions for the metric, so that
the variation of $g^{\mu\nu}$ vanishes on $\partial{\cal M}$. Since
$n^{2}=\pm1={\rm const}$, we have $K=g^{\mu\nu}\nabla_{\nu}n_{\mu}=(h^{\mu\nu}+n^{2}n^{\mu}n^{\nu})\nabla_{\nu}n_{\mu}=h^{\mu\nu}\nabla_{\nu}n_{\mu}=h^{\mu\nu}(\partial_{\nu}n_{\mu}-\Gamma_{\mu\nu}^{\rho}n_{\rho})$,
so the variation of the GHY term is
\begin{equation}
\begin{aligned}\delta S_{{\rm GHY}} & =\frac{1}{8\pi G}\int_{\partial{\cal M}}{\rm d}^{D-1}y\,n^{2}\sqrt{|\det h|}\delta K\\
 & =-\frac{1}{8\pi G}\int_{\partial{\cal M}}{\rm d}^{D-1}y\,n^{2}\sqrt{|\det h|}h^{\mu\nu}n_{\rho}\delta\Gamma_{\mu\nu}^{\rho}\\
 & =-\frac{1}{16\pi G}\int_{\partial{\cal M}}{\rm d}^{D-1}y\,n^{2}\sqrt{|\det h|}h^{\mu\nu}n^{\rho}(\partial_{\nu}\delta g_{\rho\mu}+\partial_{\mu}\delta g_{\rho\nu}-\partial_{\rho}\delta g_{\mu\nu}),
\end{aligned}
\end{equation}
where we used that $\delta g^{\mu\nu}=0$ on $\partial{\cal M}$.
This Dirichlet condition means that the tangent components of derivatives
of $\delta g_{\mu\nu}$ also vanish on the boundary, $h^{\mu\rho}\partial_{\rho}\delta g_{\alpha\beta}=0$
(which we also used above in order to set $\delta(h^{\mu\nu}\partial_{\nu}n_{\mu})$
to zero), so
\begin{equation}
\delta S_{{\rm GHY}}=\frac{1}{16\pi G}\int_{\partial{\cal M}}{\rm d}^{D-1}y\,n^{2}\sqrt{|\det h|}h^{\mu\nu}n^{\rho}\partial_{\rho}\delta g_{\mu\nu}.\label{eq:dSGHY}
\end{equation}
We compare this with the total derivative term in the second line
of $\delta S$ in Eq.~\eqref{eq:dS}, which we can write as
\begin{equation}
\begin{aligned} & \frac{1}{16\pi G}\int_{{\cal M}}{\rm d}^{D}x\sqrt{-\det g}\nabla_{\rho}(g^{\mu\nu}\delta\Gamma_{\nu\mu}^{\rho}-g^{\mu\rho}\delta\Gamma_{\nu\mu}^{\nu})\\
 & =\frac{1}{16\pi G}\int_{{\cal M}}{\rm d}^{D}x\,\partial_{\rho}\left[\sqrt{-\det g}(g^{\mu\nu}\delta\Gamma_{\nu\mu}^{\rho}-g^{\mu\rho}\delta\Gamma_{\nu\mu}^{\nu})\right]\\
 & =\frac{1}{16\pi G}\int_{\partial{\cal M}}{\rm d}^{D-1}y\,n^{2}\sqrt{|\det h|}n_{\rho}(g^{\mu\nu}\delta\Gamma_{\nu\mu}^{\rho}-g^{\mu\rho}\delta\Gamma_{\nu\mu}^{\nu}).
\end{aligned}
\end{equation}
Now, a nice identity is $\Gamma_{\nu\mu}^{\nu}=g^{\nu\rho}\partial_{\mu}g_{\nu\rho}/2$,
so on $\partial{\cal M}$, $n^{\mu}\delta\Gamma_{\nu\mu}^{\nu}=g^{\nu\rho}n^{\mu}\partial_{\mu}\delta g_{\nu\rho}/2$.
Meanwhile, 
\begin{equation}
n_{\rho}g^{\mu\nu}\delta\Gamma_{\nu\mu}^{\rho}=\frac{1}{2}(h^{\mu\nu}+n^{2}n^{\mu}n^{\nu})n^{\rho}(\partial_{\mu}\delta g_{\rho\nu}+\partial_{\nu}\delta g_{\rho\mu}-\partial_{\rho}\delta g_{\nu\mu})=-\frac{1}{2}h^{\mu\nu}n^{\rho}\partial_{\rho}\delta g_{\mu\nu}+\frac{1}{2}n^{2}n^{\mu}n^{\nu}n^{\rho}\partial_{\mu}\delta g_{\rho\nu},
\end{equation}
so putting this all together, we have
\begin{equation}
\frac{1}{16\pi G}\int_{{\cal M}}{\rm d}^{D}x\sqrt{-\det g}\nabla_{\rho}(g^{\mu\nu}\delta\Gamma_{\nu\mu}^{\rho}-g^{\mu\rho}\delta\Gamma_{\nu\mu}^{\nu})=-\frac{1}{16\pi G}\int_{\partial{\cal M}}{\rm d}^{D-1}y\,n^{2}\sqrt{|\det h|}h^{\mu\nu}n^{\rho}\partial_{\rho}\delta g_{\mu\nu}.
\end{equation}
We recognize this as precisely $-\delta S_{{\rm GHY}}$ from Eq.~\eqref{eq:dSGHY}.
So we have repaired the boundary integral, making the variation of
the Einstein\textendash Hilbert action well defined even in spacetimes
with boundary:
\begin{equation}
\delta S+\delta S_{{\rm GHY}}=\frac{1}{16\pi G}\int_{{\cal M}}{\rm d}^{D}x\sqrt{-\det g}\left(R_{\mu\nu}-\frac{1}{2}Rg_{\mu\nu}+\Lambda g_{\mu\nu}-8\pi GT_{\mu\nu}\right)\delta g^{\mu\nu}.
\end{equation}

\part{Geodesics, Singularities, and Horizons}\label{chap:geo}

In this chapter, we will build up some critical technology in classical
GR: the Raychaudhuri equation. This equation tells us about how nearby
geodesics evolve over time, in particular, how areas and volumes spanned
by collections of observers deform as they move through spacetime.
It's a beautiful, observer-centric version of the Einstein equations,
but in addition, it has profound implications. In particular, it implies
that both the early universe and the centers of black holes contain
singularities, as well as implies Hawking's area theorem for black
holes, which presages black hole thermodynamics. All of these results
point to the breakdown of classical GR, which is remarkable since
the Raychaudhuri equation itself is just (a component of) the Einstein
equations, viewed from a geodesic point of view. As a result, studying
this aspect of GR allows us to bridge foundational classical calculation
and results that are used daily in cutting-edge research.

\section{Geodesic Congruences}\label{sec:geo}

Let $u^{\mu}={\rm d}x^{\mu}/{\rm d}\tau$ be the (timelike) four-velocity
of an observer. If they feel no external forces, their path through
spacetime extremizes the proper time through the (pseudo-)Riemannian
manifold, defined by the \emph{geodesic equation}:
\begin{equation}
u^{\nu}\nabla_{\nu}u^{\mu}=\frac{{\rm d}u^{\mu}}{{\rm d}\tau}+\Gamma_{\nu\rho}^{\mu}u^{\nu}u^{\rho}=0.
\end{equation}
Here, $\tau$ is the proper time. One can derive the geodesic equation
by writing the observer's worldline action,
\begin{equation}
L=-m\int{\rm d}\tau\sqrt{-g_{\mu\nu}u^{\mu}u^{\nu}},
\end{equation}
and varying with respect to $x^{\mu}(\tau)$. We will frequently use
the notion of inextendible geodesics: ones that we have not artificially
truncated, and that therefore cannot be carried on further by additional
geodesic evolution. Of course, inextendible geodesics can still end
at boundaries of our spacetime or singularities. Instead of a single
geodesic, let's now suppose instead that we have a family of nearby
geodesics and study their geometry.

\subsection{Geometry of families of geodesics}

Consider a collection of nearby geodesics $x^{\mu}(\tau,\sigma)$,
where $\sigma$ is a parameter enumerating where in the bundle we
are, on a surface of fixed $\tau$, which we'll now just treat as
a coordinate label, and not proper time, so that our manifold has
coordinates $(\sigma,\tau)$. Of course, geodesics that start off
nearby need not stay that way forever; nearby observers can drift
apart, pulled by tidal forces. We define tangent vectors $u^{\mu}=\partial x^{\mu}/\partial\tau$
along the geodesic and $v^{\mu}=\partial x^{\mu}/\partial\sigma$
transverse. So $u^{\nu}\nabla_{\nu}v^{\mu}$ describes a ``relative
velocity'' between geodesics, and $u^{\rho}\nabla_{\rho}(u^{\nu}\nabla_{\nu}v^{\mu})$
a ``relative acceleration.'' Since $u$ and $v$ are now coordinate
vectors, $[u,v]=0$, and so $v^{\nu}\nabla_{\nu}u^{\mu}=u^{\nu}\nabla_{\nu}v^{\mu}$.
Then using the definition of the covariant derivative, we find the
\emph{equation of geodesic deviation},
\begin{equation}
u^{\rho}\nabla_{\rho}(u^{\nu}\nabla_{\nu}v^{\mu})=\frac{{\rm D}^{2}}{{\rm d}\tau^{2}}v^{\mu}=R_{\;\;\nu\rho\sigma}^{\mu}u^{\nu}u^{\rho}v^{\sigma},\label{eq:deviation}
\end{equation}
where ${\rm D}/{\rm d}\tau=u^{\mu}\nabla_{\mu}$ is the directional
derivative.

A codimension-zero family of geodesic curves\textemdash that is, a
set of curves in a region of spacetime such that every point in that
region is located on precisely one geodesic\textemdash is called a
\emph{geodesic congruence}. If we have parameterized spacetime with
our coordinates $\tau$ (along the geodesic congruence) and $\sigma$
(transverse to it), such that any constant-$\tau$ hypersurface $\Sigma$
is orthogonal to $u$, then as we discussed in Chapter~\ref{sec:intro},
in slightly different notation, we have a projection tensor onto $\Sigma$,
\begin{equation}
P_{\mu\nu}=g_{\mu\nu}-u^{2}u_{\mu}u_{\nu},
\end{equation}
where we now require unit normalization $u^{2}=\pm1$ at our chosen
value of $\tau$. This projection tensor is idempotent, $P_{\;\;\rho}^{\mu}P_{\;\;\nu}^{\rho}=P_{\;\;\nu}^{\mu}$,
and acts like a metric for vectors tangent to $\Sigma$: $y^{\mu}z^{\nu}P_{\mu\nu}=y^{\mu}z^{\nu}g_{\mu\nu}$.
It sometimes goes by the name \emph{first fundamental form}. The extrinsic
curvature of $\Sigma$\textemdash its curvature within the ambient
spacetime\textemdash is sometimes also called the \emph{second fundamental
form} and is given by 
\begin{equation}
K_{\mu\nu}=\frac{1}{2}{\cal L}_{u}P_{\mu\nu}=\frac{1}{2}P_{\;\;\mu}^{\alpha}P_{\;\;\nu}^{\beta}{\cal L}_{u}g_{\alpha\beta}=P_{\;\;\mu}^{\alpha}P_{\;\;\nu}^{\beta}\nabla_{(\alpha}u_{\beta)}=\nabla_{\mu}u_{\nu}-u^{2}u_{\mu}\frac{{\rm D}}{{\rm d}\tau}u_{\nu},
\end{equation}
where ${\cal L}$ is the Lie derivative. The extrinsic curvature is
symmetric and transverse, $u^{\mu}K_{\mu\nu}=0$, and by hypersurface
orthogonality of $u$, one can show that $K_{\mu\nu}=K_{\nu\mu}$.
For $u$ a geodesic, $K_{\mu\nu}=\nabla_{\mu}u_{\nu}$. See Ref.~\citep{Sean}
for further details. We can also define the Riemann tensor describing
the intrinsic curvature of $\Sigma$, i.e., the three-dimensional
Riemann tensor $\!\,^{(3)}R_{\;\;\nu\rho\sigma}^{\mu}$ within the
hypersurface. Together, the extrinsic curvature and the intrinsic
Riemann tensor form a decomposition of the full Riemann tensor of
the embedding spacetime via the \emph{Gauss\textendash Codazzi equations}.
Gauss's equation is
\begin{equation}
\!\,^{(3)}R_{\;\;\nu\rho\sigma}^{\mu}=P_{\;\;\alpha}^{\mu}P_{\;\;\nu}^{\beta}P_{\;\;\rho}^{\gamma}P_{\;\;\sigma}^{\delta}R_{\;\;\beta\gamma\delta}^{\alpha}+u^{2}(K_{\;\;\rho}^{\mu}K_{\nu\sigma}-K_{\;\;\sigma}^{\mu}K_{\nu\rho}),
\end{equation}
while the Codazzi equation is~\citep{MTW}
\begin{equation}
u_{\alpha}P_{\;\;\nu}^{\beta}P_{\;\;\rho}^{\gamma}P_{\;\;\sigma}^{\delta}R_{\;\;\beta\gamma\delta}^{\alpha}=P_{\;\;\nu}^{\beta}P_{\;\;\rho}^{\gamma}P_{\;\;\sigma}^{\delta}(\nabla_{\delta}K_{\beta\gamma}-\nabla_{\gamma}K_{\beta\delta}).
\end{equation}

We also take this opportunity to develop some other commonly used
topological terminology. Many of these terms are discussed in Wald's
textbook~\citep{Wald} and are reviewed in conveniently distilled
form in Ref.~\citep{Akers:2017nrr}. A \emph{fiber bundle} is a space
that locally looks like some product manifold, ${\cal M}_{1}\times{\cal M}_{2}$,
but globally may have nontrivial structure (a common such situation
is if there is some warp factor multiplying the metric of ${\cal M}_{2}$
whose value depends on locations in ${\cal M}_{1}$). Given a manifold
${\cal M}$ and point $p\in{\cal M}$, the \emph{tangent space} $T_{p}{\cal M}$
is just a vector space comprising all of the tangent vectors at $p$.
By local flatness, $T_{p}{\cal M}$ is isomorphic to Minkowski space.
The \emph{tangent bundle }of the full spacetime is then $T{\cal M}=\cup_{p\in{\cal M}}\{p\}\times T_{p}{\cal M}$.
If $T{\cal M}$ describes the space of velocity vectors at every point
in the spacetime, then $T_{p,v}T{\cal M}=T_{p}{\cal M}\times T_{v}T_{p}{\cal M}$
is the tangent space of $T{\cal M}$ at point $p\in{\cal M}$ and
velocity $v\in T_{p}{\cal M}$, describing some set of acceleration
vectors. Every choice of initial data $(p,v)\in T{\cal M}$ picks
out a unique inextendible geodesic $c_{p,v}(\lambda)$ with affine
parameter $\lambda$. Then the \emph{exponential map} is the map from
$T{\cal M}\rightarrow{\cal M}$ defined by sending $(p,v)$ to $c_{p,v}(1)$,
provided the latter exists (i.e., the relevant geodesic has not terminated).
Restricted to a point $p$, one writes $\exp_{p}(v)=c_{p,v}(1)$ as
a map from $T_{p}{\cal M}$ to ${\cal M}$. The differential of the
exponential map, $\exp_{p^{*}}$, takes us from $T_{v}T_{p}{\cal M}$
to $T_{c_{p,v}(1)}{\cal M}$, parameterizing how the map $\exp_{p}(v)$
varies under infinitesimal changes in the initial velocity $v$. For
a smooth submanifold $\Sigma\subset{\cal M}$, the \emph{normal bundle}
is defined as $N\Sigma=\cup_{p\in\Sigma}\{p\}\times T_{p}\Sigma^{\perp}$
for $T_{p}\Sigma^{\perp}$ comprising tangent vectors orthogonal to
$\Sigma$ at $p$. Then $\exp_{\Sigma}$ defines a surface-orthogonal
exponential map, taking a point $(p,v)\in N\Sigma$ to $c_{p,v}(1)$.
Its differential is called the \emph{Jacobian}, $\exp_{\Sigma^{*}}$,
which maps $T_{p,v}N\Sigma$ to $T{\cal M}$. If $\exp_{\Sigma^{*}}$
is not an isomorphism in a neighborhood of some point $(p,v)$, then
we say that $\exp_{\Sigma}$ is singular and say that $(p,v)$ has
\emph{conjugate point} at $c_{p,v}(1)$. For geodesic congruences
discussed above, a conjugate point is a \emph{caustic}, where infinitesimally
close geodesics cross. We will come back to this concept shortly in
the context of Jacobi fields, but it's worth having the formal topological
definitions in hand as well.

\subsection{Raychaudhuri equation}

Let us consider a timelike geodesic congruence defined as above, where
for convenience we will fix the normalization $u^{2}=-1$. We can
think of the relative velocity introduced before Eq.~\eqref{eq:deviation},
which recall equals $v^{\nu}\nabla_{\nu}u^{\mu}=v^{\nu}K_{\nu}^{\;\;\mu}$,
as measuring the failure of $v$ to be parallel transported along
$u$. Here, we will define $B_{\mu\nu}=\nabla_{\nu}u_{\mu}$, but
we will not assume that this is a hypersurface-orthogonal extrinsic
curvature $K$ anymore, so in particular it may not be symmetric;
this will eventually allow us to consider congruences that have some
rotation. We note that $B$ is still tangent to $\Sigma$, since $u^{\mu}B_{\nu\mu}=0$
by the geodesic equation, while $u^{\mu}B_{\mu\nu}=\nabla_{\nu}(u^{2})/2=0$
since $u^{2}=-1$. We can decompose $B$ into its irreducible representations
under the Lorentz group,
\begin{equation}
\begin{aligned}B_{\mu\nu} & =\frac{1}{D-1}\theta P_{\mu\nu}+\varsigma_{\mu\nu}+\omega_{\mu\nu}\\
\theta & =P^{\mu\nu}B_{\mu\nu}=\nabla_{\mu}u^{\mu}\\
\varsigma_{\mu\nu} & =B_{(\mu\nu)}-\frac{1}{D-1}\theta P_{\mu\nu}\\
\omega_{\mu\nu} & =B_{[\mu\nu]},
\end{aligned}
\end{equation}
working in $D$ spacetime dimensions. Here, $\varsigma_{\mu\nu}$
is symmetric and traceless under $P$, and $\omega_{\mu\nu}$ is antisymmetric.
These quantities have names: $\theta$ is the \emph{expansion}, $\varsigma_{\mu\nu}$
is the \emph{shear}, and $\omega_{\mu\nu}$ is the \emph{rotation
}or \emph{vorticity} of the congruence. If you picture the set of
points defined by the congruence at an instant of $\tau$, $\theta$
tells you how the volume enclosed by those points changes with $\tau$
as we flow along the congruence; meanwhile, $\varsigma_{\mu\nu}$
tells you about constant-volume symmetric distortion\textemdash like
squashing/stretching the sphere of points while keeping its volume
fixed, such as the effect generated by gravitational waves\textemdash while
$\omega_{\mu\nu}$ tells you about distortions that twist the sphere
of points.

The information about how $B_{\mu\nu}$ evolves along $\tau$, along
with the induced metric on surfaces of constant $\tau$, describes
the full spacetime geometry. The reason is immediate, at least in
the case where we consider hypersurface orthogonal $u^{\mu}$, so
that $B_{\mu\nu}=K_{\mu\nu}$: since we are considering a geodesic
congruence, every point in the spacetime belongs to some geodesic
at some instant. The full geometry of the points in the congruence
at an instant of $\tau$ is a submanifold whose extrinsic curvature
is given by $K_{\mu\nu}$. Sweeping $\Sigma$ forward through its
evolution in $\tau$ sweeps through the full spacetime, and the description
of $K_{\mu\nu}$ as a function of $\tau$, along with the induced
metric on the $\tau$ slices, comprises the full spacetime geometry.

By direct computation, recalling the definition of the Riemann tensor
as the commutator of covariant derivatives, we find
\begin{equation}
\begin{aligned}\frac{{\rm D}}{{\rm d}\tau}B_{\mu\nu} & =u^{\rho}\nabla_{\rho}\nabla_{\nu}u_{\mu}\\
 & =u^{\rho}\nabla_{\nu}\nabla_{\rho}u_{\mu}+u^{\rho}u^{\sigma}R_{\rho\mu\nu\sigma}\\
 & =\nabla_{\nu}(u^{\rho}\nabla_{\rho}u_{\mu})-(\nabla_{\nu}u^{\rho})(\nabla_{\rho}u_{\mu})+u^{\rho}u^{\sigma}R_{\rho\mu\nu\sigma}\\
 & =-B_{\;\;\nu}^{\rho}B_{\mu\rho}+u^{\rho}u^{\sigma}R_{\rho\mu\nu\sigma},
\end{aligned}
\end{equation}
using the geodesic equation in the final line. Taking the trace gives
us the \emph{Raychaudhuri equation}:
\begin{equation}
\frac{{\rm d}\theta}{{\rm d}\tau}=-\frac{1}{D-1}\theta^{2}-\varsigma_{\mu\nu}\varsigma^{\mu\nu}+\omega_{\mu\nu}\omega^{\mu\nu}-u^{\mu}u^{\nu}R_{\mu\nu}.\label{eq:Raychaudhuri}
\end{equation}
This will be an extremely useful result. One can show that the $u^{\mu}$
are globally orthogonal to a family of hypersurfaces if and only if
$\omega_{\mu\nu}=0$ as a consequence of Frobenius's theorem.\footnote{Frobenius's theorem says that specifying a smoothly-varying family of $n$-dimensional subspaces $S_p$ of $T_p {\cal  M}$ at each $p\in {\cal M}$ defines a foliation of ${\cal M}$ into a disjoint union of $n$-dimensional submanifolds if and only if the set of vector fields with values in $S_p$ is closed under taking commutators, so $[v_1,v_2](p)\in S_p$ for all vector fields satisfying $v_1(p),v_2(p)\in S_p$ at all $p\in {\cal M}$. See Appendix C of Ref.~\cite{Sean} for further discussion.}

The other components can be straightforwardly computed as well:
\begin{equation}
\begin{aligned}\frac{{\rm D}}{{\rm d}\tau}\varsigma_{\mu\nu} & =-\frac{2}{D-1}\theta\varsigma_{\mu\nu}-\varsigma_{\mu\rho}\varsigma_{\;\;\nu}^{\rho}-\omega_{\mu\rho}\omega_{\;\;\nu}^{\rho}+\frac{1}{D-1}P_{\mu\nu}\left(\varsigma_{\alpha\beta}\varsigma^{\alpha\beta}-\omega_{\alpha\beta}\omega^{\alpha\beta}\right)\\
 & \qquad+u^{\rho}u^{\sigma}R_{\rho(\mu\nu)\sigma}+\frac{1}{D-1}P_{\mu\nu}u^{\rho}u^{\sigma}R_{\rho\sigma}\\
\frac{{\rm D}}{{\rm d}\tau}\omega_{\mu\nu} & =-\frac{2}{D-1}\theta\omega_{\mu\nu}+2\varsigma_{[\mu}^{\;\;\rho}\omega_{\nu]\rho}^{\phantom{\rho}},
\end{aligned}
\end{equation}
where we used the Bianchi identity $R_{\mu[\nu\rho\sigma]}=0$ to
simplify the final expression. We see in particular that if we have
some instant where $\omega_{\mu\nu}=0$, then it remains zero at all
other times. For such a congruence\textemdash that is, one where there
is some hypersurface somewhere on which the $u^{\mu}$ are normal
to the surface\textemdash we have a completely \emph{irrotational}
congruence. The picture to have in mind is some global spacelike surface
to which the $u^{\mu}$ are orthogonal and parameterize the direction
of the flow of time.

\section{Cosmological Singularity Theorem}\label{sec:cosmosing}

We see that if $\omega=0$ (an irrotational congruence), then each
term in Eq.~\eqref{eq:Raychaudhuri} enters with a minus sign. Indeed,
since these objects are real, $\theta^{2}$ and $\varsigma_{\mu\nu}\varsigma^{\mu\nu}$
are both $\geq0$. What about $u^{\mu}u^{\nu}R_{\mu\nu}$? Since $u^{\mu}$
is the time direction of some observer, then in the case of zero pressure,
and assuming the Einstein equation, $u^{\mu}u^{\nu}R_{\mu\nu}$ is
just the energy density, which we would expect to be positive. In
that case, all of the terms on the right-hand side of Eq.~\eqref{eq:Raychaudhuri}
are negative, and we have ${\rm d}\theta/{\rm d}\tau<0$. This is
what we usually expect: the logarithmic rate of expansion of a set
of observers falls with time, and trajectories are focused under the
gravitational effects of curvature and matter. This observation underlines
the importance of \emph{energy conditions}.

\subsection{Energy conditions}

Let us assume the Einstein equation throughout, so we can freely replace
$R_{\mu\nu}$ with $T_{\mu\nu}-\frac{1}{D-2}T_{\alpha}^{\;\;\alpha}g_{\mu\nu}$.
It will also be useful to consider the case where $T_{\mu\nu}$ is
described by a fluid with some density $\rho$ and pressure $p$,
\begin{equation}
T_{\mu\nu}={\rm diag}(\rho,p,p,p)=(\rho+p)u_{\mu}u_{\nu}+pg_{\mu\nu}.
\end{equation}
Then the following energy conditions are commonly used:
\begin{equation}
\!\!\!\!\!\begin{aligned} & \textit{Null Energy Condition (NEC)}: & \!\!\!\! & \text{\ensuremath{\forall} null \ensuremath{k}, \ensuremath{T_{\mu\nu}k^{\mu}k^{\nu}\geq0}} & \!\!\!\!\!\!\text{\ensuremath{\implies}} & \text{\ensuremath{\rho+p\geq0}}\\
 & \textit{Weak Energy Condition (WEC)}: & \!\!\!\! & \text{\ensuremath{\forall} timelike \ensuremath{t}, \ensuremath{T_{\mu\nu}t^{\mu}t^{\nu}\geq0}} & \!\!\!\!\!\!\text{\ensuremath{\implies}} & \text{\ensuremath{\rho\geq0} and \ensuremath{\rho+p\geq0}}\\
 & \textit{Dominant Energy Condition (DEC)}: & \!\!\!\! & \text{WEC + \ensuremath{T^{\mu\nu}t_{\mu}} nonspacelike} & \!\!\!\!\!\!\text{\ensuremath{\implies}} & \text{\ensuremath{\rho\geq|p|}}\\
 & \textit{Null Dominant Energy Condition (NDEC)}: & \!\!\!\! & \text{NEC + \ensuremath{T^{\mu\nu}k_{\mu}} nonspacelike} & \!\!\!\!\!\!\text{\ensuremath{\implies}} & \text{\ensuremath{\rho\geq|p|} or \ensuremath{\rho=-p}}\\
 & \textit{Strong Energy Condition (SEC)}: & \!\!\!\! & \text{\ensuremath{\forall} timelike \ensuremath{t},\,\ensuremath{R_{\mu\nu}t^{\mu}t^{\nu}\geq0}} & \!\!\!\!\!\!\text{\ensuremath{\implies}} & \text{\ensuremath{\rho+p\geq0} and \ensuremath{\rho+3p\geq0}}.
\end{aligned}
\!\!\!\!\!\!\!\!\!
\end{equation}
We have the following logical structure:
\begin{equation}
\begin{aligned}\text{DEC} & \implies\!\!\!\! & \text{WEC} & \ensuremath{\implies}\text{NEC}\\
\text{DEC} & \implies\!\!\!\! & \text{NDEC} & \implies\text{NEC}\\
 &  & \text{SEC} & \ensuremath{\implies}\text{NEC}.
\end{aligned}
\end{equation}
There are forms of quantum matter that violate any and all of these
energy conditions locally. However, most of the time, for the kinds
of classical matter you encounter every day, all of these energy conditions
are satisfied.

Below, we will be interested in a slightly modified version of the
SEC where we demand that matter satisfy the SEC, but where we allow
an arbitrary cosmological constant $\Lambda$. We will call this slightly
weakened condition the $\Lambda$SEC.

\subsection{The Big Bang}

If we assume some energy conditions, the Raychaudhuri equation can
be used to prove extremely powerful statements. In particular, we
can investigate the beginning of the universe! You've probably heard
of homogeneous and isotropic FLRW spacetimes, the Hubble constant,
etc. But you might well ask: How much of the conclusions of standard
cosmology depend on our choice of ansatz for the spacetime? The \emph{cosmological
singularity theorem }allows us to free ourselves of this ansatz and
instead prove, under very general assumptions, that the universe must
have experienced a Big Bang: a prediction of a singular beginning
of time, beyond which GR breaks down. See Refs.~\citep{Hirata2012GlobalStructure,Wald}
for further reading. It is worth noting that what the singularity
theorem strictly proves is geodesic incompleteness of the spacetime;
we will not derive the existence of a spacetime region with divergent
curvature. The same will be true of the black hole singularity theorem
that we will discuss later.

Let us specialize to $D=4$ dimensions. In FLRW, the Hubble parameter
$H=\dot{a}/a$ is the logarithmic rate of change in the linear scale
of the universe. So we can think of $H$ as $\langle\theta\rangle/3$,
an averaged value of the expansion parameter $\theta$, on a slice
of constant time. This gives us motivation to ask about how $\theta$
may cosmologically evolve. If we assume the $\Lambda$SEC and an irrotational
geodesic congruence, then by the Raychaudhuri equation in Eq.~\eqref{eq:Raychaudhuri},
\begin{equation}
\frac{{\rm d}\theta}{{\rm d}\tau}\leq-\frac{1}{3}\theta^{2}+\Lambda.
\end{equation}
If $\Lambda\leq0$, then we have ${\rm d}\theta/{\rm d}\tau\leq-\theta^{2}/3$,
and so defining $\xi=3/\theta$, we have ${\rm d}\xi/{\rm d}\tau\geq1$.
This means that if $\theta>0$ on our time slice at $\tau=\tau_{0}$,
then at some time $\tau_{{\rm c}}$, we have $\xi(\tau_{{\rm c}})=0$,
and so $\theta=+\infty$, where this critical time satisfies
\begin{equation}
\tau_{0}-\frac{3}{\theta(\tau_{0})}\leq\tau_{{\rm c}}<\tau_{0}.
\end{equation}
On the other hand, if $\Lambda>0$, we define $\xi$ as
\begin{equation}
\xi=\sqrt{\frac{3}{4\Lambda}}\log\left(\frac{\theta+\sqrt{3\Lambda}}{\theta-\sqrt{3\Lambda}}\right),
\end{equation}
so provided $\theta>\sqrt{3\Lambda}$, we have
\begin{equation}
\frac{{\rm d}\xi}{{\rm d}\tau}=\frac{{\rm d}\xi}{{\rm d}\theta}\frac{{\rm d}\theta}{{\rm d}\tau}=\frac{{\rm d}\theta/{\rm d}\tau}{-\frac{1}{3}\theta^{2}+\Lambda}\geq1,
\end{equation}
and again, looking backwards in time, we reach a time-slice $\tau_{{\rm c}}$
where $\theta=+\infty$, where $\tau_{0}-\xi(\tau_{0})\leq\tau_{{\rm c}}<\tau_{0}$.
This suggests a singularity! But of course, it's possible for $\theta$
to reach infinity without the geometry being singular: consider a
caustic, where geodesics cross like lines of longitude on a globe.

We are now equipped with the necessary intuition to prove the cosmological
singularity theorem, a landmark result discovered by Roger Penrose
and Stephen Hawking in the late 1960s~\citep{Penrose:1964wq,Hawking:1970zqf}.
In particular, let us assume:
\begin{enumerate}
\item There is a globally-defined direction of time: there is a spacelike
hypersurface $\Sigma$ through which every inextendible timelike curve
passes exactly once, going in the same direction (so no closed timelike
curves).
\item The matter energy-momentum tensor obeys the SEC (but we allow an arbitrary
cosmological constant $\Lambda$).
\item On $\Sigma$, $\theta$ is globally lower-bounded finitely away from
the critical value of $\sqrt{3\Lambda}$, if $\Lambda\geq0$: there
exists some $\epsilon$ for which $\theta-\sqrt{3\Lambda}\geq\epsilon>0$.
If $\Lambda<0$, the bound becomes $\theta\geq\epsilon>0$ on $\Sigma$.
\end{enumerate}
Consider a point $p$ in the past of $\Sigma$, which means there
is at least one timelike curve from $p$ to some point in $\Sigma$.
Let the set of all such paths from $p$ to $\Sigma$ be ${\cal P}(p)$.
On this set, we can define a function $L:\,{\cal P}(p)\rightarrow\mathbb{R}$
defining the proper time along a curve $\gamma\in{\cal P}$ from $p$
to its intersection with $\Sigma$. For each point $p$\textemdash and
thus for each set ${\cal P}(p)$\textemdash we will identify the path
of maximum proper time $\gamma_{{\rm max}}$. (You can see why the
no-time-machine requirement was necessary here, to prevent endless
loops and making $L_{{\rm max}}=L(\gamma_{{\rm max}})$ diverge. There
are some technical continuity conditions on $L$, which you can find
discussed more thoroughly in the literature.) Now, $\gamma_{{\rm max}}$
must be a geodesic from $p$ to the point $q$ where it intersects
$\Sigma$, since maximizing proper time is what geodesics do. It must
be normal to $\Sigma$ at $q$, since otherwise we could increase
the proper time by infinitesimally straightening it. Thus, $\gamma_{{\rm max}}$
is a member of our surface-orthogonal geodesic congruence. If $L_{{\rm max}}>\xi(\tau_{0})$,
then there must be orbit crossing in the geodesic congruence between
$p$ and $q$.

But this is a contradiction! As soon as you extend a geodesic past
a caustic, it is no longer the maximal-length geodesic. We can see
this explicitly as follows. Let ${\cal D}(\tau,\sigma)$ be a deformation
of our path $\gamma_{{\rm max}}$, where we treat $(\tau,\sigma)$
as coordinates and choose ${\cal D}(\tau,0)=\gamma_{{\rm max}}(\tau)$.
Let $u^{\mu}=(\partial_{\tau})^{\mu}{\cal D}$ and $v^{\mu}=(\partial_{\sigma})^{\mu}{\cal D}$.
We fix ${\cal D}(-L_{\max},\sigma)=p$ and ${\cal D}(0,\sigma)\in\Sigma$,
with $u^{\mu}$ normal to $\Sigma$. We have fixed $\tau_{0}=0$.
(For geodesics, the proper term for $v^{\mu}$ defined in this way
is a \emph{Jacobi field}, and a caustic is where a Jacobi field vanishes.)
Note that, at $\sigma=0$, $u^{\mu}$ reduces to the tangent to our
geodesic congruence. We have
\begin{equation}
\frac{{\rm d}L({\cal D})}{{\rm d}\sigma}=\int_{-L_{\max}}^{0}\partial_{\sigma}\sqrt{-u^{2}}{\rm d}\tau=-\int_{-L_{\max}}^{0}\frac{u_{\mu}({\rm D}v^{\mu}/\partial\tau)}{\sqrt{-u^{2}}}{\rm d}\tau=\int_{-L_{\max}}^{0}v_{\mu}\frac{{\rm D}\hat{u}^{\mu}}{\partial\tau}{\rm d}\tau,
\end{equation}
since by commutation of the coordinates ${\rm D}u/\partial\sigma={\rm D}v/\partial\tau$.
In the final equality, we integrated by parts and defined $\hat{u}=u/\sqrt{-u^{2}}$.
Note that the boundary terms vanish: by definition $v=0$ at $p$,
and $u\cdot v=0$ on $\Sigma$. The second derivative is
\begin{equation}
\frac{{\rm d}^{2}L({\cal D})}{{\rm d}\sigma^{2}}=\int_{-L_{{\rm max}}}^{0}\left(\frac{{\rm D}v^{\mu}}{\partial\sigma}\frac{{\rm D}\hat{u}_{\mu}}{\partial\tau}+v_{\mu}\frac{{\rm D}^{2}\hat{u}^{\mu}}{\partial\sigma\partial\tau}\right){\rm d}\tau.
\end{equation}
Now, if we're interested in evaluating this expression at $\sigma=0$,
i.e., at the geodesic $\gamma_{\max}$, then ${\rm D}\hat{u}/\partial\tau$
vanishes by the geodesic equation. Using orthogonality of $u$ and
$v$, the geodesic equation, and commuting derivatives in the second
term using the Riemann tensor, a straightforward calculation gives
\begin{equation}
\left.\frac{{\rm d}^{2}L({\cal D})}{{\rm d}\sigma^{2}}\right|_{\sigma=0}=\int_{-L_{{\rm max}}}^{0}v^{\alpha}u^{\beta}u^{\gamma}\nabla_{\beta}\nabla_{\gamma}v_{\alpha}{\rm d}\tau+\text{Riemann tensor term.}\label{eq:d2L}
\end{equation}

Suppose we choose a path $\gamma\in{\cal D}$ that matches $\gamma_{\max}$
for all $\tau$ between $-L_{{\rm max}}$ and $\tau_{{\rm c}}-\epsilon$,
where the caustic occurs at $\tau_{{\rm c}}$. We define $\gamma$
as a first-order deformation of $\gamma_{\max}$, with tangent vector
chosen as follows:
\begin{equation}
v^{\mu}(\tau)=\begin{cases}
0 & \tau<\tau_{-},\\
X^{\mu}(\tau) & \tau_{-}\leq\tau\leq\tau_{+},\\
J^{\mu}(\tau) & \tau>\tau_{+},
\end{cases}
\end{equation}
defining $\tau_{\pm}=\tau_{{\rm c}}\pm\epsilon$ for some small $\epsilon$.
Here, $J$ is the perturbation away from $\gamma_{\max}$ by some
geodesic $\gamma_{{\rm pert}}$ in ${\cal D}$ that starts at a perturbed
first-order shift away from $\gamma_{\max}$ at $\tau=\tau_{{\rm c}}+\epsilon$,
i.e., it is a nonzero Jacobi field. We choose the interpolation $X$
to satisfy $X(\tau_{-})=0$ and $X(\tau_{+})=J(\tau_{+})$. Since
we are in a small neighborhood, we can ignore the Riemann part of
Eq.~\eqref{eq:d2L}.

Since $\gamma_{{\rm pert}}$ and $\gamma_{\max}$ are geodesics, they
are locally of maximum length, so Eq.~\eqref{eq:d2L} will vanish
on those parts of the integral, i.e., everywhere except $\tau_{-}\leq\tau\leq\tau_{+}$.
Moreover, we can choose $X$ to also be a geodesic, in the neighborhood
of the caustic. Thus, for this direction within ${\cal D}$, $\nabla_{u}\nabla_{u}v^{\alpha}$
has delta-function support at $\tau=\tau_{\pm}$:
\begin{equation}
\begin{aligned}\left.\frac{{\rm d}^{2}L({\cal D})}{{\rm d}\sigma^{2}}\right|_{\sigma=0} & =\int v^{\mu}\left(\left.\frac{{\rm D}v_{\mu}}{{\rm d}\tau}\right|_{\tau=\tau_{-}^{+}}-\left.\frac{{\rm D}v_{\mu}}{{\rm d}\tau}\right|_{\tau_{-}^{-}}\right)\delta(\tau-\tau_{-}){\rm d}\tau\\
 & \qquad+\int v^{\mu}\left(\left.\frac{{\rm D}v_{\mu}}{{\rm d}\tau}\right|_{\tau=\tau_{+}^{+}}-\left.\frac{{\rm D}v_{\mu}}{{\rm d}\tau}\right|_{\tau_{+}^{-}}\right)\delta(\tau-\tau_{+}){\rm d}\tau\\
 & =J^{\mu}(\tau_{+})\left.\left(\frac{{\rm D}J_{\mu}}{{\rm d}\tau}-\frac{{\rm D}X_{\mu}}{{\rm d}\tau}\right)\right|_{\tau=\tau_{+}^{+}}.
\end{aligned}
\end{equation}

Now, in this small neighborhood, we can write the Jacobi field $J$
as $J^{\mu}=w^{\mu}\times(\tau-\tau_{{\rm c}})$, since $J$ must
vanish at $\tau=\tau_{{\rm c}}$ since it is a caustic. Meanwhile,
we must similarly have $X^{\mu}=w^{\mu}\times(\tau-\tau_{-})/2$,
so that $X(\tau_{-})=0$ and $X(\tau_{+})=\epsilon w=J(\tau_{+})$.
Then we have
\begin{equation}
\left.\frac{{\rm d}^{2}L({\cal D})}{{\rm d}\sigma^{2}}\right|_{\sigma=0}=\frac{1}{2}\epsilon w_{\mu}w^{\mu}+O(\epsilon^{2})>0
\end{equation}
since $w$ is a spacelike vector. This means that $\gamma_{\max}$
cannot be a maximum-length geodesic.

This contradiction completes the proof: \begin{equation}
\parbox{0.9\textwidth}{
{\bf Cosmological singularity theorem:} If you follow any observer's trajectory back in time, it must end: the observer will unavoidably hit a singularity within a time of $\xi(\tau_0)$. Thus, GR---assuming the $\Lambda$SEC and the other conditions specified above---implies the inevitability of the Big Bang.}
\end{equation}

\section{Black Hole Theorems}

We are now ready to build some classic results concerning the theory
of black holes, starting with the dynamics of null geodesic congruences
and culminating in Hawking's area theorem and the black hole singularity
theorem.

\subsection{Null geodesic congruences}\label{sec:nullgeo}

We will now turn to the question of null geodesics, rather than timelike
observers. In some sense, and though they are far from our everyday
experience of timelike worldlines, null geodesic congruences are the
most natural way of exploring the structure of spacetime. They divide
``space'' from ``time,'' define the overall causal structure of
spacetime, demarcate event horizons, and more. In the modern anti-de
Sitter / conformal field theory correspondence (AdS/CFT)\textemdash the
holographic description of quantum gravity that has emerged from string
theory\textemdash the notion of \emph{light sheets}, i.e., null geodesic
congruences, is an indispensable tool in current research.

Let us make some definitions. Consider a smooth spacetime ${\cal M}$.
For a set of points $S\subset{\cal M}$, we define the \emph{chronological
future and past} of $S$ as $I^{\pm}[S]$, the set of points $\subset{\cal M}$
accessible via (nonzero length) timelike paths from $S$, and the
\emph{causal future and past} $J^{\pm}[S]$ defined analogously for
\emph{causal} (timelike or null) paths. The \emph{future and past
domain of dependence} of $S$, $D^{\pm}[S]$, is the set of points
$p\in{\cal M}$ through which every past (respectively, future) inextendible
causal curve necessarily intersects $S$. The \emph{domain of dependence}
$D[S]=D^{+}[S]\cup D^{-}[S]$. A set $S$ is \emph{acausal} (respectively,
\emph{achronal}) if there do not exist $p,q\in S$ for which $p$
and $q$ are connected by a causal (respectively, timelike) curve.
We define a \emph{Cauchy surface} $\text{\ensuremath{\Sigma}}$ to
be a closed, achronal set for which $D[\Sigma]={\cal M}$. A spacetime
is \emph{globally hyperbolic} if it has a Cauchy surface. Intuitively,
global hyperbolicity is what we usually mean in physics by causal
determinism: if you specify the data on some initial surface, you
can predict the dynamics at all past and future times. In a spacetime
with asymptotically AdS behavior\textemdash or other spacetimes with
a timelike boundary\textemdash global hyperbolicity must sometimes
be supplemented with appropriate boundary conditions.

\begin{figure}
\begin{centering}
\includegraphics[width=0.42\textwidth]{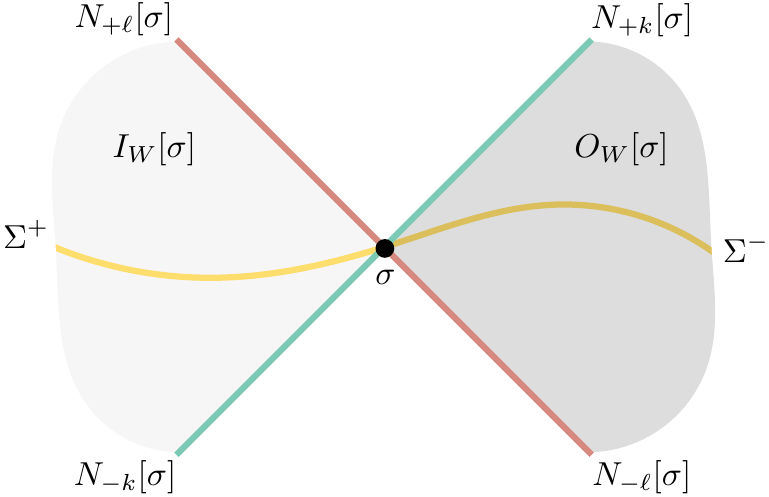}
\par\end{centering}
\caption{Illustration of the division of spacetime induced by the null congruences
orthogonal to some codimension-two surface $\sigma$ (black). A Cauchy
slice (yellow) is divided into inner ($\Sigma^{+}$) and outer ($\Sigma^{-}$)
halves, defining the wedges $I_{W}[\sigma]$ (light gray) and $O_{W}[\sigma]$
(dark gray). The null congruences, with tangents $k$ and $\ell$,
define the light sheets $N_{k}[\sigma]$ (green) and $N_{\ell}[\sigma]$
(red) as in Eq.~\eqref{eq:lightsheets}.\label{fig:lightsheets}}

\end{figure}

Suppose we consider some codimension-two, compact, boundaryless, acausal
surface $\sigma$, e.g., a sphere at an instant of time, located within
some Cauchy surface $\Sigma$. We take $\sigma$ to be orientable
and such that it splits $\Sigma$ into two parts, which we can call
``inside'' and ``outside,'' denoting them as $\Sigma^{+}$ and
$\Sigma^{-}$, respectively. From $\sigma$, one can launch four surface-orthogonal
null congruences, defined by two null vectors $k$ and $\ell$. We
take $k$ to point toward $\Sigma^{-}$ in the future direction, and
$\ell$ toward $\Sigma^{+}$. The four congruences are along $\pm k$
and $\pm\ell$. We can choose the scaling of these null congruences
such that $k\cdot\ell=-1$ on $\sigma$. These congruences split the
spacetime into four regions: the outer and inner wedges, $O_{W}[\sigma]=\mathring{D}[\Sigma^{-}]$
and $I_{W}[\sigma]=\mathring{D}[\Sigma^{+}]$, and the chronological
future and past, $I^{\pm}[\sigma]$. The light sheets\textemdash the
regions spanned by the null geodesic congruences\textemdash are the
boundaries,\footnote{Throughout, we will use standard set notation where $\dot S$ defines the boundary (sometimes denoted $\partial S$) and $\mathring S$ the interior of a set $S$.}
\begin{equation}
\begin{aligned}N_{+k}[\sigma] & =\dot{I}^{+}[\Sigma^{+}]-\Sigma^{+}\\
N_{-k}[\sigma] & =\dot{I}^{-}[\Sigma^{-}]-\Sigma^{-}\\
N_{+\ell}[\sigma] & =\dot{I}^{+}[\Sigma^{-}]-\Sigma^{-}\\
N_{-\ell}[\sigma] & =\dot{I}^{-}[\Sigma^{+}]-\Sigma^{+},
\end{aligned}
\label{eq:lightsheets}
\end{equation}
which we can group into $N_{k}[\sigma]=N_{+k}[\sigma]\cup N_{-k}[\sigma]$
and $N_{\ell}[\sigma]=N_{+\ell}[\sigma]\cup N_{-\ell}[\sigma]$. By
the geodesic equation, $k^{\mu}$ is parallel transported along $N_{k}[\sigma]$
and $\ell^{\mu}$ is parallel transported along $N_{\ell}[\sigma]$.
We would also like to define $\ell^{\mu}$ off of its own congruence,
in particular, to define $\ell$ along $N_{k}[\sigma]$; to do so,
we define $\ell$ to be the orthogonal null vector on each constant-affine
slice of $N_{k}[\sigma]$ with normalization $k\cdot\ell=-1$. We
similarly define $k^{\mu}$ along $N_{\ell}[\sigma]$. See Fig.~\ref{fig:lightsheets}
for an illustration and Ref.~\citep{Bousso:2018fou} and refs. therein
for a review.

Now, using these null vectors, we can define an induced metric on
$\sigma$:\footnote{Note that this is different from the case of $P_{\mu\nu}$, the projector we defined earlier onto a codimension-one surface using the timelike congruence. Here, we are projecting onto a codimension-two surface.}
\begin{equation}
q_{\mu\nu}=g_{\mu\nu}+k_{\mu}\ell_{\nu}+k_{\nu}\ell_{\mu}.\label{eq:indq}
\end{equation}
The null extrinsic curvature for each congruence can be defined as:
\begin{equation}
\begin{aligned}(B_{k})_{\mu\nu} & =q_{\mu}^{\;\;\rho}q_{\nu}^{\;\;\sigma}\nabla_{\sigma}k_{\rho}\\
(B_{\ell})_{\mu\nu} & =q_{\mu}^{\;\;\rho}q_{\nu}^{\;\;\sigma}\nabla_{\sigma}\ell_{\rho},
\end{aligned}
\label{eq:nullextrinsic}
\end{equation}
which we can decompose into null expansions,
\begin{equation}
\begin{aligned}\theta_{k} & =q^{\mu\nu}(B_{k})_{\mu\nu}\\
\theta_{\ell} & =q^{\mu\nu}(B_{\ell})_{\mu\nu},
\end{aligned}
\end{equation}
and shears,
\begin{equation}
\begin{aligned}(\varsigma_{k})_{\mu\nu} & =(B_{k})_{(\mu\nu)}-\frac{1}{D-2}\theta_{k}q_{\mu\nu}\\
(\varsigma_{\ell})_{\mu\nu} & =(B_{\ell})_{(\mu\nu)}-\frac{1}{D-2}\theta_{\ell}q_{\mu\nu}.
\end{aligned}
\end{equation}
We are considering hypersurface-orthogonal congruences here, so the
null extrinsic curvatures are symmetric and there is no rotation tensor.
However, there is still a notion of frame-dragging, i.e., how $\ell$
gets rotated around as it evolves down the $k$ congruence and vice
versa. This is defined by the \emph{twist one-form}:
\begin{equation}
\omega_{\mu}=-\ell_{\nu}q_{\mu}^{\;\;\rho}\nabla_{\rho}k^{\nu}.
\end{equation}
Let us write the Lie derivative along $k$ as ${\cal L}_{k}$, which
for a one-form acts as ${\cal L}_{k}\omega_{\mu}=k^{\nu}\partial_{\nu}\omega_{\mu}+\omega_{\nu}\partial_{\mu}k^{\nu}$,
and define the covariant derivative along $\sigma$ as ${\cal D}_{\mu}=q_{\mu}^{\;\;\nu}\nabla_{\nu}$
and the intrinsic Ricci curvature of constant-affine-parameter slices
of the congruence as ${\cal R}$. Then we can package Einstein's equations
along $N_{k}[\sigma]$ in terms of how $\theta_{k}$, $\omega_{\mu}$,
and $\theta_{\ell}$ evolve along the light sheet. These are known
as the \emph{constraint equations}:
\begin{equation}
\begin{aligned} & \text{Raychaudhuri equation:} & \nabla_{k}\theta_{k} & =-\frac{1}{D-2}\theta_{k}^{2}-(\varsigma_{k})_{\mu\nu}(\varsigma_{k})^{\mu\nu}-R_{kk}\\
 & \text{Damour--Navier--Stokes equation:} & q_{\mu}^{\;\;\nu}{\cal L}_{k}\omega_{\nu} & =-\theta_{k}\omega_{\mu}+\frac{D-3}{D-2}{\cal D}_{\mu}\theta_{k}-{\cal D}^{\nu}(\varsigma_{k})_{\mu\nu}+R_{\mu k}\\
 & \text{cross-focusing equation:} & \nabla_{k}\theta_{\ell} & =-\frac{1}{2}{\cal R}-\theta_{k}\theta_{\ell}+\omega_{\mu}\omega^{\mu}+{\cal D}^{\mu}\omega_{\mu}+R_{k\ell}+\frac{1}{2}R.
\end{aligned}
\label{eq:constrainteqs}
\end{equation}
The analogous equations along $N_{\ell}[\sigma]$ are precisely the
same with $k\leftrightarrow\ell$ and $\omega\rightarrow-\omega$. 

Just as one can think of GR in a $3+1$ formalism, starting with data
on a spacelike Cauchy surface and evolving forward in time, the characteristic
initial data formalism~\citep{Rendall:2000,Brady:1995na,ChoquetBruhat:2010ih,Luk:2011vf,Chrusciel:2012ap,Chrusciel:2012xf,Chrusciel:2014lha}
shows that GR admits a $2+2$ formalism: specifying data on some Cauchy
surface made up of (perhaps piecewise-connected segments of\footnote{In the case of gluing together a spacetime across a null surface on which the energy-momentum tensor has a shock wave, i.e., a delta-function distribution, the Barrab\`{e}s--Israel junction conditions fix how the expansion, twist, and any inaffinity (an additional term $\kappa_k \theta_k$ on the right-hand side of the Raychaudhuri equation) must jump across the shell so that the Einstein equations are distributionally satisfied; see also Refs.~\cite{Engelhardt:2018kcs,Poisson:2002nv}. In the case of gluing across spacelike or timelike boundaries, the Israel junction conditions analogously constrain the extrinsic curvature~\cite{Israel:1966rt}.})
light sheets, with geometric quantities satisfying the constraint
equations in Eq.~\eqref{eq:constrainteqs}, a unique, full spacetime
is completely determined.

\subsection{Hawking's area theorem}\label{sec:areatheorem}

Now let us momentarily shift our focus to the\emph{ event horizons
}of black holes. These are defined teleologically: Given an asymptotically
flat spacetime, where we define \emph{future null infinity} ${\cal I}^{+}$
(pronounced ``scri-plus''), the future event horizon is simply the
boundary of the past of future null infinity: ${\cal H}=\dot{J}^{-}[{\cal I}^{+}]$.
(This defines a future event horizon; a past event horizon, from which
you can leave but never get back, such as that present in the analytically
extended white hole solution we will discuss in Sec.~\ref{sec:Kruskal},
is the boundary of the future of past null infinity ${\cal I}^{-}$.)
Note that this definition of the horizon allows for \emph{naked singularities},
which are conjectured to be usually forbidden by the \emph{cosmic
censorship hypothesis}~\citep{Penrose:1969pc,Wald:1997wa}.\footnote{See also Ref.~\cite{Shapiro:1991zza}, as well as Choptuik's landmark work on critical phenomena in GR~\cite{Choptuik:1992jv}, which showed that naked singularities can be formed in certain circumstances.}

The horizon is generated by a null geodesic congruence with tangent
$k^{\mu}$, which itself is normal to the horizon. Hence the congruence
is irrotational, and so provided the NEC is true, so that $R_{kk}\geq0$,
we have, by the Raychaudhuri equation in Eq.~\eqref{eq:constrainteqs},
\begin{equation}
\frac{{\rm d}\theta}{{\rm d}\lambda}\leq-\frac{1}{D-2}\theta^{2}.\label{eq:Raychrecap}
\end{equation}
Now, the horizon must be achronal: no two points in ${\cal H}$ can
be connected by any timelike curve. Were this not the case, the horizon
would fail to be the boundary of the past of ${\cal I}^{+}$. We can
understand this as follows: if there were a past-directed timelike
path from $p$ to $q$ for $p,q\in{\cal H}$, then since every neighborhood
$U$ of $p$ has a past-directed causal path from ${\cal I}^{+}$
to $U$, that would mean that there exists a past-directed timelike
path from ${\cal I}^{+}$ to $q$; since the chronological (timelike)
past is an open set, this would mean that $q\in I^{-}[{\cal I}^{+}]$
and therefore $q\not\in\dot{I}^{-}[{\cal I}^{+}]=\dot{J}^{-}[{\cal I}^{+}]$.
By definition of the horizon as the boundary of the past, it must
have null tangent. Achronality therefore means that the horizon is
generated by null geodesics. Assuming no singularities on the horizon
itself, these geodesics are inextendible. Since a geodesic cannot
exit the boundary of $\dot{J}^{-}[{\cal I}^{+}]$ once having entered
it, the generators of the horizon cannot hit a caustic in their future
evolution, since once geodesics pass through a caustic, they exit
the boundary of the past and enter its interior~\citep{Akers:2017nrr,Wald}.
That is, past the caustic, points can be connected to ${\cal I}^{+}$
via timelike curves. But anytime we have $\theta=\theta_{0}<0$, we
hit a caustic where $\theta=-\infty$ within a finite affine parameter\textemdash specifically,
within $(D-2)/|\theta_{0}|$\textemdash by Eq.~\eqref{eq:Raychrecap}.
Since this is forbidden by the definition of the horizon, we must
have $\theta\geq0$ on the horizon. But since $\theta={\rm d}(\log{\rm d}{\cal A})/{\rm d}\lambda$
for area element ${\rm d}{\cal A}$ of the congruence, we have the
black hole area theorem, discovered by Hawking in 1971~\citep{Hawking:1971tu}:
\begin{equation}
\frac{{\rm d}}{{\rm d}\lambda}{\rm Area}[{\cal H}]\geq0.\label{eq:areatheorem}
\end{equation}
This observation was crucial to the development of black hole thermodynamics.
It was even recently verified by LIGO~\citep{LIGOScientific:2025rid}.

\subsection{Black hole singularity theorem}\label{sec:BHsing}

Let us consider a codimension-two surface $\sigma$, with orthogonal
null congruences defined by tangents $k$ and $\ell$ as discussed
in Sec.~\ref{sec:nullgeo}. This surface is said to be \emph{normal}
if $\theta_{k}>0$ and $\theta_{\ell}<0$ on $\sigma$. It is said
to be \emph{trapped} if both $\theta_{k}$ and $\theta_{\ell}$ are
negative everywhere on $\sigma$, and \emph{antitrapped} if they are
positive. A marginally trapped surface is one on which $\theta_{\ell}$
is negative and $\theta_{k}=0$, while a marginally antitrapped surface
has $\theta_{\ell}=0$ and $\theta_{k}>0$.

A particular surface of interest is the \emph{outermost} marginally
trapped surface. A marginally trapped surface $\sigma$ is outermost
if it is homologous to the boundary, such that there exists a partial
spacelike Cauchy surface $\Sigma^{-}$ connecting $\sigma$ with the
boundary on which any surface $\sigma'$ in $\Sigma^{-}$ circumscribing
$\sigma$ has ${\rm Area}[\sigma']>{\rm Area}[\sigma]$. The outermost
marginally trapped surface is often dubbed the \emph{apparent horizon}:
a bundle of light rays shot outward along the apparent horizon has
a cross sectional area that is instantaneously constant. This coincides
with our usual intuition of a black hole horizon as the point at which
light rays cannot escape. However, due to the teleological definition
of the event horizon, it is possible for the event horizon to be a
normal surface: you can be crossing an event horizon\textemdash i.e.,
the point of no escaping to ${\cal I}^{+}$\textemdash without realizing
it, due to some infalling shell of matter (as can happen in the Vaidya
geometry we will discuss in Sec.~\ref{sec:Kruskal}). Unfortunately,
apparent horizons are observer dependent: they explicitly depend on
a slicing, as we have seen. The apparent horizon is inside (or coincident
with) the event horizon. The reason is that light rays are marginally
trapped on the apparent horizon, and thus unable to escape to ${\cal I}^{+}$
(since, assuming the NEC, the expansion can only stay zero or become
negative as it evolves). If the apparent horizon were to extend outside
the event horizon, that would contradict the definition of the event
horizon as $\dot{J}^{-}[{\cal I}^{+}]$.

Then the black hole singularity theorem proven by Penrose in 1965~\citep{Penrose:1964wq}
(see also Refs.~\citep{Hawking:1970zqf,Wald,Rokaj}) states:\begin{equation}\parbox{0.9\textwidth}{
{\bf Black hole singularity theorem:} Given a connected, globally hyperbolic spacetime satisfying the NEC, if there exists a noncompact Cauchy slice containing a trapped surface, the spacetime is singular.}
\end{equation}

Let $\theta_{0}<0$ be the maximum value of $\{\theta_{k},\theta_{\ell}\}$
on a trapped surface $\sigma$ within a noncompact Cauchy slice $\Sigma$
of our spacetime ${\cal M}$, and let $\lambda_{0}=(D-2)/|\theta_{0}|$.
Suppose the spacetime is not singular, so all future-directed null
geodesics continue forever, i.e., to infinite affine parameter. Define
a map $f_{+}\!\!:\sigma\times[0,\lambda_{0}]\rightarrow{\cal M}$
such that, for $p\in\sigma$, $f_{+}(p,\lambda)$ is the point in
${\cal M}$ at affine parameter $\lambda$ on the geodesic in $N_{+k}[\sigma]$
starting at $p$. We define $f_{-}$ similarly, but for $N_{+\ell}[\sigma]$.
Since the functions $f_{\pm}$ are continuous and their domains are
compact, their range
\begin{equation}
S=f_{+}(\sigma\times[0,\lambda_{0}])\cup f_{-}(\sigma\times[0,\lambda_{0}])
\end{equation}
 is also compact.

But as we discussed in Sec.~\ref{sec:areatheorem}, the NEC and the
Raychaudhuri equation in Eq.~\eqref{eq:Raychrecap} imply that null
geodesics must go through a caustic for $\lambda\leq\lambda_{0}$.
And once geodesics go through a caustic, they exit $\dot{I}^{+}[\sigma]$
and enter its interior, the chronological future $I^{+}[\sigma]$,
for the same reasons as we discussed there. This is basically the
null version of the construction we explored in depth for the cosmological
singularity theorem: if geodesics cross, there's always a different
smooth geodesic nearby that better extremizes the length. Hence, $\dot{I}^{+}[\sigma]\subset S$,
and therefore since $\dot{I}^{+}[\sigma]$ is closed, it is compact. 

Using global hyperbolicity, we can define a global time function $t:\,{\cal M}\rightarrow\mathbb{R}$,
where $\partial^{\mu}t$ has integral curves that intersect $\Sigma$
exactly once (which we can define as the $t=0$ surface). These integral
curves each intersect $\dot{I}^{+}[\sigma]$ at most once, since it
is an achronal surface. Taking a point $p$ on $\dot{I}^{+}[\sigma]$
and following the integral curve from $p$ back along $-\partial^{\mu}t$
to $\Sigma$ defines a continuous injective function $\psi:\,\dot{I}^{+}[\sigma]\rightarrow\Sigma$.
Let $P\subset\Sigma$ be defined as the image, $P=\psi(\dot{I}^{+}[\sigma])$.
Since $\dot{I}^{+}[\sigma]$ is compact, $P$ is compact and hence
closed. 

But since $\dot{I}^{+}[\sigma]$ is a continuous manifold, for any
$p\in\dot{I}^{+}[\sigma]$, a small open neighborhood $U\ni p$, $U\subset\dot{I}^{+}[\sigma]$,
must be homeomorphic to $\mathbb{R}^{D-1}$. Thus $\psi(U)\subset\Sigma$
must also be homeomorphic to $\mathbb{R}^{D-1}$, and we note that
$\psi(U)$ is a neighborhood of $\psi(p)\in P$. Every neighborhood
$V$ of $q\in P$ has such a description, since $\psi$ is a homeomorphism.
Thus, $P$ is open.

But since $\Sigma$ is connected, its only clopen subsets are $\varnothing$
and $\Sigma$ itself. Since $P$ is clopen and $\neq\varnothing$,
we must have $P=\Sigma$. But this is a contradiction, since $P$
is compact and $\Sigma$ is by hypothesis noncompact. We are thus
forced to conclude that there exists an inextendible geodesic that
terminates at affine parameter $\lambda\leq\lambda_{0}$, and so the
spacetime is geodesically incomplete: there is a singularity!

\section{Wormholes, ANEC, and Topological Censorship}\label{sec:ANEC}

\begin{figure}
\begin{centering}
\includegraphics[width=1\textwidth]{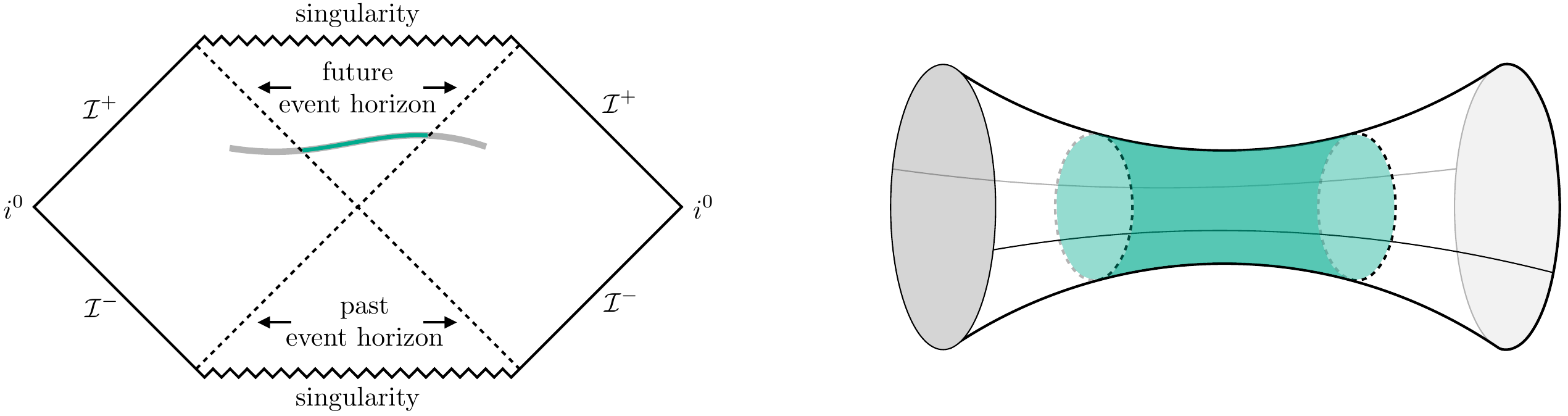}
\par\end{centering}
\caption{Penrose diagram of the maximally-extended Schwarzschild black hole
(left). Each point is a topological sphere in the full four-dimensional
spacetime. A partial Cauchy slice that crosses the horizons on both
sides, indicated in gray in the Penrose diagram, describes a nontraversable
wormhole (right). The portion interior to the horizons is indicated
in green.\label{fig:BH1}}

\end{figure}

We now turn to the subject of \emph{wormholes}~\citep{Einstein:1935tc,Ellis:1973yv,Bronnikov:1973fh,Morris:1988cz,Morris:1988tu,Bao:2018fso,Bao:2020hsc}:
topologically nontrivial tunnels through spacetime. The classic example
of a wormhole is the \emph{Einstein\textendash Rosen bridge}, formed
by the maximal analytic continuation of the Schwarzschild spacetime.\footnote{In recent years, the Einstein--Rosen bridge has been of interest in quantum gravity in the form of the {\it ER = EPR conjecture}~\cite{Maldacena:2013xja}; see also Ref.~\cite{Bao:2025hxx,Bao:2018msr,Bao:2017thr,Remmen:2016wax,Bao:2015nca,Bao:2015nqa,Bao:2019wcf,Bao:2021ebo}. Indeed, the version of the maximally-extended black hole with AdS boundary conditions has a CFT dual state that is precisely known, the {\it thermofield double}~\cite{Maldacena:2001kr}.}
We will postpone a detailed discussion of Penrose diagrams and Kruskal
coordinates to Sec.~\ref{sec:Kruskal}, but you can get an idea of
the global causal structure from Fig.~\ref{fig:BH1}. The important
feature of this wormhole is that it is non-traversable: one would
need to travel faster than light to get across it. Under a certain
choice of spatial slicing of the spacetime, one can visualize the
wormhole pinching off. Unfortunately, there is no free lunch in gravity,
as this obstacle to a wormhole's usefulness turns out to be a general
feature, and indeed, one can prove \emph{topological censorship theorems}
in GR that forbid the use of a wormhole in various senses. 

Like the other black hole theorems we discussed in previous sections,
topological censorship is predicated on an energy condition. After
all, if anything goes for $T_{\mu\nu}$, we can specify any geometry
we like and then order up a distribution of energy-momentum to satisfy
Einstein's equations. A natural starting point is the NEC, but it's
worthwhile being a bit more general, since the NEC can be locally
violated in quantum field theory due to the Casimir effect~\citep{Casimir:1948dh}.
Since the Casimir effect is usually a localized phenomenon, for example,
between conducting plates, a natural generalization is the \emph{averaged
NEC (ANEC)}, the requirement that
\begin{equation}
\int_{-\infty}^{+\infty}T_{\mu\nu}k^{\mu}k^{\nu}\,{\rm d}\lambda\geq0
\end{equation}
along a complete null geodesic. While this weaker condition evades
the issues of the local NEC in many situations, such as a Casimir
plate with a hole~\citep{Graham:2005cq}, it can still be violated
in, e.g., spacetimes with a compact dimension~\citep{Graham:2007va}.
A final weakening of the condition is the \emph{achronal ANEC}, which
mandates the ANEC only for achronal null geodesics, i.e., null geodesics
on which no two points are connected by a timelike path. The achronal
ANEC has been proven in various contexts~\citep{Wall:2009wi,Kelly:2014mra,Kontou:2015yha,Faulkner:2016mzt,Hartman:2016lgu,Hartman:2023qdn}.

We are now ready to prove a topological censorship theorem, following
the approach of Graham and Olum~\citep{Graham:2007va}. First, suppose
${\cal M}$ is a spacetime satisfying the achronal ANEC and the null
generic condition, which is the requirement that, on every complete
null geodesic with tangent $k^{\mu}$, there exists some point at
which $k^{\mu}k^{\nu}k_{[\rho}R_{\sigma]\mu\nu[\alpha}k_{\beta]}\neq0$.
Intuitively, this generic condition is the very weak requirement that
the Raychaudhuri equation in Eq.~\eqref{eq:constrainteqs} must be
nonzero somewhere, i.e., that we have not chosen a spacetime so symmetric
that the null geodesic congruences do not change with affine parameter,
so every geodesic feels matter or tidal forces at some point. Then
a consequence of the Raychaudhuri equation shown in Ref.~\citep{Borde:1987qr}
is that the null generic condition plus the ANEC together imply that
every complete null geodesic must contain a conjugate point. But as
we saw in the context of the area theorem and singularity theorem
in Secs.~\ref{sec:areatheorem} and \ref{sec:BHsing}, once a geodesic
congruence passes through a caustic, it becomes chronal, since it
exits the boundary of the future of its defining surface~\citep{Akers:2017nrr,Wald}.
Hence, the generic condition and achronal ANEC forbid the existence
of complete achronal null geodesics. As an immediate consequence,
we obtain the topological censorship theorem~\citep{Graham:2007va,Friedman:2006tea}:\begin{equation}\parbox{0.9\textwidth}{
{\bf Topological censorship theorem:} Given a simply connected, globally hyperbolic, asymptotically flat spacetime satisfying the achronal ANEC and the null generic condition, every causal curve from $\cal I^-$ to $\cal I^+$ is homotopic (that is, continuously deformable) to a causal curve near null infinity.}
\end{equation}

Let's break down what the theorem is saying. Imagine we had a spacetime
like the maximally-extended Schwarzschild geometry in Fig.~\ref{fig:BH1}.
It is simply connected, with two asymptotically flat universes connected
by a wormhole. Now suppose that that wormhole were traversable, meaning
there's a causal curve from ${\cal I}^{-}$ in one universe to ${\cal I}^{+}$
in another. Such a curve cannot be continuously deformed into one
that lives purely near null infinity on one side of the wormhole.
The topological censorship theorem says that such a setup, with a
usable wormhole, is forbidden. 

The proof by contradiction is straightforward. Suppose $\gamma$ is
a causal curve from ${\cal I}^{-}$ to ${\cal I}^{+}$ that cannot
be deformed to lie near null infinity. Within the homotopy class of
$\gamma$, let $\gamma'$ be the fastest null geodesic, i.e., the
one that reaches ${\cal I}^{+}$ in $J^{-}[\gamma]$ and that leaves
${\cal I}^{-}$ in $J^{+}[\gamma]$. It's clear that $\gamma'$ must
be complete, since it extends from ${\cal I}^{-}$ to ${\cal I}^{+}$.
It must be null, since any timelike segment adds time to the total
path compared to nearby null trajectories. Finally, $\gamma'$ must
be achronal, since if any two points in $\gamma'$ were in each other's
chronological past or future, one could replace the segment between
them with a timelike curve (while remaining in the same homotopy class
by simple connectedness). Thus, $\gamma'$ is a complete achronal
null geodesic, which we have already ruled out. In recent years, Maldacena
et al.~\citep{Maldacena:2018gjk,Maldacena:2020sxe} have developed
realistic wormhole constructions, which avoid the no-go theorem above
by being long wormholes, with the distance through the wormhole longer
than that in the ambient spacetime.

There also exist chronology protection results forbidding time machines~\citep{Hawking:1991nk}:\begin{equation}\parbox{0.9\textwidth}{
{\bf Chronology protection theorem:} Given a noncompact partial Cauchy surface $\Sigma$ in an asymptotically flat spacetime satisfying the NEC, the {\it Cauchy horizon} (the future boundary of $D^+[\Sigma]$) cannot be compactly generated.}\label{eq:chronologyprotection}
\end{equation}The Cauchy horizon is generated by some set of null generators. A
compactly generated Cauchy horizon is one for which these generators
originate from (i.e., ultimately stay within, when followed to the
past) some compact region: the time machine in question starts from
some compact region of spacetime. Alternatively, Tipler's version~\citep{Tipler:1976bi}
hinges on null geodesic completeness, rather than compact generation
of the Cauchy horizon. See also Refs.~\citep{Graham:2007va,UrbanThesis}
for discussions of generalizations of the chronology protection theorem,
and attempts to generalize the singularity theorem, to the ANEC. 
\begin{figure}
\begin{centering}
\includegraphics[width=0.8\textwidth]{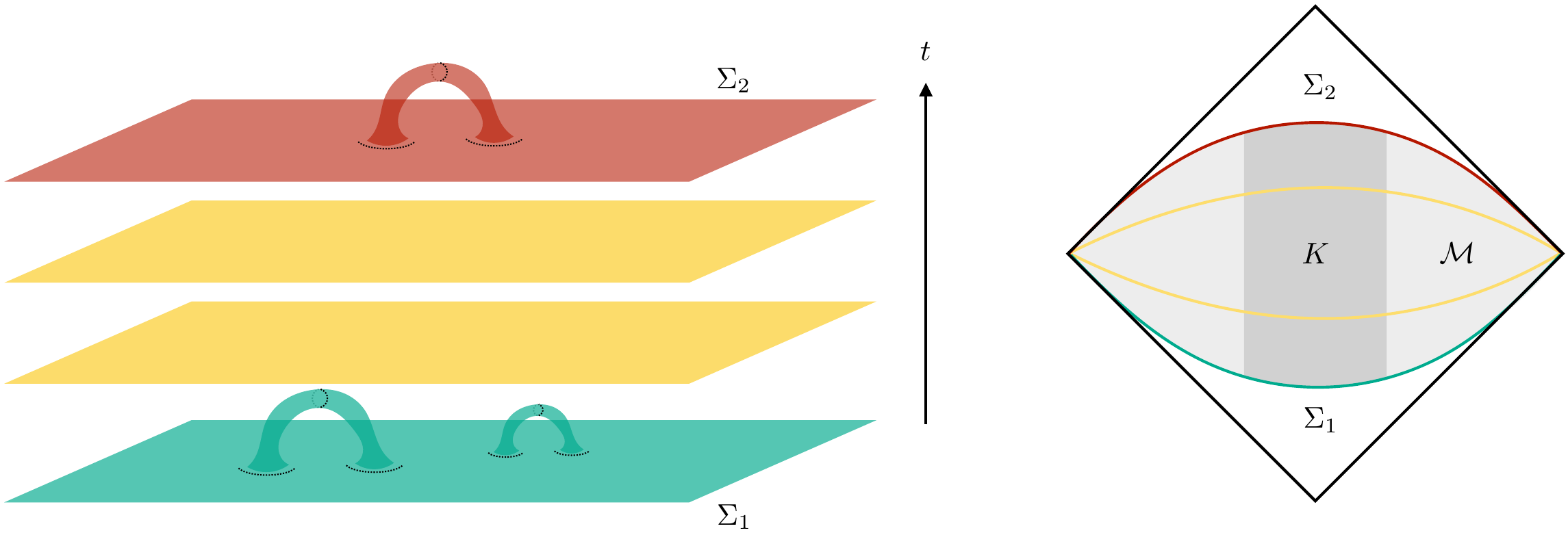}
\par\end{centering}
\caption{Illustration of a process violating the topology conservation theorem.
The externally Lorentzian spacetime region ${\cal M}$ (light and
dark gray) contains a compact region $K$ (dark gray) and has initial
time-slice $\Sigma_{1}$ (green) and final time-slice $\Sigma_{2}$
(red), where $\Sigma_{1}$ and $\Sigma_{2}$ are topologically distinct.
Then ${\cal M}$ must contain a closed timelike curve.\label{fig:Geroch}}
\end{figure}

Additionally, there is a strong no-go theorem for the change of spacetime
topology due to Geroch~\citep{GerochThesis,Centenary,Tipler}, illustrated
in Fig.~\ref{fig:Geroch}:\begin{equation}\parbox{0.9\textwidth}{
{\bf Topology conservation theorem:} Suppose we have a  spacetime region ${\cal M}$ that is {\it externally Lorentzian}---meaning it contains some compact region $K$ such that ${\cal M}-K$ is diffeomorphic to a time-interval of Minkowski space minus $B$, for $B$ a three-ball times the time interval---and for which the initial time-slice of $\partial{\cal M}$ is $\Sigma_1$ and the final time-slice of $\partial{\cal M}$ is $\Sigma_2$. Then if ${\cal M}$ contains no closed timelike curves, $\Sigma_1$ and $\Sigma_2$ must be diffeomorphic.}\label{eq:topologyconservation}
\end{equation}Tipler's version~\citep{Tipler,Tipler2} of this result shows that,
given the null generic condition, if $\Sigma_{1}$ and $\Sigma_{2}$
are not diffeomorphic, the NEC must fail. We gave a further review
of these results in Ref.~\citep{Bao:2015nqa}. In the interest of
time, we will not include the proofs of the theorems in Eqs.~\eqref{eq:chronologyprotection}
and \eqref{eq:topologyconservation} here.

\part{Black Hole Mechanics and Thermodynamics}\label{chap:thermo}

We have seen some broad-brush properties of how horizons work in general,
leveraging topology to prove powerful results about how horizons grow
with time and why singularities are inevitable. But so far we have
not yet plunged into the \emph{geometry} of a black hole. Doing so,
we will see that there is a great deal more insight to be gained,
ranging from classical properties of black holes, to the realization
that black holes are in fact thermodynamic systems, and the powerful
implications this may have for quantum gravity.

\section{Charge, Spin, and Extremality}

\subsection{Black hole solutions}\label{sec:metrics}

First, let us take a look at the black hole solutions themselves.
In $D=4$ spacetime dimensions, a black hole can be parameterized
by just a few numbers, namely mass $M$, charge $Q$ (possibly electric
and/or magnetic), and angular momentum $J$; this is the famous statement
that black holes \emph{have no hair}. The uncharged nonspinning black
hole is called the \emph{Schwarzschild} solution~\citep{Schwarzschild1916,Schwarzschild1916b}.
The spinning black hole with $Q=0$ is \emph{Kerr}~\citep{Kerr:1963ud}.
The charged black hole with $J=0$ is called \emph{Reissner\textendash Nordström}~\citep{Reissner,Nordstrom}.
And the general black hole with $M$, $Q$, and $J$ all nonzero is
\emph{Kerr\textendash Newman}~\citep{Newman:1965tw,Newman:1965my}.
Let's just briefly write the solutions. We have Schwarzschild,
\begin{equation}
\begin{aligned}{\rm d}s^{2} & =-\left(1-\frac{2M}{r}\right){\rm d}t^{2}+\left(1-\frac{2M}{r}\right)^{-1}{\rm d}r^{2}+r^{2}{\rm d}\Omega^{2},\label{eq:Schwarzschild}\end{aligned}
\end{equation}
Reissner\textendash Nordström,
\begin{equation}
\begin{aligned}{\rm d}s^{2} & =-\left(1-\frac{2M}{r}+\frac{Q^{2}+P^{2}}{r^{2}}\right){\rm d}t^{2}+\left(1-\frac{2M}{r}+\frac{Q^{2}+P^{2}}{r^{2}}\right)^{-1}{\rm d}r^{2}+r^{2}{\rm d}\Omega^{2}\\
A & =\frac{1}{\sqrt{4\pi G}}\left(-\frac{Q}{r}{\rm dt}+P\cos\theta\,{\rm d}\phi\right),
\end{aligned}
\label{eq:RN}
\end{equation}
Kerr,
\begin{equation}
\begin{aligned}{\rm d}s^{2} & =-\frac{\Delta(r)}{\Sigma(r,\theta)}({\rm d}t-a\sin^{2}\theta\,{\rm d}\phi)^{2}+\Sigma(r,\theta)\left(\frac{{\rm d}r^{2}}{\Delta(r)}+{\rm d}\theta^{2}\right)+\frac{\sin^{2}\theta}{\Sigma(r,\theta)}\left[a\,{\rm d}t-(r^{2}+a^{2}){\rm d}\phi\right]^{2}\\
\Sigma(r,\theta) & =r^{2}+a^{2}\cos^{2}\theta\\
\Delta(r) & =r^{2}+a^{2}-2Mr,
\end{aligned}
\label{eq:Kerr}
\end{equation}
and Kerr\textendash Newman, where the metric takes the same form as
Kerr, but with the substitution,
\begin{equation}
\begin{aligned}\Delta(r) & =r^{2}+a^{2}-2Mr+Q^{2}+P^{2}\\
A & =\frac{1}{\sqrt{4\pi G}}\left\{ -\frac{Qr}{\Sigma(r,\theta)}({\rm dt}-a\sin^{2}\theta\,{\rm d}\phi)+\frac{P\cos\theta}{\Sigma(r,\theta)}\,\left[-a\,{\rm d}t+(r^{2}+a^{2}){\rm d}\phi\right]\right\} .
\end{aligned}
\end{equation}
There are of course a great many interesting topics and applications
of these geometries to explore beyond what we will have space to cover
in these lectures, most of which should have been covered in your
introductory GR course. A few that are especially fun to explore on
your own include the de Sitter and Lense\textendash Thirring (frame-dragging)
effects describing precession of vectors (e.g., angular momentum)
as they traverse a curved spacetime, the photon sphere and orbits
of geodesics as a function of charge and spin of the black hole, the
ring singularity of the Kerr geometry, and many others.

All of these black hole solutions generalize in various ways to $D$
dimensions, as well as to the case of de~Sitter or anti-de Sitter
boundary conditions, rather than the asymptotically flat solutions
we have written above.\footnote{An interesting case is the Schwarzschild--de Sitter black hole, which in four dimensions has metric ${\rm d}s^2 = -f(r){\rm d}t^2 + {\rm d}r^2/f(r) + r^2 {\rm d}\Omega^2$ for $f(r) = 1-\frac{2M}{r} - \frac{r^2}{L^2}$. When we tune $M=L/3\sqrt{3} = r_0/3$, the black hole and cosmological horizon collide at $r_0$, giving us the {\it Nariai solution}~\cite{Nariai:1951}, ${\rm dS}_2 \times S^2$.}
Simply for completeness, let us write the (anti-)de Sitter, or (A)dS,
solutions,
\begin{equation}
{\rm d}s^{2}=-\left(1\mp\frac{r^{2}}{L^{2}}\right){\rm d}t^{2}+\left(1\mp\frac{r^{2}}{L^{2}}\right)^{-1}{\rm d}r^{2}+r^{2}{\rm d}\Omega_{D-2}^{2},\label{eq:(A)dSmetric}
\end{equation}
where $-$ obtains for de Sitter and $+$ for anti-de Sitter, and
$L$ denotes the length scale associated with the cosmological constant
$\Lambda=\pm(D-1)(D-2)/2L^{2}$. Collectively, de Sitter, anti-de
Sitter, and Minkowski solutions comprise the maximally symmetric spacetimes
and are examples of \emph{Einstein spaces}, defined as any geometry
where $R_{\mu\nu}\propto g_{\mu\nu}$. Of course, there are many different
coordinate charts that have various uses for (A)dS space. Those above
are known as global coordinates for AdS and static coordinates for
dS. In AdS/CFT, another common chart for AdS is ${\rm d}s^{2}=L^{2}(-{\rm d}t^{2}+{\rm d}x^{2}+{\rm d}y^{2}+{\rm d}z^{2})/z^{2}$,
which covers the Poincaré patch, a half-space of AdS with a horizon
at $z=\infty$ and boundary at $z=0$.

Let us return to the Kerr\textendash Newman case, as it contains all
the others in asymptotically flat space. We'll drop magnetic charges
for now, for simplicity. There are horizons at $r_{\pm}=M\pm\sqrt{M^{2}-a^{2}-Q^{2}}$.
We therefore have an \emph{extremality} bound:
\begin{equation}
\sqrt{a^{2}+Q^{2}}\leq M.
\end{equation}
A black hole saturating the extremality bound is said to be \emph{extremal}.
Superextremal black hole solutions, with charge and/or spin exceeding
the extremality bound, have no horizons and instead possess a naked
singularity; they are unphysical. These spacetimes are axisymmetric
and stationary. That is, the axial vector $m=\partial/\partial\phi$
and asymptotically timelike vector $k=\partial/\partial t$ are both
Killing. A vector is a \emph{Killing vector} if it satisfies the Killing
equation,
\begin{equation}
\nabla_{\mu}v_{\nu}+\nabla_{\nu}v_{\mu}=0,\label{eq:Killing}
\end{equation}
which describes the isometries of the spacetime. The event horizon
${\cal H}$ at $r=r_{+}$ is generated by the horizon Killing vector,
\begin{equation}
K=k+\Omega m,\label{eq:KillingKerr}
\end{equation}
where $\Omega$ defines the \emph{angular velocity},
\begin{equation}
\Omega=\frac{a}{a^{2}+r_{+}^{2}}.
\end{equation}
Analogously, the \emph{chemical potential} associated with the charge
is
\begin{equation}
\mu=-\sqrt{4\pi G}\left(K^{\mu}A_{\mu}|_{{\cal H}}-\lim_{r\rightarrow+\infty}K^{\mu}A_{\mu}\right)=\frac{Qr_{+}}{r_{+}^{2}+a^{2}}.
\end{equation}
The Killing vector is by definition surface-orthogonal to ${\cal H}$,
and so it obeys a geodesic equation
\begin{equation}
K^{\mu}\nabla_{\mu}K^{\nu}=\kappa K^{\nu},\label{eq:surfacegrav}
\end{equation}
where the right-hand side is not zero simply because we have not normalized
$K$ in such a way that the generators of ${\cal H}$ are affinely
parameterized. By the Killing equation\textemdash and also using $K_{[\mu}\nabla_{\nu}K_{\rho]}=0$,
which follows from the Frobenius theorem by surface orthogonality\textemdash one
can show that
\begin{equation}
\kappa^{2}=-\frac{1}{2}(\nabla_{\mu}K_{\nu})(\nabla^{\mu}K^{\nu})|_{{\cal H}}.
\end{equation}
This inaffinity parameter is known as the \emph{surface gravity},
since, in a static, asymptotically flat spacetime, one finds that
it is the acceleration of a static observer near the horizon, as measured
(appropriately redshifted) by an asymptotic static observer. For these
black holes, we have
\begin{equation}
\kappa=\frac{r_{+}^{2}-a^{2}-Q^{2}}{2r_{+}(r_{+}^{2}+a^{2})}.\label{eq:kappa}
\end{equation}
Interestingly, the Kerr\textendash Newman black hole possesses a region
outside the horizon\textemdash the \emph{ergoregion} or \emph{ergosphere}\textemdash within
which the asymptotically timelike Killing vector becomes spacelike,
$k^{2}>0$. Within this region, it is impossible for a timelike observer
not to co-rotate with the black hole. The \emph{rigidity theorems}~\citep{Hawking:1971vc,Hawking:1973uf,Hollands:2006rj}
guarantee that a stationary rotating black hole is axisymmetric, with
a Killing horizon with constant angular velocity, chemical potential,
and surface gravity.

It is worth noting in passing the simple fact that extremal Reissner\textendash Nordström
black holes of same-sign charges automatically have zero net force
between them: the gravitational attraction and electrostatic repulsion
precisely cancel. As a result, uniquely in the extremal case, there
is a known multi-centered static solution featuring an arbitrary number
of extremal charged black holes, the \emph{Majumdar\textendash Papapetrou
solution}~\citep{Majumdar:1947eu,Papapetrou1947},
\begin{equation}
\begin{aligned}{\rm d}s^{2} & =-H({\bf x})^{-2}{\rm d}t^{2}+H({\bf x})^{2}{\rm d}{\bf x}^{2}\\
H({\bf x}) & =1+\sum_{i}\frac{Q_{i}}{|\vec{x}-\vec{x}_{i}|},
\end{aligned}
\label{eq:MP}
\end{equation}
where $\vec{x}_{i}$ are the locations of the black holes. These coordinates
describe only the exterior solution, outside the horizons.

Of course, higher-dimensional generalizations of all of these objects
exist as well. The notion of spinning black holes becomes more complicated
in spacetimes of greater than four dimensions, since black holes can
have more than one angular momentum defined with respect to multiple
different orthogonal planes (the \emph{Myers\textendash Perry solution}~\citep{Myers:1986un}).
Additionally, in higher dimensions, nonspherical horizon topologies
are admissible\textemdash black strings, black branes, and so on\textemdash though
these can be subject to instabilities as discovered by Gregory and
Laflamme~\citep{Gregory:1993vy}. We will not dive further into these
issues here.

However, in the case of spherical symmetry, \emph{Birkhoff's theorem}~\citep{Jebsen,Birkhoff}
guarantees that any spherically symmetric solution of the Einstein
equations in vacuum must be static and asymptotically flat. This applies
in arbitrary dimension, and tells us that, at least for spherically
symmetric cases, the Schwarzschild solution is unique. This generalizes
straightforwardly to the Reissner\textendash Nordström case as the
unique spherically symmetric electrovacuum solution. Moreover, special
to $D=4$ dimensions is the black hole uniqueness theorem\textemdash the
\emph{no-hair theorem} that resulted from the work of Israel~\citep{Israel:1967wq,Israel:1967za},
Carter~\citep{Carter:1971zc}, Hawking~\citep{Hawking:1971vc},
and Robinson~\citep{Robinson:1975bv}\textemdash which guarantees
that all stationary electrovacuum solutions (under the assumption
of axisymmetry, a smooth and connected horizon, and asymptotic flatness)
are characterized solely by $M$, $Q$, and $J$, so that black holes
eventually settle down to the Kerr\textendash Newman solution.

\subsection{Near-horizon geometry, Rindler, and Milne}\label{sec:Rindler}

Suppose we are interested in approximating the geometry of a black
hole for an observer near to, but outside, the event horizon at $r=r_{{\rm H}}$,
blasting their rockets to keep in place at fixed $r$. Let us consider
the Schwarzschild case, where $r_{{\rm H}}=2M$. Defining a near-horizon
radial coordinate,
\begin{equation}
\rho=\int\frac{{\rm d}r}{\sqrt{1-\frac{r_{{\rm H}}}{r}}}=r\sqrt{1-\frac{r_{{\rm H}}}{r}}+r_{{\rm H}}\,{\rm arctanh}\sqrt{1-\frac{r_{{\rm H}}}{r}}\simeq2\sqrt{r_{{\rm H}}}\sqrt{r-r_{{\rm H}}},
\end{equation}
the metric in Eq.~\eqref{eq:Schwarzschild} becomes, for small $\rho$,
\begin{equation}
{\rm d}s^{2}=-\kappa^{2}\rho^{2}{\rm d}t^{2}+{\rm d}\rho^{2}+r_{{\rm H}}^{2}{\rm d}\Omega^{2},\label{eq:Rindler}
\end{equation}
where we recognized the surface gravity $\kappa=1/2r_{{\rm H}}$ from
Eq.~\eqref{eq:kappa}. Despite appearances, this spacetime\textemdash \emph{Rindler
space}~\citep{Rindler:1960zz}\textemdash is actually flat along
the $(t,\rho)$ directions, as you can verify by computing the Riemann
tensor. It is just two-dimensional Minkowski space in strange coordinates,
namely, those of the frame of a uniformly accelerating observer whose
proper acceleration is $\kappa$. Defining $\hat{t}=\rho\sinh\kappa t$
and $\hat{\rho}=\rho\cosh\kappa t$, Eq.~\eqref{eq:Rindler} becomes
simply $\mathbb{R}^{1,1}\times S^{2}$,
\begin{equation}
{\rm d}s^{2}=-{\rm d}\hat{t}^{2}+{\rm d}\hat{\rho}^{2}+r_{{\rm H}}^{2}{\rm d}\Omega^{2}.
\end{equation}
The location $\rho=0$ is the Rindler horizon, but it is a horizon
of the observer's own making: the null trajectory that they asymptotically
approach as they accelerate. This example makes it clear what surface
gravity means in the black hole context, in a striking demonstration
of the equivalence principle: $\kappa$ is the proper acceleration
(redshifted to a reference frame at infinity) that an observer must
maintain to keep from falling through the event horizon, and it is
no different locally from the experience of a uniformly accelerating
observer in flat space.

The spherical Rindler space, formed by filling Minkowski space ${\rm d}s^{2}=-{\rm d}t^{2}+{\rm d}x^{2}+{\rm d}y^{2}+{\rm d}z^{2}$
with radially accelerating observers in all directions, produces a
flat metric outside the lightcone $r=\sqrt{x^{2}+y^{2}+z^{2}}>|t|$,
\begin{equation}
{\rm d}s^{2}=-\kappa^{2}\rho^{2}{\rm d}t^{2}+{\rm d}\rho^{2}+\rho^{2}\cosh^{2}\kappa t\,{\rm d}\Omega_{2}^{2}.
\end{equation}
On slices of constant $\rho$, we have three-dimensional de Sitter
space, ${\rm d}s^{2}=\kappa^{2}\rho^{2}({\rm d}s^{2})_{{\rm dS}_{3}}$.
On the other hand, sending $\rho\rightarrow i\tau$ and $t\rightarrow\eta-\frac{i\pi}{2\kappa}$
gives us
\begin{equation}
{\rm d}s^{2}=-{\rm d}\tau^{2}+\kappa^{2}\tau^{2}{\rm d}\eta^{2}+\tau^{2}\sinh^{2}\kappa\eta\,{\rm d}\Omega_{2}^{2},
\end{equation}
the \emph{Milne slicing}~\citep{Milne,Cheung:2016iub}, which applies
to the interior of the lightcone, $r<|t|$. On slices of constant
$\tau$, we have three-dimensional hyperbolic space, ${\rm d}s^{2}=\kappa^{2}\tau^{2}{\rm d}H_{3}^{2}$,
a Euclideanized ${\rm AdS}_{3}$.

\subsection{Near-horizon geometry of extremal black holes}\label{sec:nearhorizon}

The near-horizon geometry of extremal black holes is particularly
interesting, and it possesses diverse applications ranging from string
theory to potential astrophysical effects.

Let us first consider the Reissner\textendash Nordström black hole,
Eq.~\eqref{eq:RN} with $Q=M$. Define parameters $(\tau,\rho)$ via
\begin{equation}
t=4M\tau/\lambda\qquad{\rm and}\qquad r=M\left(1+\frac{\lambda\rho}{4}\right),
\end{equation}
and take the $\lambda\rightarrow0$ limit. We have
\begin{equation}
{\rm ds}^{2}=M^{2}\left(-\rho^{2}{\rm d}\tau^{2}+\frac{{\rm d}\rho^{2}}{\rho^{2}}+{\rm d}\Omega^{2}\right),\label{eq:BR}
\end{equation}
where the gauge field is simply $A=M\,\rho\,{\rm d}\tau/\sqrt{4\pi G}$.
This is known as \emph{Bertotti\textendash Robinson space}~\citep{Bertotti:1959pf,Robinson:1959ev},
and it is a full solution to the Einstein equations in its own right,
in a universe threaded by a constant electric field; the analogous
magnetic version exists, too. It is extremely symmetric; in fact,
it's simply ${\rm AdS}_{2}\times S^{2}$, with equal lengths for the
cosmological constant scale and the radius of the sphere. The ${\rm AdS}_{2}$
factor has a symmetry ${\rm O}(2,1)$ (or equivalently, at the level
of the Lie algebra, ${\rm SL}(2,\mathbb{R})$), generated by the combination
of time translations, dilatations, and special conformal transformations
(SCT), which we can write as $x^{\mu}\rightarrow x^{\mu}+\Delta x_{0,1,2}^{\mu}$,
where~\citep{Hadar:2020kry,Porfyriadis:2021psx}
\begin{equation}
\begin{aligned}\Delta x_{0} & =-\alpha\,\partial_{\tau} &  & \text{[time translations]}\\
\Delta x_{1} & =-\frac{\beta}{1+\beta}\tau\,\partial_{\tau}+\beta\,\rho\,\partial_{\rho} &  & \text{[dilatations]}\\
\Delta x_{2} & =\left[\frac{\tau+\gamma(\tau^{2}-\rho^{-2})}{1+2\gamma\tau+\gamma^{2}(\tau^{2}-\rho^{-2})}-\tau\right]\partial_{\tau}+\rho\left[2\gamma\tau+\gamma^{2}(\tau^{2}-\rho^{-2})\right]\partial_{\rho}. &  & \text{[SCT]}
\end{aligned}
\end{equation}
The infinitesimal versions\textemdash $\delta x_{0}=-\partial_{\tau}$,
$\delta x_{1}=-\tau\,\partial_{\tau}+\rho\,\partial_{\rho}$, and
$\delta x_{2}=-(\tau^{2}+\rho^{-2})\partial_{\tau}+2\tau\rho\,\partial_{\rho}$\textemdash are
Killing vectors of the spacetime, and one can show by computing their
commutators that they indeed form an ${\rm SL}(2,\mathbb{R})$ algebra:
$[\delta x_{m},\delta x_{n}]=(m-n)\delta x_{m+n-1}$.

In fact, ${\rm SL}(2,\mathbb{R})$ symmetry turns out to be a general
feature of extremal horizons. In 1999, Bardeen and Horowitz~\citep{Bardeen:1999px}
discovered the so-called \emph{NHEK} (near-horizon extremal Kerr)
geometry, which was generalized~\citep{Bardeen:1999px,Hartman:2008pb}
to a nice near-horizon extremal Kerr\textendash Newman geometry (see
also Refs.~\citep{Horowitz:2024dch,Banerjee:2024zix}, which review
the relevant coordinate transformations):
\begin{equation}
\!\!\!\begin{aligned}{\rm d}s_{{\rm NH-KN}}^{2} & =M^{2}\left(1+\xi^{2}\cos^{2}\theta\right)\left[-\rho^{2}{\rm d}\tau^{2}+\frac{{\rm d}\rho^{2}}{\rho^{2}}+{\rm d}\theta^{2}+\left(\frac{1+\xi^{2}}{1+\xi^{2}\cos^{2}\theta}\right)^{2}\sin^{2}\theta\left({\rm d}\varphi+\frac{2\xi}{1+\xi^{2}}\rho\,{\rm d}\tau\right)^{2}\right]\\
A & =\frac{M\sqrt{1-\xi^{2}}}{\sqrt{4\pi G}}\left[\frac{1-\xi^{2}}{1+\xi^{2}}\rho\,{\rm d}\tau+\frac{\xi\sin^{2}\theta}{1+\xi^{2}\cos^{2}\theta}\left({\rm d}\varphi+\frac{2\xi}{1+\xi^{2}}\rho\,{\rm d}\tau\right)\right],
\end{aligned}
\!\!
\end{equation}
where we are sitting on the extremality surface where $a^{2}=M^{2}-Q^{2}$
and have defined $\xi=\sqrt{1-(Q/M)^{2}}\in[0,1]$, so $\xi=1$ corresponds
to extremal Kerr and $\xi=0$ to extremal Reissner\textendash Nordström.
This spacetime enjoys an ${\rm O}(2,1)\times{\rm U}(1)_{\varphi}$
symmetry. The AdS-like behavior near the horizon\textemdash effectively
an infinitely long throat in the extremal limit\textemdash can be
thought of as explaining the vanishing surface gravity, and thus zero
temperature, of the extremal black hole.

In spacetime dimensions $D>4$, one can write down \emph{black brane}
geometries, where the charged object is extended rather than pointlike.
A $p$-brane in $D$ dimensions breaks the ${\rm SO}(D-1,1)$ Lorentz
symmetry of the original spacetime down to ${\rm SO}(D-p-1)\times{\rm SO}(p,1)$,
where the second factor comprises Lorentz symmetry within the brane,
while the first factor describes rotations in the angular directions
transverse to the brane. A $p$-dimensional object couples to a $(p+1)$-form
gauge field. Let us start with the Lagrangian:
\begin{equation}
{\cal L}=R-\frac{1}{2(p+2)!}F_{p+2}^{2}.
\end{equation}
As discussed in Refs.~\citep{Duff:1993ye,Charalambous:2025ekl},
we have the following metric, writing $y^{\mu}$ for the coordinates
along the brane:
\begin{equation}
\begin{aligned}{\rm d}s^{2} & =[f_{-}(r)]^{\frac{2}{p+1}}\left[-\frac{f_{+}(r)}{f_{-}(r)}{\rm d}t^{2}+{\rm d}y_{\mu}{\rm d}y^{\mu}\right]+\frac{{\rm d}r^{2}}{f_{+}(r)f_{-}(r)}+r^{2}{\rm d}\Omega_{D-2-p}^{2}\\
f_{\pm}(r) & =1-\left(\frac{r_{\pm}}{r}\right)^{D-3-p},
\end{aligned}
\end{equation}
with gauge field satisfying $(\star F)_{\mu_{1}\cdots\mu_{D-2-p}}=Q\,\epsilon_{\mu_{1}\cdots\mu_{D-2-p}}$.
In the extremal limit, where $r_{-}=r_{+}$, we have
\begin{equation}
{\rm d}s^{2}=[f_{+}(r)]^{\frac{2}{p+1}}\left(-{\rm d}t^{2}+{\rm d}y_{\mu}{\rm d}y^{\mu}\right)+\frac{{\rm d}r^{2}}{[f_{+}(r)]^{2}}+r^{2}{\rm d}\Omega_{D-2-p}^{2},
\end{equation}
which via a change of coordinates makes the ${\rm AdS}_{p+2}\times S^{D-2-p}$
structure manifest in the near-horizon limit,
\begin{equation}
{\rm d}s^{2}=\left(\frac{D-3-p}{p+1}\right)^{2}\frac{\rho^{2}}{r_{+}^{2}}\left(-{\rm d}t^{2}+{\rm d}y_{\mu}{\rm d}y^{\mu}\right)+\left(\frac{p+1}{D-3-p}\right)^{2}r_{+}^{2}\frac{{\rm d}\rho^{2}}{\rho^{2}}+r_{+}^{2}{\rm d}\Omega_{D-2-p}^{2}.
\end{equation}
In fact, a construction very close to this was a key ingredient in
the original development of the celebrated AdS/CFT correspondence
in string theory~\citep{Maldacena:1997re,Aharony:1999ti,Witten:1998qj},
wherein quantum gravity in an asymptotically AdS universe in $D$
dimensions is found to be equivalent to a CFT in $D-1$ dimensions.
The AdS part of the story arises from the string-theoretic construction
involving a stack of a large number of charged black branes (e.g.,
D3-branes dual to ${\cal N}=4$ super-Yang-Mills theory, or M2 or
M5 branes in M-theory), where after zooming near the horizon, one
obtains a space that looks like AdS times a sphere (e.g., ${\rm AdS}_{5}\times S^{5}$,
${\rm AdS_{4}\times S^{7}}$, or ${\rm AdS}_{7}\times S^{4}$), precisely
as we saw here. 

Aside from their ubiquity in string-theoretic constructions, extremal
black holes are interesting for other reasons. Many Kerr black holes
in our universe are thought to be highly spinning~\citep{Gou:2011nq,Risaliti:2013cga,Zackay:2019tzo},
though spinning them up to the extremal limit is unlikely due to back
reaction and effective friction from the matter in which the black
hole is embedded, where the \emph{Thorne limit}~\citep{Thorne:1974ve}
estimates $a/M\lesssim0.998$. The ${\rm SL}(2,\mathbb{R})$ symmetry
has led to conjectures of a Kerr/CFT correspondence~\citep{Guica:2008mu},
in analogy with AdS/CFT.

\subsection{Analytic continuation and Penrose diagrams}\label{sec:Kruskal}

Just as important as the metric is the global causal structure of
a spacetime. However, this causal structure can be obscured by our
choice of coordinates. For example, we know that the event horizon
is a null surface, but in the usual coordinates of the Schwarzschild
metric in Eq.~\eqref{eq:Schwarzschild} it is a surface at $r=2M$,
which might naively seem like a two-surface in space, times a time
direction. But we also see that components of the metric itself either
vanish or diverge there; this is not indicative of a curvature singularity,
of course, but merely of a coordinate singularity, like the north
pole on a sphere. Let us therefore choose some other coordinates that
will make the global structure of the spacetime more clear. As we
will see, there are more regions to Schwarzschild (and indeed the
other spacetimes) than is obvious from the forms of the metrics in
Sec.~\ref{sec:metrics}.

\begin{figure}
\begin{centering}
\includegraphics[width=1\textwidth]{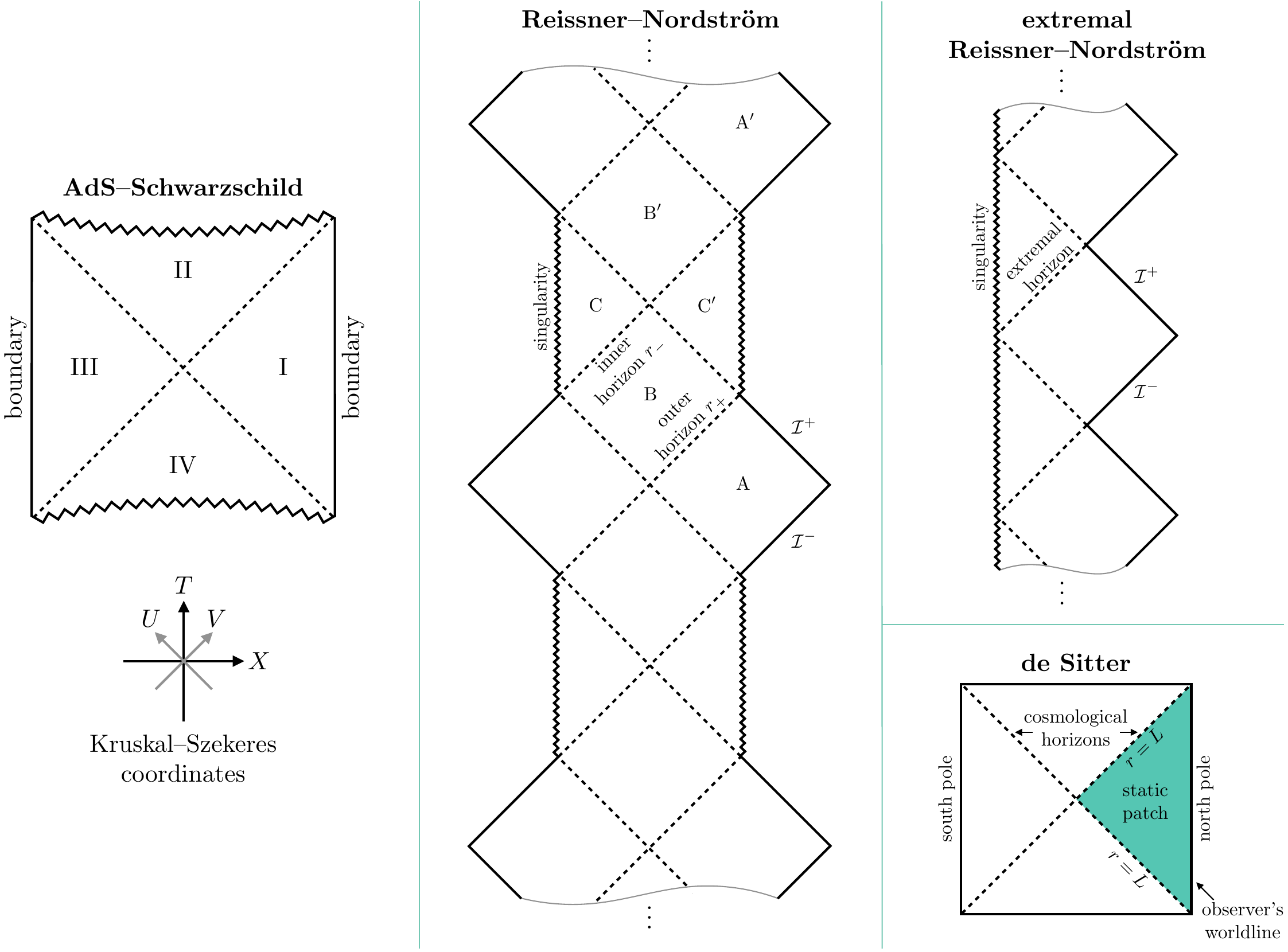}
\par\end{centering}
\caption{Penrose diagrams for a selection of spacetimes discussed in text.
At left is the AdS\textendash Schwarzschild geometry, with regions
labeled according to Eq.~\eqref{eq:regions} and where the lightcone
Kruskal\textendash Szekeres coordinates $(U,V)$ are defined in Eq.~\eqref{eq:lightconeKS}.
At center is the Reissner\textendash Nordström geometry, with metric
given in Eq.~\eqref{eq:RN} and regions labeled as defined in text.
The maximal extension comprises an infinite sequence of asymptotically
flat universes, connected by the region between the inner and outer
horizons at $r_{\pm}=M\pm\sqrt{M^{2}-Q^{2}-P^{2}}$. The singularity
is timelike and located behind the inner horizon. At extremality,
when $M=\sqrt{Q^{2}+P^{2}}$, the inner and outer horizons become
degenerate, and the global structure of the maximally extended solution
is as given at top right. At bottom right, we depict the Penrose diagram
for global de Sitter, with metric given in Eq.~\eqref{eq:(A)dSmetric},
where the static patch is indicated in green.\label{fig:Penrose}}
\end{figure}

To connect this discussion with holography, let us write down the
metric for the AdS\textendash Schwarzschild black hole. It's a simple
change to the original Schwarzschild metric, and we will work in $D$
dimensions:
\begin{equation}
\begin{aligned}{\rm d}s^{2} & =-f(r){\rm d}t^{2}+\frac{{\rm d}r^{2}}{f(r)}+r^{2}{\rm d}\Omega_{D-2}^{2}\\
f(r) & =1-\frac{16\pi G_{D}M}{(D-2)\Omega_{D-2}r^{D-3}}+\frac{r^{2}}{L^{2}}
\end{aligned}
\end{equation}
where ${\rm d}\Omega_{D-2}^{2}$ is the surface element for the unit
$(D-2)$-sphere, $\Omega_{D-2}=2\pi^{(D-1)/2}/\Gamma\left(\frac{D-1}{2}\right)$
its area, and $L$ is the AdS scale, defining a cosmological constant
$\Lambda=-(D-1)(D-2)/2L^{2}$. For the dS-Schwarzschild metric, simply
send $L^{2}\rightarrow-L^{2}$. Here, we have kept the $D$-dimensional
Newton's constant explicit. The horizon is located at $r_{{\rm H}}$,
where $f(r_{{\rm H}})=0$. Let us now change coordinates to ones that
will be more useful in elucidating the causal structure. Define a
\emph{tortoise coordinate}\textemdash so named because its advance
through the geometry slows to zero at the horizon\textemdash via $r^{*}=\int{\rm d}r/f(r)$,
from which the outgoing and ingoing Eddington\textendash Finkelstein
coordinates are $u=t-r^{*}$ and $v=t+r^{*}$. Finally, we define
the lightcone Kruskal\textendash Szekeres coordinates~\citep{Kruskal:1959vx,Szekeres:1960gm},
which we reviewed in Ref.~\citep{Bao:2015nca}:
\begin{equation}
U=s_{1}e^{s_{2}f'(r_{{\rm H}})u/2},\qquad V=s_{3}e^{s_{4}f'(r_{{\rm H}})v/2},\label{eq:lightconeKS}
\end{equation}
where $s_{1,2,3,4}$ are sign choices that define four different regions:
\begin{equation}
\begin{aligned}(s_{1},s_{2},s_{3},s_{4}) & =(-,-,+,+) &  & \text{region I}\\
 & =(+,-,+,+) &  & \text{region II}\\
 & =(+,-,-,+) &  & \text{region III}\\
 & =(-,-,-,+) &  & \text{region IV.}
\end{aligned}
\label{eq:regions}
\end{equation}
All together, these regions define the maximally extended AdS\textendash Schwarzschild
black hole. The horizons (which are located at $r^{*}\rightarrow-\infty$)
are on the null surface defined by $UV=\pm e^{f'(r_{{\rm H}})r^{*}}=0$,
or writing $T=(U+V)/2$ and $X=(V-U)/2$, at $T=\pm X$. The singularity
is the spacelike surface $T^{2}-X^{2}=1$. Note that this black hole
is two-sided! There are two distinct asymptotic regions, linked by
a (nontraversable) wormhole: the Einstein\textendash Rosen bridge
we mentioned in Sec.~\ref{sec:ANEC}. There are four horizons: a future
and a past event horizon on either side of the wormhole. This black
hole exists forever into the infinite future and past, and so is sometimes
dubbed an eternal black hole. In the one-sided region\textemdash i.e.,
the region corresponding to our original coordinates, and that which
applies to a black hole formed from collapse\textemdash we have $V>0$
and $X>0$. In this part of the metric, we have
\begin{equation}
{\rm d}s^{2}=-\Phi\,{\rm d}U{\rm d}V+r^{2}{\rm d}\Omega_{D-2}^{2}=\Phi(-{\rm d}T^{2}+{\rm d}X^{2})+r^{2}{\rm d}\Omega_{D-2}^{2},
\end{equation}
where $\Phi=4|f(r)|e^{-f'(r_{{\rm H}})r^{*}}/[f'(r_{{\rm H}})]^{2}$.
This enables us to draw a \emph{Penrose diagram} for the black hole.
We suppress the angular directions, and apply a conformal transformation
to the remaining metric to draw it as a compact region; see Fig.~\ref{fig:Penrose}.
Note that, holding the angle fixed, null geodesics map to null geodesics
under a conformal transformation of $T$ and $X$, so this action
preserves the causal relations in the spacetime, making the Penrose
diagram a very useful tool. On a constant-$T$ slice, one can compute
the length from one horizon to the other, and one finds that it grows
as $T$ increases, until the constant-$T$ slice hits the singularity
and splits in two.

The Penrose diagram for the charged black hole is particularly interesting:
falling through the event horizon at $r=r_{+}$ from the exterior
region A connecting to asymptotic infinity, one enters a distinct
region B of spacetime between the two horizons at $r=r_{\pm}$. If
one keeps falling inward, past the Cauchy horizon at $r=r_{-}$, one
enters a third region C of spacetime containing the timelike singularity.
However, in regions B and C, one also has the option to enter a different
region, but not enter the original universe one started from. Instead,
the future null boundary of region B also borders a distinct copy
${\rm C}'$ of region C, with another timelike singularity. Meanwhile,
the future null boundary of region C contains a new, time-reversed
copy ${\rm B}'$ of region B, from which one can exit a white hole
into a new asymptotic universe ${\rm A}'$: a new copy of region A!
See Fig.~\ref{fig:Penrose}. Obviously, all of these extra regions
of spacetime are not created in any black hole formed from collapse,
but are instead formal features of the maximally analytically extended
solutions. In fact, in real black holes we expect that the inner horizon
itself is dynamically unstable and becomes singular due to matter
perturbations; this is known as the \emph{mass inflation instability~}\citep{Poisson:1990eh}.

The introduction of Eddington\textendash Finkelstein coordinates above
presents us with the opportunity to write down a dynamical generalization
of the Schwarzschild black hole: the \emph{Vaidya metric}~\citep{Vaidya:1951zz}.
Since, due to Birkhoff's theorem as discussed in Sec.~\ref{sec:metrics},
the Schwarzschild solution is the unique spherically symmetric geometry
in vacuum, it follows that as long as we are outside any spherically
symmetric distribution of matter\textemdash even a non-static distribution\textemdash the
exterior geometry must match Schwarzschild. (This is the direct GR
analogue of Newton's \emph{shell theorem}, proved in the \emph{Principia},
that the mass of a spherical body behaves as though it were concentrated
at its center.) In particular, we can have an energy-momentum tensor
described by ingoing null dust, wherein $T_{\mu\nu}k^{\mu}k^{\nu}$
is nonzero for $k^{\mu}$ an outgoing radial null direction, with
the corresponding geometry
\begin{equation}
{\rm d}s^{2}=-\left(1-\frac{2M(v)}{r}\right){\rm d}v^{2}+2\,{\rm d}v\,{\rm d}r+r^{2}{\rm d}\Omega^{2},
\end{equation}
where $M(v)$ is an arbitrary function of the ingoing Eddington\textendash Finkelstein
coordinate $v$; for the analogous outgoing Vaidya solution, one simply
replaces $v\rightarrow-u$. The limit considered by Dray and 't Hooft~\citep{Dray:1985yt}
where $T_{\mu\nu}$ represents a null shock wave, and its three-dimensional
analogue, is useful in the context of holographic wormhole constructions~\citep{Shenker:2013pqa,Gao:2016bin,Bao:2018msr,Stanford:2014jda}.

\section{Black Hole Thermodynamics}

\subsection{First and second laws}

Within the family of Kerr\textendash Newman black holes, an amazing
relation was discovered by Bardeen, Carter, and Hawking in 1973~\citep{Bardeen:1973gs}.
Consider perturbing $M$, $Q$, and $J$, along with the black hole's
area $A$. Then after much algebra, one finds that these solutions
obey a remarkable identity in terms of the unperturbed black hole's
values of $\kappa$, $\mu$, and $\Omega$:
\begin{equation}
{\rm d}M=\frac{\kappa}{8\pi}{\rm d}A+\Omega\,{\rm d}J+\mu\,{\rm d}Q.\label{eq:firstlaw}
\end{equation}
This is known as the \emph{first law of black hole mechanics}. Hawking's
area theorem in Eq.~\eqref{eq:areatheorem} is the \emph{second law}.\footnote{A proposed third law of black hole mechanics~\cite{Israel:1986gqz}, that it is impossible to cool a black hole to extremality (and hence zero temperature) in finite time, has been shown to be violated~\cite{Kehle:2022uvc,Crump:2026kgu}.}
This is all beginning to sound a lot like thermodynamics! Conjectured
by Jacob Bekenstein in 1972~\citep{Bekenstein:1972tm} and subsequently
confirmed by Hawking~\citep{Hawking:1974rv}, the Bekenstein\textendash Hawking
entropy is
\begin{equation}
S_{{\rm BH}}=\frac{A}{4G},\label{eq:SBH}
\end{equation}
and the black hole temperature is just given by the surface gravity,
\begin{equation}
T=\frac{\kappa}{2\pi}.
\end{equation}
Then (in the $G=1$ units in which we were working above), the first
law becomes the familiar ${\rm d}M=T{\rm d}S+\Omega\,{\rm d}J+\mu\,{\rm d}Q$
from thermodynamics, and the second law becomes literally the thermodynamic
second law, ${\rm d}S_{{\rm BH}}/{\rm d}\lambda\geq0$. For a black
hole in the presence of matter, this relation gets uplifted to a \emph{generalized
second law}:
\begin{equation}
\frac{{\rm d}}{{\rm d}t}S_{{\rm gen}}=\frac{{\rm d}}{{\rm d}t}\left(S_{{\rm BH}}+S_{{\rm matter}}\right)\geq0,\label{eq:GSL}
\end{equation}
where the black hole entropy is just one\textemdash usually dominant\textemdash component
of the total entropy.

\subsection{Hawking temperature}\label{sec:Hawkingtemp}

In a landmark 1974 paper~\citep{Hawking:1974rv}, Hawking showed
that this temperature is physical: black holes \emph{evaporate}! Let
us now try to understand this surprising effect, now known as \emph{Hawking
radiation}.

We have seen that the temperature of the black hole is pinned to the
surface gravity. In quantum field theory, an observer undergoing acceleration
$\kappa$ in vacuum will see a thermal state at a temperature $\kappa/2\pi$.
This is known as the \emph{Unruh effect}~\citep{Unruh:1976db}, and
it is totally non-gravitational in nature. (However, it so happens
that the analogous effect for black holes, where the observer is static
but still undergoing proper acceleration due to their proximity to
a black hole horizon, was discovered just before, in Hawking's 1974
paper.) Of course, just because an accelerating observer near a horizon
sees a thermal state does not mean that an observer out at infinity
will see a stream of radiation from the evaporating black hole. The
fact that they do see such a stream depends on the choice of vacuum,
i.e., the boundary conditions one places on the vacuum associated
with the spacetime out at asymptotic infinity. In the case of the
Hartle\textendash Hawking vacuum~\citep{Hartle:1976tp}, the black
hole is in a perfectly reflecting box, there is no evaporation, and
the energy-momentum tensor is regular at both the past and future
event horizons. In the Boulware vacuum~\citep{Boulware:1974dm},
the asymptotic observer sees no flux, but the past and future horizons
have divergent energy-momentum tensor. Finally, in the Unruh vacuum,
there is no influx at ${\cal I}^{-}$, but there is an outgoing flow
of radiation at ${\cal I}^{+}$ at the Hawking temperature; the energy-momentum
tensor is finite on the future horizon, but divergent on the (not
physically realized) past horizon. Of course, as a consequence of
Hawking's area theorem in Eq.~\eqref{eq:areatheorem}, black hole
evaporation necessarily violates the NEC~\citep{Candelas}.

These issues are dealt with in detail in the treatment of quantum
field theory in curved spacetime. While this is the more general arena
in which to derive the existence and details of Hawking radiation\textemdash including
graybody factors, Bogoliubov transformations of creation/annihilation
operators between frames, etc.\textemdash it lies outside the scope
of this course.

Happily, however, there is a more geometric way in which to quickly
derive the Hawking temperature and see that it is indeed associated
with a bona fide thermal state, at least in the case of a static metric~\citep{BBS}.
Remember the form of the thermodynamic partition function,
\begin{equation}
Z={\rm Tr}(e^{-\beta H}),
\end{equation}
for $\beta=1/T$ the inverse temperature and $H$ the Hamiltonian,
which allows us to compute expectation values,
\begin{equation}
\langle{\cal O}\rangle=\frac{1}{Z}{\rm Tr}(e^{-\beta H}{\cal O}).
\end{equation}
Compare with the form of the propagator in quantum mechanics, $e^{-iHt}$,
and Euclideanize by defining $\tau=it$. To evolve an operator ${\cal O}(t)$
in imaginary time, we conjugate with the Euclidean propagator: ${\cal O}(\tau+\beta)=e^{(\beta+\tau)H}{\cal O}(0)e^{-(\beta+\tau)H}=e^{\beta H}{\cal O}(\tau)e^{-\beta H}$,
so
\begin{equation}
\langle{\cal O}(\tau+\beta)\rangle=\frac{1}{Z}{\rm Tr}(e^{-\beta H}{\cal O}(\tau)).
\end{equation}
Hence, in Euclidean time, we have periodicity in $\beta$ for a thermal
state.

So what we should do now is analytically continue our black holes
to Euclidean time, and figure out the periodicity in $\tau$ required
to make them regular. Let's do this for Reissner\textendash Nordström,
where the metric is given in Eq.~\eqref{eq:RN}, and we'll drop the
magnetic monopole charge. Using some of the intuition we developed
in Sec.~\ref{sec:nearhorizon}, we'll examine the near-horizon geometry.
We define $r=r_{+}(1+\rho^{2})$ for $\rho$ our small near-horizon
coordinate and also define an extremality parameter $\xi=\sqrt{1-(Q/M)^{2}}$,
which is $1$ for Schwarzschild and $0$ for extremal Reissner\textendash Nordström.
We find that near the horizon, the Euclidean geometry becomes
\begin{equation}
{\rm d}s^{2}=\frac{2(1+\xi)r_{+}^{2}}{\xi}\left\{ {\rm d}\rho^{2}+\rho^{2}\left[\frac{\xi}{(1+\xi)r_{+}}\right]^{2}{\rm d}\tau^{2}+\frac{\xi}{2(1+\xi)}{\rm d}\Omega^{2}\right\} .
\end{equation}
Looking at the $(\tau,\rho)$ section of the geometry, we see that
there is a conical singularity unless $\tau$ is periodic with periodicity
$\beta$ satisfying
\begin{equation}
\beta=\frac{1}{T}=\frac{2\pi(1+\xi)}{\xi}r_{+}.\label{eq:Hawkingtemp}
\end{equation}
Comparing with the temperature $T=\kappa/2\pi$ predicted from the
surface gravity in Eq.~\eqref{eq:kappa}, we find perfect agreement.
When $Q=0$, we have $T=1/8\pi M$, while in the extremal limit, $T\rightarrow0$.\footnote{We note that there is also a temperature in de Sitter space~\cite{Gibbons:1977mu}, of order the Hubble parameter associated with the positive cosmological constant, and indeed a cosmic no-hair theorem~\cite{Wald:1983ky}, which time prevents us from covering in more detail.}

\subsection{Black hole lifetime and Page time}

From the Hawking temperature, it is straightforward to calculate the
black hole lifetime. In our particle physicist's units, using the
Stefan\textendash Boltzmann law for the emitted power per unit area,
the rate of mass loss for a Schwarzschild black hole is
\begin{equation}
\frac{{\rm d}M}{{\rm d}t}=-\frac{\pi^{2}}{60}T^{4}A=-\frac{1}{15360\pi M^{2}},
\end{equation}
so the lifetime of the black hole is
\begin{equation}
t_{{\rm BH}}=\int_{M_{0}}^{0}\left(\frac{{\rm d}M}{{\rm d}t}\right)^{-1}{\rm d}M=5120\pi M_{0}^{3}\simeq2.1\times10^{67}\,{\rm years}\times\left(\frac{M_{0}}{\text{solar mass}}\right)^{3}.
\end{equation}

Since the black hole mass evolves like
\begin{equation}
M(t)=M_{0}\left(1-\frac{t}{t_{{\rm BH}}}\right)^{1/3},
\end{equation}
and since the entropy goes like the area, $S_{{\rm BH}}\propto M^{2}$,
we have
\begin{equation}
S_{{\rm BH}}(t)=S_{0}\left(1-\frac{t}{t_{{\rm BH}}}\right)^{2/3}.
\end{equation}
On the other hand, since the entropy of a photon gas satisfies $S=4E/3T$,
the entropy emitted as radiation should satisfy
\begin{equation}
{\rm d}S_{{\rm rad}}=-\frac{4}{3}\frac{{\rm d}M}{T}=-\frac{32\pi}{3}M\,{\rm d}M,
\end{equation}
so 
\begin{equation}
S_{{\rm rad}}(t)=\frac{16\pi}{3}\left(M_{0}^{2}-M(t)^{2}\right)=\frac{4}{3}\left(S_{0}-S_{{\rm BH}}(t)\right).
\end{equation}
While $S_{{\rm BH}}$ is a thermodynamic entropy parameterizing our
ignorance of the detailed microstate of the black hole~\citep{Strominger:1996sh},
the entropy of the radiation parameterizes the quantum (von~Neumann)
entanglement entropy between the black hole and its environment, which
is upper-bounded by $S_{{\rm BH}}$. The initial entanglement entropy
between the black hole and its environment is $S_{{\rm rad}}(0)=0$
for a black hole created in a pure state. As the black hole evaporates,
we eventually reach a time when $S_{{\rm rad}}(t)>S_{{\rm BH}}(t)$.
But this would constitute a violation of unitarity: if a black hole
has entanglement $S_{{\rm rad}}$ with the rest of the universe and
has $e^{S_{{\rm BH}}}$ microstates, then when $S_{{\rm BH}}=S_{{\rm rad}}$
the black hole is maximally entangled with its radiation. By definition
of entanglement entropy, there are not enough degrees of freedom in
the Hilbert space of the black hole to allow $S_{{\rm rad}}$ to exceed
$S_{{\rm BH}}$. This situation occurs at the \emph{Page time}~\citep{Page:1993wv,Page:2013dx},
defined such that $S_{{\rm BH}}(t_{{\rm Page}})=S_{{\rm rad}}(t_{{\rm Page}})$,
\begin{equation}
t_{{\rm Page}}=\left[1-\left(\frac{4}{7}\right)^{3/2}\right]t_{{\rm BH}}\simeq0.57t_{{\rm BH}}.\label{eq:tpage}
\end{equation}
(Of course, Eq.~\eqref{eq:tpage} is a rough estimate, as we have
not accounted for graybody factors.) Beyond $t_{{\rm Page}}$, we
therefore expect the information-theoretic predictions of the semiclassical
calculation of Hawking radiation to break down, and for the remaining
degrees of freedom in the black hole to ``purify'' the state of
the external radiation as the black hole continues to evaporate. Understanding
this process, and the evolution of the black hole entropy as a function
of time, is the crux of the black hole information paradox~\citep{Hawking:1976ra,Susskind:1993if,Preskill:1992tc,Giddings:1995gd,Hayden:2007cs,Almheiri:2012rt,Hawking:2016msc,Strominger:2017aeh,Bao:2017who,Almheiri:2019psf,Penington:2019npb,Penington:2019kki}.

\subsection{Schwinger pair production}\label{sec:Schwinger}

In a background electric field $E$, quantum electrodynamics allows
the virtual electron-positron loops to be pulled out of the vacuum
and promoted to real, on-shell particles. Known as the \emph{Schwinger
effect}~\citep{Schwinger:1951nm}, this process occurs with rate
\begin{equation}
\Gamma=\frac{(eE)^{2}}{4\pi^{3}}\sum_{n=1}^{\infty}\frac{1}{n^{2}}e^{-\pi m^{2}n/eE}.\label{eq:Schwinger}
\end{equation}
See Ref.~\citep{Dunne:2004nc} for a review. The regime where this
process is unsuppressed, called the \emph{Schwinger limit}, occurs
when $E\geq m^{2}/e\sim10^{18}\,\text{Volts per meter}$. For highly
charged black holes, where the Hawking temperature in Eq.~\eqref{eq:Hawkingtemp}
becomes small, the dominant decay mode can indeed be Schwinger pair
production, and it is an interesting exercise to calculate the electric
field at the horizon for a black hole of moderate charge. For this
reason, in our universe\textemdash suffused as it is with astrophysical
plasma\textemdash we do not expect black holes with significant charge
to last for long.

In vacuum, however, a charged black hole has an interestingly punctuated
decay process~\citep{Brown:2024ajk}. It first dominantly Hawking-radiates
into photons and gravitons, causing its $Q/M$ ratio to increase toward
$1$ and thus its temperature to decrease. However, once the temperature
is so low that the emission of such neutral particles falls below
the threshold set by Schwinger pair production in Eq.~\eqref{eq:Schwinger},
the latter then dominates. Provided $e/m>1/m_{{\rm Pl}}$, the emission
of electrons causes the black hole's $Q/M$ ratio to decrease stochastically,
eventually turning on Hawking radiation again, and the process repeats.

\subsection{Horizons as thermodynamic membranes}

Equipped with a thermodynamic understanding of black holes, we can
compute an array of other properties. For convenience, in the electric
Kerr\textendash Newman case, let us define a generalized extremality
parameter $\zeta=\sqrt{a^{2}+Q^{2}}/M$, along with $\xi=\sqrt{1-\zeta^{2}}$,
so that $\xi=1$ is Schwarzschild and $\xi=0$ is extremal Kerr\textendash Newman,
and we have $r_{+}=M(1+\xi)$. We will also define a normalized spin
parameter $\nu=a/r_{+}$ as in Ref.~\citep{Cheung:2019cwi}. Then
in terms of the angular momentum $J=aM$ and the angular velocity
$\Omega$ defined in Sec.~\ref{sec:metrics}, we have the heat capacity~\citep{Monteiro:2009tc},
\begin{equation}
C_{\Omega}=T\left(\frac{\partial S}{\partial T}\right)_{\Omega}=\frac{2\pi M^{2}\xi(1+\xi)^{2}(1+\nu^{2})}{\left[1-3\nu^{2}-2(1+\nu^{2})\xi\right]},
\end{equation}
and the isothermal moment of inertia,
\begin{equation}
\epsilon^{ij}=\left(\frac{\partial J^{i}}{\partial\Omega^{j}}\right)_{T}=\frac{M^{3}(1+\xi)^{2}(1+\nu^{2})^{2}\left[1-2\xi+(1+\xi)^{2}\nu^{2}\right]}{\left[1-3\nu^{2}-2(1+\nu^{2})\xi\right]}\delta^{ij}.
\end{equation}
For a black hole to be thermodynamically stable, both of these quantities
must be positive. In terms of $C_{\Omega}$ alone, for example, for
a non-spinning (Reissner\textendash Nordström) black hole, we have
$C_{\Omega}>0$ for $\sqrt{3}/2<Q/M<1$.

In addition to these thermodynamic properties, the horizon can be
understood as possessing various mechanical properties as well. Consider
a surface\textemdash the \emph{stretched horizon}\textemdash comprising
the timelike evolution of a codimension-two spatial surface a tiny
distance outside the event horizon. Then the \emph{membrane paradigm}
of Damour, Thorne, Price, and MacDonald~\citep{Damour,Thorne:1986iy}
allows us to describe the dynamics of GR in terms of effective properties
of the stretched horizon. In particular, looking at the constraint
equations in Eq.~\eqref{eq:constrainteqs}, which we discussed in
Sec.~\ref{sec:nullgeo}\textemdash and reintroducing an inaffinity
to parameterize the surface gravity\textemdash one finds that they
can be viewed as describing a fluid, with energy density $\rho=-\theta_{k}/8\pi G$,
momentum $p_{\mu}=-\omega_{\mu}/8\pi G$, pressure $p=\kappa/8\pi G$,
shear viscosity $\eta=1/16\pi G$, bulk viscosity $\zeta=-(D-3)/[(D-2)8\pi G]$,
and entropy density $s=1/4G$, where we have restored factors of Newton's
constant. See Ref.~\citep{Gourgoulhon:2008pu} and refs. therein
for a review. The negative bulk viscosity reflects the propensity
of the horizon to readily respond dynamically to matter, in contrast
to typical fluids that resist compression. Notably, the viscosity-to-entropy
ratio is $\eta/s=1/4\pi$, saturating a previously-conjectured bound~\citep{Kovtun:2004de}
and hinting at the chaotic, ``fast scrambling'' nature of black
holes~\citep{Maldacena:2015waa,Sekino:2008he}, which plays an important
role in quantum gravity. Via thought experiments involving dropping
charges into black holes, one can also attribute various electrical
properties, such as conductivity and resistivity, to the stretched
horizon as well.

\part{Gravitational Entropy and Energy}\label{chap:EE}

Now that we have developed the theoretical tools of black hole thermodynamics,
let us turn to the larger question of energy and entropy in gravity
in greater generality. Though much of this discussion will be framed
in terms of holography and quantum gravity, the calculation of gravitational
entropy can be formulated elegantly in terms of classical quantities,
beyond the case of black hole horizons.

\section{Holographic Entropy as Geometry}\label{sec:holography}

A striking aspect of the Bekenstein\textendash Hawking entropy in
Eq.~\eqref{eq:SBH} is that it is not extensive, scaling with the
area of the region enclosed by the horizon rather than its volume.
This is an unusual feature for a thermodynamic system to possess,
and it suggests that perhaps the fundamental degrees of freedom can
actually be thought of as encoded on the boundary of the region\textemdash on
the event horizon\textemdash rather than its interior. This fundamental
observation of the nonextensivity of black hole entropy historically
kick-started ideas about quantum gravity being \emph{holographic}~\citep{tHooft:1993dmi,Susskind:1994vu,Bousso:2002ju,Bekenstein:1980jp,Bousso:1999xy,Bousso:1999cb},
with physics in the interior of some region having a dual description
on the boundary of that region. There are good reasons to believe
that the ultimate theory of quantum gravity cannot be local: for example,
truly local measurements in spacetime involve tacitly using a measuring
device of infinite mass, by which point it would have collapsed into
a black hole~\citep{NimaInterview}. These ideas saw their fruition
in the discovery of the AdS/CFT correspondence~\citep{Maldacena:1997re,Aharony:1999ti,Witten:1998qj}
that we discussed in Sec.~\ref{sec:nearhorizon}.

\subsection{RT and HRT entropy formulas}\label{sec:RT}

\begin{figure}
\begin{centering}
\includegraphics[width=0.33\textwidth]{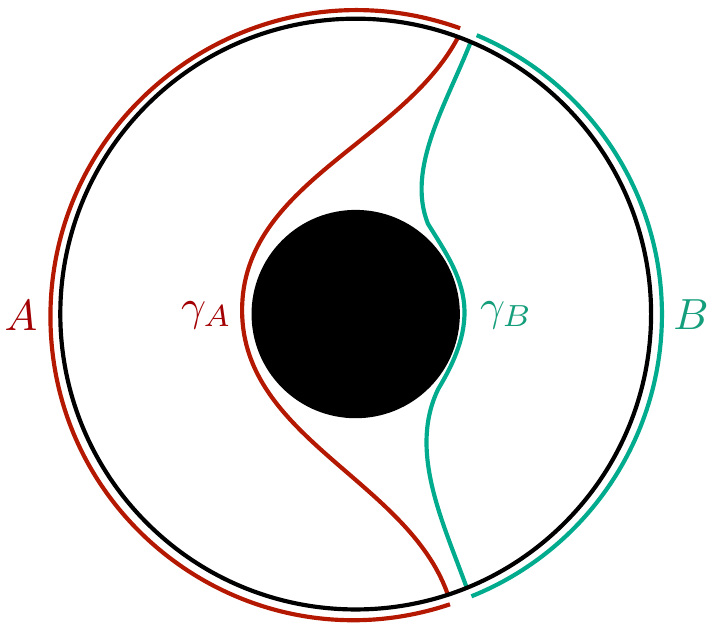}
\par\end{centering}
\caption{Illustration of RT surfaces $\gamma_{A}$ and $\gamma_{B}$ associated
with boundary regions $A$ and $B$ for a slice of a stationary asymptotically
AdS spacetime containing a black hole.\label{fig:RT}}

\end{figure}

Geometrical constructions are an active source of new insights into
holographic quantum gravity. In a holographic context, the black hole
entropy is generalized to allow us to compute the von~Neumann entropy
(that is, the entanglement entropy) geometrically for regions of spacetime
that are not hidden behind horizons. We will not go through the quantum
gravity background here, but rather just state the results. Consider
a classical, static, asymptotically AdS spacetime, whose dual description
is a boundary CFT. Choose some region $A$ on the boundary, and locate
the codimension-two bulk surface $\gamma_{A}$ that is homologous
to $A$ and with minimal area. Homologous here means simply that $\gamma_{A}$
can be deformed into $A$ without passing through some topological
obstruction like a horizon, or equivalently, that $\gamma_{A}$ and
$A$ together comprise the boundary of some spacelike region. Then
the \emph{Ryu\textendash Takayanagi formula}~\citep{Ryu:2006bv,Lewkowycz:2013nqa}
states that the entanglement entropy of $A$, $S[A]=-{\rm Tr}\rho_{A}\log\rho_{A}$
for $\rho_{A}$ the reduced density matrix on $A$, satisfies
\begin{equation}
S[A]=\frac{{\rm Area}[\gamma_{A}]}{4G},\label{eq:RT}
\end{equation}
precisely in analogy with the Bekenstein\textendash Hawking entropy.
See Fig.~\ref{fig:RT} for an illustration adapted from Ref.~\citep{Nishioka:2009un}.
In fact, we can think of the Ryu\textendash Takayanagi formula as
generalizing the Bekenstein\textendash Hawking entropy: if $A$ is
the entire boundary, Eq.~\eqref{eq:RT} reduces to Eq.~\eqref{eq:SBH}.

What about spacetimes that are dynamical? Clearly, the Ryu\textendash Takayanagi
formula needs to be generalized, since it instructs us to pick out
a minimal-area spatial surface without specifying on which Cauchy
slice to choose it. The correct covariant generalization is the \emph{Hubeny\textendash Rangamani\textendash Takayanagi
(HRT) prescription}~\citep{Hubeny:2007xt}, proven within AdS/CFT
in Ref.~\citep{Dong:2016hjy}. Again choose some region $A$ on the
boundary for which we want to compute the entropy. For region $A$,
identify the HRT surface $X_{A}$ as follows. Find all spacelike codimension-two
bulk surfaces $X[A]$ homologous to $A$, and demand that $X$ be
the minimal extremal surface: among all $X$, find those for which
$\delta\,{\rm Area}[X]=0$ among infinitesimal variations, and select
the one of minimum area. Equivalently, an \emph{extremal surface}
is one for which the expansions $\theta_{k}$ and $\theta_{\ell}$
of the orthogonal null congruences as defined in Sec.~\ref{sec:nullgeo}
both vanish; then $X_{A}$ is such an extremal surface for which there
exists a Cauchy surface $\Sigma$ on which $X_{A}$ is the minimal-area
surface within $\Sigma$ homologous to $A$. Another equivalent construction
is the \emph{maximin prescription}~\citep{Wall:2012uf}, in which
one first selects a Cauchy surface $\Sigma$ containing $A$, defines
$X_{A,\Sigma}$ as the minimal-area surface within $\Sigma$ homologous
to $A$, and then defines $X_{A}$ as the surface with maximal area
of all the $X_{A,\Sigma}$, among the set of all Cauchy surfaces $\Sigma$.
Once $X_{A}$ is identified, one then has
\begin{equation}
S[A]=\frac{{\rm Area}[X_{A}]}{4G},\label{eq:SHRT}
\end{equation}
which reduces to the Ryu\textendash Takayanagi formula in the static
case.

\begin{figure}
\begin{centering}
\includegraphics[width=0.8\textwidth]{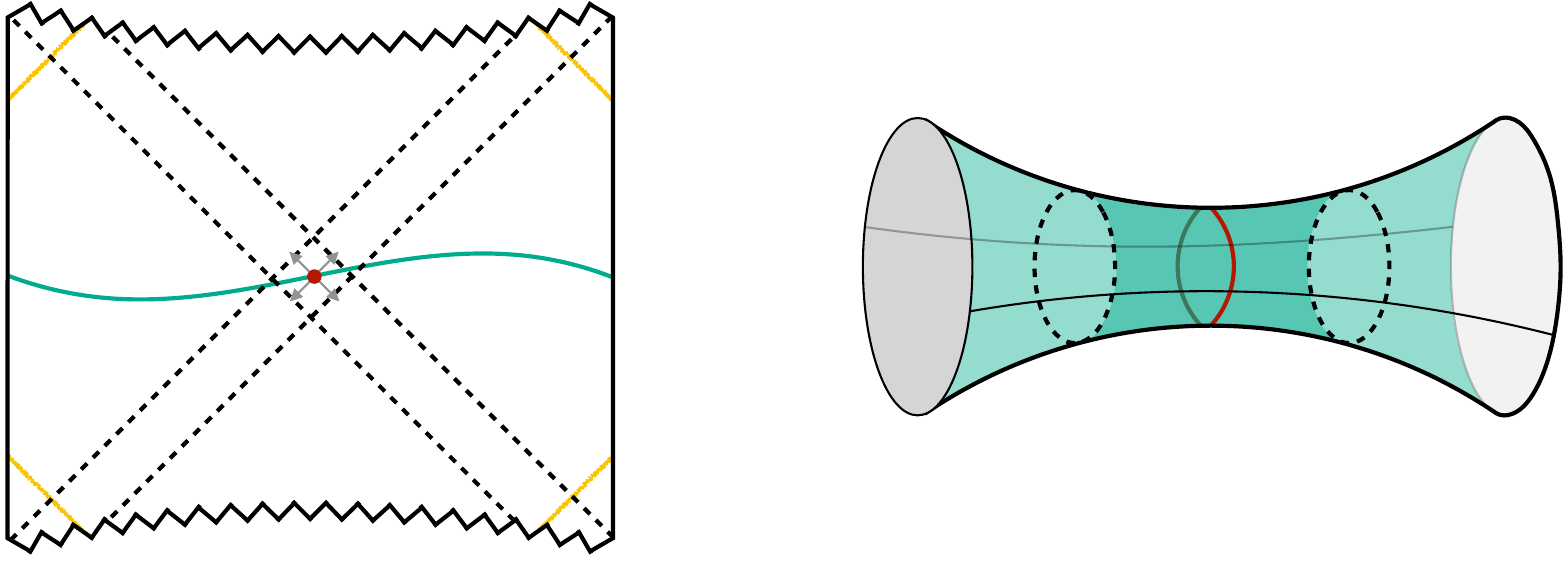}
\par\end{centering}
\caption{Illustration of the HRT surface in an AdS\textendash Schwarzschild
spacetime that has been deformed by the injection of shock waves (yellow).
In the Penrose diagram at left, the codimension-two HRT surface is
shown by the red dot. Its orthogonal null congruences (gray arrows)
all have vanishing expansion, and it is a minimal surface on some
Cauchy slice (green), a portion of which is shown at right.\label{fig:HRT}}

\end{figure}

For example, in the case where we take an AdS\textendash Schwarzschild
black hole and send in past- and future-directed shock waves with
positive null energy, the bifurcate Killing surface splits and the
wormhole connecting the two sides lengthens. The HRT surface associated
with one whole boundary, which computes the full entanglement entropy
between the left and right CFTs, is generically then strictly behind
the horizon~\citep{Bao:2021vyq,Chatwin-Davies:2023ofu}, as depicted
in Fig.~\ref{fig:HRT}.

\subsection{Outer entropy and a new area law}\label{sec:outer}

With the technology of the HRT prescription in hand, we can now define
a coarse-grained holographic entropy: the \emph{outer entropy}~\citep{Engelhardt:2017aux,Nomura:2018aus,Engelhardt:2018kcs,Bousso:2018fou}.
Take a closed codimension-two surface $\sigma$ homologous to one
of the boundaries in some asymptotically AdS spacetime and define
its outer wedge $O_{W}[\sigma]$ using orthogonal null congruences
as in Sec.~\ref{sec:nullgeo}. Taking $A$ to be the entire boundary
manifold with which $\sigma$ is homologous, with reduced density
matrix $\rho_{A}$ in the CFT, compute $S[A]$ according to the HRT
prescription in Eq.~\eqref{eq:SHRT}. Then the outer entropy is
\begin{equation}
S_{{\rm outer}}[\sigma]=\max_{\rho_{A}}\left\{ S[A]\;|\;O_{W}[\sigma]\;\text{fixed}\right\} .\label{eq:Souter}
\end{equation}
That is, subject to holding the full spacetime geometry outside of
$\sigma$ fixed, we are asking for the area of the largest HRT surface
that can be placed inside of $\sigma$. 

It was shown by Engelhardt and Wall in Ref.~\citep{Engelhardt:2017aux}
that for $\sigma$ marginally trapped (i.e., $\theta_{k}=0$), along
with a handful of other technical conditions~\citep{Engelhardt:2018kcs},
one has $S_{{\rm outer}}[\sigma]={\rm Area}[\sigma]/4G$. The idea
is that one can track the past-directed ingoing null congruence $N_{-k}[\sigma]$
from $\sigma$ and hold its cross-sectional area fixed (so that $\theta_{k}=0$)
by imposing zero null energy and shear, per the constraint equations
in Eq.~\eqref{eq:constrainteqs}, while the nonvanishing null expansion
in the other direction $(\theta_{\ell}$) monotonically tends to zero
along the congruence, eventually producing a surface where both null
expansions vanish. Then the characteristic initial data formalism
guarantees uniqueness of the completed spacetime, implying that one
must have $S_{{\rm outer}}[\sigma]\geq A[\sigma]/4G$. The other direction
is trivial: since $X_{A}$ is outermost (for some Cauchy slice $\Sigma$),
$\text{{\rm Area}}[X_{A}]\leq{\rm Area}[\Sigma\cap N_{\pm k}[\sigma]]$,
while the null energy condition, plus the requirement that $\theta_{k}=0$
on $\sigma$, guarantees that any slice of $N_{\pm k}[\sigma]$ has
area $\leq{\rm Area}[\sigma]$. For normal surfaces (i.e., $\theta_{k}>0$
and $\theta_{\ell}<0$), one instead has $S_{{\rm outer}}[\sigma]<{\rm Area}[\sigma]/4G$,
and we devised an algorithm for computing the outer entropy in this
generalized case in Ref.~\citep{Bousso:2018fou}.

Closely connected with outer entropy is a relatively new area theorem
that has been proven by Bousso and Engelhardt~\citep{Bousso:2015qqa,Bousso:2015mqa}.
In Sec.~\ref{sec:BHsing}, we defined the apparent horizon, a marginally
trapped surface inside a black hole. Consider a codimension-one surface
in spacetime for which there exists a foliation (i.e., a disjoint
union) into codimension-two surfaces called leaves, each of which
is marginally trapped. While the worldvolumes of apparent horizons
built up in this way are spacelike or null, one can extend this definition
to surfaces that are timelike as well. Doing so defines a \emph{(future)
holographic screen }${\cal H}$. For some leaf $\sigma\subset{\cal H}$,
one can define a tangent vector $h^{\mu}=\alpha\ell^{\mu}+\beta k^{\mu}$,
and a parameter $\tau$ that specifies leaves along ${\cal H}$, with
normalization $h^{\mu}({\rm d}\tau)_{\mu}=1$. Then Ref.~\citep{Bousso:2015qqa}
showed that, assuming the null energy condition and some technical
assumptions, $\alpha<0$ on ${\cal H}$, which means that the screen
evolves either toward the past or outward. Notably, Bousso and Engelhardt
showed that the leaves of a holographic screen satisfy an area law
reminiscent of Hawking's for the horizon:
\begin{equation}
\frac{{\rm d}}{{\rm d}\tau}{\rm Area}[\sigma(\tau)]>0.\label{eq:newarealaw}
\end{equation}
For the spacelike portion of ${\cal H}$, the outer wedges of subsequent
leaves nest: $O_{W}[\sigma(\tau_{1})]\supset O_{W}[\sigma(\tau_{2})]$
for $\tau_{2}>\tau_{1}$. Hence, the result of Ref.~\citep{Engelhardt:2017aux}
provides an entropic interpretation of the area law: the area of $\sigma\subset{\cal H}$
is the outer entropy associated with $\sigma$, and as we flow along
the screen, the outer entropy becomes more and more coarse-grained,
since we hold less and less of the spacetime fixed in performing the
maximization in Eq.~\eqref{eq:Souter}. In Ref.~\citep{Nomura:2018aus},
we showed that the event horizon and holographic screen could both
be treated as special cases of an even larger family of surfaces inside
a black hole, all of which have area laws.

\subsection{Bekenstein bound}

The realization that entropy can be encoded as geometry in a gravitational
system\textemdash at least in one for which there exists a holographic
description\textemdash raises the question of how geometry, conversely,
can constrain what entropy is allowed. A classic thought experiment
along these lines is due to Bekenstein~\citep{Bekenstein:1980jp}.
Suppose we have a small thermodynamic system\textemdash a box of gas,
for example\textemdash with mass $m$ and entropy $S$, which we drop
into a Schwarzschild black hole of mass $M$. Taking the black hole
to be of astrophysical size and our experimental budget to be modest,
we assume $M\gg m$. The total initial entropy is
\begin{equation}
S_{{\rm tot,initial}}=S_{{\rm BH}}+S=\frac{4\pi(2GM)^{2}}{4G}+S.
\end{equation}
We assume that the absorption of the system gently perturbs the black
hole, so that energy losses due to gravitational radiation are negligible,
and that we drop our box into the black hole on a timescale much shorter
than the black hole lifetime, so Hawking evaporation can also be ignored.
The final entropy is just the Bekenstein\textendash Hawking entropy
for the black hole of mass $M+m$,
\begin{equation}
S_{{\rm tot,final}}=\frac{4\pi[2G(M+m)]^{2}}{4G},
\end{equation}
so at leading order in $m/M$, 
\begin{equation}
\Delta S=S_{{\rm tot,final}}-S_{{\rm tot,initial}}=8\pi GMm-S.
\end{equation}
Imposing the generalized second law on this process, we must have
$\Delta S\geq0$, so $S\leq8\pi GMm$. If our original system (the
box) has size $R$, we needed $R\lesssim4GM$ to fit into the black
hole. Taking the smallest black hole compatible with fitting our system
into it, obtain the \emph{Bekenstein bound},
\begin{equation}
S\lesssim2\pi Rm.
\end{equation}

While for many reasonable thermodynamic systems the Bekenstein bound
holds, it can fail~\citep{Bousso:1999xy}, for example, in the regime
of strong gravity, for a system already inside its own event horizon
but not yet collapsed to a singularity, in which the area can be tiny
despite large entropy. The Bekenstein bound also assumes that we are
discussing thermodynamic entropy, but it would be preferable in a
quantum theory to have a more fine-grained entropic quantity appear
in any fundamental bound (e.g., the von~Neumann entropy). Fischler
and Susskind~\citep{Fischler:1998st} suggested a holographic bound,
in which the entropy of a region of area $A$ and volume $V$ has
entropy density upper bounded by $A/4GV$. However, the notion of
a volume of a region becomes nontrivial in curved spacetime. For this
reason, a generally applicable entropy bound\textemdash in terms of
a fine-grained quantum mechanical entropy and formulated in a manner
respecting general covariance\textemdash is desirable.

\subsection{Covariant entropy bound, quantum focusing conjecture, and QNEC}

The\emph{ covariant entropy bound }proposed by Bousso~\citep{Bousso:1999xy}
uses a naturally covariant object: the null geodesic congruences we
discussed in Sec.~\ref{sec:nullgeo}. Specifically, the idea is to
choose a codimension-two surface $\sigma$, construct the congruences
in Eq.~\eqref{eq:lightsheets}, and then choose one on which $\theta\leq0$.
Then truncate the congruence, either where the congruence ends (at
caustics or singularities), or at an arbitrary cross section $\sigma'$,
to define a segment $L$ of the light sheet. Define $\Delta A={\rm Area}[\sigma]-{\rm Area}[\sigma']$,
which, assuming the NEC, satisfies $\Delta A\geq0$ by the Raychaudhuri
equation in Eq.~\eqref{eq:constrainteqs}. Then Bousso's conjecture
was that
\begin{equation}
\Delta S\leq\frac{\Delta A}{4G},\label{eq:CEC}
\end{equation}
where $\Delta S$ is the entropy on $L$. The bound was proven in
the limit of weak back reaction in Refs.~\citep{Bousso:2014sda,Bousso:2014uxa}
by Bousso, Casini, Fisher, and Maldacena, taking $\Delta S$ to be
the vacuum-subtracted von~Neumann entropy on the light sheet,
\begin{equation}
\Delta S=-{\rm tr}\rho_{L}\log\rho_{L}+{\rm tr}\sigma_{L}\log\sigma_{L},
\end{equation}
for $\sigma_{L}$ the vacuum state and $\rho_{L}$ the state of the
system. Specifically, in the null limit for interacting quantum field
theories in $D>2$ dimensions, it was shown that $\Delta S=\Delta K$,
the vacuum-subtracted modular Hamiltonian expectation value,
\begin{equation}
\Delta K={\rm tr}(K\rho_{L})-{\rm tr}(K\sigma_{L})=2\pi\int{\rm d}{\cal A}\int_{0}^{1}{\rm d}\lambda\,g(\lambda)\,T_{kk},
\end{equation}
where $K$ is the modular Hamiltonian (defined via $\sigma_{L}=e^{-K}/{\rm tr}(e^{-K})$),
$k$ is the null generator of the light sheet with affine parameter
$\lambda$, and the function $g$ depends on the theory, within certain
bounds.

It is notable the central role that the Raychaudhuri equation plays
in a litany of results in GR, from the covariant entropy bound above,
to Hawking's area theorem in Sec.~\ref{sec:areatheorem}, to the cosmological
and black hole singularity theorems of Sec.~\ref{sec:cosmosing} and
\ref{sec:BHsing}, to the area theorem for holographic screens in
Sec.~\ref{sec:outer}, to the no-go results for wormholes as a consequence
of the ANEC in Sec.~\ref{sec:ANEC}. The notion of focusing of light
rays is crucial for all of these foundational results. At the same
time, while we know that the area of bundles of light rays has a deep
connection to entropy\textemdash e.g., in the Bekenstein\textendash Hawking
entropy of Eq.~\eqref{eq:SBH} and in the holographic entropy of Sec.~\ref{sec:RT}\textemdash in
a full accounting, the gravitational entropy is supplemented with
the entropy of matter as well, in the generalized second law in Eq.~\eqref{eq:GSL}.
Therefore, just as the ordinary null expansion $\theta$ keeps track
of logarithmic changes to the area along a light sheet, and therefore
changes to the black hole entropy, it is well motivated to define
a \emph{quantum expansion} $\Theta$ to account for the entropy of
matter as well. Following Ref.~\citep{Bousso:2015mna}, choose a
codimension-two surface $\sigma$ splitting a Cauchy surface as in
Sec.~\ref{sec:nullgeo} and choose one of its light sheets $L$ in
Eq.~\eqref{eq:lightsheets}, with affine parameter $\lambda=0$ on
$\sigma$ and increasing away from $\sigma$. Label each point on
$\sigma$ with a coordinate $y$, which also labels a unique generator
of the light sheet $L$. Let $V(y)\geq0$ define a slice through $L$
on which $\lambda=V(y)$ for the generator $y$, and use this slice
to define a generalized entropy,
\begin{equation}
S_{{\rm gen}}[V(y)]=\frac{{\rm Area}[V(y)]}{4G}+S_{{\rm matter}}[V(y)],
\end{equation}
where here we are treating the area of $V(y)$ as a Bekenstein\textendash Hawking
entropy, regardless of whether $L$ is an event horizon, and $S_{{\rm matter}}$
is the appropriately renormalized von~Neumann entropy of the matter
in the part of the Cauchy slice outside of $V(y)$. Now, let us take
$V(y)$ to be zero everywhere except in the neighborhood of some generator
$y'$. Then the quantum expansion $\Theta$ on $\sigma$, at location
$y'$, is defined by varying $V(y)$ at $y'$,
\begin{equation}
\Theta[V(y);y']=\frac{4G}{\sqrt{\det\gamma_{V}(y')}}\frac{\delta S_{{\rm gen}}}{\delta V(y')},
\end{equation}
where $\gamma_{V}$ is the induced metric on $\sigma$. When $S_{{\rm matter}}$
vanishes, $\Theta$ reduces to the logarithmic derivative of the area
element on $\sigma$, i.e., the null expansion $\theta$. Then the
\emph{quantum focusing conjecture}~\citep{Bousso:2015mna} posits
that
\begin{equation}
\frac{\delta}{\delta V(y'')}\Theta[V(y);y']\leq0.\label{eq:QFC}
\end{equation}

The quantum focusing conjecture immediately implies the covariant
entropy bound. Choosing our profile $V(y)\ge0$ when $\Theta[0;y]\leq0$
and $V(y)=0$ when $\Theta[0;y]>0$, the quantum focusing conjecture
in Eq.~\eqref{eq:QFC} for $y'=y''$ tells us that ${\rm d}\Theta/{\rm d}\lambda\leq0$
(which reduces to the Raychaudhuri equation when the matter term vanishes,
assuming the NEC). This implies that $S_{{\rm gen}}[V(y)]\leq S_{{\rm gen}}[0]$,
which upon rearranging terms becomes precisely the Bousso bound in
Eq.~\eqref{eq:CEC}, identifying $\Delta S$ appearing there with
$\Delta S_{{\rm matter}}$. Similarly, we have
\begin{equation}
\Theta=\theta+\frac{4G}{{\cal A}}S'_{{\rm matter}},
\end{equation}
where $^{\prime}={\rm d}/{\rm d}\lambda$ and ${\cal A}$ is the transverse
area of a small pencil of generators around $y'$. Taking derivatives,
imposing the quantum focusing conjecture, inputting the Raychaudhuri
equation, and choosing a surface with vanishing shear and null expansion
$\theta$, one finds 
\begin{equation}
\langle T_{kk}\rangle\geq\frac{1}{2\pi{\cal A}}S''_{{\rm matter}}.\label{eq:QNEC}
\end{equation}
If we kept Planck's constant scaling explicit, the right-hand side
would be $\propto\hbar$. Here, angle brackets denote the expectation
value for the state on our light sheet. The bound in Eq.~\eqref{eq:QNEC}
is a remarkable statement, giving us a quantum mechanical lower-bound
on the average violation of the NEC. For this reason, it is known
as the \emph{quantum null energy condition (QNEC)}. While it can be
obtained as a field-theory limit of the quantum focusing conjecture,
it can be understood entirely within quantum field theory, within
which it was subsequently proven in Refs.~\citep{Bousso:2015wca,Malik:2019dpg}
(and in holography in Ref.~\citep{Koeller:2015qmn}). 

Having considered many gravitational manifestations of entropy, let
us now turn to the question of the gravitational signatures of a more
visceral quantity: energy.

\section{Energy and Conserved Charges in GR}\label{sec:energy}

The energy-momentum tensor $T_{\mu\nu}$ encodes the local energy
density, but what about the ``total mass'' of a given configuration
of matter? In flat spacetime, this is a trivial question: simply integrate
up the density. But once spacetime is curved and, in particular, dynamical,
the notion of a total mass\textemdash or other observables like charge
or angular momentum\textemdash can become a bit more subtle than simply
integrating up a local density. 

\subsection{Komar mass}\label{sec:Komar}

Of course, there's another definition of a total mass we could adopt,
and a very physical one at that, namely, measure the gravitational
mass felt by a distant observer, and equate this to the inertial mass
by the equivalence principle. For a stationary spacetime, which possesses
an asymptotically timelike Killing vector $k^{\mu}$, this is indeed
a well-defined notion of mass, called the \emph{Komar mass}~\citep{Komar:1958wp}:
\begin{equation}
M_{{\rm K}}=\frac{1}{4\pi G}\int_{i^{0}}{\rm d}^{2}x\,\sqrt{\det\gamma}\,n^{\mu}\sigma^{\nu}\nabla_{\mu}k_{\nu},\label{eq:MKomar}
\end{equation}
where $i^{0}$ represents a spacelike sphere at infinity, $\sigma^{\mu}$
is a unit-normalized outward-pointing spacelike normal vector, $n^{\mu}$
is a unit-normalized timelike vector, $\gamma$ is the induced metric
on $i^{0}$, and $k^{\mu}$ is asymptotically unit-normalized. Analogously,
we can define Komar integrals for the electric and magnetic charge,
\begin{equation}
Q_{{\rm K}}=-\frac{1}{4\pi}\int_{i^{0}}{\rm d}^{2}x\,\sqrt{\det\gamma}\,n^{\mu}\sigma^{\nu}F_{\mu\nu}\qquad\text{and}\qquad P_{{\rm K}}=-\frac{1}{4\pi}\int_{i^{0}}{\rm d}^{2}x\,\sqrt{\det\gamma}\,n^{\mu}\sigma^{\nu}\widetilde{F}_{\mu\nu},\label{eq:QKomar}
\end{equation}
for $\widetilde{F}_{\mu\nu}=\epsilon_{\mu\nu\rho\sigma}F^{\rho\sigma}/2$
the dual field strength.\footnote{Note that to match these onto the units used in the Reissner--Nordstr\"om solution in Eq.~\eqref{eq:RN}, one needs to multiply the Komar charges by factors of $\sqrt{4\pi G}$ and the Komar mass by $G$.}
Finally, for asymptotically axisymmetric spacetimes, with axial Killing
vector $\Phi^{\mu}$ that asymptotes to $(\partial_{\phi})^{\mu}$,
we can define a Komar angular momentum,\footnote{In the units of the Kerr metric in Eq.~\eqref{eq:Kerr}, this equals $aM/G$.}
\begin{equation}
J=-\frac{1}{8\pi G}\int_{i^{0}}{\rm d}^{2}x\,\sqrt{\det\gamma}\,n^{\mu}\sigma^{\nu}\nabla_{\mu}\Phi_{\nu}.
\end{equation}

Note that we can think of the Komar charges as integrals over spacelike
slices (as long as there is no other boundary interior to $i^{0}$),
e.g., the charge in Eq.~\eqref{eq:QKomar} can be written as
\begin{equation}
Q_{{\rm K}}=-\frac{1}{4\pi}\int_{\Sigma}{\rm d}^{3}x\,\sqrt{\det h}\,n_{\mu}\nabla_{\nu}F^{\mu\nu}=-\int_{\Sigma}{\rm d}^{3}x\,\sqrt{\det h}\,n_{\mu}J_{{\rm e}}^{\mu},
\end{equation}
integrated on a Cauchy slice $\Sigma$ with induced metric $h$. Similarly,
we can define the Ricci tensor flux seen in the timelike Killing rest
frame, as in Ref.~\citep{Sean}, as $J_{R}^{\mu}=k_{\nu}R^{\mu\nu}$.
Computing the divergence, we find
\begin{equation}
\nabla_{\mu}J_{R}^{\mu}=R^{\mu\nu}\nabla_{\mu}k_{\nu}+k_{\nu}\nabla_{\mu}R^{\mu\nu}=\frac{1}{2}k_{\mu}\nabla^{\mu}R=\frac{1}{2}{\cal L}_{k}R=0,
\end{equation}
where we used the contracted Bianchi identity in Eq.~\eqref{eq:contractedBianchi},
the Killing equation in Eq.~\eqref{eq:Killing}, $\nabla_{(\mu}k_{\nu)}=0$,
and finally the fact that a Killing vector is by definition an isometry.
Thus, $J_{R}^{\mu}$ is conserved. Writing the Riemann tensor in terms
of the commutator of covariant derivatives, one can show that $\nabla_{\mu}\nabla_{\nu}k^{\mu}=R_{\nu\mu}k^{\mu}$.
We can therefore integrate by parts to write the Komar mass in Eq.~\eqref{eq:MKomar}
as
\begin{equation}
M_{{\rm K}}=\frac{1}{4\pi G}\int_{\Sigma}{\rm d}^{3}x\,\sqrt{\det h}\,n_{\mu}J_{R}^{\mu}.
\end{equation}

\subsection{ADM formalism}

Since most systems in nature change nontrivially with time, we would
like a definition of the total energy of a system that does not require
a stationary geometry. A famous and well-defined one is the ADM mass,
named for Arnowitt, Deser, and Misner~\citep{Arnowitt:1959ah}, which
applies for asymptotically flat spacetime. Writing the spatial metric
as $h_{ij}$, we have
\begin{equation}
M_{{\rm ADM}}=\frac{1}{16\pi G}\int_{i^{0}}{\rm d}^{2}x\,\sqrt{\det\gamma}\,\sigma^{i}\left(\partial_{j}h_{\;\;i}^{j}-\partial_{i}h_{\;\;j}^{j}\right),\label{eq:MADM}
\end{equation}
where $h_{\;\;j}^{i}=\delta^{ik}h_{kj}$. For stationary, asymptotically
flat spacetimes, $M_{{\rm ADM}}=M_{{\rm K}}$. A famous result that
we will not have time to discuss in detail is the \emph{positive energy
theorem}\textemdash proven in various forms by Schoen and Yau~\citep{Schoen:1979zz,Schoen:1981vd}
and Witten~\citep{Witten:1981mf}\textemdash which states that for
an asymptotically flat spacetime that satisfies the DEC with smooth
initial data on a full spatial slice, one has $M_{{\rm ADM}}\geq0$,
with $M_{{\rm ADM}}=0$ if and only if the spacetime is Minkowski.
See Ref.~\citep{Parker:1981uy} for a review.

The formula for the ADM mass is somewhat reminiscent of the GHY boundary
term in Eq.~\eqref{eq:GHY}; in fact, one can show that $M_{{\rm ADM}}$
is literally the extrinsic curvature of an embedded two-sphere, with
the flat-space curvature of a reference geometry subtracted off. This
observation suggests that the on-shell evaluation of the action might
be important, and leads us to the ADM formalism for GR~\citep{Arnowitt:1960es,Arnowitt:1962hi}
(sometimes called the $3+1$ formalism and reviewed in Ref.~\citep{Gourgoulhon:2007ue}),
a Hamiltonian formulation of GR that has applications in numerical
relativity and quantum gravity. One writes the ADM split into time
and spatial components by defining a lapse function $N$ and a shift
vector $N^{i}$, in terms of which
\begin{equation}
{\rm d}s^{2}=-N^{2}{\rm d}t^{2}+h_{ij}({\rm d}x^{i}+N^{i}{\rm d}t)({\rm d}x^{j}+N^{j}{\rm d}t).
\end{equation}
Treating the $h_{ij}$ components of the metric on each spatial slice
as the canonical coordinates on phase space, the conjugate momenta
are
\begin{equation}
\pi^{ij}=\sqrt{-\det g}\left(\Gamma_{kl}^{0}-h_{kl}\Gamma_{pq}^{0}h^{pq}\right)h^{ik}h^{jl}=\sqrt{\det h}\left(K^{ij}-h^{ij}K\right).
\end{equation}
The Einstein\textendash Hilbert action becomes
\begin{equation}
\sqrt{-\det g}\,R=-h_{ij}\partial_{t}\pi^{ij}-NH-N_{i}P^{i}-2\partial_{i}\left(\pi^{ij}N_{j}-\frac{1}{2}\pi_{\;\;j}^{j}N^{i}+\nabla^{i}N\sqrt{\det h}\right),\label{eq:LADM}
\end{equation}
where the Hamiltonian and momentum are
\begin{equation}
\begin{aligned}H & =-\sqrt{\det h}\left[\,^{(3)}R+\frac{1}{\det h}\left(\frac{1}{2}\pi_{\;\;i}^{i}\pi_{\;\;j}^{j}-\pi^{ij}\pi_{ij}\right)\right]\\
P^{i} & =-2\nabla_{j}\pi^{ij}.
\end{aligned}
\end{equation}
One can then compute the equations of motion for $h_{ij}$ and $\pi_{ij}$
in standard fashion. GR has thus been turned into a more straightforward
Cauchy problem, with initial data specified on some surface and evolution
equations governing how those quantities change. Varying Eq.~\eqref{eq:LADM}
with respect to $N$ gives the \emph{Hamiltonian constraint},
\begin{equation}
H=0.
\end{equation}
(Similarly, varying with respect to $N^{i}$ gives the momentum constraint
$P^{i}=0$.) Since the bulk Hamiltonian in GR vanishes identically
on-shell, it therefore makes sense that the ADM mass in Eq.~\eqref{eq:MADM}
is supplied entirely by the boundary term.\footnote{This observation has important consequences for quantum gravity in the form of the {\it Wheeler--DeWitt equation}~\cite{DeWitt:1967yk}, $\hat H |\psi\rangle=0$ for $|\psi\rangle$ the wave function of the universe, suggesting that time may ultimately need to be emergent.}

\subsection{Bondi mass and BMS symmetry}

Instead of privileging timelike evolution of the spacetime, as the
ADM formalism does, we can instead privilege null geodesics. This
is the approach adopted in the \emph{Bondi\textendash Sachs formalism}.
Following Ref.~\citep{Strominger:2017zoo}, write a general metric
in Bondi gauge,
\begin{equation}
{\rm d}s^{2}=-U\,{\rm d}u^{2}-2e^{2\beta}{\rm d}u\,{\rm d}r+g_{AB}\left({\rm d}\Theta^{A}+\frac{1}{2}U^{A}{\rm d}u\right)\left({\rm d}\Theta^{B}+\frac{1}{2}U^{B}{\rm d}u\right),\label{eq:Bondigauge}
\end{equation}
where the angular directions have been packaged into a pair of complex
coordinates $\Theta^{A}=(z,\bar{z})$ on the celestial sphere. In
Minkowski space, we would write
\begin{equation}
z=\frac{x^{1}+ix^{2}}{x^{3}+r},
\end{equation}
so that the north pole is at $z=0$, the south pole at $z=\infty$,
and the equator at $z\bar{z}=1$. In Eq.~\eqref{eq:Bondigauge}, we
have made no assumption of asymptotic flatness, but we have assumed
that we have chosen coordinates such that the gauge condition $\partial_{r}\det(g_{AB}/r^{2})=0$
holds. The coordinate $r$ is called the \emph{luminosity distance}.\footnote{Beyond what we will have space to cover in these lectures, it is worth mentioning that there are deep connections among this parameterization of Minkowski space, the $(2,2)$ split-signature Klein space~\cite{Atanasov:2021oyu,Fefferman:2007rka}, the spinor-helicity formalism we will cover in Chapter~\ref{chap:amps}, the {\it celestial amplitudes program}~\cite{Pasterski:2016qvg,McLoughlin:2022ljp}, and {\it self-dual gravity}, a modified gravity theory in which $R_{\mu\nu\rho\sigma} = \pm i \epsilon_{\mu\nu\alpha\beta} R^{\alpha\beta}_{\;\;\;\;\rho\sigma}/2$~\cite{Atiyah:1978wi,Krasnov:2016emc,Ball:2021tmb}.}

In an asymptotically flat spacetime, one can show that the metric
in Eq.~\eqref{eq:Bondigauge} can be written in the form
\begin{equation}
\begin{aligned}{\rm d}s^{2} & =-{\rm d}u^{2}-2{\rm d}u\,{\rm d}r+2r^{2}\gamma_{z\bar{z}}{\rm d}z\,{\rm d}\bar{z}+\frac{2m_{{\rm B}}}{r}{\rm d}u^{2}\\
 & \qquad+\left\{ r\,C_{zz}{\rm d}z^{2}+D^{z}C_{zz}{\rm d}u\,{\rm d}z+\frac{1}{r}\left[\frac{4}{3}\left(N_{z}+u\partial_{z}m_{{\rm B}}\right)-\frac{1}{4}\partial_{z}(C_{zz}C^{zz})\right]{\rm d}u\,{\rm d}z+{\rm c.c.}\right\} \\
 & \qquad+\cdots,
\end{aligned}
\label{eq:asympflat}
\end{equation}
where ellipses denote terms subleading in the large-$r$ expansion.
The objects $C_{zz}$, $m_{{\rm B}}$, and $N_{z}$ depend on $(u,z,\bar{z})$,
where $u=t-r$ defines an outgoing coordinate. (We could analogously
define our coordinates with respect to ${\cal I}^{-}$, with an ingoing
coordinate $v=t+r$.) The quantity $m_{{\rm B}}$ is the \emph{Bondi
mass aspect}, and it corresponds to $M$ in a Kerr spacetime but more
generally can depend on $u$ and the angle. The \emph{Bondi news}
is $N_{zz}=\partial_{u}C_{zz}$. The \emph{Bondi mass} is simply the
integral of the Bondi mass aspect,
\begin{equation}
M_{{\rm B}}=\frac{1}{4\pi G}\int_{S^{2}}{\rm d}^{2}x\,\sqrt{\det\gamma}\,m_{{\rm B}},
\end{equation}
where we can integrate over any sphere of constant $r$.

We are now in a position to review a remarkable enhanced symmetry
of GR for asymptotically flat spacetimes, the \emph{Bondi\textendash van~der~Burg\textendash Metzner\textendash Sachs
(BMS) group~}\citep{Bondi:1962px,Sachs:1962wk}, reviewed by Strominger
in Ref.~\citep{Strominger:2017zoo}. Taking the large-$r$ limit
of an asymptotically flat spacetime in the form in Eq.~\eqref{eq:asympflat},
one finds that the symmetry is larger than the mere Poincar\'e group.
In particular, the global translations are upgraded to \emph{supertranslations}:
in effect, an angle-dependent translation for each point on the celestial
sphere. Define \emph{large gauge transformations}\textemdash ``large''
in the sense that they asymptote to a constant in an orthonormal frame,
rather than falling off at the boundary\textemdash which in our coordinates
have the scalings $\xi^{u},\xi^{r}\sim O(1)$ and $\xi^{z},\xi^{\bar{z}}\sim O(1/r)$.
One finds that preserving the asymptotically flat metric with the
falloffs in Eq.~\eqref{eq:asympflat} requires that $\xi$ be of the
form
\begin{equation}
\xi=f\partial_{u}-\frac{1}{r}\left(D^{z}f\partial_{z}+D^{\bar{z}}f\partial_{\bar{z}}\right)+D^{z}D_{z}f\partial_{r}+\cdots,
\end{equation}
where $D_{z}$ is the covariant derivative on the unit round two-sphere
and $D^{z}=\gamma^{z\bar{z}}D_{\bar{z}}$. The function $f(z,\bar{z})$
is a completely arbitrary function on the celestial sphere. One can
show that, under a supertranslation, there are an infinite number
of charges that are conserved, which are given by the integral of
the Bondi mass aspect with respect to $f$:
\begin{equation}
Q_{f}^{\pm}=\frac{1}{4\pi G}\int_{{\cal I}_{\mp}^{\pm}}{\rm d}^{2}x\,\gamma_{z\bar{z}}fm_{B},
\end{equation}
where ${\cal I}_{-}^{+}$ (respectively, ${\cal I}_{+}^{-}$) is the
two-sphere on the past (future) boundary component of ${\cal I}^{+}$
(${\cal I}^{-}$). In effect, these charges represent an angle-dependent
``mass'' along every single direction on the celestial sphere, since
we can take $f(z,\bar{z})$ to represent a delta function centered
around any given angular direction. Taking the antipodal matching
conditions in Ref.~\citep{Strominger:2013jfa}\textemdash which is
smooth across spatial infinity $i^{0}$ by the seminal results of
Christodoulou and Klainerman on the nonlinear stability of Minkowski
spacetime~\citep{CK}\textemdash we have that $m_{B}(z,\bar{z})$
is equal on ${\cal I}_{\mp}^{\pm}$, breaking the BMS groups on ${\cal I}^{\pm}$
down to their diagonal subgroup where $f(z,\bar{z})$ is identified
on ${\cal I}_{\mp}^{\pm}$. We therefore have $Q_{f}^{+}=Q_{f}^{-}$,
which using the Einstein equations translates into a matching of the
flux at each individual angular direction on ${\cal I}^{+}$ with
its antipodal point on ${\cal I}^{-}$:
\begin{equation}
\begin{aligned}\int_{{\cal I}^{+}}{\rm d}u\,\gamma_{z\bar{z}}\left[T_{uu}-\frac{1}{4}\left(D_{z}^{2}N^{zz}+D_{\bar{z}}^{2}N^{\bar{z}\bar{z}}\right)\right] & =\int_{{\cal I}^{-}}{\rm d}v\,\gamma_{z\bar{z}}\left[T_{vv}+\frac{1}{4}\left(D_{z}^{2}N^{zz}+D_{\bar{z}}^{2}N^{\bar{z}\bar{z}}\right)\right],\\
T_{uu} & =\frac{1}{4}N_{zz}N^{zz}+4\pi G\lim_{r\rightarrow\infty}(r^{2}T_{uu}^{{\rm matter}}),\\
T_{vv} & =\frac{1}{4}N_{zz}N^{zz}+4\pi G\lim_{r\rightarrow\infty}(r^{2}T_{vv}^{{\rm matter}}),
\end{aligned}
\label{eq:anglewise}
\end{equation}
provided $m_{B}\rightarrow0$ on ${\cal I}_{+}^{+}$ and ${\cal I}_{-}^{-}$.
Analogously, there are also an infinite set of conserved \emph{superrotations},
\begin{equation}
Q_{Y}^{\pm}=\frac{1}{8\pi G}\int_{{\cal I}_{\mp}^{\pm}}{\rm d}^{2}z\,\gamma_{z\bar{z}}(Y^{z}N_{z}+Y^{\bar{z}}N_{\bar{z}}),
\end{equation}
for $Y^{z}$ an arbitrary vector field defined on the celestial sphere.
Analogous infinite families of conserved charges have also been found
in gauge theory~\citep{Strominger:2013lka,He:2014cra}. A deep result
found by Strominger~\citep{Strominger:2013jfa,He:2014laa,Strominger:2014pwa}
is that the anglewise energy conservation in Eq.~\eqref{eq:anglewise}
is precisely equivalent to Weinberg's soft theorem for graviton scattering~\citep{Weinberg:1964ew,Weinberg:1965nx},
which we discuss in Chapter~\ref{chap:amps}.

A related phenomenon is the \emph{memory effect}~\citep{Zeldovich:1974gvh,Braginsky:1987kwo,Christodoulou:1991cr,Donnay:2018ckb,Pasterski:2015tva,He:2023qha},
a physical manifestation of a supertranslation in the form of a permanent
displacement of spacetime due to a passing gravitational wave. Consider
two detectors following timelike worldlines through an asymptotically
flat spacetime. Suppose these detectors are far away, i.e., near ${\cal I}^{+}$
in our chosen coordinates, and have worldlines that are close to each
other, which we parameterize as part of a family $x^{\mu}(\tau,\lambda)$.
Defining a relative separation vector $s^{\mu}=\delta\lambda\,\partial_{\lambda}x^{\mu}$,
let us consider the angular parts $(s^{z},s^{\bar{z}})$. The equation
of geodesic deviation in Eq.~\eqref{eq:deviation} gives
\begin{equation}
r^{2}\gamma_{z\bar{z}}\partial_{u}^{2}s^{\bar{z}}=-R_{uzuz}s^{z}=\frac{r}{2}s^{z}\partial_{u}^{2}C_{zz},
\end{equation}
so after a gravitational wave passes, we have the net displacement
proportional to the integral of the Bondi news along $u$:
\begin{equation}
\Delta s^{\bar{z}}=\frac{\gamma^{z\bar{z}}}{2r}\Delta C_{zz}s^{z}.
\end{equation}
It has been conjectured that the memory effect and BMS symmetries
may play a role in the black hole information problem~\citep{Hawking:2016msc}. 

\subsection{Irreducible mass}

When we introduced the Kerr metric, we mentioned the ergoregion: the
region of spacetime outside the horizon but within which the asymptotically
timelike Killing vector becomes spacelike. A massive object in this
region, with four-momentum $p^{\mu}=\mu\,{\rm d}x^{\mu}/{\rm d}\tau$,
can have negative energy as measured at infinity, $E=-k_{\mu}p^{\mu}<0$.
This observation affords the possibility of extracting energy from
a Kerr black hole through the \emph{Penrose process}~\citep{Penrose:1971uk}.
The basic idea is as follows. Suppose we have a rocket with initial
four-momentum $p_{{\rm i}}^{\mu}$. The rocket flies close to a Kerr
black hole and dumps some garbage into the event horizon with four-momentum
$p_{{\rm g}}^{\mu}$. The rocket does not fire its engines, but simply
coasts away with four-momentum $p_{{\rm f}}^{\mu}=p_{{\rm i}}^{\mu}-p_{{\rm g}}^{\mu}$,
by energy conservation. Now, suppose the rocket dumps the garbage
within the ergoregion, so that $E_{{\rm g}}=-p_{{\rm g}}^{\mu}k_{\mu}<0$.
The rocket is flying in from far away, so initially $E_{{\rm i}}=-p_{{\rm i}}^{\mu}k_{\mu}>0$.
We thus have a final rocket energy greater than its initial one:
\begin{equation}
E_{{\rm f}}=-p_{{\rm f}}^{\mu}k_{\mu}=E_{{\rm i}}-E_{{\rm g}}>E_{{\rm i}}.
\end{equation}
This energy has not come from nothing, however: the black hole has
lost mass. Recall from Eq.~\eqref{eq:KillingKerr} that the horizon
is generated by a null Killing vector $K=k+\Omega m$, so $p_{{\rm g}}^{\mu}K_{\mu}<0$,
since the garbage's trajectory is timelike and future-directed. But
the Killing vector $m=\partial_{\phi}$ defines a conserved quantity
as well, namely, the angular momentum, $L_{{\rm g}}=p_{{\rm g}}^{\mu}m_{\mu}$.
So
\begin{equation}
L_{{\rm g}}<\frac{E_{{\rm g}}}{\Omega}<0,
\end{equation}
which means the garbage must be counter-rotating when it falls into
the black hole. The net changes in the parameters of the black hole
are then ${\rm d}M=E_{{\rm g}}<0$ and ${\rm d}J=L_{{\rm g}}<0$,
and we have
\begin{equation}
{\rm d}J<\frac{{\rm d}M}{\Omega}.
\end{equation}
Thus, from the first law in Eq.~\eqref{eq:firstlaw}, we have ${\rm d}A>0$,
as required. The process generates positive entropy according to Eq.~\eqref{eq:SBH},
with the idealized thermodynamic limit of a reversible process being
${\rm d}A=0$. The Penrose process is not a merely theoretical construct:
in a black hole with an accretion disk, which often generates a powerful
magnetic field threading through the ergosphere, frame-dragging twists
the magnetic field lines, resulting in a Poynting flux and the generation
of powerful jets. That is, a magnetic-mediated version of the Penrose
process\textemdash called the \emph{Blandford\textendash Znajek process}~\citep{BZmech,Kinoshita:2017mio}\textemdash is
thought to be responsible for the formation of astrophysical jets
that power quasars, active supermassive black holes found in the early
universe! A closely related phenomenon is\emph{ superradiance}~\citep{Press:1972zz,Starobinskii:1973vzb,Zeldovich:1971ffh,Brito:2015oca},
wherein a bosonic field is coherently amplified in the ergoregion.

The important lesson of the Penrose process is that, no matter how
we extract angular momentum or energy from a black hole, its entropy
must always go up. Eventually, there's nothing we can extract, and
we are left with a Schwarzschild black hole. There is thus an \emph{irreducible
mass}~\citep{Christodoulou:1970wf,Christodoulou:1971pcn} that we
cannot extract, given by the mass of a Schwarzschild black hole with
the same area as whatever black hole we are considering:
\begin{equation}
M_{{\rm irr}}=\sqrt{\frac{A}{16\pi G^{2}}},
\end{equation}
or in $D$ dimensions,
\begin{equation}
M_{{\rm irr}}=\frac{(D-2)\Omega_{D-2}^{\frac{1}{D-2}}}{16\pi G}A^{\frac{D-3}{D-2}}.\label{eq:MirrD}
\end{equation}

\subsection{Quasilocal energy}

What about the mass contained within a finite region? Given a codimension-two
surface $\sigma$ with induced metric $\gamma$, we wish to define
a \emph{quasilocal energy}~\citep{Brown:1992br}: a mass quantity
entirely in terms of (extrinsic or intrinsic) curvature quantities
evaluable on $\sigma$. Of course, in spherically-symmetric spacetimes,
it is straightforward to define a generalization of the Komar mass,
as proposed by Misner and Sharp~\citep{Misner:1964je,Hernandez:1966zia,CahillMcVittie},
given in $D=4$ by
\begin{equation}
M_{{\rm MS}}[\sigma]=\frac{1}{2G}rR_{\;\;\theta\phi\theta}^{\phi}=\frac{1}{8G}r^{3}R_{\mu\nu\rho\sigma}\epsilon^{\mu\nu}\epsilon^{\rho\sigma}=\frac{r}{2G}(1-g^{rr}),
\end{equation}
and generalized to $D$ dimensions in Ref.~\citep{Bousso:2018fou},
\begin{equation}
M_{{\rm MS}}[\sigma]=\frac{\Omega_{D-2}r^{D-1}}{32\pi(D-3)!G}R_{\mu\nu\rho\sigma}\epsilon^{\mu\nu\alpha_{1}\cdots\alpha_{D-4}}\epsilon_{\;\;\;\;\alpha_{1}\cdots\alpha_{D-4}}^{\rho\sigma}.
\end{equation}

We can do better by defining a quantity that does not rely on spherical
symmetry in the form of the \emph{Hawking mass}~\citep{Hawking:1968qt,Hayward:1993ph},
as generalized to $D$ dimensions~\citep{Bousso:2018fou},
\begin{equation}
M_{{\rm H}}[\sigma]=\frac{1}{8\pi(D-3)G}\left(\frac{{\rm Area}[\sigma]}{\Omega_{D-2}}\right)^{\frac{1}{D-2}}\int_{\sigma}{\rm d}^{D-2}x\,\sqrt{\det\gamma}\,\left(\frac{1}{2}{\cal R}+\frac{D-3}{D-2}\theta_{k}\theta_{\ell}\right),
\end{equation}
for ${\cal R}$ the intrinsic Ricci curvature scalar and $\theta_{k}$
and $\theta_{\ell}$ the null expansions defined in Sec.~\ref{sec:nullgeo}.
Unfortunately, despite its elegance, the Hawking mass suffers from
various pathologies: it is not in general positive, monotonic under
deformations, or rigid (in the sense that $M_{{\rm H}}=0$ does not
imply a flat interior).

Another notion of quasilocal energy is that of Bartnik and Bray~\citep{Bartnik:1989zz,Bray:1999eow},
which asks for the largest irreducible mass one can put inside $\sigma$
while holding the geometry exterior to $\sigma$ fixed. A closely
related notion~\citep{Wang:2020vxc} is the outer entropy in holography~\citep{Engelhardt:2017aux,Bousso:2018fou},
which we discussed in Sec.~\ref{sec:holography}. This mass satisfies
desirable properties like positivity and monotonicity, but is very
difficult to evaluate for general spacetimes.\footnote{A notable proposal for another quasilocal mass that obeys all of the required properties was found by Wang and Yau~\cite{Wang:2008jy,Wang:2015rua}.}
In terms of the outer entropy, we can define this quasilocal mass
in precise analogy with the irreducible mass in Eq.~\eqref{eq:MirrD}:
\begin{equation}
M_{{\rm outer}}=\frac{(D-2)\Omega_{D-2}^{\frac{1}{D-2}}}{16\pi G}(4GS_{{\rm outer}}[\sigma])^{\frac{D-3}{D-2}}.
\end{equation}

\subsection{Penrose conjecture}

Another related concept is the \emph{Penrose conjecture} (or Penrose
inequality)~\citep{Penrose:1973um}, placing a lower bound on the
mass contained in a spacetime. Given a four-dimensional spacetime
with some asymptotically flat Cauchy surface with ADM mass $M$ and
an apparent horizon $\sigma$, which we recall is simply the outermost
marginally trapped surface, Penrose conjectured that
\begin{equation}
M\geq\sqrt{\frac{{\rm Area}[\sigma]}{16\pi G^{2}}}.\label{eq:PC}
\end{equation}
One can view the Penrose conjecture as a test of cosmic censorship:
In the absence of naked singularities, the apparent horizon $\sigma$
lies inside an event horizon, which by no-hair arguments one expects
to asymptote eventually to a Kerr\textendash Newman geometry. By Hawking's
area theorem, the event horizon area (which upper-bounds the apparent
horizon) can't decrease, while the ADM mass is conserved. Of course,
Eq.~\eqref{eq:PC} is saturated in the Schwarzschild case and satisfied
by all other stationary black holes, for which the right-hand side
represents the irreducible mass. Evidence for the general Penrose
conjecture has been given in a holographic context~\citep{Engelhardt:2019btp}.
Assuming the DEC, a recent AI-based proof of the Penrose inequality
has been claimed~\citep{PenroseIneq1}, with a human-written argument
following shortly thereafter~\citep{PenroseIneq2}.

However, a special case, the \emph{Riemannian Penrose inequality},
has been proven by Bray~\citep{Bray:1999eow} (see also the work
of Huisken and Ilmanen~\citep{Huisken} and Ref.~\citep{Bray:2003ns}
for a review). This case is called ``Riemannian'' because it applies
to a purely spatial manifold. Consider a complete Riemannian $3$-manifold
${\cal M}$ with metric $g$ and nonnegative scalar curvature. Suppose
that ${\cal M}$ is asymptotically flat; specifically, we will demand
that ${\cal M}$ is asymptotically harmonically flat at infinity,
which means that its metric is asymptotically diffeomorphic to a conformal
transformation of the flat metric, $g_{ij}\rightarrow u(x)^{4}\delta_{ij}$,
where $u(x)=a+b/|x|+O(1/|x|^{2})$. For such metrics, the ADM mass
is simply $M_{{\rm ADM}}=2ab/G$. Then the Riemannian Penrose inequality
is precisely the statement in Eq.~\eqref{eq:PC}, for $\sigma$ the
outermost minimal surface within ${\cal M}$. Additionally, the Riemannian
Penrose inequality is saturated if and only if ${\cal M}$ is isometric
to a time-slice of the Schwarzschild spacetime outside of $\sigma$.
To upgrade the Riemannian Penrose inequality to a version of the Penrose
conjecture for a four-dimensional pseudo-Riemannian spacetime ${\cal M}_{4}$,
where ${\cal M}$ is some Cauchy surface within the spacetime, we
would require ${\cal M}_{4}$ to be time-symmetric about ${\cal M}$.

\section{Entropic Gravity}

The emergence of gravity in holography, and indeed the Bekenstein\textendash Hawking
entropy itself as a thermodynamic quantity arising from pure spacetime\textemdash might
suggest that GR could be some emergent description, i.e., an entropic
force, from some underlying system. Proposals vary~\citep{Jacobson:1995ab,Jacobson2,Verlinde,Padmanabhan:2009vy,Tian,Cai:2005ra,Faulkner:2013ica,Lashkari:2013koa,Swingle,Bao:2015uaa},
and indeed the question of what one could consistently mean by an
entropic notion of gravity is a challenging one~\citep{Carroll:2016lku}.
In an AdS/CFT context, where we expect the nature of quantum gravity
to be reasonably well understood, one can show that the Einstein equation
is precisely dual to the dynamics of entanglement entropy in the boundary
conformal field theory~\citep{Faulkner:2013ica,Lashkari:2013koa,Swingle}.

An elegant early formulation of entropic gravity was famously proposed
by Jacobson in Ref.~\citep{Jacobson:1995ab}. Choose a small infinitesimal
two-dimensional surface element $\sigma$ in spacetime, and in the
Minkowski limit of a small neighborhood around $\sigma$, draw a Killing
field $K^{\mu}$ that generates boosts orthogonal to $\sigma$ and
vanishing on $\sigma$. We can think of $K^{\mu}$ as defining a Rindler
observer with proper acceleration $\kappa$, as discussed in Sec.~\ref{sec:Rindler}:
a uniformly accelerating observer for whom, in the flat-spacetime
limit of their local frame, $K^{\mu}$ generates their Rindler horizon
${\cal H}$. The flow of energy across the horizon, expressed as a
loss of energy in the past of $\sigma$, is
\begin{equation}
\delta Q=-\int_{{\cal H}}T_{\mu\nu}K^{\mu}{\rm d}\Sigma^{\nu},
\end{equation}
where ${\rm d}\Sigma^{\mu}$ is the area element. Here, we should
think of the integral over a beam of light rays on part of the past
horizon of $\sigma$. If ${\cal H}$ has tangent vector $k^{\mu}$,
with some future-directed affine parameter $\lambda$ vanishing on
$\sigma$, then $K^{\mu}=\kappa\lambda k^{\mu}$ and ${\rm d}\Sigma^{\mu}=k^{\mu}{\rm d}\lambda\,{\rm d}{\cal A}$,
for ${\rm d}{\cal A}$ the area element of ${\cal H}$, so
\begin{equation}
\delta Q=-\kappa\int_{{\cal H}}\lambda\,T_{\mu\nu}k^{\mu}k^{\nu}{\rm d}\lambda\,{\rm d}{\cal A}.
\end{equation}
On this same part of the horizon, by the definition of the null expansion
in Sec.~\ref{sec:nullgeo}, the variation in the area is
\begin{equation}
\delta A=\int_{{\cal H}}\theta_{k}\,{\rm d}\lambda\,{\rm d}A=-\int_{{\cal H}}\lambda\,R_{\mu\nu}k^{\mu}k^{\nu}{\rm d}\lambda\,{\rm d}{\cal A},
\end{equation}
where in the second equality we used the Raychaudhuri equation in
Eq.~\eqref{eq:constrainteqs}, and where we drop the $\theta_{k}^{2}$
and shear terms by choosing the Rindler horizon to be locally stationary
at $\sigma$.

So far, so geometrical. But suppose we now equate $\delta S=\delta A/4G$,
interpreting the area change as a change in some (unspecified) entropy.
Further, we use the Clausius relation to equate $\delta S=\delta Q/T$,
where the temperature in question is just the Unruh temperature of
our Rindler observer, $T=\kappa/2\pi$, discussed in Sec.~\ref{sec:Hawkingtemp}.
Putting this all together, we have
\begin{equation}
\int_{{\cal H}}\lambda\,R_{\mu\nu}k^{\mu}k^{\nu}{\rm d}\lambda\,{\rm d}{\cal A}=8\pi G\int_{{\cal H}}\lambda\,T_{\mu\nu}k^{\mu}k^{\nu}{\rm d}\lambda\,{\rm d}{\cal A}.
\end{equation}
Since this is being imposed at every point in spacetime, we have
\begin{equation}
R_{\mu\nu}k^{\mu}k^{\nu}=8\pi G\,T_{\mu\nu}k^{\mu}k^{\nu}\label{eq:Einnull}
\end{equation}
locally. Requiring conservation of energy-momentum, $\nabla_{\mu}T^{\mu\nu}=0$,
and demanding Eq.~\eqref{eq:Einnull} for all null vectors $k^{\mu}$,
we are uniquely left with the Einstein equations in Eq.~\eqref{eq:Einstein}.

\part{Graviton Scattering Amplitudes}\label{chap:amps}

\section{Perturbative General Relativity}

Let us now treat general relativity as a perturbative theory. This
can be done classically or even quantum mechanically. Despite what
is often said in popular-science treatments, gravity and quantum mechanics
can indeed actually play nicely together, as long as one does not
view general relativity as a fully ultraviolet-complete theory, but
rather\textemdash in the modern Wilsonian understanding\textemdash as
an \emph{effective field theory}, which breaks down at some cutoff,
in this case, at the Planck scale; see Donoghue~\citep{Donoghue:1995cz}
for a review. Below the Planck scale, perturbative quantum gravity
can be trusted, and one can treat the Einstein\textendash Hilbert
action like any other perturbative quantum field theory. Let's develop
the tools to do just that.

Recall the Einstein\textendash Hilbert Lagrangian,
\begin{equation}
{\cal L}=\frac{1}{2\kappa^{2}}\sqrt{-\det g}R.\label{eq:LEH}
\end{equation}
where for convenience we have defined the Planck length $\kappa=\sqrt{8\pi G}=1/m_{{\rm Pl}}$,
and we have brought the spacetime density factor $\sqrt{-\det g}$
inside ${\cal L}$. We can expand the metric $g_{\mu\nu}$ around
some background spacetime metric $\bar{g}_{\mu\nu}$ as\footnote{In classical general relativity, one sometimes instead uses the unnormalized convention $g_{\mu\nu}=\bar g_{\mu\nu} + h_{\mu\nu}$, but the reason for the normalization above will become clear shortly.}
\begin{equation}
g_{\mu\nu}=\bar{g}_{\mu\nu}+2\kappa h_{\mu\nu}.
\end{equation}
Here, the perturbation $h_{\mu\nu}$ is called the \emph{graviton},
but you can also think of it classically as a gravitational wave.
It plays the analogous role to the photon, i.e., the electromagnetic
four-potential, in Maxwell theory. We will be interested in the dynamics
of these gravitons. Unlike the photon, gravitons self-interact, meaning
they are ``charged'' under gravity, since they carry nonzero energy-momentum. 

We can define an inverse metric
\begin{equation}
g^{\mu\nu}=\bar{g}^{\mu\nu}-2\kappa h^{\mu\nu}+\cdots,
\end{equation}
where $+\cdots$ indicates higher-order terms in the $h_{\mu\nu}$
expansion. We raise and lower indices on $h_{\mu\nu}$ using the background
metric $\bar{g}_{\mu\nu}$, which plays the role of the identity. 

\subsection{Tadpole term}

Expanding Eq.~\eqref{eq:LEH} order by order in $h_{\mu\nu}$,
\begin{equation}
{\cal L}=\sqrt{-\det\bar{g}}\left({\cal L}_{0}+{\cal L}_{1}+{\cal L}_{2}+{\cal L}_{3}+\cdots\right),
\end{equation}
we first have the trivial background action,
\begin{equation}
{\cal L}_{0}=\frac{1}{2\kappa^{2}}\bar{R},
\end{equation}
followed by
\begin{equation}
{\cal L}_{1}=-\frac{1}{\kappa}\left[\left(\bar{R}_{\mu\nu}-\frac{1}{2}\bar{R}\bar{g}_{\mu\nu}\right)h^{\mu\nu}-\bar{\nabla}^{\mu}\bar{\nabla}^{\nu}h_{\mu\nu}+\bar{\Box}h_{\mu}^{\;\;\mu}\right].
\end{equation}
The final two terms are total derivatives, which upon partial integration
become pure boundary terms and therefore do not affect the dynamics.
The first term, meanwhile, vanishes if the background metric $\bar{g}_{\mu\nu}$
satisfies the background Einstein equation, $\bar{R}_{\mu\nu}-\frac{1}{2}\bar{R}\bar{g}_{\mu\nu}=0$.
The same would apply if we were working in a theory containing both
gravity and other fields, with the right-hand side replaced by $\kappa^{2}\bar{T}_{\mu\nu}$,
for $\bar{T}_{\mu\nu}$ the background energy-momentum tensor. This
is a general feature of field theory: the first-order variation in
a field\textemdash the so-called \emph{tadpole term}\textemdash vanishes
on the classical equations of motion, which ensure we are expanding
around a sensible background.

\subsection{Quadratic order}

Things start to get interesting at second order in the graviton. Setting
$\bar{R}_{\mu\nu}=0$ throughout and freely integrating by parts,
we have
\begin{equation}
{\cal L}_{2}=-\frac{1}{2}\bar{\nabla}_{\rho}h_{\mu\nu}\bar{\nabla}^{\rho}h^{\mu\nu}+\bar{\nabla}_{\mu}h_{\nu\rho}\bar{\nabla}^{\nu}h^{\mu\rho}-\bar{\nabla}_{\mu}h^{\mu\nu}\bar{\nabla}_{\nu}h_{\rho}^{\;\;\rho}+\frac{1}{2}\bar{\nabla}_{\rho}h_{\mu}^{\;\;\mu}\bar{\nabla}^{\rho}h_{\nu}^{\;\;\nu}.\label{eq:FP}
\end{equation}
This is known as the \emph{Fierz\textendash Pauli action}~\citep{Fierz:1939ix},
and it describes the canonical kinetic term for a massless spin-two
field. We see that there is a gauge symmetry,
\begin{equation}
h_{\mu\nu}\rightarrow h_{\mu\nu}+\bar{\nabla}_{\mu}\xi_{\nu}+\bar{\nabla}_{\nu}\xi_{\mu},\label{eq:gauge}
\end{equation}
under which ${\cal L}_{2}$ is invariant, using repeated integration
by parts and dropping total derivatives.

Let us now specialize to flat space, where $\bar{g}_{\mu\nu}\rightarrow\eta_{\mu\nu}$
and $\bar{\nabla}_{\mu}\rightarrow\partial_{\mu}$. We would like
to compute the graviton propagator, but first we must choose a gauge,
just as in Maxwell theory. A commonly chosen one is de Donder gauge
(also known as harmonic gauge or Lorenz gauge), where
\begin{equation}
\partial^{\mu}h_{\mu\nu}-\frac{1}{2}\partial_{\nu}h_{\mu}^{\;\;\mu}=0.\label{eq:DD}
\end{equation}
Implementing the gauge transformation in Eq.~\eqref{eq:gauge}, choosing
$\Box\xi_{\mu}=-\partial^{\nu}h_{\mu\nu}+\frac{1}{2}\partial_{\mu}h_{\nu}^{\;\;\nu}$,
ensures the gauge condition in Eq.~\eqref{eq:DD}, leaving the residual
gauge freedom in Eq.~\eqref{eq:gauge} for any $\xi$ for which $\Box\xi_{\mu}=0$
. In terms of coordinates, this gauge choice corresponds to $\Box x^{\mu}=0$,
hence the name ``harmonic gauge''; you can check this by treating
each of the $x^{\mu}$ as a scalar field and explicitly computing
its d'Alembertian.

In this gauge, the leading-order equations of motion
\begin{equation}
\frac{\delta{\cal L}_{2}}{\delta h^{\mu\nu}}=0
\end{equation}
take the nice form
\begin{equation}
\Box\left(h_{\mu\nu}-\frac{1}{2}g_{\mu\nu}h_{\rho}^{\;\;\rho}\right)=0.
\end{equation}
In $D=4$, there are two propagating transverse, traceless degrees
of freedom, for which $\partial_{\mu}h^{\mu\nu}=h_{\nu}^{\;\;\nu}=0$:
\begin{equation}
h_{\mu\nu}=\left(\begin{array}{cccc}
0 & 0 & 0 & 0\\
0 & h_{+} & h_{\times} & 0\\
0 & h_{\times} & -h_{+} & 0\\
0 & 0 & 0 & 0
\end{array}\right)e^{ipx},
\end{equation}
where $p_{\mu}=(\omega,0,0,\omega)$, $p^{2}=0$. 

We write
\begin{equation}
{\cal L}_{2}=\frac{1}{2}h_{\mu\nu}{\cal O}^{\mu\nu,\rho\sigma}h_{\rho\sigma},
\end{equation}
where, as always up to total derivatives, we have
\begin{equation}
\begin{aligned}{\cal O}^{\mu\nu,\rho\sigma} & =\frac{1}{2}\left(\eta^{\mu\rho}\eta^{\nu\sigma}+\eta^{\nu\rho}\eta^{\mu\sigma}-2\eta^{\mu\nu}\eta^{\rho\sigma}\right)\Box\\
 & \qquad-\frac{1}{2}\left(\eta^{\nu\sigma}\partial^{\mu}\partial^{\rho}+\eta^{\nu\rho}\partial^{\mu}\partial^{\sigma}+\eta^{\mu\sigma}\partial^{\nu}\partial^{\rho}+\eta^{\mu\rho}\partial^{\nu}\partial^{\sigma}\right)\\
 & \qquad+\eta^{\rho\sigma}\partial^{\mu}\partial^{\nu}+\eta^{\mu\nu}\partial^{\rho}\partial^{\sigma},
\end{aligned}
\end{equation}
accounting for all possible symmetrizations. We want to derive the
graviton propagator. Doing this works just the same as in ordinary
quantum field theory: Send the quadratic operator ${\cal O}$ to Fourier
space via $\partial\rightarrow ip$, and compute the inverse. Here,
because we have Lorentz indices, this is a matrix inverse, but it
works just the same as if these were any other quantum numbers (e.g.,
flavor). But just as in gauge theory, ${\cal O}$ is not invertible
on its own. We must add a \emph{Faddeev\textendash Popov gauge-fixing
term},\footnote{See any quantum field theory textbook for further discussion on Faddeev--Popov ghosts and how adding such terms cures the overcounting of gauge-redundant field configurations in the path integral.}
\begin{equation}
{\cal L}_{{\rm FP}}=-\sqrt{-\det g}J_{\mu}J^{\mu},\label{eq:LFP}
\end{equation}
where $J_{\mu}=\partial^{\nu}h_{\mu\nu}-\frac{1}{2}\partial_{\mu}h_{\nu}^{\;\;\nu}$.
Of course, on harmonic gauge, where $J_{\mu}=0$, adding this term
does not change the action.

We now have ${\cal O}\rightarrow\hat{{\cal O}}$ under adding this
term, where we find the dramatic simplification,
\begin{equation}
{\cal \hat{O}}^{\mu\nu,\rho\sigma}=\frac{1}{2}\left(\eta^{\mu\rho}\eta^{\nu\sigma}+\eta^{\nu\rho}\eta^{\mu\sigma}-\eta^{\mu\nu}\eta^{\rho\sigma}\right)\Box.
\end{equation}
Going to Fourier space and inverting,
\begin{equation}
\hat{{\cal O}}^{\mu\nu,\rho\sigma}\Pi_{\rho\sigma,\alpha\beta}=\frac{i}{2}\left(\delta_{\alpha}^{\mu}\delta_{\beta}^{\nu}+\delta_{\alpha}^{\nu}\delta_{\beta}^{\mu}\right),
\end{equation}
we find the graviton propagator:
\begin{equation}
\Pi_{\mu\nu,\alpha\beta}(p)=-\frac{i}{p^{2}}\left[\frac{1}{2}\left(\eta_{\mu\alpha}\eta_{\nu\beta}+\eta_{\mu\beta}\eta_{\nu\alpha}\right)-\frac{1}{D-2}\eta_{\mu\nu}\eta_{\alpha\beta}\right].\label{eq:prop}
\end{equation}
See the massless sections of Ref.~\citep{Hinterbichler:2011tt} for
an excellent review.

\subsection{Cubic order and higher}

Let's do just one more order, to arrive at the first graviton self-interaction.
Just straightforwardly expanding the Einstein\textendash Hilbert action,
one finds 30 terms at $O(h_{\mu\nu}^{3})$. Using integration by parts,
we can simplify this to
\begin{equation}
\begin{aligned}{\cal L}_{3}= & \,\kappa\,\biggl[-\frac{1}{4}h^{2}\Box h-h^{\mu\nu}\partial_{\mu}h_{\rho\sigma}\partial_{\nu}h^{\rho\sigma}+h\,h^{\mu\nu}\partial_{\mu}\partial_{\nu}h-2h^{\mu\rho}h_{\;\;\rho}^{\nu}\partial_{\mu}\partial_{\nu}h\\
 & \qquad+h_{\mu\nu}h^{\mu\nu}\Box h+h\partial_{\mu}h_{\nu\rho}\partial^{\nu}h^{\mu\rho}-\frac{1}{2}h\partial_{\rho}h_{\mu\nu}\partial^{\rho}h^{\mu\nu}-2h^{\mu\nu}\partial_{\rho}h_{\mu}^{\;\;\rho}\partial_{\sigma}h_{\nu}^{\;\;\sigma}\\
 & \qquad+2h^{\mu\nu}h^{\rho\sigma}\partial_{\nu}\partial_{\sigma}h_{\mu\rho}-2h^{\mu\nu}h^{\rho\sigma}\partial_{\rho}\partial_{\sigma}h_{\mu\nu}-h_{\mu\rho}h_{\nu}^{\;\;\rho}\Box h^{\mu\nu}\biggr],
\end{aligned}
\end{equation}
defining $h=h_{\mu}^{\;\;\mu}$. This can laboriously albeit mechanically
be expressed as an off-shell three-point vertex $iV_{3}^{\mu\nu,\rho\sigma,\alpha\beta}(p_{1},p_{2},p_{3})$
using the usual Feynman rules. After repeatedly using transverse,
traceless, and massless conditions for on-shell gravitons, along with
total momentum conservation $p_{1}+p_{2}+p_{3}=0$ (i.e., integration
by parts), we find the following three-point amplitude,
\begin{equation}
{\cal M}_{3}=V_{3}^{\mu\nu,\rho\sigma,\alpha\beta}(p_{1},p_{2},p_{3})\epsilon_{1\mu\nu}\epsilon_{2\rho\sigma}\epsilon_{3\alpha\beta}=\kappa\left(\epsilon_{1}^{\mu\nu}\epsilon_{2\mu\nu}\epsilon_{3}^{\rho\sigma}p_{1\rho}p_{1\sigma}-2p_{1}^{\mu}\epsilon_{2\mu\nu}\epsilon_{1}^{\nu\rho}\epsilon_{3\rho\sigma}p_{1}^{\sigma}+{\rm permutations}\right).\label{eq:M3}
\end{equation}
Here, $\epsilon_{i}^{\mu\nu}$ are the polarization tensors, which
satisfy $\eta_{\mu\nu}\epsilon_{i}^{\mu\nu}=\eta_{\mu\nu}p_{i}^{\mu}\epsilon_{i}^{\nu\rho}=0$.
Of course, for real momenta, ${\cal M}_{3}$ vanishes on-shell since
it is not possible to construct three real non-collinear null vectors
that sum to zero.

In our present field basis, there is an additional contact vertex
at each order in graviton multiplicity, $V_{n}^{\mu_{1}\nu_{1},\ldots,\mu_{n}\nu_{n}}(p_{1},\ldots,p_{n})$.
One can read all of these off by expanding the Einstein\textendash Hilbert
action, but the number of Lorentz invariant terms in each vertex grows
very quickly with $n$. We will revisit the choice of field basis,
and the problem of finding a more advantageous one, in Sec.~\ref{sec:fieldbases}.

\section{Graviton Scattering}

\subsection{Four-point amplitude from Feynman rules}

Putting everything together, we're ready to compute the four-point
graviton-graviton scattering amplitude:
\begin{equation}
\!\!\begin{aligned}{\cal M}_{4} & =\frac{1}{i}\epsilon_{1\mu\nu}\epsilon_{2\rho\sigma}\epsilon_{3\alpha\beta}\epsilon_{4\gamma\delta}iV_{3}^{\mu\nu,\rho\sigma,\tau\eta}(p_{1},p_{2},-p_{1}-p_{2})\Pi_{\tau\eta,\chi\psi}(p_{1}+p_{2})iV_{3}^{\alpha\beta,\gamma\delta,\chi\psi}(p_{3},p_{4},-p_{3}-p_{4})\\
 & \qquad+\frac{1}{i}\epsilon_{1\mu\nu}\epsilon_{3\rho\sigma}\epsilon_{2\alpha\beta}\epsilon_{4\gamma\delta}iV_{3}^{\mu\nu,\rho\sigma,\tau\eta}(p_{1},p_{3},-p_{1}-p_{3})\Pi_{\tau\eta,\chi\psi}(p_{1}+p_{3})iV_{3}^{\alpha\beta,\gamma\delta,\chi\psi}(p_{2},p_{4},-p_{2}-p_{4})\\
 & \qquad+\frac{1}{i}\epsilon_{1\mu\nu}\epsilon_{4\rho\sigma}\epsilon_{2\alpha\beta}\epsilon_{3\gamma\delta}iV_{3}^{\mu\nu,\rho\sigma,\tau\eta}(p_{1},p_{4},-p_{1}-p_{4})\Pi_{\tau\eta,\chi\psi}(p_{1}+p_{4})iV_{3}^{\alpha\beta,\gamma\delta,\chi\psi}(p_{2},p_{3},-p_{2}-p_{3})\\
 & \qquad+V_{4}^{\mu\nu,\rho\sigma,\alpha\beta,\gamma\delta}(p_{1},p_{2},p_{3},p_{4})\epsilon_{1\mu\nu}\epsilon_{2\rho\sigma}\epsilon_{3\alpha\beta}\epsilon_{4\gamma\delta},
\end{aligned}
\!\!
\end{equation}
where $p_{1}+p_{2}+p_{3}+p_{4}=0$. Defining the \emph{Mandelstam
variables},
\begin{equation}
\begin{aligned}s & =-(p_{1}+p_{2})^{2}\\
t & =-(p_{1}+p_{3})^{2}\\
u & =-(p_{1}+p_{4})^{2},
\end{aligned}
\end{equation}
where $s+t+u=0$, one finds that the graviton amplitude can be written
in the following beautiful form:
\begin{equation}
{\cal M}_{4}=\frac{\kappa^{2}{\cal R}^{4}}{stu},\label{eq:M4}
\end{equation}
where ${\cal R}^{4}$ is a kinematic invariant built out of the $\epsilon_{i}$
and $p_{i}$, which turns out to be writeable as a linearized quartic
Riemann tensor~\citep{Huang:2022mdb},
\begin{equation}
\begin{aligned}{\cal R}^{4} & =32(R_{1})^{\mu\nu\rho\sigma}(R_{2})_{\mu\;\;\rho}^{\;\;\alpha\;\;\beta}(R_{3})_{\alpha\;\;\nu}^{\;\;\gamma\;\;\delta}(R_{4})_{\beta\gamma\sigma\delta}-8(R_{1})^{\mu\nu\rho\sigma}(R_{2})_{\mu\nu}^{\;\;\;\;\alpha\beta}(R_{3})_{\rho\alpha}^{\;\;\;\;\gamma\delta}(R_{4})_{\sigma\beta\gamma\delta}\\
 & \qquad+\text{all other permutations of \ensuremath{1234}},
\end{aligned}
\label{eq:M4post}
\end{equation}
where the linearized Riemann tensor is
\begin{equation}
R_{i}^{\mu\nu\rho\sigma}=\frac{1}{2}\left(p_{i}^{\nu}p_{i}^{\sigma}\epsilon_{i}^{\mu\rho}-p_{i}^{\nu}p_{i}^{\rho}\epsilon_{i}^{\mu\sigma}-p_{i}^{\mu}p_{i}^{\sigma}\epsilon_{i}^{\nu\rho}+p_{i}^{\mu}p_{i}^{\rho}\epsilon_{i}^{\nu\sigma}\right).
\end{equation}

If instead we have a theory with massless scalars minimally coupled
to gravity,
\begin{equation}
{\cal L}=\frac{1}{2\kappa^{2}}R-\frac{1}{2}\nabla_{\mu}\phi\nabla^{\mu}\phi,
\end{equation}
then the four-point $\phi$-$\phi$ scattering amplitude, induced
by the exchange of gravitons, is exactly the same as in Eq.~\eqref{eq:M4},
but with ${\cal R}^{4}\rightarrow(s^{4}+t^{4}+u^{4})/2$.

\subsection{Ward identity}

You might be wondering at this point how all of these amplitudes ideas
connect to how we usually think about classical GR, since the language
looks very different. But they are very closely connected! Indeed,
computing tree-level scattering amplitudes constitutes nothing more
nor less than solving the classical equations of motion order by order
in the perturbative expansion. In fact, even loop-level calculations
for gravitational scattering secretly contain classical pieces encoding
higher orders in the post-Minkowskian expansion, and an industry has
developed in recent years that allows for these amplitudes to be mapped
to the effective potential for the interactions of two black holes,
with applications to LIGO~\citep{Cheung:2018wkq,Bern:2019nnu,Bern:2019crd,Bjerrum-Bohr:2018xdl},
vastly generalizing the classic first post-Newtonian result of Einstein,
Infeld, and Hoffmann~\citep{Einstein:1938yz}.

It will be useful to further develop our intuition in identifying
how some aspects of classical gravity are manifested at the level
of the amplitude. First and foremost is general coordinate invariance,
i.e., gauge invariance, which from Eq.~\eqref{eq:gauge} means invariance
of all perturbative observables around flat space under the remapping
$h_{\mu\nu}\rightarrow h_{\mu\nu}+\delta h_{\mu\nu}$ for $\delta h_{\mu\nu}$
of the form $\partial_{\mu}\xi_{\nu}+\partial_{\nu}\xi_{\mu}$ for
any gauge vector $\xi_{\mu}$. Let us consider any gravitational amplitude
${\cal M}$ and write it as $\epsilon_{\mu\nu}{\cal M}^{\mu\nu}$,
where $\epsilon_{\mu\nu}$ is the polarization tensor of one of the
external gravitons. Writing $\delta h_{\mu\nu}$ in Fourier space,
we have $\delta\epsilon_{\mu\nu}=p_{\mu}\xi_{\nu}+p_{\nu}\xi_{\mu}$,
for $p_{\mu}$ the graviton momentum. Thus, the amplitude acquires
a shift $\delta{\cal M}=2p_{\mu}\xi_{\nu}{\cal M}^{\mu\nu}$. By coordinate
invariance, $\delta{\cal M}$ must vanish for all $\xi_{\mu}$, so
we have the \emph{gravitational Ward identity}~\citep{Brout:1966oea},
\begin{equation}
p_{\mu}{\cal M}^{\mu\nu}=0.\label{eq:Ward}
\end{equation}
In other words, the amplitude is invariant under
\begin{equation}
\epsilon_{\mu}\rightarrow\epsilon_{\mu}+p_{\mu},\label{eq:Ward2}
\end{equation}
where we view each graviton polarization as a bivector $\epsilon_{\mu\nu}=\epsilon_{\mu}\epsilon_{\nu}$.

The Ward identity has immediate consequences for the possible form
of gravitational amplitudes. For example, suppose we did not know
the Einstein\textendash Hilbert action at all, and were just trying
to construct a theory of an interacting massless spin-two particle
around flat space. All we are given is the Ward identity in Eq.~\eqref{eq:Ward},
along with the power-counting requirement of building a theory at
second order in derivatives. Let's try to build a three-point amplitude.
We again use the bivector definition of $\epsilon_{\mu\nu}$ and choose
circular polarizations, e.g., so that in four dimensions in some frame
we have $\epsilon_{\mu}\propto(0,1,i,0)$ and hence $\epsilon^{2}=0$.
We use Lorentz invariance to build the amplitude from the independent
Mandelstam variables\textemdash Lorentz scalar combinations of $\epsilon_{1,2,3}$
and $p_{1,2,3}$\textemdash and use the on-shell conditions $p_{i}^{2}=\epsilon_{i}^{2}=\epsilon_{i}\cdot p_{i}=0$,
Bose symmetry, and momentum conservation $p_{1}+p_{2}+p_{3}=0$ to
write the three-point amplitude in the following basis:
\begin{equation}
\begin{aligned}{\cal M}_{3}= & \phantom{{\;+\;}}c_{1}(\epsilon_{1}\cdot\epsilon_{3})^{2}(p_{1}\cdot\epsilon_{2})^{2}+c_{2}(\epsilon_{1}\cdot\epsilon_{2})(\epsilon_{1}\cdot\epsilon_{3})(p_{1}\cdot\epsilon_{3})(p_{1}\cdot\epsilon_{2})+c_{3}(\epsilon_{1}\cdot\epsilon_{2})^{2}(p_{1}\cdot\epsilon_{3})^{2}\\
 & +c_{4}(\epsilon_{1}\cdot\epsilon_{3})(\epsilon_{2}\cdot\epsilon_{3})(p_{2}\cdot\epsilon_{1})(p_{1}\cdot\epsilon_{2})+c_{5}(\epsilon_{1}\cdot\epsilon_{2})(\epsilon_{2}\cdot\epsilon_{3})(p_{1}\cdot\epsilon_{3})(p_{2}\cdot\epsilon_{1})+c_{6}(\epsilon_{2}\cdot\epsilon_{3})^{2}(p_{2}\cdot\epsilon_{1})^{2}.
\end{aligned}
\label{eq:M3boot}
\end{equation}
Applying the Ward identity to particles $1$, $2$, and $3$ individually,
following Ref.~\citep{Cheung:2017pzi} one can show that the only
combination consistent with diffeomorphism invariance is $(c_{1},c_{2},c_{3},c_{4},c_{5},c_{6})\propto(1,-2,1,-2,2,1)$,
which precisely gives us the amplitude we computed in Eq.~\eqref{eq:M3}
using Feynman diagrams read off from the Einstein\textendash Hilbert
action. That is, at lowest order in the derivative expansion, the
self-interaction of gravitons is inevitable and unique; it is precisely
fixed by the Ward identity! This observation can be carried further,
and will allow us to fully bootstrap\footnote{The language of {\it bootstrap} here is common throughout particle physics to denote the unique derivation or constraint of some observables by imposing physical conditions on an ansatz. It derives from a common idiom, ``pulling yourself up by your bootstraps,'' and dates back to the S-matrix bootstrap program for hadronic physics championed by Geoffrey Chew and others (Stanley Mandelstam, Murray Gell-Mann, Steven Frautschi, Francis Low, and more) in the 1960s, prior to the discovery of asymptotic freedom. In the modern amplitudes program, bootstrap ideas have seen a resurgence, with many well-known theories proving amenable to unique derivation from a bootstrap~\cite{Benincasa:2007xk,Arkani-Hamed:2012zlh,Arkani-Hamed:2013jha,Cheung:2016drk,Low:2019ynd,Elvang:2020lue}. Current active areas of investigation include bootstrapping the observables of CFTs~\cite{Poland:2018epd,Simmons-Duffin:2016gjk}, as well as deriving string theory as a unique output of a bootstrap~\cite{Cheung:2025tbr,Remmen:2026zmd,Cheung:2024uhn,Cheung:2024obl,Cheung:2023adk,Berman:2026ezk,Elvang:2026pmc,Berman:2023jys,Boisvert:2026sfh,Albert:2024yap,Basile:2026gnd,Cheung:2025nhw,Arkani-Hamed:2023jwn,Cheung:2022mkw,Maldacena:2022ckr}.}
GR using the technology of scattering amplitudes.

\section{Spinor-Helicity and a Gravity Bootstrap}

\subsection{Spinor-helicity primer}

We would like to pursue these bootstrap ideas further, to investigate
how we can construct the full structure of four-point graviton-graviton
scattering from the bootstrap. To do so, it will be useful to work
in $D=4$ dimensions and introduce \emph{spinor-helicity variables}.
See the excellent review by Elvang and Huang~\citep{Elvang:2013cua}
for more details.\footnote{While versions of spinor-helicity exist for massive particles and dimensions other than four~\cite{Arkani-Hamed:2017jhn, Kleiss:1985yh, Kleiss:1988xr, Cheung:2009dc, Pokraka:2024fao}, for our present purposes the standard massless four-dimensional formalism will be enough.}
Consider a massless four-momentum, which we will write in a Cartesian
coordinate system as $p_{\mu}=(p_{t},p_{x},p_{y},p_{z})$. Let us
define the Pauli matrix four-vector $\sigma^{\mu}=(\sigma^{0},\sigma^{x},\sigma^{y},\sigma^{z})$,
where $\sigma^{0}=\mathbbm{1}$. In terms of explicit spinor indices,
we write the momentum as
\begin{equation}
p_{\alpha\dot{\alpha}}=p_{\mu}\sigma_{\alpha\dot{\alpha}}^{\mu}=\left(\begin{array}{cc}
p_{t}+p_{z} & p_{x}-ip_{y}\\
p_{x}+ip_{y} & p_{t}-p_{z}
\end{array}\right).\label{eq:pmatrix}
\end{equation}
Then the on-shell condition is $\det p_{\alpha\dot{\alpha}}=-p^{2}=0$.
Since its rank must therefore be $<2$, we can write $p$ as an outer
product of two-component spinors,
\begin{equation}
p_{\alpha\dot{\alpha}}=\lambda_{\alpha}\tilde{\lambda}_{\dot{\alpha}},
\end{equation}
known as (anti-)holomorphic, respectively. For general complex momenta,
the two spinors are independent, while for real momenta, $\tilde{\lambda}_{\dot{\alpha}}=\pm(\lambda^{*})_{\dot{\alpha}}$.
We can now introduce the hallmark of the spinor-helicity formalism,
the angle and square bracket notation,
\begin{equation}
\langle ij\rangle=\lambda_{i\alpha}\lambda_{j\beta}\varepsilon^{\alpha\beta}\qquad{\rm and}\qquad[ij]=\tilde{\lambda}_{i\dot{\alpha}}\tilde{\lambda}_{j\dot{\beta}}\varepsilon^{\dot{\alpha}\dot{\beta}},
\end{equation}
where $\lambda_{i\alpha}$ and $\tilde{\lambda}_{i\dot{\alpha}}$
are the spinors for the momentum $p_{i}$ of particle $i$ and the
factors of $\varepsilon$ are two-dimensional Levi\textendash Civita
symbols. We can exchange ordinary Mandelstam invariants for these
brackets, e.g., $p_{i}\cdot p_{j}=\langle ij\rangle[ij]/2$. The brackets
satisfy a host of identities (Schouten, Fierz, etc.) reviewed in Ref.~\citep{Elvang:2013cua},
which we will not cover here for the sake of time. Importantly, they
are antisymmetric, $\langle ij\rangle=-\langle ji\rangle$ and $[ij]=-[ji]$.

Using Lorentz invariance to write $p_{\mu}$ in the $(t,z)$ subspace
as $p_{\mu}=(\omega,0,0,\omega)$, if this is the momentum of some
massless spinning particle, the transverse polarizations live in the
$(x,y)$ plane. The remaining Lorentz invariance describes rotations
in this two-dimensional plane, while gauge invariance in Eq.~\eqref{eq:Ward2}
gives additional translational invariance that upgrades the group
to ${\rm ISO}(2)$, which is known as the \emph{little group} associated
with the massless state. In terms of the momentum spinors, a general
little group transformation is simply
\begin{equation}
\lambda\rightarrow t\lambda,\qquad\tilde{\lambda}\rightarrow t^{-1}\tilde{\lambda}\label{eq:LG}
\end{equation}
for some complex number $t$ that becomes a phase for real kinematics.
Writing the polarization tensor of the graviton as a bivector, we
can write each polarization vector for definite-helicity states as
a matrix by dotting into $\sigma_{\alpha\dot{\alpha}}^{\mu}$ just
as we did for the momentum in Eq.~\eqref{eq:pmatrix},
\begin{equation}
\epsilon_{\alpha\dot{\alpha}}^{+}=\frac{\eta_{\alpha}\tilde{\lambda}_{\dot{\alpha}}}{\langle\eta\lambda\rangle}\qquad{\rm and}\qquad\epsilon_{\alpha\dot{\alpha}}^{-}=\frac{\lambda_{\alpha}\tilde{\eta}_{\dot{\alpha}}}{[\tilde{\lambda}\tilde{\eta}]},\label{eq:epseta}
\end{equation}
for $+$ and $-$ helicity, respectively. Here, $\eta$ and $\tilde{\eta}$
are completely arbitrary reference spinors not $\propto\lambda$ and
$\tilde{\lambda}$, respectively. The freedom in these spinors provides
precisely diffeomorphism invariance and leaves all amplitudes unchanged.
One can see this as follows. An arbitrary two-component reference
spinor can be written as a linear combination of $\eta_{\alpha}$
and $\lambda_{\alpha}$, so an arbitrary shift $\delta\eta_{\alpha}$
of $\eta_{\alpha}$ is, up to a normalization that divides out of
Eq.~\eqref{eq:epseta}, itself $\propto\lambda_{\alpha}$, which simply
shifts $\epsilon_{\alpha\dot{\alpha}}^{+}$ by an amount $\propto\lambda_{\alpha}\tilde{\lambda}_{\dot{\alpha}}/\langle\eta\lambda\rangle=p_{\alpha\dot{\alpha}}/\langle\eta\lambda\rangle$.
Thus, redefining $\eta_{\alpha}$ amounts to simply shifting $\epsilon_{\mu}$
by $p_{\mu}$, which is precisely the gauge transformation in Eq.~\eqref{eq:Ward2}.
Since a little group transformation rescales each polarization vector
$\epsilon_{i}^{\pm}$ by $t_{i}^{\mp2}$, the scattering amplitude
rescales by
\begin{equation}
{\cal M}\rightarrow\prod_{i}t_{i}^{-2h_{i}}{\cal M}\label{eq:LG2}
\end{equation}
for $h_{i}$ the helicity of particle $i$, and for physical kinematics
these pure phases drop out of cross sections formed from the square
of the amplitude. 

\subsection{Constructibility of the graviton amplitude}\label{sec:bootstrap}

Now, let us again consider the three-particle amplitude. Following
the review by Cheung in Ref.~\citep{Cheung:2017pzi}, we will find
that spinor-helicity variables allow it to be uniquely bootstrapped
from little group covariance. Since $p_{1}+p_{2}+p_{3}=0$ and $p_{1}^{2}=p_{2}^{2}=p_{3}^{2}=0$,
we have $\langle12\rangle[12]=\langle23\rangle[23]=\langle31\rangle[31]=0$.
Since either $\langle12\rangle=0$ or $[12]=0$, let's consider the
case where $[12]\neq0$, so $\langle12\rangle=0$. Since $|2\rangle_{\alpha}[2|_{\dot{\alpha}}$
is just $p_{2}=-p_{1}-p_{3}$, we have $\langle32\rangle[21]=-\langle31\rangle[11]-\langle33\rangle[31]=0$
by antisymmetry, and hence $\langle23\rangle=0$. Similarly, $\langle31\rangle[12]=-\langle32\rangle[22]-\langle33\rangle[32]=0$,
so $\langle13\rangle=0$. That is, in the case where $[12]\neq0$,
we have $\langle12\rangle=\langle23\rangle=\langle31\rangle=0$, which
means that the holomorphic spinors $\lambda_{1}$, $\lambda_{2}$,
and $\lambda_{3}$ are all proportional. Running through a similar
exercise, one finds in the case where $\langle12\rangle\neq0$ that
$[12]=[23]=[31]=0$, which makes all of the antiholomorphic spinors
proportional.

For the all-holomorphic amplitude, we must have
\begin{equation}
{\cal M}_{3}(1^{h_{1}}2^{h_{2}}3^{h_{3}})=\langle12\rangle^{n_{3}}\langle23\rangle^{n_{1}}\langle31\rangle^{n_{2}}
\end{equation}
for some integers $n_{1,2,3}$. Demanding the required little group
scaling in Eqs.~\eqref{eq:LG} and \eqref{eq:LG2}, we have $-2h_{1}=n_{2}+n_{3}$
and similarly for the other legs, which means $n_{1}=h_{1}-h_{2}-h_{3}$,
along with its cyclic cousins. Since $n_{1}+n_{2}+n_{3}\geq0$ by
locality (to ensure that the overall derivative order is nonnegative),
we must have $h_{1}+h_{2}+h_{3}\leq0$ for this holomorphic amplitude.
Again doing the same exercise for the antiholomorphic case, one has
the following bootstrapped expressions for three-particle massless
amplitudes in $D=4$, which must hold for \emph{all} theories up to
a multiplicative coupling~\citep{Cheung:2017pzi}:
\begin{equation}
{\cal M}_{3}(1^{h_{1}}2^{h_{2}}3^{h_{3}})=\begin{cases}
\langle12\rangle^{h_{3}-h_{1}-h_{2}}\langle23\rangle^{h_{1}-h_{2}-h_{3}}\langle31\rangle^{h_{2}-h_{3}-h_{1}}, & h_{1}+h_{2}+h_{3}\leq0\\{}
[12]^{h_{1}+h_{2}-h_{3}}[23]^{h_{2}+h_{3}-h_{1}}[31]^{h_{3}+h_{1}-h_{2}}, & h_{1}+h_{2}+h_{3}\geq0.
\end{cases}
\end{equation}

For the case of the graviton, where $h_{i}=\pm2$, we have
\begin{equation}
{\cal M}_{3}(1^{--}2^{--}3^{++})=\frac{\langle12\rangle^{6}}{\langle23\rangle^{2}\langle31\rangle^{2}}\qquad{\rm and}\qquad{\cal M}_{3}(1^{++}2^{++}3^{--})=\frac{[12]^{6}}{[23]^{2}[31]^{2}}.\label{eq:M3boot2}
\end{equation}
Comparing this expression with Eq.~\eqref{eq:M3} and \eqref{eq:M3boot},
the three-point amplitudes we computed from Feynman diagrams and the
Ward identity bootstrap, respectively, one finds perfect agreement.
For the all-plus and all-minus amplitudes, we have
\begin{equation}
{\cal M}_{3}(1^{--}2^{--}3^{--})=\langle12\rangle^{2}\langle23\rangle^{2}\langle31\rangle^{2}\qquad{\rm and}\qquad{\cal M}_{3}(1^{++}2^{++}3^{++})=[12]^{2}[23]^{2}[31]^{2}.\label{eq:allplus}
\end{equation}
These objects are $O(p^{6})$, and therefore are vertex operators
that do not show up in GR. Instead, these terms originate from a higher-derivative
operator in the gravitational effective theory, namely, the Riemann-cubed
operator $R_{\mu\nu}^{\;\;\;\;\rho\sigma}R_{\rho\sigma}^{\;\;\;\;\alpha\beta}R_{\alpha\beta}^{\;\;\;\;\mu\nu}$.
We will consider gravitational effective field theory in Chapter~\ref{chap:EFT}.

Given this success, we now ask: Can we bootstrap two-to-two graviton
scattering? Again following the approach of Ref.~\citep{Cheung:2017pzi},
we note that the mass dimension of the graviton amplitude is $[{\cal M}_{3}]=2$,
modulo couplings, just by counting derivatives in Eq.~\eqref{eq:M3boot2}.
Further, unitarity demands that higher-point amplitudes obey on-shell
factorization into lower-point amplitudes. That is, for a tree-level
amplitude, sending one of its kinematic invariants $s_{i}$ associated
with an internal propagator on-shell, equal to $m^{2}$ for the mass
of one of the particles exchanged, we have
\begin{equation}
{\cal M}_{n}\stackrel{s_{i}\rightarrow m^{2}}{\longrightarrow}\frac{1}{m^{2}-s_{i}}{\cal M}_{n_{1}}{\cal M}_{n_{2}},
\end{equation}
where $n_{1}+n_{2}-2=n$. The four-point amplitude must therefore
have mass dimension $[{\cal M}_{4}]=2[{\cal M}_{3}]-2=2$. Consider
the amplitude ${\cal M}_{4}(1^{--}2^{--}3^{++}4^{++})$. Under a little
group transformation, it must go like $t_{1}^{4}t_{2}^{4}t_{3}^{-4}t_{4}^{-4}$
according to Eq.~\eqref{eq:LG2}. From the scalings of the spinors
under little group transformations given in Eq.~\eqref{eq:LG}, that
means we have
\begin{equation}
{\cal M}_{4}(1^{--}2^{--}3^{++}4^{++})=\langle12\rangle^{4}[34]^{4}f(s,t,u),
\end{equation}
for some function $f(s,t,u)$. Since $f$ must be little group invariant,
it is built from the Mandelstam variables. In order to have $[{\cal M}_{4}]=2$,
we must have $[f]=-6$. But by locality, $f$ can have only simple
poles in $s$, $t$, and $u$. The only option is $f(s,t,u)=1/stu$,
so 
\begin{equation}
{\cal M}_{4}(1^{--}2^{--}3^{++}4^{++})=\frac{\langle12\rangle^{4}[34]^{4}}{stu},\label{eq:M4boot}
\end{equation}
again up to a multiplicative coupling. One finds that Eq.~\eqref{eq:M4boot}
agrees perfectly with the laborious Feynman diagram calculation of
the amplitude in Eqs.~\eqref{eq:M4} and \eqref{eq:M4post}. Simply
by a careful accounting of the little group\textemdash along with
basic considerations like locality, unitarity, and dimensional analysis\textemdash we
have precisely bootstrapped graviton-graviton scattering! 

A similar argument allows for $n$-point graviton scattering to be
bootstrapped using gauge invariance and kinematic singularities~\citep{Arkani-Hamed:2016rak,Rodina:2016jyz},
giving the full structure of perturbative GR. A Lagrangian-first approach
similarly can be used to bootstrap GR as the unique interacting theory
of a massless spin-two field at lowest order in derivatives. The idea,
as shown by Feynman~\citep{FeynmanLecturesGrav}, Weinberg~\citep{Weinberg:1965rz},
Deser~\citep{Deser:1969wk}, and others~\citep{PapapetrouEinstein,Gupta:1952zz,Kraichnan:1955zz},
is to take the Fierz\textendash Pauli action in Eq.~\eqref{eq:FP}
and treat its energy-momentum as a source to be coupled to $h_{\mu\nu}$,
expanded around flat space. The induced cubic coupling then can be
treated as a correction to the source, which must itself couple to
the graviton; repeating order by order in the perturbation, one ultimately
obtains the full Einstein\textendash Hilbert action. See Appendix
B of Ref.~\citep{Joyce:2014kja} for a review.

\subsection{Weinberg soft theorem and universality}

Gravitational amplitudes satisfy a remarkable property\textemdash the\emph{
Weinberg soft theorem}\textemdash in the \emph{soft limit}, where
we take the external momentum of one of the particles to zero. An
analogous soft theorem holds for gauge theory. Specifically, Weinberg~\citep{Weinberg:1964ew,Weinberg:1965nx}
showed that, for an $(n+1)$-particle amplitude ${\cal M}_{n+1}(p_{1},\ldots,p_{n},q)$,
where particles 1 through $n$ can be of any type and have arbitrary
hard (i.e., nonzero) momenta, and where particle $n+1$ is a graviton
with momentum $q$ and polarization tensor $\epsilon_{\mu\nu}$, one
has 
\begin{equation}
\lim_{q\rightarrow0}{\cal M}_{n+1}(p_{1},\ldots,p_{n},q)=\epsilon_{\mu\nu}S^{\mu\nu}{\cal M}_{n}(p_{1},\ldots,p_{n}).\label{eq:Weinbergsoft}
\end{equation}
In Weinberg's work, the precise form of the soft factor $S_{\mu\nu}$
was explicitly derived.\footnote{While Weinberg's universal soft factor $S_{\mu\nu}$ is $O(q^{-1})$ and holds at all orders in perturbation theory, we note here that the first subleading soft theorem of Cachazo and Strominger at $O(q^0)$ is also universal at tree level~\cite{Cachazo:2014fwa,Elvang:2016qvq}. However, the subsubleading soft behavior at $O(q^1)$ is not universal, since it is affected by higher-derivative terms in the gravitational EFT~\cite{Elvang:2016qvq,Laddha:2017ygw}, of the sort we will discuss in Chapter~\ref{chap:EFT}.}

However, let's suppose we don't have access to the full machinery
of GR and instead see where a bootstrap approach can take us. Positing
a universal soft theorem of the form in Eq.~\eqref{eq:Weinbergsoft},
consider what $S^{\mu\nu}$ must look like. We suppose the graviton
has two Lorentz indices and has interactions that are derivatively
coupled and second order, so that the graviton interacts with whatever
particle it attaches to via two copies of that particle's hard momentum.
We therefore should have
\begin{equation}
S^{\mu\nu}=\sum_{i=1}^{n}S_{i}p_{i}^{\mu}p_{i}^{\nu}
\end{equation}
for some $S_{i}$. Further, we should expect the $S_{i}$ to scale
like $1/p_{i}\cdot q$, since in the strict $q\rightarrow0$ limit
we should expect the soft factor to diverge, due to the hard particle
the graviton is interacting with going on-shell, with a propagator
going like 1/$[m^{2}+(p_{i}+q)^{2}]\propto1/p_{i}\cdot q$, so
\begin{equation}
S^{\mu\nu}=\sum_{i=1}^{n}\kappa_{i}\frac{p_{i}^{\mu}p_{i}^{\nu}}{p_{i}\cdot q}
\end{equation}
for some couplings $\kappa_{i}$, purely on general grounds. Imposing
invariance under the Ward identity in Eq.~\eqref{eq:Ward2}, $\epsilon_{\mu\nu}\rightarrow\epsilon_{\mu\nu}+\xi_{\mu}q_{\nu}+q_{\mu}\xi_{\nu}$,
we have
\begin{equation}
\epsilon_{\mu\nu}S^{\mu\nu}{\cal M}_{n}(p_{1},\ldots,p_{n})\rightarrow\epsilon_{\mu\nu}S^{\mu\nu}{\cal M}_{n}(p_{1},\ldots,p_{n})+2{\cal M}_{n}(p_{1},\ldots,p_{n})\xi_{\mu}\sum_{i=1}^{n}\kappa_{i}p_{i}^{\mu},
\end{equation}
so we must have $\sum_{i=1}^{n}\kappa_{i}p_{i}^{\mu}=0$. But the
$p_{i}$ are already constrained by momentum conservation, $\sum_{i=1}^{n}p_{i}^{\mu}=0$.
Absent special kinematics, they cannot satisfy both constraints simultaneously
for general couplings $\kappa_{i}$, and these constraints are supposed
to hold for arbitrary momenta. We are thus forced to the conclusion
of the \emph{law of universal gravitation},
\begin{equation}
\kappa_{i}=\kappa,\label{eq:universal}
\end{equation}
i.e., all matter couples to gravity with the same strength. Noticed
by Newton over three centuries ago and central to Einstein's general
theory of relativity, it is striking that such a foundational conclusion
can be reached via amplitudes technology, with no apples, gedankenexperiments,
or even any notion of a spacetime geometry.

\section{The Double Copy}\label{sec:doublecopy}

The \emph{double copy} is a remarkable relation between the amplitudes
of gravity and gauge theory. Specifically, gluon amplitudes in \emph{Yang\textendash Mills
theory}\textemdash the theory of self-interacting gauge bosons underpinning
much of the Standard Model\textemdash square to amplitudes in gravity!
That is, in a real sense, at least at perturbative order,
\begin{equation}
{\rm gravity}=\left(\text{gauge theory}\right)^{2}.
\end{equation}
The sense in which this is true, its ramifications, and how far it
can be generalized\textemdash e.g., to loop level~\citep{He:2016mzd},
implications for super-Yang\textendash Mills (arguably the natural
setting for the double copy) and ultraviolet divergences of supergravity
theories~\citep{Bern:2023zkg}, applications to black hole dynamics~\citep{Bern:2019crd},
and more~\citep{Bjerrum-Bohr:2009ulz,Cheung:2017yef,Lee:2018gxc,Cheung:2020uts,Carrasco:2025ymt}\textemdash is
a subject of ongoing research. It turns out that there is an entire
web of theories related by the double copy~\citep{Cheung:2017ems}.
The precise reasons for why the double copy should be true are in
some senses still mysterious, but we can get some insight by looking
at string theory, where the double copy also holds. There, gauge bosons
are open strings, while gravitons are closed strings, so it makes
sense that sewing together two open-string amplitudes\textemdash which
at tree level are just a disk\textemdash along their edges produces
a graviton amplitude, which is a punctured sphere. Below, we will
give a lightning tour through some features of the double copy. This
will of necessity not be complete, but rather should give you a sense
of some of its essential aspects.

\subsection{KLT relations}\label{sec:KLT}

To build the double copy, we first need to define our gauge theory
amplitudes. We will follow the presentation in Ref.~\citep{Elvang:2013cua}.
We start with the Yang\textendash Mills Lagrangian,
\begin{equation}
{\cal L}=-\frac{1}{4}{\rm Tr}(F_{\mu\nu}F^{\mu\nu}),
\end{equation}
where the nonabelian gauge field strength is $F_{\mu\nu}=\partial_{\mu}A_{\nu}-\partial_{\nu}A_{\mu}-\frac{ig}{\sqrt{2}}[A_{\mu},A_{\nu}]$,
for $g$ a coupling. Gluons carry color charge, transforming as adjoints
of the gauge group, so these gauge fields are matrix-valued, $A_{\mu}=A_{\mu}^{a}T^{a}$,
where $T^{a}$ are the generators of whatever gauge group we are considering.
The full amplitudes will therefore also depend on these generators,
which come along for the ride in a manner analogous to polarizations
in gravity. We can therefore write the amplitude in a basis of \emph{color-ordered
(partial) amplitudes}, stripping off these group-theoretic factors.
At tree level, we write
\begin{equation}
{\cal A}_{n}=g^{n-2}\sum_{\sigma}{\cal A}_{n}[1\sigma(2\ldots n)]{\rm Tr}\left(T^{a_{1}}T^{a_{\sigma(2)}}\cdots T^{a_{\sigma(n)}}\right),\label{eq:Afull}
\end{equation}
where $\sigma$ denotes the elements of the permutation group on $n-1$
labels. For example,
\begin{equation}
{\cal A}_{4}=g^{2}\left[{\cal A}_{4}[1234]\,{\rm Tr}\left(T^{a_{1}}T^{a_{2}}T^{a_{3}}T^{a_{4}}\right)+\text{permutations of \ensuremath{2,3,4}}\right].
\end{equation}
These color-ordered amplitudes have many remarkable features, which
we will not have time to cover, but in particular, their form can
be uniquely bootstrapped from little group covariance and gauge invariance~\citep{Cheung:2017pzi},
just as we found for gravity in Sec.~\ref{sec:bootstrap}. For example,
\begin{equation}
{\cal A}_{4}[1^{-}2^{-}3^{+}4^{+}]=\frac{\langle12\rangle^{4}}{\langle12\rangle\langle23\rangle\langle34\rangle\langle41\rangle},
\end{equation}
which is an example of the celebrated Parke\textendash Taylor formula~\citep{Parke:1986gb}
for amplitudes with two gluons of opposite helicity to the rest, which
extends beautifully to $n$-point scattering.

Suppose we have the color-ordered amplitudes at tree level given to
us as data. The \emph{KLT relations}\textemdash an incredible set
of formulas discovered in string theory by Kawai, Lewellen, and Tye~\citep{Kawai:1985xq},
from which the field-theoretic limit can be taken\textemdash allow
us to write the amplitudes in perturbative GR as particular squares
of color-ordered Yang\textendash Mills amplitudes, with kinematic
dressing in terms of $s_{ij}=-(p_{i}+p_{j})^{2}$. The first few KLT
relations are
\begin{equation}
\begin{aligned}{\cal M}_{3} & ={\cal A}_{3}[123]{\cal A}_{3}[123]\\
{\cal M}_{4} & =s_{12}{\cal A}_{4}[1234]{\cal A}_{4}[1243]\\
{\cal M}_{5} & =s_{23}s_{45}{\cal A}_{5}[12345]{\cal A}_{5}[13254]+(3\leftrightarrow4)\\
{\cal M}_{6} & =s_{12}s_{45}{\cal A}_{6}[123456]\left(s_{35}{\cal A}_{6}[153462]+(s_{34}+s_{35}){\cal A}_{6}[154362]\right)+{\cal P}(2,3,4),
\end{aligned}
\end{equation}
writing ${\cal P}(2,3,4)$ for the sum over all permutations of $2,3,4$.
At $n$-point (taking $n$ even for simplicity), we have~\citep{Bern:1998sv}:
\begin{equation}
\begin{aligned}{\cal M} & ={\cal A}_{n}(12\ldots n)\sum_{{\rm perms}}f(i_{1},\ldots,i_{\frac{n}{2}-1})\bar{f}(\ell_{1},\ldots,\ell_{\frac{n}{2}-2}){\cal A}_{n}(i_{1}\ldots i_{\frac{n}{2}-1}1(n-1)\ell_{1}\ldots\ell_{\frac{n}{2}-2}n)\\
 & \qquad+{\cal P}(2,\ldots,n-2),
\end{aligned}
\end{equation}
where the sum over permutations is over $(i_{1},\ldots,i_{\frac{n}{2}-1})\in{\cal P}(2,\ldots,n/2)$
and $(\ell_{1},\ldots,\ell_{\frac{n}{2}-2})\in{\cal P}(n/2+1,\ldots,n-2)$,
and the kinematic factors are defined by
\begin{equation}
\begin{aligned}f(i_{1}\ldots,i_{j}) & =s_{1i_{j}}\prod_{m=1}^{j-1}\left(s_{1i_{m}}+\sum_{k=m+1}^{j}\Theta(i_{m}-i_{k})s_{i_{m}i_{k}}\right)\\
\bar{f}(\ell_{1},\ldots,\ell_{j'}) & =s_{\ell_{1}(n-1)}\prod_{m=2}^{j'}\left(s_{\ell_{m}(n-1)}+\sum_{k=1}^{m-1}\Theta(\ell_{k}-\ell_{m})s_{\ell_{k}\ell_{m}}\right).
\end{aligned}
\end{equation}

\subsection{BCJ double copy}

There is another type of double copy relation, discovered by Bern,
Carrasco, and Johansson~\citep{Bern:2008qj}, known as \emph{color-kinematics
duality} or the \emph{BCJ double copy}. We start with the observation
that the collection of color-ordered gauge theory amplitudes is an
overcomplete basis. Due to properties of the trace structure, one
has a multitude of identities among the color-ordered amplitudes associated
with cyclicity (e.g., ${\cal A}_{4}[1234]={\cal A}_{4}[2341]$), reflection
(e.g., ${\cal A}_{5}[12345]=-{\cal A}_{5}[54321]$), and more exotic
structures such as the Kleiss\textendash Kuijf relations (e.g., ${\cal A}_{5}[12534]={\cal A}_{5}[12435]+{\cal A}_{5}[14235]+{\cal A}_{5}[14325]$),
reviewed in Ref.~\citep{Elvang:2013cua}. But there are even more,
hidden redundancies. In particular, one can show~\citep{Bern:2008qj}
that 
\begin{equation}
{\cal A}_{4}[1234]+{\cal A}_{4}[1342]+{\cal A}_{4}[1423]\propto(s+t+u)=0,
\end{equation}
which can be rearranged into $s\,{\cal A}_{4}[1234]=t\,{\cal A}_{4}[1423]$,
an example of the \emph{BCJ relations},
\begin{equation}
\sum_{i=3}^{n}\left(\sum_{j=3}^{i}s_{2j}\right){\cal A}_{n}[13\ldots i\,2\,(i+1)\ldots n]=0.
\end{equation}
Writing the kinematic numerators on each pole as $n_{s}$, $n_{t}$,
and $n_{u}$, we can define
\begin{equation}
{\cal A}_{4}[1234]=-\frac{n_{s}}{s}+\frac{n_{u}}{u},
\end{equation}
and similarly for other permutations. Redressing the color-ordered
amplitudes with their color traces\textemdash objects constructed
out of the structure constants of the gauge group, which we can denote
as $c_{s}$, $c_{t}$, and $c_{u}$\textemdash we have the full amplitude
in Eq.~\eqref{eq:Afull} in the form
\begin{equation}
{\cal A}_{4}=g^{2}\left(\frac{n_{s}c_{s}}{s}+\frac{n_{t}c_{t}}{t}+\frac{n_{u}c_{u}}{u}\right).\label{eq:ABCJ}
\end{equation}
In Yang\textendash Mills theory, one finds that the kinematic numerators
satisfy $n_{s}+n_{t}+n_{u}=0$ (which is reminiscent of the conservation
equation $s+t+u=0$ but contains polarizations). But the Lie algebra
structure satisfies an analogous relation among the color factors,
$c_{s}+c_{t}+c_{u}=0$, which is just the Jacobi identity $f^{ade}f^{bcd}+f^{bde}f^{cad}+f^{cde}f^{abd}=0$.
Suppose we then posit a new amplitude where we simply take the color
factors $c_{s,t,u}$ in Eq.~\eqref{eq:ABCJ} and replace them with
the kinematic factors $n_{s,t,u}$:
\begin{equation}
{\cal M}_{4}=-\frac{n_{s}^{2}}{s}-\frac{n_{t}^{2}}{t}-\frac{n_{u}^{2}}{u}.\label{eq:MBCJ}
\end{equation}
Incredibly, one finds that Eq.~\eqref{eq:MBCJ} gives precisely the
correct four-point gravity amplitude! This observation generalizes
to all $n$-point tree-level amplitudes:
\begin{equation}
{\cal M}_{n}=(-1)^{n-1}\sum_{\sigma\in S_{n-2}}n_{1|\sigma_{1},\sigma_{2},\ldots,\sigma_{n-2}|n}{\cal A}_{n}(1\sigma_{1}\sigma_{2}\ldots\sigma_{n-2}n)
\end{equation}
for some kinematic numerators $n_{1|\sigma_{1},\sigma_{2},\ldots,\sigma_{n-2}|n}$ that
can be mechanically constructed. Work on constructing analogous identities
at loop level is ongoing~\citep{He:2016mzd}.

\subsection{Classical double copy}\label{sec:KS}

Remarkably, there exist spacetimes that exhibit a sort of classical
version of the double copy, explored in Refs.~\citep{Monteiro:2014cda,Monteiro:2015bna,Ridgway:2015fdl},
whose treatment we follow. Let us posit the following form for our
metric, known as the \emph{Kerr\textendash Schild ansatz},
\begin{equation}
g_{\mu\nu}=\eta_{\mu\nu}+\phi\,k_{\mu}k_{\nu},
\end{equation}
where $k$ is a vector that is null with respect to both the flat
metric and full metric, $k^{2}=0$. Note that the inverse metric is
$g^{\mu\nu}=\eta^{\mu\nu}-\phi k^{\mu}k^{\nu}$; this is not a truncation,
but exact to all orders in the difference from flat spacetime. Indeed,
the Kerr geometry in Eq.~\eqref{eq:Kerr} can be recast in this form~\citep{KerrSchild1965},
with
\begin{equation}
\begin{aligned}\phi & =\frac{2Mr^{3}}{r^{4}+a^{2}z^{2}}\\
(k_{0},k_{x},k_{y},k_{z}) & =\left(1,\frac{rx+ay}{r^{2}+a^{2}},\frac{ry-ax}{r^{2}+a^{2}},\frac{z}{r}\right),
\end{aligned}
\end{equation}
but let us now keep $\phi$ and $k$ unfixed.

Writing $h_{\mu\nu}=\phi k_{\mu}k_{\nu}$, so that
\begin{equation}
\Gamma_{\mu\nu}^{\rho}=\frac{1}{2}g^{\rho\sigma}\left(\partial_{\mu}h_{\nu\sigma}+\partial_{\nu}h_{\mu\sigma}-\partial_{\sigma}h_{\mu\nu}\right),
\end{equation}
we have $\Gamma_{\mu\nu}^{\rho}k^{\mu}k^{\nu}=0$ since $\partial_{\mu}(k^{2})=0$,
and so
\begin{equation}
k^{\mu}\nabla_{\mu}k^{\nu}=k^{\mu}\partial_{\mu}k^{\nu}.
\end{equation}
Thus, if we demand that $k$ is a geodesic, it is one with respect
to both the flat and full metrics. Raising derivative indices using
the Minkowski metric, we have the Ricci tensor
\begin{equation}
R_{\;\;\nu}^{\mu}=\frac{1}{2}\left[\partial^{\mu}\partial_{\rho}(\phi k^{\rho}k_{\nu})+\partial_{\nu}\partial_{\rho}(\phi k^{\rho}k^{\mu})-\Box(\phi k^{\mu}k_{\nu})\right].
\end{equation}
Considering a static metric with $\partial_{t}\phi=\partial_{t}k_{\mu}=0$
and fixing $k^{t}=1$ by rescaling $\phi$ as needed, we have
\begin{equation}
\begin{aligned}R_{\;\;t}^{\mu} & =-\frac{1}{2}\partial_{\nu}\left[\partial^{\mu}(\phi k^{\nu})-\partial^{\nu}(\phi k^{\mu})\right]\\
R_{\;\;j}^{i} & =\frac{1}{2}\partial_{\ell}\left[\partial^{i}(\phi k^{\ell}k_{j})+\partial_{j}(\phi k^{\ell}k^{i})-\partial^{\ell}(\phi k^{i}k_{j})\right].
\end{aligned}
\end{equation}

Incredibly, we can now view the Einstein equations as Maxwell's equations!
Defining a ``single copy'' gauge field,
\begin{equation}
A^{\mu}=\phi k^{\mu},
\end{equation}
with field strength $F^{\mu\nu}=\partial^{\mu}A^{\nu}-\partial^{\nu}A^{\mu}$,
the Ricci components become simply $R_{\;\;t}^{\mu}=-\frac{1}{2}\partial_{\nu}F^{\mu\nu}$.
So any energy flux appearing on the right-hand side of the Einstein
equations is just some current,
\begin{equation}
j^{\mu}=-\frac{1}{2\pi}R_{\;\;t}^{\mu}.
\end{equation}
We further have $R_{\;\;\nu}^{\mu}k^{\nu}k_{\mu}=0$ and $R_{\;\;j}^{i}k^{j}k_{i}=-2\pi(j^{t}-2j^{i}k_{i}).$
The charge density $j^{t}=-\Box\phi/4\pi$, in gravity language, is
just the Komar energy density $\propto n_{\mu}(\partial_{t})^{\nu}R_{\;\;\nu}^{\mu}$.
These observations, while compelling, do not fully capture the structure
of the KLT double copy at the level of classical equations of motion.
(See, however, Ref.~\citep{Bern:2019prr}, which reviews generalizations
of this approach to other spacetimes and elucidates relations to the
BCJ formalism.) To try to push this understanding further, we need
to turn to the question of which field variables are best to represent
the gravity action in the first place.

\section{Field Bases}\label{sec:fieldbases}

A fundamental fact about physics is that \emph{nature does not care
what we call things}. This sounds obvious, of course, but it has profound
implications. For example, Lagrangians are not sacrosanct: the particular
expressions we write for fields in a Lagrangian are not fundamental
properties of nature, and in fact individual Feynman rules do not
independently have meaning. Only bona fide observables like scattering
amplitudes are physical. Indeed, there are perfectly sensible theories,
like string theory, that do not have a full Lagrangian description
at all, but that nonetheless have well-defined scattering amplitudes.

As a result, scattering amplitudes are invariant under renaming the
fields in a Lagrangian. This is true not just in a trivial way\textemdash like
relabeling $\phi$ as $\sigma$\textemdash but as \emph{functional
}changes. For example, consider a scalar field theory, with Lagrangian
${\cal L}[\phi]$, for example, 
\begin{equation}
{\cal L}=-\frac{1}{2}(\partial\phi)^{2}+g\phi^{3}+\lambda\phi^{4}.
\end{equation}
Sending $\phi\rightarrow\phi+\phi^{2}$ changes the quartic potential
coupling, as well as induces new derivative-dependent interactions.
All of the individual Feynman rules change. However, you'll find that
all scattering amplitudes are miraculously invariant! This is because
the label ``$\phi$'' was not physically meaningful, and we simply
changed field bases when implementing our transformation. This operation
is called \emph{field redefinition}, and a fundamental result of field
theory is Haag's theorem~\citep{Haag:1958vt}, reviewed in Ref.~\citep{Donoghue:1992dd}:\begin{equation}\parbox{0.9\textwidth}{
{\bf Haag's theorem (field redefinition invariance):} Observables are invariant under field redefinitions that leave asymptotic single-particle states unchanged.}
\end{equation}In particular, in our Lagrangian ${\cal L}[\phi]$, we are allowed
to send $\phi\rightarrow f(\phi)$, provided $f(0)=0$ and $f'(0)=1$.

It is possible to use field redefinition invariance to our advantage,
in order to dramatically simplify the Feynman rules of perturbative
GR. Let's see how this works.

\subsection{Twofold Lorentz invariance}\label{sec:twofold}

In Ref.~\citep{Cheung:2016say}, we connected the Lagrangian formulation
of perturbative gravity at all orders to the double copy. The results
are a beautiful reformulation of the Einstein\textendash Hilbert action,
which we will review here.\footnote{In this section, we will normalize the graviton according to $g_{\mu\nu}=\eta_{\mu\nu}+h_{\mu\nu}$, without the $2\kappa$, since this can be trivially restored.} 

The double copy, which we discussed in Sec.~\ref{sec:doublecopy},
tells us that graviton amplitudes can be built from multiplying together
two gauge theory amplitudes, ${\cal M}\propto{\cal A}\bar{{\cal A}}$.
Since each gauge theory amplitude is individually Lorentz invariant,
there should somehow be two copies of Lorentz invariance hidden in
gravity. A natural way of identifying this \emph{twofold Lorentz invariance}
is by treating the left and right Lorentz indices of the graviton
as distinct, with all right indices being decorated with a bar, and
only contracting barred indices with other barred indices, and unbarred
with unbarred. 

Using $[\cdot]$ to denote tensor contractions, so $[h]=h_{\mu}^{\;\;\mu}$,
$[h^{2}]=h_{\mu\nu}h^{\mu\nu}$, $[h^{3}]=h_{\mu}^{\;\;\nu}h_{\nu}^{\;\;\rho}h_{\rho}^{\;\;\mu}$,
and so on, we see that factorizing the indices according to twofold
invariance requires that there are no odd traces in the perturbative
expansion. Of course, the standard field basis immediately presents
a problem, since the $\sqrt{-\det g}$ factor alone dramatically fails
this requirement:
\begin{equation}
\sqrt{-\det g}=\exp\left(\frac{1}{2}\sum_{n=1}^{\infty}\frac{(-1)^{n-1}}{n}[h^{n}]\right).
\end{equation}
So we must try to field-redefine the graviton to eliminate the odd
traces. This was first attempted in Ref.~\citep{Bern:1999ji}, and
we found such a field basis in Ref.~\citep{Cheung:2016say}. In addition
to field redefinition, we will allow an arbitrary Faddeev\textendash Popov
gauge-fixing term as in Eq.~\eqref{eq:LFP}, but where the gauge functional
$J_{\mu}$ is now arbitrary. 

Let us define 
\begin{equation}
\pi_{\mu\nu}=h_{\mu\nu}-\frac{1}{D-2}\eta_{\mu\nu}[h]
\end{equation}
and use this to field-redefine the graviton as
\begin{equation}
h_{\mu\nu}\rightarrow\pi_{\mu\nu}+\frac{1}{2!}\pi_{\mu\rho}\pi_{\nu}^{\;\;\rho}+\frac{1}{3!}\pi_{\mu}^{\;\;\rho}\pi_{\rho}^{\;\;\sigma}\pi_{\sigma\nu}+\frac{1}{4!}\pi_{\mu}^{\;\;\rho}\pi_{\rho}^{\;\;\sigma}\pi_{\sigma}^{\;\;\tau}\pi_{\tau\nu}+\cdots,
\end{equation}
so that the full metric is now simply
\begin{equation}
g_{\mu\nu}=(e^{\pi})_{\mu\nu},
\end{equation}
in the sense of a matrix exponential. For our Faddeev\textendash Popov
gauge-fixing functional, we choose
\begin{equation}
J_{\mu}=\frac{\sqrt{D-2}}{\sqrt{8}\kappa}\partial_{\mu}\log\sqrt{-\det g}=-\frac{1}{\sqrt{8(D-2)}\kappa}\partial_{\mu}[h].
\end{equation}
The gauge condition is $J_{\mu}=0$, i.e., a gauge in which $\sqrt{-\det g}$
is constant. Finally, we define
\begin{equation}
\sigma_{\mu\nu}=(e^{h})_{\mu\nu},
\end{equation}
where $\sigma^{\mu\nu}=(e^{-h})^{\mu\nu}$ is its matrix inverse.
With these definitions, the Einstein\textendash Hilbert action, plus
the gauge-fixing term, becomes:
\begin{equation}
S=\frac{1}{2\kappa^{2}}\int{\rm d}^{D}x\,\partial_{\mu}\sigma_{\alpha\gamma}\partial_{\nu}\sigma^{\beta\gamma}\left(\frac{1}{4}\sigma^{\mu\nu}\delta_{\beta}^{\alpha}-\frac{1}{2}\sigma^{\alpha\nu}\delta_{\beta}^{\mu}\right).
\end{equation}

One can check order by order that it is possible to index factorize:
to decorate all right indices with a bar, such that barred only contracts
with barred. We can even make this explicit by defining
\begin{equation}
\eta_{AB}=\left[\begin{array}{cc}
\eta_{\mu\nu} & 0\\
0 & \eta_{\bar{\mu}\bar{\nu}}
\end{array}\right],\;\;H_{AB}=\left[\begin{array}{cc}
0 & h_{\mu\bar{\nu}}\\
h_{\bar{\mu}\nu} & 0
\end{array}\right],\;\;\Sigma_{AB}=(e^{H})_{AB}=\left[\begin{array}{cc}
(\cosh h)_{\mu\nu} & (\sinh h)_{\mu\bar{\nu}}\\
(\sinh h)_{\bar{\mu}\nu} & (\cosh h)_{\bar{\mu}\bar{\nu}}
\end{array}\right].
\end{equation}
In these field variables, the gauge-fixed Einstein\textendash Hilbert
action can be written as
\begin{equation}
S=\frac{1}{2\kappa^{2}}\int{\rm d}^{D}x\,{\rm d}^{D}\bar{x}\,\delta^{D}(x-\bar{x})\partial_{A}\Sigma_{CE}\partial_{B}\Sigma^{DE}\left(\frac{1}{16}\Sigma^{AB}\delta_{D}^{C}-\frac{1}{4}\Sigma^{CB}\delta_{D}^{A}\right).\label{eq:doubleS}
\end{equation}
Twofold Lorentz invariance is completely manifest. This formalism
can be generalized immediately to perturbations around any Ricci-flat
spacetime with the straightforward generalization of $\partial\rightarrow\bar{\nabla}$
(and including the volume factor $\sqrt{-\det\bar{g}}$). While the
twofold Lorentz symmetric expression in Eq.~\eqref{eq:doubleS} for
the Einstein\textendash Hilbert action found in Ref.~\citep{Cheung:2016say}
is suggestive of the double copy, how to directly connect it to the
KLT relations for amplitudes in Sec.~\ref{sec:KLT}, whether an explicit
Yang\textendash Mills formulation can be extracted, and how to relate
this to the Kerr\textendash Schild ansatz of Sec.~\ref{sec:KS} remain
open areas of research~\citep{Lee:2018gxc,Carrasco:2025ymt}.

Even though we constructed this field basis so as to make a symmetry
associated with the double copy manifest, it has an unintended side-effect:
drastically simplifying the Feynman rules. While the usual field basis
gives $O(2^{n})$ terms at $n$th order in $h_{\mu\nu}$, this action
has only $O(n^{2})$ terms. The only subtlety in computing scattering
amplitudes in this model involves the propagator. In our chosen gauge,
we have the kinetic operator
\begin{equation}
{\cal O}^{\mu\bar{\nu},\rho\bar{\sigma}}=-p^{2}\eta^{\mu\rho}\eta^{\bar{\nu}\bar{\sigma}}+\eta^{\mu\rho}p^{\bar{\nu}}p^{\bar{\sigma}}+p^{\mu}p^{\rho}\eta^{\bar{\nu}\bar{\sigma}},
\end{equation}
which is not invertible. However, by index-factorizing the graviton
$h_{\mu\bar{\nu}}$, we have in effect introduced the antisymmetric
components\textemdash i.e., a two-form field\textemdash as new degrees
of freedom in the theory, and these decouple from any tree-level graviton
amplitude by the $\mathbb{Z}_{2}$ symmetry associated with twofold
Lorentz invariance.\footnote{The construction in Eq.~\eqref{eq:doubleS} is reminiscent of double field theory~\cite{Hull:2009mi,Hohm:2011dz}, a string theoretic setup in which a closed string is compactified on a torus, so that the T-duality group associated with exchanging quantized momentum and winding numbers is ${\rm O}(D,D)$. In this setup, one adds both a Kalb--Ramond two-form field~\cite{Kalb:1974yc} and a dilaton to the graviton, forming the so-called {\it fat graviton}~\cite{Luna:2016hge}, also called ${\cal N}=0$ supergravity, which comprises the low-energy limit of the bosonic string and which consequently shows up in the double copy. Since we have already shown how the two-form can be decoupled, Eq.~\eqref{eq:doubleS} effectively forms a consistent dilaton-free truncation of this theory.}
Thus, we can deform the kinetic term by adding $(\eta^{\mu\rho}p^{\bar{\nu}}p^{\bar{\sigma}}-p^{\mu}p^{\rho}\eta^{\bar{\nu}\bar{\sigma}})/\xi$,
which will automatically decouple. Then we can define an inverse ${\cal O}_{\xi}^{\mu\bar{\nu},\rho\bar{\sigma}}\Pi_{\rho\bar{\sigma},\alpha\bar{\beta}}=i\delta_{\alpha}^{\mu}\delta_{\bar{\beta}}^{\bar{\nu}}$,
where
\begin{equation}
\Pi_{\mu\bar{\nu},\rho\bar{\sigma}}=-\frac{i}{p^{2}}\left(\eta_{\mu\rho}\eta_{\bar{\nu}\bar{\sigma}}-(1+\xi)\eta_{\mu\rho}\frac{p_{\bar{\nu}}p_{\bar{\sigma}}}{p^{2}}-(1-\xi)\frac{p_{\mu}p_{\rho}}{p^{2}}\eta_{\bar{\nu}\bar{\sigma}}\right).
\end{equation}
All tree-level graviton amplitudes computed in this model will precisely
match those computed from the Feynman rules in the standard field
basis.

\subsection{Simplest field basis }

Let us use the idea of these $\sigma$ variables to do a further redefinition
and find what is likely the simplest possible field basis for gravity.
We constructed this reformulation in Ref.~\citep{Cheung:2017kzx}.
Recall that we had defined
\begin{equation}
\sigma_{\mu\nu}=\frac{1}{\sqrt{-\det g}}g_{\mu\nu},
\end{equation}
with $\sigma^{\mu\nu}=\sqrt{-\det g}\,g^{\mu\nu}$ its inverse. These
are sometimes called the ``gothic variables'' and typeset as $\mathfrak{g}_{\mu\nu}$.
We start with the form of the Einstein\textendash Hilbert Lagrangian
from before, 
\begin{equation}
{\cal L}_{{\rm EH}}=\partial_{\mu}\sigma_{\alpha\gamma}\partial_{\nu}\sigma^{\beta\gamma}\left(\frac{1}{4}\sigma^{\mu\nu}\delta_{\beta}^{\alpha}-\frac{1}{2}\sigma^{\alpha\nu}\delta_{\beta}^{\mu}\right)+\frac{D-2}{4}\sigma^{\mu\nu}\omega_{\mu}\omega_{\nu},
\end{equation}
where $\omega_{\mu}=\partial_{\mu}\log\sqrt{-\det g}=\frac{1}{D-2}\sigma_{\nu\rho}\partial_{\mu}\sigma^{\nu\rho}$.
For convenience, we will drop the $1/2\kappa^{2}$ prefactor. Let
us now add a gauge-fixing term,
\begin{equation}
{\cal L}_{{\rm GF}}=-\frac{D-2}{4}\sigma^{\mu\nu}(\omega_{\mu}-\tau_{\mu})(\omega_{\nu}-\tau_{\nu}),
\end{equation}
where
\begin{equation}
\tau_{\mu}=z\sigma_{\mu\nu}\partial_{\rho}\sigma^{\nu\rho}
\end{equation}
for $z$ an arbitrary constant. The new hybrid gauge condition is
$\omega_{\mu}-\tau_{\mu}=0$, corresponding to the coordinate condition
$\nabla_{\mu}\nabla_{\nu}x^{\mu}=-zg_{\mu\nu}\Box x^{\mu}$. In this
gauge, we have the Lagrangian
\begin{equation}
{\cal L}=-\left[\frac{z^{2}}{4}(D-2)\partial_{\alpha}\sigma^{\mu\alpha}\partial_{\beta}\sigma^{\nu\beta}-\frac{1}{2}\partial_{\beta}\sigma^{\mu\alpha}\partial_{\alpha}\sigma^{\nu\beta}+\frac{1-2z}{4}\partial_{\beta}\sigma^{\alpha\beta}\partial_{\alpha}\sigma^{\mu\nu}+\frac{1}{4}\sigma^{\alpha\beta}\partial_{\alpha}\partial_{\beta}\sigma^{\mu\nu}\right]\sigma_{\mu\nu}.
\end{equation}
Let us now perform our final field redefinition: fix $\sigma^{\mu\nu}=\eta^{\mu\nu}-h^{\mu\nu}$,
so that
\begin{equation}
\sigma_{\mu\nu}=\eta_{\mu\nu}+h_{\mu\nu}+h_{\mu\alpha}h_{\nu}^{\;\;\alpha}+h_{\mu}^{\;\;\alpha}h_{\alpha}^{\;\;\beta}h_{\beta\nu}+\cdots=\left(\frac{1}{1-h}\right)_{\mu\nu}.
\end{equation}
Then
\begin{equation}
\!\!\!\begin{aligned}{\cal L} & =-K^{\mu\nu}\sigma_{\mu\nu}\\
K^{\mu\nu} & =\frac{z^{2}}{4}(D-2)\partial_{\alpha}h^{\mu\alpha}\partial_{\beta}h^{\nu\beta}-\frac{1}{2}\partial_{\beta}h^{\mu\alpha}\partial_{\alpha}h^{\nu\beta}+\frac{1-2z}{4}\partial_{\beta}h^{\alpha\beta}\partial_{\alpha}h^{\mu\nu}+\frac{1}{4}h^{\alpha\beta}\partial_{\alpha}\partial_{\beta}h^{\mu\nu}-\frac{1}{4}h^{\mu\rho}\Box h_{\;\;\rho}^{\nu}.
\end{aligned}
\end{equation}

Let us specialize to $D=4$ and choose $z=1$ for our gauge-fixing
parameter. Then, incredibly, the Feynman rules to \emph{all orders
in the graviton} can be written in a single line. We have the propagator:
\begin{equation}
\Pi_{\mu\nu,\rho\sigma}(p)=-\frac{i}{p^{2}}\left(\eta_{\mu\rho}\eta_{\nu\sigma}+\eta_{\mu\sigma}\eta_{\nu\rho}-\frac{1}{2}\eta_{\mu\nu}\eta_{\rho\sigma}-\frac{2}{p^{4}}p_{\mu}p_{\nu}p_{\rho}p_{\sigma}\right),
\end{equation}
and the interaction term, defined such that $K^{\alpha\beta}=h^{\mu\nu}K_{\;\;\;\;\mu\nu\rho\sigma}^{\alpha\beta}h^{\rho\sigma}$,
is given as follows:
\begin{equation}
\begin{aligned}iV_{n}^{\mu_{1}\nu_{1},\ldots,\mu_{n}\nu_{n}} & =-\frac{i}{2}\sum_{\sigma\in S_{n}}\eta^{\mu_{\sigma_{3}}(\nu_{\sigma_{4}}}\eta^{\mu_{\sigma_{4}})(\nu_{\sigma_{5}}}\cdots\eta^{\mu_{\sigma_{n-1}})(\nu_{\sigma_{n}}}K^{\mu_{\sigma_{n}})\nu_{\sigma_{3}}(\mu_{\sigma_{1}}\nu_{\sigma_{1}})(\mu_{\sigma_{2}}\nu_{\sigma_{2}})}+\left(\mu_{\sigma_{3}}\leftrightarrow\nu_{\sigma_{3}}\right)\\
K_{\;\;\;\;\mu\nu\rho\sigma}^{\alpha\beta} & =\frac{1}{4}\delta_{\mu}^{\alpha}\delta_{\rho}^{\beta}\left(2\overleftarrow{\partial_{\nu}}\partial_{\sigma}-2\overleftarrow{\partial_{\sigma}}\partial_{\nu}-\eta_{\nu\sigma}\Box\right)+\frac{1}{4}\delta_{\rho}^{\alpha}\delta_{\sigma}^{\beta}\overleftrightarrow{\partial_{\nu}}\partial_{\mu}.
\end{aligned}
\end{equation}

\subsection{Cubic gravity and Palatini formalism}\label{sec:Palatini}

As a final foray into alternative field bases, we will consider the
\emph{Palatini formalism}~\citep{Ferraris1982}, in which we start
with the Einstein\textendash Hilbert action, but treat the connection
$\Gamma_{\nu\rho}^{\mu}$ as an a priori independent field:
\begin{equation}
S=\int{\rm d}^{D}x\sqrt{-\det g}\,g^{\mu\nu}R_{\mu\nu}[\Gamma],
\end{equation}
where $R_{\mu\nu}$ does not depend on the metric, but rather is simply
dependent on this new field $\Gamma$,
\begin{equation}
R_{\mu\nu}[\Gamma]=\partial_{\rho}\Gamma_{\mu\nu}^{\rho}-\partial_{\nu}\Gamma_{\mu\rho}^{\rho}+\Gamma_{\rho\sigma}^{\rho}\Gamma_{\mu\nu}^{\sigma}-\Gamma_{\nu\sigma}^{\rho}\Gamma_{\mu\rho}^{\sigma}.
\end{equation}
Of course, this is literally the definition of the Ricci tensor for
a manifold with connection $\Gamma$. But as yet we do not know how
it is related to the metric. The equation of motion for the metric,
$\delta S/\delta g^{\mu\nu}=0$, yields just the Einstein equation,
$R_{(\mu\nu)}[\Gamma]-\frac{1}{2}R[\Gamma]g_{\mu\nu}=0$, but for
this new $R_{\mu\nu}[\Gamma]$. But the equation of motion for $\Gamma$,
$\delta S/\delta\Gamma_{\nu\rho}^{\mu}=0$, yields a remarkable result:
\begin{equation}
\Gamma_{\nu\rho}^{\mu}=\frac{1}{2}g^{\mu\sigma}\left(\partial_{\rho}g_{\sigma\nu}+\partial_{\nu}g_{\sigma\rho}-\partial_{\sigma}g_{\nu\rho}\right).
\end{equation}
That is, treating the connection as an independent variable literally
sets it equal to the Levi\textendash Civita connection on-shell, giving
us the usual formula for the Christoffel symbol. In the field basis
of Ref.~\citep{Cheung:2017kzx}, where $\sqrt{-\det g}\,g^{\mu\nu}=\eta^{\mu\nu}-h^{\mu\nu}$,
treating the connection as an auxiliary field means that perturbative
GR is a purely \emph{cubic} theory.

\part{The Effective Field Theory of Gravity}\label{chap:EFT}

So far, we have focused on the theory of GR proper, a well-defined
classical theory with second-order equations of motion. Even the scattering
amplitudes we computed in Chapter~\ref{chap:amps} were all at tree
level and therefore equivalent to solving classical perturbative equations
of motion order by order in $h_{\mu\nu}$. However, once we start
taking the perturbative description seriously as a quantum theory,
it becomes clear that GR is properly understood as an \emph{effective
field theory }(EFT). 

\section{EFT Primer}

Developed by Ken Wilson and others in the second half of the twentieth
century, EFT is a powerful set of tools for treating a given quantum
field theory as a good approximate description of a system in a certain
energy window, but which breaks down and is replaced by another theory
at high energies~\citep{Wilson:1974mb,Polchinski:1983gv}. The Wilsonian
paradigm\textemdash higher-derivative operators, running of coupling
constants, etc.\textemdash is usually covered in detail in the latter
part of a quantum field theory course, but the concept of EFT is familiar
from everyday life. After all, you don't use molecular physics to
describe how water waves work. Hydrodynamics is an effective description
at length scales much larger than a water molecule. Oftentimes, quantum
field theories are smart enough to tell you when they break down.
For example, if you compute longitudinal $W$ boson scattering without
the Higgs, you find
\begin{equation}
A(WW\rightarrow WW)\propto E^{2}/m_{W}^{2},
\end{equation}
which is $O(1)$ at $E\sim m_{W}$. This violates \emph{perturbative
unitarity}: a divergent transition matrix $T$ (where $S=\mathbbm{1}+iT$)
cannot satisfy $S^{\dagger}S=\mathbbm{1}$. In the standard model,
we say that $W$ boson scattering is unitarized by the Higgs, which
enters at the electroweak scale (at the same order of magnitude as
$m_{W}$) and softens the amplitude via the introduction of new degrees
of freedom. 

An even simpler example is a linear sigma model~\citep{Adams:2006sv},
\begin{equation}
{\cal L}=-\partial_{\mu}\Phi^{\dagger}\partial^{\mu}\Phi-\lambda(|\Phi|^{2}-v^{2})^{2},\label{eq:sigmamodel}
\end{equation}
with $\Phi=(v+h)e^{i\pi/v}$. We have
\begin{equation}
{\cal L}=-\partial_{\mu}\pi\partial^{\mu}\pi-\frac{2}{v}h\partial_{\mu}\pi\partial^{\mu}\pi-\frac{h^{2}}{v^{2}}\partial_{\mu}\pi\partial^{\mu}\pi-\partial_{\mu}h\partial^{\mu}h-m_{h}^{2}h^{2}+\cdots,
\end{equation}
where $m_{h}^{2}=4\lambda v^{2}$. Integrating out $h$\textemdash that
is, performing the path integral over these high-energy modes, which
at tree level amounts to solving its classical equation of motion
perturbatively\textemdash yields an effective Lagrangian,
\begin{equation}
{\cal L}_{{\rm EFT}}\supset\frac{4\lambda}{m_{h}^{4}}(\partial_{\mu}\pi\partial^{\mu}\pi)^{2}.\label{eq:EFTexample}
\end{equation}
Computing scattering amplitudes within the EFT, one finds $A(\pi\pi\rightarrow\pi\pi)\propto(s^{2}+t^{2}+u^{2})/m_{h}^{4}$,
which similarly violates perturbative unitarity at energies of $O(m_{h})$.
However, computing amplitudes in the full theory in Eq.~\eqref{eq:sigmamodel},
one finds better behavior, due to the Higgs propagators, which contain
extra factors of energy in the denominator.

A primary feature of EFT is that, at low energies, the effects of
high-energy, massive states that are inaccessible within the EFT\textemdash i.e.,
``off-shell'' states\textemdash are repackaged as an infinite series
of \emph{higher-dimension operators}. Here, we do not mean higher
spacetime dimension, but higher \emph{mass dimension}, using the particle
physicist's version of dimensional analysis with $\hbar=c=1$. In
the case of gravity, what this will mean is the addition of higher-derivative
operators to the Einstein\textendash Hilbert Lagrangian. Each of these
operators comes with a numerical prefactor\textemdash the\emph{ Wilson
coefficient}\textemdash which one can compute in a given ultraviolet
completion, but which in the EFT is just an unknown coupling:
\begin{equation}
{\cal L}_{{\rm EFT}}\supset\sum_{n\geq D}\sum_{i}\frac{c_{i,n}{\cal O}_{i,n}}{\Lambda^{n-D}},
\end{equation}
where at fixed $n$, the operators ${\cal O}_{i,n}$ have mass dimension
$n$. These higher-derivative operators are sometimes called ``irrelevant,''
distinguishing them from ``relevant'' operators of mass dimension
$<D$ (like mass terms or cubic couplings) and ``marginal'' operators
with mass dimension $=D$. Importantly, the overall size of the Wilson
coefficient, $\propto c_{i,n}/\Lambda^{n-D}$, tells you something
about the expected scale of new physics, as we see in the example
in Eq.~\eqref{eq:EFTexample}. In an EFT, one should only trust calculations
up to a mass scale $\sim\Lambda$ that one obtains by dimensional
analysis and the order-of-magnitude size of the Wilson coefficient;
for the same reason, one should only trust EFT calculations perturbatively
in the Wilson coefficients.\footnote{One can show that, in a gravitational EFT, dimensional analysis is sharp, in the sense that it is forbidden---by arguments involving causality and/or analytic dispersion relations---for the ultraviolet states to be postponed to energies parametrically higher than the naive EFT scale one reads off from the Wilson coefficient. See Camanho, Edelstein, Maldacena, and Zhiboedov~\cite{Camanho:2014apa}, as well as Refs.~\cite{Bellazzini:2015cra,Caron-Huot:2022ugt}.}
The gravitational amplitude in Eq.~\eqref{eq:M4} tells us that we
should expect GR to be replaced by another theory at or below the
Planck scale.

Having laid the EFT groundwork, our next step is to start thinking
about what higher-derivative terms we can add to the Einstein\textendash Hilbert
action in order to build a gravitational EFT.

\section{Higher-Derivative Terms for Gravity}

In a purely gravitational theory, we must build Lorentz invariant
terms entirely out of the Riemann tensor and its derivatives: $R^{2}$,
$R^{\mu\nu}R_{\mu\alpha\beta\gamma}R_{\nu}^{\;\;\alpha\beta\gamma}$,
$(\nabla_{\alpha}R_{\mu\nu\rho\sigma}\nabla^{\alpha}R^{\mu\nu\rho\sigma})^{2}$,
and so on. We are even allowed to use Levi\textendash Civita tensors;
in even $D$, if we use an odd number of Levi\textendash Civita tensors,
then the term is odd under parity, e.g., $R_{\mu\nu\rho\sigma}\widetilde{R}^{\mu\nu\rho\sigma}R_{\alpha\beta\gamma\delta}R^{\alpha\beta\gamma\delta}$,
while with an even number the term can be written in terms of metric
contractions using the identity
\begin{equation}
\epsilon^{\mu_{1}\mu_{2}\cdots\mu_{p}\alpha_{1}\alpha_{2}\cdots\alpha_{D-p}}\epsilon_{\mu_{1}\mu_{2}\cdots\mu_{p}\beta_{1}\beta_{2}\cdots\beta_{D-p}}=-p!(D-p)!\delta_{\beta_{1}}^{[\alpha_{1}}\delta_{\beta_{2}}^{\alpha_{2}}\cdots\delta_{\beta_{D-p}}^{\alpha_{D-p}]},\label{eq:epseps}
\end{equation}
which we can think of as comprising a big determinant of metric tensors.
We will mostly be interested in the parity-even case. The problem
of finding a complete basis of objects built from the Riemann tensor\textemdash that
is to say, enumerating the EFT operators\textemdash at a given order
in derivatives and with a given number of uncontracted indices, and
modulo the Bianchi identities, is a nontrivial problem that depends
on the spacetime dimension, since in low dimension there are various
algebraic redundancies. See Ref.~\citep{Fulling:1992vm} for a thorough
treatment.\footnote{An analogous problem of enumerating an EFT basis for the standard model fields is a difficult one that has attracted recent attention in particle physics, as it is of relevance to bounds on new physics at the Large Hadron Collider~\cite{Grzadkowski:2010es,Durieux:2024zrg,Remmen:2019cyz}.}

\subsection{Gauss\textendash Bonnet and Lovelock}

The Ricci scalar comprising the Einstein\textendash Hilbert action
is second order in derivatives. We must have an even number of derivatives
in order to retain Lorentz invariance, so we should next look at objects
of quartic order in derivatives. The obvious choice $\Box R$ is a
total derivative and therefore does not affect bulk physics. We are
therefore left with three possibilities, namely the quadratic curvature
invariants,
\begin{equation}
R^{2},\;\;R_{\mu\nu}R^{\mu\nu},\;\;\text{and}\;\;R_{\mu\nu\rho\sigma}R^{\mu\nu\rho\sigma}.
\end{equation}
One such combination in particular is known as the \emph{Gauss\textendash Bonnet
term},
\begin{equation}
{\cal G}=R^{2}-4R_{\mu\nu}R^{\mu\nu}+R_{\mu\nu\rho\sigma}R^{\mu\nu\rho\sigma},
\end{equation}
which shows up in the low-energy gravitational EFT of heterotic, bosonic,
and type I string theory. In $D=4$ spacetime dimensions, the Gauss\textendash Bonnet
term is actually a total derivative, and it therefore cannot impact
bulk physics. In fact, the \emph{Chern\textendash Gauss\textendash Bonnet
theorem}~\citep{ChernGB} tells us that
\begin{equation}
\int_{{\cal M}}{\rm d}^{4}x\sqrt{|\det g|}\,{\cal G}=32\pi^{2}\chi({\cal M}),\label{eq:GBX}
\end{equation}
where $\chi$ is the Euler characteristic, a topological invariant
of the manifold (where here the metric on ${\cal M}$ is taken to
be Riemannian, compact, orientable, and boundaryless). We remark in
passing that a couple other terms at quadratic order are sometimes
given names of their own, in addition to the Gauss\textendash Bonnet
term: the \emph{Kretschmann scalar} $R_{\mu\nu\rho\sigma}R^{\mu\nu\rho\sigma}$
and the \emph{Chern\textendash Pontryagin scalar} $R_{\mu\nu\rho\sigma}\widetilde{R}^{\mu\nu\rho\sigma}$,
where $\widetilde{R}_{\mu\nu\rho\sigma}=R_{\mu\nu\alpha\beta}\epsilon_{\;\;\;\;\rho\sigma}^{\alpha\beta}/2$
is the dual of the Riemann tensor. While the latter violates parity
and is also a total derivative in four dimensions, it can be made
dynamical by multiplying it by a pseudoscalar field, forming \emph{dynamical
Chern\textendash Simons gravity}~\citep{Yunes:2009hc}.

The property of the Gauss\textendash Bonnet term in Eq.~\eqref{eq:GBX}
generalizes dramatically to the \emph{Lovelock terms}~\citep{Lovelock:1971yv}.
We first define a generalized Kronecker delta akin to Eq.~\eqref{eq:epseps},
\begin{equation}
\delta_{\nu_{1}\cdots\nu_{p}}^{\mu_{1}\cdots\mu_{p}}=p!\delta_{\nu_{1}}^{[\mu_{1}}\cdots\delta_{\nu_{p}}^{\mu_{p}]}=\left|\begin{array}{ccc}
\delta_{\nu_{1}}^{\mu_{1}} & \cdots & \delta_{\nu_{p}}^{\mu_{1}}\\
\vdots & \ddots & \vdots\\
\delta_{\nu_{1}}^{\mu_{p}} & \cdots & \delta_{\nu_{p}}^{\mu_{p}}
\end{array}\right|,
\end{equation}
where we are avoiding writing this in terms of Levi\textendash Civita
symbols, since we are currently in arbitrary dimension. Then the Lovelock
term of order $n$ is
\begin{equation}
{\cal L}_{n}=\frac{1}{2^{n}}\delta_{\alpha_{1}\beta_{1}\alpha_{2}\beta_{2}\cdots\alpha_{n}\beta_{n}}^{\gamma_{1}\delta_{1}\gamma_{2}\delta_{2}\cdots\gamma_{n}\delta_{n}}R_{\;\;\,\;\;\;\;\;\gamma_{1}\delta_{1}}^{\alpha_{1}\beta_{1}}R_{\;\;\;\;\;\,\;\;\gamma_{2}\delta_{2}}^{\alpha_{2}\beta_{2}}\cdots R_{\;\;\;\;\;\,\;\;\gamma_{n}\delta_{n}}^{\alpha_{n}\beta_{n}},
\end{equation}
for example, ${\cal L}_{0}=1$, ${\cal L}_{1}=R$, ${\cal L}_{2}={\cal G}$,
and so on. One finds that for $n>\lfloor D/2\rfloor$, ${\cal L}_{n}$
vanishes identically by low-dimension identities. See Ref.~\citep{Lachaume:2017edx}
for a discussion. For $D$ even, ${\cal L}_{D/2}$ computes the Euler
characteristic,
\begin{equation}
\int_{{\cal M}}{\rm d}^{D}x\sqrt{|\det g|}\,{\cal L}_{D/2}=\pi^{D/2}2^{D}(D/2)!\,\chi({\cal M}).\label{eq:GBXD}
\end{equation}
In particular, in $D=2$ dimensions, the Ricci scalar $R$ itself
is the Euler density, so GR is purely topological there. 

The Lovelock terms have attracted significant attention since their
equations of motion are, miraculously, purely second order; despite
all of the terms of higher order in the Riemann tensor, one finds
that only up to second derivatives of the metric appear when expanded
out. Lagrangians built in this way are called \emph{Lanczos\textendash Lovelock
models}~\citep{Lanczos:1938sf,Lovelock:1971yv}.

Now, once you add higher-curvature terms that are not of Lovelock
form, you might be worried about \emph{Ostrogradsky ghosts}: degrees
of freedom with pathological kinetic terms that signal an instability
in the equations of motion and a runaway negative direction in the
Hamiltonian. This is a reason that the Lovelock terms are popular
in the first place. For example, expanding an arbitrary combination
of quadratic curvature terms to second order in the graviton, one
finds~\citep{Zwiebach:1985uq}
\begin{equation}
\begin{aligned} & \int{\rm d}^{D}x\,\sqrt{-\det g}\left(R_{\mu\nu\rho\sigma}R^{\mu\nu\rho\sigma}+\alpha R_{\mu\nu}R^{\mu\nu}+\beta R^{2}\right)\\
 & \supset\frac{1}{4}\int{\rm d}^{D}x\left[(\alpha+4)h^{\mu\nu}\Box^{2}h_{\mu\nu}+(\beta-1)h_{\mu}^{\;\;\mu}\Box^{2}h_{\nu}^{\;\;\nu}\right],
\end{aligned}
\end{equation}
which singles out the Gauss\textendash Bonnet term as special in $D$
dimensions. However, as a good effective field theorist, you should
not take these ghosts seriously, for the following reason. All of
the higher-derivative terms we consider in an EFT are not fundamental,
and are therefore not present up to arbitrarily high energies, but
are supplanted by massive degrees of freedom, the ``integrating out''
of which generated the EFT terms in the first place. Invariably, the
ghosts that appear in connection with higher-derivative terms in the
action correspond to modes with energies of order the EFT cutoff~\citep{Burgess:2003jk},
where the effective Lagrangian does not apply anyway. In other words,
working at linear order in the Wilson coefficients and at energies
or length scales within the regime of validity of the EFT, we can
add any higher-derivative terms we like. Indeed, in many realistic
models, nature is not so kind as to give us EFTs with terms as beautiful
as the Lovelock ones.

\subsection{Field redefinitions and one-loop finiteness}

Because we treat EFT effects perturbatively and may therefore add
any arbitrary terms we like without worrying about the derivative
order of the equations of motion, it turns out that we can shuffle
various EFT terms into each other without changing any observable.
This is yet another example of the field redefinition invariance guaranteed
by Haag's theorem, which we used to our advantage in Sec.~\ref{sec:fieldbases}.
At the level of the EFT action, we can make a substitution
\begin{equation}
g_{\mu\nu}\rightarrow g_{\mu\nu}+\alpha R_{\mu\nu}+\beta Rg_{\mu\nu}=g_{\mu\nu}+\Delta g_{\mu\nu}.\label{eq:FD1}
\end{equation}
If we start with a Lagrangian
\begin{equation}
{\cal L}=R+c_{1}R^{2}+c_{2}R_{\mu\nu}R^{\mu\nu}+c_{3}R_{\mu\nu\rho\sigma}R^{\mu\nu\rho\sigma},
\end{equation}
then acting with the perturbative field redefinition in Eq.~\eqref{eq:FD1}
has the effect of sending
\begin{equation}
{\cal L}\rightarrow{\cal L}+\frac{\delta(\sqrt{-\det g}\,{\cal L})}{\sqrt{-\det g}\,\delta g^{\mu\nu}}\Delta g^{\mu\nu}={\cal L}+\left(R_{\mu\nu}-\frac{1}{2}Rg_{\mu\nu}\right)\Delta g^{\mu\nu},
\end{equation}
which simply redefines the Wilson coefficients via
\begin{equation}
\begin{aligned}c_{1} & \rightarrow c_{1}-\frac{\alpha+(D-2)\beta}{2}\\
c_{2} & \rightarrow c_{2}+\alpha\\
c_{3} & \rightarrow c_{3}.
\end{aligned}
\end{equation}
Thus, \emph{any} combination of curvature-squared coefficients can
be brought into a form $\propto{\cal G}$ via a field redefinition.

Now, by dimensional analysis, one would expect one-loop divergences
in $D=4$ to contribute to curvature-squared terms, since four-graviton
scattering at one loop goes like
\begin{equation}
\int\frac{{\rm d}^{4}\ell}{(\ell^{2})^{4}}\times(\text{vertices}).
\end{equation}
Since each vertex comes with two momenta, we see that in the case
of curvature-squared, where we have four external momenta $p$, we
have $(\text{vertices})\sim p^{4}\ell^{4}$, which gives us a net
loop momentum counting like $\int{\rm d}^{4}\ell/\ell^{4}$, which
is log-divergent in the cutoff (or equivalently, $\sim1/\epsilon$
in dimensional regularization). But if you actually compute this one-loop
Feynman diagram, which one can do using the tools we developed in
Chapter~\ref{chap:amps}, one finds that the divergence precisely
cancels! This is exactly because of the field-redefinition transformability
of any curvature-squared contribution into Gauss\textendash Bonnet
and the fact that ${\cal G}$ is a total derivative in $D=4$.

Of course, that cannot be the end of the story, since otherwise quantum
gravity would be simple. As soon as we add matter, one finds divergences
at one loop and thus EFT contributions at fourth order in derivatives.
And indeed, curvature-squared terms are \emph{not} field-redefinition
equivalent to Gauss\textendash Bonnet once we have other fields in
the theory. For example, in Einstein\textendash Maxwell theory, the
subject of Sec.~\ref{sec:EM}, the one-loop divergences were computed
in the 1970s~\citep{Deser:1974cz} in dimensional regularization;
in $4-\epsilon$ dimensions, one finds a $1/\epsilon$ divergence
proportional to $R_{\mu\nu}R^{\mu\nu}$, which means that this operator
runs, with a computable one-loop beta function. As we will see in
Sec.~\ref{sec:EM}, this is equivalent to an $F^{4}$ term under field
redefinitions, and more recently, we have generalized this calculation
to find the beta functions in Einstein\textendash Maxwell theory coupled
to matter fields of all sorts~\citep{Arkani-Hamed:2021ajd}. 

Even in pure gravity, a two-loop contribution generates the Riemann-cubed
EFT term $R_{\mu\nu}^{\;\;\;\;\rho\sigma}R_{\rho\sigma}^{\;\;\;\;\alpha\beta}R_{\alpha\beta}^{\;\;\;\;\mu\nu}$,
as shown in Ref.~\citep{Goroff:1985sz}. We note in passing that
the cubic Riemann term is also generated by integrating out massive
matter at one loop. Its Wilson coefficient is~\citep{Goon:2016mil}
\begin{equation}
\frac{1}{30240(4\pi)^{2}}\sum\left(\frac{1}{m_{{\rm s}}^{2}}-\frac{4}{m_{{\rm f}}^{2}}+\frac{3}{m_{{\rm v}}^{2}}\right),
\end{equation}
summed over the masses $m_{{\rm s}}$, $m_{{\rm f}}$, $m_{{\rm v}}$
of scalars, Dirac fermions, and vectors present in the theory. This
particular combination vanishes for massive supermultiplets, as expected
since the Riemann-cubed operator is forbidden in supersymmetric theories~\citep{Camanho:2014apa}.\footnote{Supersymmetric Ward identities imply that the all-plus graviton amplitude is forbidden in supersymmetric theories~\cite{Elvang:2013cua}, and in Eq.~\eqref{eq:allplus} we saw that the Riemann-cubed operator would generate a nonzero all-plus amplitude.}

\subsection{Gravitational EFT terms in string theory}\label{sec:quartic}

The most celebrated and successful theory of quantum gravity is string
theory. Research into whether it is provably unique is ongoing~\citep{Cheung:2025tbr}.
From the EFT point of view, a defining feature of string theory is
that it ultraviolet-completes the gravitational amplitudes, e.g.,
in Eq.~\eqref{eq:M4}, making them better behaved at high energies.
For example, in type II superstring theory\textemdash where the graviton
is described as a mode of the closed string\textemdash Eq.~\eqref{eq:M4}
is replaced by the \emph{Virasoro\textendash Shapiro amplitude}~\citep{Virasoro:1969me,Shapiro:1970gy},
\begin{equation}
{\cal M}_{{\rm VS}}=-\frac{\alpha'{}^{3}\kappa^{2}{\cal R}^{4}}{64}\frac{\Gamma\left(-\frac{\alpha'}{4}s\right)\Gamma\left(-\frac{\alpha'}{4}t\right)\Gamma\left(-\frac{\alpha'}{4}u\right)}{\Gamma\left(1+\frac{\alpha'}{4}s\right)\Gamma\left(1+\frac{\alpha'}{4}t\right)\Gamma\left(1+\frac{\alpha'}{4}u\right)}.\label{eq:VS}
\end{equation}
This amplitude describes the exchange of an infinite tower of higher-spin
particles, with masses $m_{n}^{2}=4n/\alpha'$ and spins going from
$0$ up to $2n+2$ at level $n=0,\ldots,\infty$ enumerating the modes
of the string. The amazing feat accomplished by the string amplitude
in Eq.~\eqref{eq:VS} is to improve the high-energy behavior: while
the large-$s$, fixed-$t$ limit (known as the \emph{Regge limit})
of the pure GR amplitude goes like $s^{2}/t$, the Regge limit of
the string amplitude goes like $s^{2+\frac{1}{2}\alpha't}/t$ at small
$t$, so for $t<0$ the amplitude falls off slightly faster than $s^{2}$,
as one expects by causality arguments~\citep{Haring:2022cyf}. The
improvement is even more dramatic in the high-energy, fixed-angle
limit, called \emph{hard scattering}. Using that the scattering angle
is given by $\cos\theta=1+\frac{2t}{s}$, for gravity one has ${\cal M}_{4}\sim s$
in the hard limit (suppressing the form of the $\theta$-dependence),
while the Virasoro-Shapiro amplitude is exponentially soft: ${\cal M}_{{\rm VS}}\sim se^{-\alpha's\,f(\theta)}$
for some function $f(\theta)>0$ for physical angles. Expanding at
low energies, we see that the amplitude contains corrections to GR,
\begin{equation}
{\cal M}_{{\rm VS}}=\frac{\kappa^{2}{\cal R}^{4}}{stu}+\frac{\alpha'{}^{3}\kappa^{2}}{32}\zeta(3){\cal R}^{4}+\frac{\alpha'{}^{5}\kappa^{2}}{1024}\zeta(5){\cal R}^{4}(s^{2}+t^{2}+u^{2})+\cdots,\label{eq:VSexp}
\end{equation}
which means that we have EFT terms added to GR starting at quartic
order in the Riemann tensor.

Let us enumerate a basis of the quartic Riemann operators, demanding
parity invariance. The number of independent operators is dimension-dependent.
In $D=4$, we have just two: $(R_{\mu\nu\rho\sigma}R^{\mu\nu\rho\sigma})^{2}$
and $(R_{\mu\nu\rho\sigma}\widetilde{R}^{\mu\nu\rho\sigma})^{2}$.
In $D\geq8$, we have seven independent operators (one combination
of which is a total derivative in $D=8$ but is dynamical for $D\geq9$).
A basis is given in Ref.~\citep{Fulling:1992vm}. Defining ${\cal K}=R_{\mu\nu\rho\sigma}R^{\mu\nu\rho\sigma}$,
${\cal K}_{\mu\nu}=R_{\alpha\beta\gamma\mu}R_{\;\;\;\;\;\;\nu}^{\alpha\beta\gamma}$,
${\cal K}_{\mu\nu\rho\sigma}=R_{\mu\nu\alpha\beta}R_{\;\;\;\;\rho\sigma}^{\alpha\beta}$,
${\cal Q}_{\mu\nu\rho\sigma}=R_{\mu\;\;\nu}^{\;\;\alpha\;\;\beta}R_{\rho\alpha\sigma\beta}$,
we have
\begin{equation}
\begin{aligned}O_{1} & ={\cal K}^{2}, & \qquad &  & O_{2} & ={\cal K}_{\mu\nu}{\cal K}^{\mu\nu}, & \qquad &  & O_{3} & ={\cal K}_{\mu\nu\rho\sigma}{\cal K}^{\mu\nu\rho\sigma},\\
O_{4} & ={\cal K}_{\mu\nu\rho\sigma}{\cal K}^{\mu\rho\nu\sigma}, &  &  & O_{5} & ={\cal K}_{\mu\nu\rho\sigma}{\cal Q}^{\mu\rho\nu\sigma}, &  &  & O_{6} & ={\cal Q}_{\mu\nu\rho\sigma}{\cal Q}^{\mu\nu\rho\sigma},\\
O_{7} & ={\cal Q}_{\mu\nu\rho\sigma}{\cal Q}^{\rho\mu\sigma\nu}.
\end{aligned}
\end{equation}
Using Eq.~\eqref{eq:epseps}, in four dimensions one has $(R_{\mu\nu\rho\sigma}\widetilde{R}^{\mu\nu\rho\sigma})^{2}=4(O_{2}-O_{3})=4(2O_{4}-O_{2})$,
etc., up to terms containing the Ricci tensor, which can be removed
by field redefinition.

Just as the Riemann-cubed operator is forbidden in supersymmetric
theories, so, too, are certain combinations at quartic order in the
Riemann tensor disallowed. In fact, the only permissible supersymmetric
operators at fourth order in the curvature are defined in terms of
a special $t_{8}$ tensor (a complicated combination of products of
metric tensors given in Ref.~\citep{Schwarz:1982jn}), along with
the ten-dimensional Levi\textendash Civita tensor. In terms of our
basis above, the three supersymmetric options are~\citep{deRoo:1992sm,Tseytlin:1995bi,Bellazzini:2015cra}:
\begin{equation}
\begin{aligned}t_{8}t_{8}R^{4}\propto O_{A} & =O_{1}-16O_{2}+2O_{3}-32O_{5}+16O_{6}+32O_{7}\\
t_{8}(R^{2})^{2}\propto O_{B} & =-O_{1}+8O_{2}-2O_{3}+4O_{4}\\
\epsilon_{10}\epsilon_{10}R^{4}\propto O_{C} & =O_{A}+16O_{4}-64O_{7},
\end{aligned}
\end{equation}
modding out by terms containing the Ricci tensor. Matching between
the EFT limit of string amplitudes\textemdash e.g., the Virasoro\textendash Shapiro
amplitude in Eq.~\eqref{eq:VSexp}\textemdash and the low-energy EFT
operators has been done, and one finds that the type II string~\citep{Gross:1986iv,Gross:1986mw,Kikuchi:1986rk}
has a gravitational EFT going like
\begin{equation}
\Delta{\cal L}_{\text{type II}}\supset\zeta(3)\left(O_{A}-O_{C}\right)+\cdots.
\end{equation}
Similarly, for the heterotic string~\citep{Gross:1986mw,Kikuchi:1986rk}
(or the type I dual~\citep{Tseytlin:1995bi,BBS}), one has
\begin{equation}
\Delta{\cal L}_{\text{heterotic}}\supset\zeta(3)\left(O_{A}-O_{C}\right)+O_{B}+\cdots,
\end{equation}
while for the bosonic string~\citep{Jack:1988sw,Jack:1989vp}, which
is non-supersymmetric, one finds
\begin{equation}
\Delta{\cal L}_{\text{bosonic}}\supset\zeta(3)\left(O_{A}-O_{C}\right)+16\left(-O_{1}+10O_{2}+O_{4}\right)+\cdots.
\end{equation}
While as we have seen the curvature-squared term does not appear in
type II string theory, it does appear, in the form of the Gauss\textendash Bonnet
term and with positive coefficient~\citep{Cheung:2016wjt}, in the
EFT of the bosonic~\citep{Zwiebach:1985uq}, heterotic~\citep{Gross:1986mw},
and type I string~\citep{Tseytlin:1995bi}.

\section{Einstein\textendash Maxwell EFT}\label{sec:EM}

We now want to start adding matter to the gravitational EFT. A good
place to start is electromagnetism, i.e., the Einstein\textendash Maxwell
EFT, which describes a photon and a graviton interacting through higher-dimension
operators. Indeed, if you integrated out all massive states, this
is literally the EFT of the universe at extremely low energies. For
the photon, one gets $F^{4}$ terms, which indeed are present and
generated with Wilson coefficients $\propto(e/m)^{4}$ in quantum
electrodynamics after integrating out the electron at one loop; this
is known as the \emph{Euler\textendash Heisenberg Lagrangian}~\citep{Heisenberg:1936nmg}.
The Einstein\textendash Maxwell EFT is thus a generalized version
of Euler\textendash Heisenberg that includes gravity.

\subsection{Lagrangian and field redefinitions}

The leading higher-derivative contributions to the Einstein\textendash Maxwell
Lagrangian appear at fourth order in the derivative expansion:
\begin{equation}
\begin{aligned}{\cal L}= & \,\frac{1}{2\kappa^{2}}R-\frac{1}{4}F_{\mu\nu}F^{\mu\nu}+\Delta{\cal L}\\
\Delta{\cal L}= & \,\phantom{{+}}c_{1}R^{2}+c_{2}R_{\mu\nu}R^{\mu\nu}+c_{3}R_{\mu\nu\rho\sigma}R^{\mu\nu\rho\sigma}\\
 & +c_{4}RF_{\mu\nu}F^{\mu\nu}+c_{5}R_{\mu\nu}F^{\mu\rho}F_{\;\;\rho}^{\nu}+c_{6}R_{\mu\nu\rho\sigma}F^{\mu\nu}F^{\rho\sigma}\\
 & +c_{7}F_{\mu\nu}F^{\mu\nu}F_{\rho\sigma}F^{\rho\sigma}+c_{8}F_{\mu\nu}F^{\nu\rho}F_{\rho\sigma}F^{\sigma\mu}.
\end{aligned}
\label{eq:EinMax}
\end{equation}
One finds that any terms containing explicit $\nabla$ are at higher
order than fourth in derivatives, or are pure-current terms containing
$\nabla_{\mu}F^{\mu\nu}$ (which can be removed at this order via
field redefinition in the absence of charged matter in our spacetime),
or trivialize using the Bianchi identity $\nabla_{[\mu}F_{\nu\rho]}=0$,
or can be rewritten in terms of the Riemann tensor.

Not all of the terms in Eq.~\eqref{eq:EinMax} are independent. We
can again field-redefine terms to relate them to each other~\citep{Cheung:2018cwt}:
\begin{equation}
\begin{aligned}g_{\mu\nu} & \rightarrow g_{\mu\nu}+\Delta g_{\mu\nu}\\
\Delta g_{\mu\nu} & =r_{1}R_{\mu\nu}+r_{2}Rg_{\mu\nu}+8\pi Gr_{3}F_{\mu\rho}F_{\nu}^{\;\;\rho}+8\pi Gr_{4}F_{\rho\sigma}F^{\rho\sigma}g_{\mu\nu},
\end{aligned}
\label{eq:FD2}
\end{equation}
under which
\begin{equation}
\Delta{\cal L}\rightarrow\Delta{\cal L}+\frac{1}{16\pi G}\left[R_{\mu\nu}-\frac{1}{2}Rg_{\mu\nu}-8\pi G\left(F_{\mu\rho}F_{\nu}^{\;\;\rho}-\frac{1}{4}F_{\rho\sigma}F^{\rho\sigma}g_{\mu\nu}\right)\right]\Delta g^{\mu\nu},
\end{equation}
which has the effect of redefining the Wilson coefficients. For convenience,
let us define $d_{1,2,3}=8\pi G\,c_{1,2,3}$, $d_{4,5,6}=c_{4,5,6}$,
and $d_{7,8}=c_{7,8}/8\pi G$. Then
\begin{equation}
d_{i}\rightarrow d_{i}+\Delta_{ij}r_{j},
\end{equation}
where
\begin{equation}
\Delta_{ij}=\left(\begin{array}{cccc}
-\frac{1}{4} & -\frac{D-2}{4} & 0 & 0\\
\frac{1}{2} & 0 & 0 & 0\\
0 & 0 & 0 & 0\\
\frac{1}{8} & \frac{D-4}{8} & -\frac{1}{4} & -\frac{D-2}{4}\\
-\frac{1}{2} & 0 & \frac{1}{2} & 0\\
0 & 0 & 0 & 0\\
0 & 0 & \frac{1}{8} & \frac{D-4}{8}\\
0 & 0 & -\frac{1}{2} & 0
\end{array}\right).
\end{equation}
This leaves us with four field-redefinition invariant combinations:
\begin{equation}
\begin{aligned}d_{0} & =\frac{1}{4}(D-3)(D-4)^{2}d_{1}+\frac{1}{4}(D-3)(2D^{2}-11D+16)d_{2}\\
 & \;\;+\frac{1}{2}(2D^{3}-16D^{2}+45D-44)d_{3}+\frac{1}{2}(D-2)(D-3)(D-4)d_{4}\\
 & \;\;+\frac{1}{2}(D-2)(D-3)^{2}(d_{5}+d_{6})+(D-2)^{2}(D-3)\left(d_{7}+\frac{1}{2}d_{8}\right),\\
d_{3},\;\;d_{6}, & \;\;{\rm and}\\
d_{9} & =d_{2}+d_{5}+d_{8}.
\end{aligned}
\label{eq:ds}
\end{equation}
These are the \emph{only} physically meaningful combinations. Any
gauge-invariant observable\textemdash a black hole entropy, a scattering
amplitude, or anything else\textemdash computed within the EFT must
be expressible in terms of $d_{0,3,6,9}$, since otherwise it can
be field-redefined away to zero. 

Let us now restrict to $D=4$. Defining the dual field strength $\widetilde{F}_{\mu\nu}=\epsilon_{\mu\nu\rho\sigma}F^{\rho\sigma}/2$,
the two $F^{4}$ terms can be written more symmetrically in terms
of $(F_{\mu\nu}F^{\mu\nu})^{2}$ and $(F_{\mu\nu}\widetilde{F}^{\mu\nu})^{2}$
via the nice relation
\begin{equation}
(F_{\mu\nu}\widetilde{F}^{\mu\nu})^{2}=4F_{\mu\nu}F^{\nu\rho}F_{\rho\sigma}F^{\sigma\mu}-2(F_{\mu\nu}F^{\mu\nu})^{2},\label{eq:useful}
\end{equation}
which one can derive using Eq.~\eqref{eq:epseps}. In four dimensions,
the contributions to the Einstein\textendash Maxwell Lagrangian from
integrating out massive charged matter at one loop have been computed
explicitly (see Ref.~\citep{Horowitz:2024dch} and refs therein):
\begin{equation}
\begin{aligned}(c_{4},c_{5},c_{6}) & =\frac{q^{2}}{576\pi^{2}m^{2}}\times\left(1,-\frac{26}{5},\frac{2}{5}\right)\\
(c_{7},c_{8}) & =\frac{q^{4}}{576\pi^{2}m^{4}}\times\left(-1,\frac{14}{5}\right)
\end{aligned}
\label{eq:cf}
\end{equation}
in the case of a massive fermion, and
\begin{equation}
\begin{aligned}(c_{4},c_{5},c_{6}) & =\frac{q^{2}}{576\pi^{2}m^{2}}\times\left(-\frac{1}{2},-\frac{2}{5},-\frac{1}{5}\right)\\
(c_{7},c_{8}) & =\frac{q^{4}}{576\pi^{2}m^{4}}\times\left(\frac{1}{8},\frac{1}{10}\right)
\end{aligned}
\label{eq:cs}
\end{equation}
in the case of a massive scalar. The coefficients of $c_{1,2,3}$,
which would go like $q^{0}/m^{0}$, are generated by unknown quantum
gravity effects. Happily, for most realistic charged matter, $q/m\gg1/m_{{\rm Pl}}$,
and so $c_{7,8}$ dominate over everything else; we will discuss this
observation again later in the context of the Weak Gravity Conjecture.

\subsection{Gravitational birefringence and positivity bounds}\label{sec:birefringence}

Higher-derivative terms clearly affect the equations of motion, in
a manner that is at first blush extremely complicated. However, recall
that\textemdash from the EFT perspective\textemdash these higher-derivative
terms are small deformations of the original two-derivative equations
of motion, so we can handle their effects in a principled, perturbative
manner. A good place to start is asking about the dispersion relation,
in the usual classical sense: the speed of fluctuations of propagating
degrees of freedom. Let's focus on the photon.

Even without gravity, we see that the $F^{4}$ terms impact the speed
of propagation of a photon in an electromagnetic background $\bar{F}_{\mu\nu}$.
Let us work in the basis $\Delta{\cal L}=c\,(F_{\mu\nu}F^{\mu\nu})^{2}+\tilde{c}\,(F_{\mu\nu}\widetilde{F}^{\mu\nu})^{2}$.
Suppose we have a photon with some momentum $k_{\mu}$ and (possibly
complex) polarization $\varepsilon_{\mu}$ in Lorenz gauge and with
unit normalization, so $k_{\mu}\varepsilon^{\mu}=0$ and $\varepsilon^{\mu}\varepsilon_{\mu}^{*}=1$.
In the geometric-optics limit, where the length scale associated with
$\bar{F}_{\mu\nu}$ is much longer than the wavelength implied by
$k_{\mu}$, we can describe the propagation of a photon via an effective
metric that we can compute straightforwardly from the Lagrangian.
Working in vierbein coordinates\footnote{We will have much more to say about vierbeins in Chapter~\ref{chap:forms}.}
with $\eta_{ab}=e_{a}^{\mu}e_{b}^{\nu}g_{\mu\nu}$, we have $k_{a}=(k_{0},{\bf k})$,
and the speed of the fluctuation is $v=k_{0}/|{\bf k}|$. We can compute
this speed by recasting the equation of motion, for a perturbative
photon $\sim\varepsilon_{\mu}e^{ikx}$, as an effective metric,
\begin{equation}
k_{a}k_{b}\eta_{{\rm eff}}^{ab}=0,
\end{equation}
where by a simple perturbative calculation, as we found in Ref.~\citep{Cheung:2014ega},
\begin{equation}
\eta_{{\rm eff}}^{ab}=\eta^{ab}-32\left(c\,\overline{F^{ac}F^{bd}}+\tilde{c}\overline{\widetilde{F}^{ac}\widetilde{F}^{bd}}\right)\varepsilon_{c}^{*}\varepsilon_{d}.
\end{equation}
We see that a nontrivial electromagnetic background generates \emph{birefringence}:
a direction dependent difference in the speed that depends on the
polarization. If we take ${\bf k}$ to point in the $z$-direction
and $\varepsilon_{\mu}$ to point in the $y$-direction, then
\begin{equation}
v=\frac{k_{0}}{|{\bf k}|}=1-16\left[c\,(B_{x}-E_{y})^{2}+\tilde{c}(E_{x}+B_{y})^{2}\right].
\end{equation}
Notably, only if $c,\widetilde{c}\geq0$ is $v$ guaranteed to be
$\leq1$. In reasonable ultraviolet completions, this is indeed the
case, as one can check from Eqs.~\eqref{eq:cf} and \eqref{eq:cs}
with the help of Eq.~\eqref{eq:useful}. Were one of $c$ or $\widetilde{c}$
to be $<0$, one could construct electromagnetic backgrounds in which
$v>1$ in a local lab frame, and then boosting such backgrounds past
each other, create a closed signal trajectory into the past. This
is obviously unhealthy for our cherished notions of causality in physics
and hints at something deeper going on that prevents signs of Wilson
coefficients from taking on certain values. Given some field content
and symmetries, one might have imagined that the space of all EFTs
can be constructed simply by writing down the minimal basis of higher-dimension
operators (modulo field redefinitions) and assigning some arbitrary
Wilson coefficient to each one. However, as we have seen, it turns
out that not just anything goes. There are choices of couplings\textemdash signs
or relative sizes of certain combinations of the Wilson coefficients\textemdash that
are forbidden in any healthy ultraviolet completion. The task of mapping
the allowed space of EFTs is broadly known as placing \emph{positivity
bounds}, which now comprises a large program ranging from phenomenological
applications~\citep{Remmen:2019cyz} to quantum gravity~\citep{Bellazzini:2015cra}.
Harkening back to the S-matrix bootstrap program of the 1960s, the
modern positivity bounds program~\citep{Arkani-Hamed:2020blm} was
initiated by Adams, Arkani-Hamed, Dubovsky, Nicolis, and Rattazzi
in Ref.~\citep{Adams:2006sv}. They showed that basic precepts expected
to be true in any consistent theory\textemdash namely unitarity of
quantum mechanics, locality in the sense of the analytic structure
of scattering amplitudes, and causality of signal propagation\textemdash place
constraints on Wilson coefficients. Indeed, one can place positivity
bounds on the quartic Riemann terms we investigated in Sec.~\ref{sec:quartic},
which induce gravitational birefringence in various backgrounds~\citep{Gruzinov:2006ie},
and we generalized these bounds on gravitational EFT terms using analytic
dispersion relations in Ref.~\citep{Bellazzini:2015cra}; indeed,
all of these positivity bounds are obeyed by string theory (e.g.,
Eq.~\eqref{eq:VSexp}), as must be the case.\footnote{Bounding the coefficient of Gauss--Bonnet is more challenging, since the $O(s^2)$ term it induces in the amplitude competes with the $G s^2/t$ term from ordinary GR. Placing bounds on this term, such as those we found in Ref.~\cite{Caron-Huot:2022ugt}, requires additional assumptions. Such $t$-channel singularities are an indelible challenge in bounding gravitational scattering at fourth order in derivatives~\cite{Caron-Huot:2022ugt}.}

What about adding gravity? Let's turn off the background electromagnetic
field and just consider purely gravitational backgrounds, e.g., light
traveling in a Schwarzschild or Kerr spacetime. This situation was
first considered in Ref.~\citep{Drummond:1979pp}. There, the correction
that matters is $\Delta{\cal L}=c_{6}R_{\mu\nu\rho\sigma}F^{\mu\nu}F^{\rho\sigma}$,
which induces the following correction to the effective metric:
\begin{equation}
\eta_{{\rm eff}}^{ab}=\eta^{ab}-8c_{6}\bar{R}^{acbd}\varepsilon_{c}^{*}\varepsilon_{d}.
\end{equation}
Let's input the Schwarzschild metric here and compute $v$ at $O(c_{6})$.
We find that radial photons have unmodified speed, which is reassuring
for the horizon remaining well defined. On the other hand, photons
propagating tangent to the horizon have speed
\begin{equation}
v=1-\frac{12Mc_{6}\cos2\chi}{r^{3}},
\end{equation}
where $\chi$ is the angle between the polarization vector and the
horizon. That is, transverse photons with polarizations that are also
transverse have $\Delta v=-12Mc_{6}/r^{3}$, while those with radial
polarization have $\Delta v=12Mc_{6}/r^{3}$. This is an example of
\emph{gravitational birefringence}: spacetime itself is acting as
a medium with index of refraction that depends on the direction and
polarization of the beam of light. Notably, regardless of the sign
of $c_{6}$, there will be some photons for which the speed is $>1$
as measured in a lab frame! This disturbing phenomenon is present
in the standard model, where this operator is generated dominantly
by virtual electron loops interacting with two photons and a graviton,
with Wilson coefficient given in Eq.~\eqref{eq:cf}. One finds
\begin{equation}
\Delta v\simeq5.8\times10^{-30}\times\left(\frac{r_{S}}{r}\right)\times\left(\frac{1\;{\rm meter}}{r}\right)^{2},\label{eq:Dv}
\end{equation}
so at the surface of the Earth, $\Delta v\simeq2\times10^{-52}$,
and even at the surface of a stellar-mass black hole, $\Delta v\simeq7\times10^{-37}$.
At that latter speed, it would take around 360 million years for a
light beam to gain an advance of just one electron Compton wavelength
($\sim2.4\times10^{-12}$ meters) compared to one with $v=1$. Nonetheless,
should you be worried about the fate of causality, have no fear. Recall
that in order to actually send a signal back using superluminality
in one frame, you need two such frames rapidly boosted past each other,
which in this case requires two black holes at high relative boost.
Building such a system, one would find that gravitational time dilation
would more than make up for the time advance in Eq.~\eqref{eq:Dv}.

\subsection{Photon-graviton mixing}\label{sec:mixing}

While we are on the subject of the dynamics of photons and gravitons,
let us examine an interesting phenomenon that occurs in the pure Einstein\textendash Maxwell
theory, even before we take into account any EFT effects at all: photon-graviton
conversion, also called the \emph{Gertsenshte\u{\i}n effect}~\citep{Gertsenshtein}.
When we turn on an electromagnetic field, the Maxwell kinetic term
causes the photon and graviton to undergo kinetic mixing. This is
allowed because the missing angular momentum to convert between a
spin-one and spin-two particle can be supplied by the background electromagnetic
field. We can see this by simply expanding $\sqrt{-\det g}\,F_{\mu\nu}F^{\mu\nu}$
in photons and gravitons, where $g_{\mu\nu}=\eta_{\mu\nu}+h_{\mu\nu}$
and $F_{\mu\nu}=\bar{F}_{\mu\nu}+f_{\mu\nu}$:
\begin{equation}
\sqrt{-\det g}\,F_{\mu\nu}F^{\mu\nu}\supset h_{\mu}^{\;\;\mu}f_{\nu\rho}\bar{F}^{\nu\rho}-4h^{\mu\nu}f_{\mu\rho}\bar{F}_{\nu}^{\;\;\rho}.
\end{equation}
One can compute the transition probability by taking the Einstein\textendash Maxwell
equations, linearizing them in the presence of a background electromagnetic
field, and decoupling the eigenmodes. In amplitudes language, we have
a triple coupling between the background (i.e., soft) photon, the
propagating photon, and the propagating graviton. Using the canonical
graviton normalization,
\begin{equation}
{\cal M}_{\gamma\rightarrow h}=2i\kappa\epsilon^{\mu\nu}\varepsilon_{\mu}k_{\rho}\bar{F}_{\nu}^{\;\;\rho}.
\end{equation}
Suppose our photon is polarized along the $y$-direction and propagating
in the $z$-direction with energy $\omega$, and we have a magnetic
field $B$ in the $x$-direction. Then we find $|{\cal M}_{\gamma\rightarrow h}|=\sqrt{16\pi G}B\omega$.
This ${\cal M}$ is the off-diagonal element in our wave equation,
\begin{equation}
(\omega^{2}+\nabla^{2})\left(\begin{array}{c}
\Psi_{\gamma}\\
\Psi_{h}
\end{array}\right)=\left(\begin{array}{cc}
0 & {\cal M}\\
{\cal M}^{*} & 0
\end{array}\right)\left(\begin{array}{c}
\Psi_{\gamma}\\
\Psi_{h}
\end{array}\right).
\end{equation}
If our wave function $\Psi$ is modeled as $\propto e^{i\omega z}\psi(z)$
for $\psi$ some slowly-varying envelope parameterizing conversion
among photons and gravitons, we have $(\omega^{2}+\nabla^{2})\Psi_{\gamma}\rightarrow2ie^{i\omega z}\omega\psi'(z)$.
Thus, $|\psi_{h}'(z)|=\left|{\cal M}/2\omega\right|\left|\psi_{\gamma}(z)\right|$,
so at leading order,
\begin{equation}
P_{\gamma\rightarrow h}=4\pi GB^{2}L^{2}\simeq8.3\times10^{-38}\times\left(\frac{B}{1\;{\rm Tesla}}\right)^{2}\times\left(\frac{L}{1\;{\rm meter}}\right)^{2}.
\end{equation}
This is a small effect, to be sure, but an important theoretical demonstration
of the reality of the graviton. A precisely analogous calculation
applies for kinetic mixing between the conjectured axion and the photon
in the presence of a magnetic field\textemdash a subject of active
dark matter experiments\textemdash and a similar calculation applies
for neutrino mixing among flavor eigenstates.

\subsection{Wald entropy}\label{sec:Waldentropy}

Higher-order terms in the gravitational action change the entropy
of the black hole in two ways. First, they deform the Einstein equations
and therefore induce small corrections to the solutions to those equations,
i.e., to the metric, so that the black hole solutions are no longer
precisely Schwarzschild, Kerr, and so on. Furthermore, even as a functional
of the geometry, the correct entropy to associate with a black hole
in a gravitational EFT is not simply its area. The reason why this
must be can be seen from our discussion of field redefinitions. Shifting
$g_{\mu\nu}$ as in Eq.~\eqref{eq:FD2} changes the area of the black
hole at linear order in the Wilson coefficients; in the EFT, area
itself is no longer a good gauge-invariant operator, unless we specify
a particular metric frame.\footnote{This is analogous to the issue of conformal transformations of the metric, which we will explore later.}
Additionally, the Bekenstein\textendash Hawking entropy defined in
terms of the area no longer obeys the first law in Eq.~\eqref{eq:firstlaw}
for these EFT-corrected solutions.

A solution to this issue was found by Wald; in a beautiful paper~\citep{Wald:1993nt},
and in following work with Iyer~\citep{Iyer:1994ys}, it was demonstrated
that the properly EFT-generalized entropy is given by the following
\emph{Wald entropy}:
\begin{equation}
S_{{\rm Wald}}=-2\pi\oint_{\sigma}{\rm d}^{D-2}x\,\sqrt{\det\gamma}\frac{\delta{\cal L}}{\delta R_{\mu\nu\rho\sigma}}\epsilon_{\mu\nu}\epsilon_{\rho\sigma}.\label{eq:Wald}
\end{equation}
Let us unpack Eq.~\eqref{eq:Wald}. We consider a stationary black
hole spacetime, with Killing vector $K^{\mu}$ that vanishes on a
bifurcation surface $\sigma$, where the future and past event horizons
meet. Here, $K^{\mu}=(\partial_{t})^{\mu}+\cdots$, where $(\partial_{t})^{\mu}$
is the asymptotically timelike Killing vector with asymptotically
unit norm, and $+\cdots$ indicates any angular contributions on the
horizon. The induced metric on $\sigma$ is $\gamma$. We define the
surface gravity $\kappa$ as in Eq.~\eqref{eq:surfacegrav}, and we
define a binormal $\epsilon_{\mu\nu}$ to the horizon via $\nabla_{\mu}K_{\nu}=\kappa\,\epsilon_{\mu\nu}$,
which has normalization $\epsilon_{\mu\nu}\epsilon^{\mu\nu}=-2$.
The crucial part of Eq.~\eqref{eq:Wald} is that we treat the Riemann
tensor as an independent field in the effective action, with respect
to which we can compute a variational derivative.

The Wald entropy can be shown to be the unique object satisfying the
first law of black hole mechanics in Eq.~\eqref{eq:firstlaw} for
EFT-corrected black holes. It will automatically be field-redefinition
invariant, i.e., holding the Komar mass, charge, etc.~fixed, the
shift in entropy under Eq.~\eqref{eq:FD2} can be written purely in
terms of the invariant combinations of Wilson coefficients in Eq.~\eqref{eq:ds}~\citep{Cheung:2018cwt,Cheung:2019cwi}.
In the case where ${\cal L}$ is just the Einstein\textendash Hilbert
action plus matter, one finds that Eq.~\eqref{eq:Wald} reduces to
the Bekenstein\textendash Hawking entropy of $A/4G$.

At this point, you may be asking the natural question of what Wald's
entropy in Eq.~\eqref{eq:Wald} means for holographic entropy, which
we discussed in Sec.~\ref{sec:holography}. In particular, the RT
and HRT formulas from Sec.~\ref{sec:RT} nicely gave the entropy of
a subregion of the boundary theory, dual to a given bulk region, as
equal to $1/4G$ times the area of some minimal surface subtending
the bulk region (with appropriate covariant generalization in the
HRT case). Surely this generalizes to something analogous to Wald's
formula if we consider a holographic bulk theory containing higher-derivative
terms in the gravitational EFT? And indeed it does. As shown by Dong~\citep{Dong:2013qoa},
the area in RT/HRT is replaced with
\begin{equation}
\begin{aligned}S & =2\pi\int{\rm d}^{D-2}x\sqrt{\det q}\biggl\{-\frac{\delta{\cal L}}{\delta R_{\mu\nu\rho\sigma}}\epsilon_{\mu\nu}\epsilon_{\rho\sigma}+\sum_{\alpha}\left(\frac{\delta^{2}{\cal L}}{\delta R_{\mu_{1}\nu_{1}\rho_{1}\sigma_{1}}\delta R_{\mu_{2}\nu_{2}\rho_{2}\sigma_{2}}}\right)_{\alpha}\frac{2K_{\beta\nu_{1}\sigma_{1}}K_{\delta\nu_{2}\sigma_{2}}}{q_{\alpha}+1}\times\\
 & \qquad\qquad\qquad\qquad\qquad\times\left[(n_{\mu_{1}\mu_{2}}\epsilon_{\rho_{1}\rho_{2}}+\epsilon_{\mu_{1}\mu_{2}}n_{\rho_{1}\rho_{2}})\epsilon^{\beta\delta}-(n_{\mu_{1}\mu_{2}}n_{\rho_{1}\rho_{2}}+\epsilon_{\mu_{1}\mu_{2}}\epsilon_{\rho_{1}\rho_{2}})n^{\beta\delta}\right]\biggr\},
\end{aligned}
\label{eq:Dong}
\end{equation}
providing a consistent~\citep{Dong:2023bax} EFT definition of holographic
entropy. Here, $\epsilon_{\mu\nu}$ is the binormal along the two
directions orthogonal to our surface, and $n_{\mu\nu}$ is the induced
metric there, $n_{\mu\nu}=g_{\mu\nu}-q_{\mu\nu}$ for $q_{\mu\nu}$
the induced metric on our codimension-two surface defined in Eq.~\eqref{eq:indq}.
The extrinsic curvature is $K_{\rho\mu\nu}=-q_{\mu}^{\;\;\alpha}q_{\nu}^{\;\;\beta}\nabla_{\alpha}q_{\rho\beta}$.\footnote{For each term in the second variation in Eq.~\eqref{eq:Dong}, indexed by $\alpha$, the constant $q_\alpha$ is an anomaly coefficient that characterizes how that term depends on the warp factor of the regularized cone, in the replica construction of the R\'enyi entropy. That is, if we write ${\rm d}s^2 = e^{2A}({\rm d}\rho^2 + \rho^2 {\rm d}\tau^2) + (g_{ij} + 2K_{aij}x^a){\rm d}y^i {\rm d}y^j+\cdots$, then we read off the $A$-dependence for each $\alpha$ term, going as $e^{-2(q_\alpha+1)A}$; see Ref.~\cite{Dong:2013qoa} for details.}
For a stationary horizon, to which Wald's formula for the black hole
entropy applies, the twist, shear, and expansion all vanish, so the
extrinsic curvature does, too. While Eq.~\eqref{eq:Dong} applies
for EFTs that are purely algebraic in the Riemann tensor, this has
been generalized~\citep{Miao:2014nxa} to include terms with explicit
covariant derivatives.

\subsection{Extremality and the Weak Gravity Conjecture}

As we mentioned in Sec.~\ref{sec:Waldentropy}, the solutions to the
Einstein equations are modified in the presence of higher-derivative
EFT terms. Treating these terms perturbatively\textemdash i.e., solving
the modified Einstein equations to first order in the Wilson coefficients\textemdash we
can treat the EFT terms as some fixed source,
\begin{equation}
R_{\mu\nu}-\frac{1}{2}Rg_{\mu\nu}-8\pi GT_{\mu\nu}=8\pi G\,\Delta E_{\mu\nu},\label{eq:EinE}
\end{equation}
where $T_{\mu\nu}$ is the ordinary Maxwell energy-momentum (or whatever
source is appropriate to the matter in question), while
\begin{equation}
\Delta E_{\mu\nu}=-\frac{2}{\sqrt{-\det g}}\left.\frac{\delta(\sqrt{-\det g}\Delta{\cal L})}{\delta g^{\mu\nu}}\right|_{g=\bar{g},\,\text{etc.}},\label{eq:DeltaE}
\end{equation}
where $\Delta{\cal L}$ comprises all EFT terms in the Lagrangian,
and we set the metric and all matter fields to their background values
on the unmodified Kerr-Newman solution (or whatever solution we are
EFT-correcting) after performing the variation. In this sense, at
first order in the EFT couplings, $\Delta E_{\mu\nu}$ is a nondynamical
source term, so solving the Einstein equations reduces to the usual
second-order problem.

Let's look at an example. Consider again the gravitationally generalized
Euler\textendash Heisenberg Lagrangian in Eq.~\eqref{eq:EinMax}.
Performing the calculation described in Eq.~\eqref{eq:DeltaE} and
using it to solve Eq.~\eqref{eq:EinE} for the deformed Reissner\textendash Nordström
metric, we find~\citep{Cheung:2018cwt,Cheung:2019cwi,Arkani-Hamed:2006emk,Kats:2006xp}:
\begin{equation}
\begin{aligned}{\rm d}s^{2} & =-f(r){\rm d}t^{2}+\frac{{\rm d}r^{2}}{g(r)}+r^{2}{\rm d}\Omega^{2}\\
f(r) & =1-\frac{2M}{r}+\frac{Q^{2}}{r^{2}}+\Delta f(r)\\
g(r) & =1-\frac{2M}{r}+\frac{Q^{2}}{r^{2}}+\Delta g(r)\\
\Delta f(r) & =-\frac{4Q^{2}(Q^{2}-5Mr+5r^{2})}{5r^{6}}(d_{2}+4d_{3})+\frac{8Q^{2}(2Q^{2}-3Mr+r^{2})}{r^{6}}d_{4}\\
 & \qquad+\frac{4Q^{2}(4Q^{2}-5Mr)}{5r^{6}}d_{5}-\frac{4Q^{2}(Q^{2}-5Mr+5r^{2})}{5r^{6}}d_{6}\\
 & \qquad-\frac{8Q^{4}}{5r^{6}}(2d_{7}+d_{8})\\
\Delta g(r) & =-\frac{4Q^{2}(6Q^{2}-15Mr+10r^{2})}{5r^{6}}(d_{2}+4d_{3})-\frac{8Q^{2}(3Q^{2}-7Mr+4r^{2})}{r^{6}}d_{4}\\
 & \qquad-\frac{4Q^{2}(11Q^{2}-25Mr+15r^{2})}{5r^{6}}d_{5}-\frac{4Q^{2}(16Q^{2}-35Mr+20r^{2})}{5r^{6}}d_{6}\\
 & \qquad-\frac{8Q^{4}}{5r^{6}}(2d_{7}+d_{8}).
\end{aligned}
\label{eq:deformedsolns}
\end{equation}
The shift in the black hole entropy as defined in Sec.~\ref{sec:Waldentropy},
holding the Komar charges fixed as defined in Sec.~\ref{sec:Komar},
can be written entirely in terms of the field redefinition invariant
combinations of Wilson coefficients defined in Eq.~\eqref{eq:ds},
as required:
\begin{equation}
\Delta S=\bar{S}\times\frac{4}{5M^{2}\xi(1+\xi)^{3}}\left[(1-\xi)^{2}d_{0}+20\xi d_{3}-5\xi(1-\xi)(2d_{3}+d_{6})\right],
\end{equation}
writing $\bar{S}$ for the entropy of the unmodified black hole and
using the extremality parameter $\xi=\sqrt{1-(Q/M)^{2}}$ defined
in Sec.~\ref{sec:Hawkingtemp}. 

What about the shift in extremality? We can explore the space of solutions
in Eq.~\eqref{eq:deformedsolns} to determine $\Delta(Q/M)_{{\rm ext}}$,
the shift in maximal charge-to-mass ratio for which there is no naked
singularity. Writing $Q/M=z$, we can determine this shift mechanically
as follows. Writing the $rr$ component of the inverse metric as $g(r,z)$
to keep track of the $z$-dependence at fixed $M$, the location of
the horizon $r_{{\rm H}}$ shifts from $\bar{r}_{{\rm H}}$ to $\bar{r}_{{\rm H}}+\Delta r_{{\rm H}}$.
By definition, $g(r,z)$ vanishes on the location of the horizon,
so writing $g$ itself as $\bar{g}+\Delta g$, we have the horizon
condition,
\begin{equation}
0=g(r_{{\rm H}},z)=\bar{g}(\bar{r}_{{\rm H}},\bar{z})+\Delta g(\bar{r}_{{\rm H}},\bar{z})+\Delta r_{{\rm H}}\,\partial_{\bar{r}_{{\rm H}}}\bar{g}(\bar{r}_{{\rm H}},\bar{z})+\Delta z\,\partial_{\bar{z}}\bar{g}(\bar{r}_{{\rm H}},\bar{z}).
\end{equation}
By definition of the unperturbed horizon, $\bar{g}(\bar{r}_{{\rm H}},\bar{z})=0$,
while in the extremal limit, the two horizons are degenerate, so $\Delta r_{{\rm H}}\,\partial_{\bar{r}_{{\rm H}}}\bar{g}(\bar{r}_{{\rm H}},\bar{z})\rightarrow0$
to first order in $d_{i}$. Thus,
\begin{equation}
\Delta z=-\frac{\Delta g(\bar{r}_{{\rm H}},\bar{z})}{\partial_{\bar{z}}\bar{g}(\bar{r}_{{\rm H}},\bar{z})},
\end{equation}
which we can straightforwardly evaluate:
\begin{equation}
\Delta\left(\frac{Q}{M}\right)_{{\rm ext}}=\frac{2d_{0}}{5M^{2}}.
\end{equation}

We note that $\Delta(Q/M)_{{\rm ext}}$ and $\Delta S$ are both $\propto d_{0}$
in the extremal limit, and this is not a coincidence. It turns out
that there is an extremely deep relation between the shift in entropy
and shift in extremality. In essence, in the extremal limit, the shift
in entropy is dominated by the shift in the area, as opposed to explicit
Wald terms, since the vanishing of $\partial_{r}g^{rr}$ causes the
shift in radius to formally diverge at fixed charge in the extremal
limit. Hence, $\Delta S\propto\Delta g^{rr}\propto\Delta r$. Meanwhile,
as we have seen, the extremality shift is also $\propto\Delta g^{rr}$.
Since the solution is stationary, the shift in Euclidean action is
simply
\begin{equation}
\Delta I=-\beta\int{\rm d}^{3}x\,\sqrt{-\det g}\,\Delta{\cal L}_{{\rm KN}},
\end{equation}
the shift in the Lorentzian EFT Lagrangian, evaluated on the background
Kerr\textendash Newman solution. Putting everything together, one
obtains a beautiful relation among the shift in extremality, entropy,
and the action, which we found in Refs.~\citep{Cheung:2018cwt,Cheung:2019cwi},
given in $G=1$ units by
\begin{equation}
\Delta\zeta_{{\rm ext}}=\frac{M^{2}+a^{2}}{M^{3}}\lim_{\zeta\rightarrow1}\left(T\Delta S\right)=\frac{M^{2}+a^{2}}{M^{3}}\lim_{\zeta\rightarrow1}\int{\rm d}^{3}x\,\sqrt{-\det g}\,\Delta{\cal L}|_{{\rm KN}},
\end{equation}
in terms of the generalized extremality parameter $\zeta=\sqrt{a^{2}+Q^{2}}/M$
appropriate for Kerr\textendash Newman. This relation has been extended
and checked in a broad range of contexts~\citep{Arkani-Hamed:2021ajd,Horowitz:2024dch,Goon:2019faz,Reall:2019sah},
and indeed we verified our predictions for the entropy shift from
Ref.~\citep{Cheung:2019cwi} via explicit numerical computation of
the EFT-corrected Kerr metric in Ref.~\citep{Horowitz:2024dch}.
See also Ref.~\citep{Quanta}.

The question of the EFT-induced shift in the extreme charge-to-mass
ratio of black holes brings us to the \emph{Weak Gravity Conjecture
(WGC)}~\citep{Arkani-Hamed:2006emk}. This is the most celebrated
conjecture in the swampland program~\citep{Vafa:2005ui,Ooguri:2006in},
which comprises the endeavor to determine which EFTs lie in the landscape
of possible ultraviolet completions of gravity (e.g., string theory)
from the so-called swampland of apparently healthy low-energy theories
that can nonetheless never be realized in quantum gravity. You may
have heard about the famously large landscape of string theory produced
by various compactification geometries and fluxes, which is beyond
the scope of these lectures. However, despite this apparent abundance
of possibilities for low-energy physics, it turns out that there are
some general patterns that have been noticed. Specifically, any time
there is an abelian gauge theory (i.e., a copy of electromagnetism)
coupled to gravity, string theory contains a particle with $q/m>1/m_{{\rm Pl}}$
in the low-energy spectrum of the theory. In the real-world standard
model, the electron satisfies this condition in abundance, with $q\,m_{{\rm Pl}}/m\sim10^{21}$.
The postulate that there always\emph{ must} be such a state in the
spectrum\textemdash a state that, interpreted as a black hole, would
be superextremal\footnote{If we are careful about factors of $\sqrt{2}$, the precise criterion is that there exists a state with $q/m > \sqrt{4\pi G}$.}\textemdash is
the WGC. Other swampland conjectures include the forbidding of exact
global symmetries in quantum gravity~\citep{Banks:1988yz,Harlow:2018tng},
the completeness hypothesis for the existence of charged states of
all possible charges~\citep{Polchinski:2003bq,Banks:2010zn,Rudelius:2020orz,Heidenreich:2021xpr,Calisto:2025tjo,Calisto:2026stl},
and many others~\citep{Ooguri:2006in,Font:2019cxq,Ooguri:2016pdq,Obied:2018sgi,Ooguri:2018wrx,Heidenreich:2016aqi,Andriolo:2018lvp,Heidenreich:2015wga,Harlow:2022ich,Herderschee:2026mwz,DiUbaldo:2026lcl,McNamara:2019rup}.
A reason you might want the WGC to be true is that it allows all black
holes to decay (aside from those protected by supersymmetry). We discussed
black hole decay in the context of Hawking radiation in Sec.~\ref{sec:Hawkingtemp}
and Schwinger pair production in Sec.~\ref{sec:Schwinger}, but the
important observation here is kinematic rather than dynamical: black
hole decay must conserve charge and energy. In order for a decay process
to ever occur, it must have nonzero volume in phase space, meaning
that the decay products must have nonzero kinetic energy. Hence, if
a black hole of charge $Q$ and mass $M$ is to decay to some states
with charges $q_{i}$ and rest masses $m_{i}$, we must have $Q=\sum_{i}q_{i}$
and $M>\sum_{i}m_{i}$. As a consequence, the charge-to-mass ratio
of the decay products must, in an averaged sense, be larger than $Q/M$
of the original black hole; this requirement generalizes in a natural
way to the case of black holes with multiple types of charges~\citep{Cheung:2014vva}.
Of course, subextremal black holes can always neutrally Hawking-radiate
up to near extremality. But if there is absolutely no state in the
spectrum with $q/m>1$ in Planck units, then exactly extremal black
holes are perfectly stable and never decay. The WGC asserts that this
cannot happen. The EFT corrections to black holes offer an interesting
option from the WGC perspective. Rather than mandating the existence
of light charged particles like electrons, if $\Delta(Q/M)_{{\rm ext}}$
induced by EFT corrections is $>0$, then black holes themselves can
supply the required WGC states~\citep{Cheung:2018cwt,Kats:2006xp,Cheung:2019cwi,Cheung:2014ega,Arkani-Hamed:2006emk,Arkani-Hamed:2021ajd},
with large extremal black holes decaying into smaller ones via instanton
processes that involve the pair-creation of black holes akin to Schwinger
pair production~\citep{Garfinkle:1990eq,Brill:1992ydn}.

Incidentally, while you might expect astrophysical black holes to
be perfectly neutral\textemdash since any accumulated charge on a
black hole can be quickly cancelled by the accretion of an opposite
charge supplied by an electron or proton from the interstellar plasma\textemdash Wald~\citep{Wald:1974np}
showed that spinning black holes in a uniform magnetic field can accumulate
some ambient charge. The reason is intuitive from classical electrodynamics,
since in a rotating frame, magnetic fields partially transform into
electric fields. Indeed, the frame-dragging of spacetime in a Kerr
geometry gives the magnetic fields an electric component at the horizon,
forcing some equilibrium charge onto the black hole, up to $Q=2JB$
in a magnetic field $B$ for a black hole with angular momentum $J=aM$.
For a large magnetic field of $10^{12}\;{\rm Gauss}$ and a stellar-mass
black hole, the charge-to-mass ratio induced by this \emph{Wald effect}
is on the order of $10^{-7}$~\citep{Horowitz:2024dch,Levin:2018mzg},
though there may be scenarios where the tiny Wald charge can matter
in triggering horizon singularities from nonlinear electromagnetic
terms~\citep{Horowitz:2024dch}.

\part{Differential Forms}\label{chap:forms}

For the purposes of introducing as many interesting gravitational
topics as possible with relevance to the modern theoretical physicist
while maintaining minimal mathematical overhead, we have avoided using
much of the formal technology of differential forms in most of this
course. However, it is important to have facility with the terminology
and concepts of differential forms, which appear in various guises
throughout gravitational physics, particle physics, string theory,
and beyond. To that end, we will include a brief primer on Élie Cartan's
machinery for differential forms, following the notation in Ref.~\citep{Sean},
and then explore some related topics in general relativity, including
applications to the cosmological constant and string theory.

\section{A Crash Course on Differential Forms}

A \emph{$p$-form} is simply a fully antisymmetric tensor with $p$
covariant (i.e., lowered) Lorentz indices,
\begin{equation}
A_{\mu_{1}\cdots\mu_{p}}=A_{[\mu_{1}\cdots\mu_{p}]}.
\end{equation}
Defining a vector of the coordinate differentials, ${\rm d}x^{\mu}=({\rm d}x^{0},{\rm d}x^{1},\ldots)$,
the \emph{basis one-forms},\footnote{In the language of the basis one-forms ${\rm d}x^\mu$ and basis vectors $\partial_\mu$, the simple act of raising and lowering indices acquires some fancy notation that you may sometimes see: {\it musical isomorphism}. That is, at a point $p$ in some spacetime ${\cal M}$, where the tangent space $T_p {\cal M}$ defines all possible values of vector fields at $p$, the cotangent space $T_p^* {\cal M}$ defines all possible values of one-forms at $p$. The act of raising and lowering indices can be thought of as an isomorphism between these two spaces, where for a vector $v$, one defines its {\it flat} as the one-form $v^\flat = g_{\mu\nu} v^\nu {\rm d x}^\mu$. Similarly, given a one-form $\omega$, its {\it sharp} is the vector $\omega^\sharp = g^{\mu\nu} \omega_\nu \partial_\mu$.}
in whatever coordinate system we are using, we often write a differential
form as an index-free object,
\begin{equation}
A=\frac{1}{p!}A_{\mu_{1}\mu_{2}\cdots\mu_{p}}{\rm d}x^{\mu_{1}}\wedge{\rm d}x^{\mu_{2}}\wedge\cdots\wedge{\rm d}x^{\mu_{p}}.
\end{equation}
The most familiar differential form is probably the field strength
from electromagnetism, $F=\frac{1}{2}F_{\mu\nu}{\rm d}x^{\mu}\wedge{\rm d}x^{\nu}$.
Here, we have introduced the \emph{exterior product} (or wedge product)
$\wedge$, defined as an antisymmetric tensor product; for $A$ a
$p$-form and $B$ a $q$-form, we define
\begin{equation}
(A\wedge B)_{\mu_{1}\cdots\mu_{p+q}}=\frac{(p+q)!}{p!q!}A_{[\mu_{1}\cdots\mu_{p}}B_{\mu_{p+1}\cdots\mu_{p+q}]}.
\end{equation}
By antisymmetry of the product, $B\wedge A=(-1)^{pq}A\wedge B$. Given
a vector field $X^{\mu}$, we can also define the \emph{interior product
}$\iota_{X}$, which maps a $p$-form $A$ to a $(p-1$)-form $\iota_{X}A$
with components $(\iota_{X}A)_{\mu_{1}\cdots\mu_{p-1}}=X^{\mu}A_{\mu\mu_{1}\cdots\mu_{p-1}}$.

We have already encountered a $D$-form for spacetimes of dimension
$D$, the volume form given by the Levi\textendash Civita tensor $\epsilon_{\mu_{1}\cdots\mu_{D}}$.
This object can be used to define the \emph{Hodge dual}, via the Hodge
star operator
\begin{equation}
(\star A)_{\mu_{1}\cdots\mu_{D-p}}=\frac{1}{p!}\epsilon_{\;\;\;\;\;\;\;\;\;\;\mu_{1}\cdots\mu_{D-p}}^{\nu_{1}\cdots\nu_{p}}A_{\nu_{1}\cdots\nu_{p}}.
\end{equation}
The dual field strength we used in electromagnetism in Secs.~\ref{sec:energy}
and \ref{sec:EM} is an example, where $\widetilde{F}_{\mu\nu}$ gives
the components of $\star F$. The star operator indeed defines a dual,
since applying it twice gives us back the original form, up to a sign,
$\star\star A=(-1)^{p(D-p)+1}A$, which follows from Eq.~\eqref{eq:epseps}.

We further define the \emph{exterior derivative} ${\rm d}$, which
for a $p$-form $A$ produces a $(p+1)$-form ${\rm d}A$ with components
\begin{equation}
({\rm d}A)_{\mu_{1}\cdots\mu_{p+1}}=(p+1)\partial_{[\mu_{1}}A_{\mu_{2}\cdots\mu_{p+1}]}.
\end{equation}
The Leibniz rule for exterior derivatives and wedge products is as
follows, for a $p$-form $A$ and $q$-form $B$, which you can straightforwardly
work out in component form: ${\rm d}(A\wedge B)=({\rm d}A)\wedge B+(-1)^{p}A\wedge({\rm d}B)$.
We say that a form $A$ is \emph{closed }if ${\rm d}A=0$, while a
$p$-form $A$ is \emph{exact} if there exists a $(p-1)$-form $B$
for which $A={\rm d}B$. Given a manifold ${\cal M}$ of dimension
$D$, we can integrate a $D$-form $A=f(x)\,{\rm d}x^{1}\wedge\cdots\wedge{\rm d}x^{D}$
on it as
\begin{equation}
\int_{{\cal M}}A=\int_{{\cal M}}f(x)\,{\rm d}x^{1}\cdots{\rm d}x^{D}.\label{eq:formint}
\end{equation}
The lack of the usual explicit volume element on the left-hand side
of Eq.~\eqref{eq:formint} might look strange at first, but this is
the standard notation for the integration of differential forms, since
the form itself is understood to contain all the necessary factors
of ${\rm d}$ in its basis one-forms. Taking $A$ to be a $(D-1)$-form,
we can express Stokes's theorem in particularly pithy form:
\begin{equation}
\int_{{\cal M}}{\rm d}A=\int_{\partial{\cal M}}A.\label{eq:Stokes}
\end{equation}
Since partial derivatives commute, we have ${\rm d}^{2}A=0$ for any
$p$-form $A$, i.e., 
\begin{equation}
{\rm d}^{2}=0.\label{eq:dd}
\end{equation}
As a consequence, all exact forms are closed. The fact in Eq.~\eqref{eq:dd}
is sometimes stated in words as \emph{the boundary of a boundary is
zero}. For ${\cal M}$ a smooth manifold, a small neighborhood of
every point on its boundary $\partial{\cal M}$ is topologically equivalent
to any other. Hence $\partial\partial{\cal M}=\varnothing$. But were
${\rm d}^{2}A$ nonzero for some $(D-2)$-form $A$, it could be integrated
on ${\cal M}$ to yield $\int_{{\cal M}}{\rm d}^{2}A=\int_{{\cal \partial M}}{\rm d}A=\int_{\partial^{2}{\cal M}}A$
by Stokes's theorem in Eq.~\eqref{eq:Stokes}. So the fact that the
boundary of a boundary does not exist precisely implies Eq.~\eqref{eq:dd}.

This fact has immediate physical consequences. Since the electromagnetic
field strength is the two-form $F={\rm d}A$ for $A$ the one-form
Maxwell gauge field, we have ${\rm d}F=0$, which is just the electromagnetic
Bianchi identity $\partial_{[\mu}F_{\nu\rho]}=0$. In the presence
of magnetic monopoles, we would have ${\rm d}F\neq0$ due to the magnetic
monopole current; in this situation, Eq.~\eqref{eq:dd} then gives
a purely topological obstruction for why the electromagnetic two-form
cannot be globally exact. With no monopoles, Maxwell's equations $\nabla_{\mu}F^{\nu\mu}=J^{\nu}$
are just $\star{\rm d}(\star F)=J$, where $J=J_{\mu}{\rm d}x^{\mu}$
is the electric current. We then see that Hodge duality in four dimensions,
in exchanging $F\leftrightarrow\pm\star F$, amounts to exchanging
electric current for magnetic current and vice versa.

\section{GR in the Language of Differential Forms}

Let's now cast GR in the language of differential forms. Though the
following sections may seem like considerable formalism, familiarity
with this language is useful, and we will encounter a panoply of interesting
mathematical objects with all sorts of applications.

\subsection{Fermions and vierbeins}

We start with a seemingly unrelated question: How do fermions couple
to gravity? The Dirac Lagrangian in flat spacetime, ${\cal L}=\bar{\psi}(i\slashed{\partial}-m)\psi$,
must have its derivative $\slashed{\partial}=\gamma^{\mu}\partial_{\mu}$
upgraded to some sort of covariant derivative. But we defined how
the covariant derivative acts on tensors of various ranks in Eq.~\eqref{eq:CDgeneral}.
We now need to determine how it acts on spinor fields. To do so, we
introduce the \emph{vierbein} (or tetrad) $e_{a}^{\mu}$, in terms
of which
\begin{equation}
\eta_{ab}=e_{a}^{\mu}e_{b}^{\nu}g_{\mu\nu}
\end{equation}
for $\eta_{ab}$ the flat Minkowski metric. The nomenclature here
comes from German \emph{vier} (four) and \emph{bein} (leg); in $D=3$
dimensions we say \emph{dreibein}, while remaining dimension-agnostic
we say \emph{vielbein} (meaning ``many legs''). We can define the
dual to the vierbein as $e_{\mu}^{a}$, where $e_{\mu}^{a}e_{b}^{\mu}=\delta_{b}^{a}$
and $e_{\mu}^{a}e_{a}^{\nu}=\delta_{\mu}^{\nu}$, and taking the determinant
of $e_{\mu}^{a}$ gives us $\det e=\sqrt{-\det g}$. It is natural
to write the ordinary gamma matrices, those with $\pm1$ components,
as indexed by tetrad indices $\gamma^{a}$, and use the vierbein to
define the gamma matrices in curved spacetime $\gamma^{\mu}=e_{a}^{\mu}\gamma^{a}$.
These versions satisfy the Clifford algebra for the curved spacetime
metric, $\{\gamma_{\mu},\gamma_{\nu}\}=-2g_{\mu\nu}$. Then let us
posit the following form for a covariant derivative of the fermion:
\begin{equation}
\begin{aligned}\nabla_{\mu}\psi & =\partial_{\mu}\psi-\frac{1}{8}\omega_{\mu ab}[\gamma^{a},\gamma^{b}]\psi\\
\nabla_{\mu}\bar{\psi} & =\partial_{\mu}\bar{\psi}+\frac{1}{8}\omega_{\mu ab}\bar{\psi}[\gamma^{a},\gamma^{b}].
\end{aligned}
\label{eq:FIder}
\end{equation}
See Ref.~\citep{Shapiro:2016pfm} (but beware of potential issues
involving signs and factors of $2$). One finds using this ansatz
that $\nabla_{\mu}(\bar{\psi}\psi)=\partial_{\mu}(\bar{\psi}\psi)$,
as required for a scalar. Enforcing that $\nabla_{\mu}(\bar{\psi}\gamma^{\nu}\psi)=\partial_{\mu}(\bar{\psi}\gamma^{\nu}\psi)+\Gamma_{\mu\rho}^{\nu}\bar{\psi}\gamma^{\rho}\psi$
as required for a vector $\bar{\psi}\gamma^{\nu}\psi$, and working
through the gamma matrix identities, one finds that $\omega_{\mu ab}$
is fixed uniquely:
\begin{equation}
\omega_{\mu}^{ab}=e_{\nu}^{a}\partial_{\mu}e^{\nu b}+e_{\nu}^{a}\Gamma_{\rho\mu}^{\nu}e^{\rho b}=e_{\nu}^{a}\nabla_{\mu}e^{\nu b}.\label{eq:omega}
\end{equation}
Defining a one-form $\Omega_{\mu}=-\frac{1}{8}\omega_{\mu ab}[\gamma^{a},\gamma^{b}]$,
we have the elegant expression $\nabla_{\mu}\psi=(\partial_{\mu}+\Omega_{\mu})\psi$.
The object in Eq.~\eqref{eq:omega} is known as the \emph{spin connection},
and the derivative we defined in Eq.~\eqref{eq:FIder} the \emph{Fock\textendash Ivanenko
covariant derivative}. 

\subsection{Torsion and Cartan's structure equations}

In Eq.~\eqref{eq:omega}, we assumed that the covariant derivative
for the vielbein was defined with respect to the usual Levi\textendash Civita
connection, meaning that $\omega_{\mu ab}$ was a torsion-free spin
connection. To understand what this means, we must define the \emph{torsion
tensor}, which is just the antisymmetric part of the connection on
its lower indices,
\begin{equation}
\Theta_{\;\;\nu\rho}^{\mu}=\Gamma_{\nu\rho}^{\mu}-\Gamma_{\rho\nu}^{\mu}.\label{eq:torsion}
\end{equation}
Of course, the usual Christoffel symbol definition of $\Gamma_{\nu\rho}^{\mu}$
has zero torsion. In fact, one can show that the Levi\textendash Civita
connection is the unique connection that is metric compatible (so
$\nabla_{\mu}g_{\nu\rho}=0$) and torsion-free (so $\Gamma_{[\nu\rho]}^{\mu}=0$).
If we instead use a connection with torsion, it enters into the commutator
of vector fields, $[\nabla_{\mu},\nabla_{\nu}]X^{\rho}=R_{\;\;\sigma\mu\nu}^{\rho}X^{\sigma}-\Theta_{\;\;\mu\nu}^{\sigma}\nabla_{\sigma}X^{\rho}$.
Since the difference of two connections is a tensor, we can define
the difference added to a given connection by the torsion as the \emph{contorsion
tensor}~\citep{Wheeler:2023qyy},
\begin{equation}
K_{\rho\mu\nu}=-K_{\rho\nu\mu}=\frac{1}{2}(\Theta_{\rho\mu\nu}-\Theta_{\mu\nu\rho}+\Theta_{\nu\mu\rho}),
\end{equation}
which we can contract into the vielbein indices via $K_{\rho ab}=e_{a}^{\mu}e_{b}^{\nu}K_{\rho\mu\nu}$.
(This is not to be confused with the extrinsic curvature $K_{\rho\mu\nu}$
appearing in Eq.~\eqref{eq:Dong}.) Then the torsion-free spin connection
$\mathring{\omega}_{\mu ab}$ changes under the addition of torsion
simply by adding the contorsion,
\begin{equation}
\omega_{\mu ab}=\mathring{\omega}_{\mu ab}+K_{\mu ab}.
\end{equation}

Writing the vielbein as a one-form $e^{a}=e_{\mu}^{a}{\rm d}x^{\mu}$
and similarly for the spin connection $\omega_{\;\;b}^{a}=\omega_{\mu\;\;\,b}^{\;\;a}{\rm d}x^{\mu}$,
we can define the torsion as a two-form,
\begin{equation}
\Theta^{a}={\rm d}e^{a}+\omega_{\;\;b}^{a}\wedge e^{b},\label{eq:Tdif}
\end{equation}
which has components $\frac{1}{2}\Theta_{\mu\nu}^{a}{\rm d}x^{\mu}\wedge{\rm d}x^{\nu}$
and which is equivalent to the component form $\Theta_{\;\;\mu\nu}^{\rho}$
given in Eq.~\eqref{eq:torsion} simply by contraction with the vielbein
$\Theta_{\mu\nu}^{a}e_{a}^{\rho}=\Theta_{\;\;\mu\nu}^{\rho}$. The
torsion and contorsion $K_{\;\;b}^{a}=K_{\mu\;\,\;b}^{\;\;a}{\rm d}x^{\mu}$
are related nicely via $K_{\;\;b}^{a}\wedge e^{b}=\Theta^{a}$.

In the language of the spin connection and differential forms, the
curvature becomes the \emph{Riemann\textendash Cartan curvature two-form}
defined by
\begin{equation}
\boldsymbol{{\cal R}}_{\;\;b}^{a}={\rm d}\omega_{\;\;b}^{a}+\omega_{\;\;c}^{a}\wedge\omega_{\;\;b}^{c},\label{eq:Rdif}
\end{equation}
where the ordinary Riemann curvature $\boldsymbol{R}_{\;\;b}^{a}$
is defined as follows~\citep{Wheeler:2023qyy}:
\begin{equation}
\boldsymbol{R}_{\;\;b}^{a}=\boldsymbol{{\cal R}}_{\;\;b}^{a}-{\rm d}K_{\;\;b}^{a}-\omega_{\;\;c}^{a}\wedge K_{\;\;b}^{c}-K_{\;\;c}^{a}\wedge\omega_{\;\;b}^{c}+K_{\;\;c}^{a}\wedge K_{\;\;b}^{c}.
\end{equation}
This object contains the full Riemann tensor, not the Ricci tensor,
i.e., $\boldsymbol{R}_{\;\;b}^{a}=\frac{1}{2}R_{\;\;bcd}^{a}e^{c}\wedge e^{d}$.
The definitions in Eqs.~\eqref{eq:Tdif} and \eqref{eq:Rdif} are
known as \emph{Cartan's structure equations}. In this language, the
Bianchi identities in Eq.~\eqref{eq:Bianchi} become
\begin{equation}
\begin{aligned}\boldsymbol{{\cal R}}_{\;\;b}^{a}\wedge e^{b}-{\rm d}\Theta^{a}-\omega_{\;\;b}^{a}\wedge\Theta^{b} & =0\\
{\rm d}\boldsymbol{{\cal R}}_{\;\;b}^{a}+\omega_{\;\;c}^{a}\wedge\boldsymbol{{\cal R}}_{\;\;b}^{c}-\boldsymbol{{\cal R}}_{\;\;c}^{a}\wedge\omega_{\;\;b}^{c} & =0.
\end{aligned}
\end{equation}

The notion of torsion plays an interesting role in supergravity theories,
where the constraint on the torsion is less automatic than in standard
GR; indeed, in eleven-dimensional supergravity, one can show that
fixing the superspace torsion enforces the equations of motion precisely~\citep{Candiello:1993di,Howe:1997he}.

\subsection{Einstein\textendash Cartan theory}

We are now ready to use this mathematical technology to formulate
GR in terms of the language of differential forms. The ideas here
will be very closely related to the Palatini formalism we discussed
in Sec.~\ref{sec:Palatini}. To be somewhat more general, we will
discuss a proposed modification of GR, the \emph{Einstein\textendash Cartan(\textendash Sciama\textendash Kibble)
theory}, first proposed by Cartan in 1922~\citep{Cartan,Kibble:1961ba,Sciama:1964wt}.
The only difference between Einstein\textendash Cartan gravity and
ordinary GR is that, in the former, the intrinsic spin of fermionic
matter couples to torsion through a contact interaction. If we fix
the torsion to zero, Einstein\textendash Cartan gravity reduces to
standard GR coupled to fermions.

Treating the spin connection as an independent variable, we can define
the \emph{spin current},
\begin{equation}
S_{ab}^{\mu}=-\frac{2}{\sqrt{-\det g}}\frac{\delta(\sqrt{-\det g}{\cal L}[e_{a}^{\mu},\omega_{\mu}^{ab}])}{\delta\omega_{\mu}^{ab}},
\end{equation}
while holding $e_{a}^{\mu}$ fixed. Defining the generator of Lorentz
transformations around flat space, $M_{\mu\nu}=\int{\rm d}^{3}x\,M_{\;\;\mu\nu}^{0}$,
in terms of a local current,
\begin{equation}
M_{\;\;\nu\rho}^{\mu}=x_{\nu}T_{\;\;\rho}^{\mu}-x_{\rho}T_{\;\;\nu}^{\mu}+S_{\;\;\nu\rho}^{\mu},
\end{equation}
where $\partial_{\mu}T^{\mu\nu}=0$, we can write conservation of
angular momentum as $\partial_{\mu}M_{\;\;\nu\rho}^{\mu}=0$, which
implies $\partial_{\mu}S_{\;\;\nu\rho}^{\mu}=T_{\rho\nu}-T_{\nu\rho}$.
That is, the spin current is associated with a canonical stress-energy
tensor that is no longer symmetric, but which is generated by variation
of the vielbein via
\begin{equation}
T_{cb}\eta^{ca}e_{\mu}^{b}=-\frac{1}{\sqrt{-\det g}}\frac{\delta(\sqrt{-\det g}{\cal L}[e_{a}^{\mu},\omega_{\mu}^{ab}])}{\delta e_{a}^{\mu}}\label{eq:Tcan}
\end{equation}
at fixed spin connection. Then the correct energy\textendash momentum
tensor that canonically couples to gravity in the Einstein\textendash Hilbert
action, and that is symmetric and conserved, is the \emph{Belinfante\textendash Rosenfeld
tensor}~\citep{Belinfante,Rosenfeld}, defined around flat space
as
\begin{equation}
T_{{\rm BR}}^{\mu\nu}=T^{\mu\nu}+\frac{1}{2}\partial_{\rho}(S^{\mu\nu\rho}+S^{\nu\mu\rho}-S^{\rho\nu\mu}).
\end{equation}

In the language of forms, the Einstein\textendash Hilbert action is
\begin{equation}
S_{{\rm EH}}=\frac{1}{16\pi G(D-2)!}\int\boldsymbol{{\cal R}}^{ab}\wedge e^{c_{1}}\wedge\cdots\wedge e^{c_{D-2}}\epsilon_{abc_{1}\cdots c_{D-2}}.
\end{equation}
In terms of components ${\cal R}_{\;\;bcd}^{a}$ of the Riemann\textendash Cartan
curvature, define the contractions ${\cal R}_{ab}=\eta^{cd}{\cal R}_{cadb}$
and ${\cal R}=\eta^{ab}{\cal R}_{ab}$. Then variation of the action
by the vielbein yields the Einstein equation,
\begin{equation}
{\cal R}_{ab}-\frac{1}{2}{\cal R}\eta_{ab}=8\pi G\,T_{ab}
\end{equation}
for the canonical energy-momentum in Eq.~\eqref{eq:Tcan}. Meanwhile,
variation by the spin connection yields~\citep{Wheeler:2023qyy}
\begin{equation}
\Theta_{\;\;ab}^{c}-\delta_{a}^{c}\Theta_{\;\;db}^{d}+\delta_{b}^{c}\Theta_{\;\;da}^{d}=8\pi GS_{\;\;ab}^{c}.
\end{equation}
We therefore see that the torsion is fixed by the equation of motion
as an algebraic constraint (cf. Palatini formalism), and it thus is
sourced locally as a contact term within matter containing intrinsic
spin in the Einstein\textendash Cartan theory of gravity.

\section{Top Forms and the Cosmological Constant}

We'll now turn to a perhaps unexpected application of higher-form
fields to the cosmological constant. These ideas date back to attempts
by Hawking~\citep{Hawking:1984hk,Turok:1998he}, Coleman~\citep{Coleman:1988tj},
and others~\citep{Duff:1989ah,Duncan:1989ug} to solve the cosmological
constant problem in the context of 1980s-style Euclidean quantum gravity,
involving ``baby universes,'' Planck-scale wormholes, and dynamical
discharge through the mechanism of Brown and Teitelboim~\citep{Brown:1987dd,Brown:1988kg,Feng:2000if}.
See also Ref.~\citep{Bousso:2000xa} for issues regarding quantization,
as well as Weinberg's nice review~\citep{Weinberg:1988cp}, which
discusses obstructions from an EFT perspective. (Some of the ideas
concerning baby universes have come back into current discussions
about the black hole information problem~\citep{Marolf:2020xie,McNamara:2020uza};
see also Giddings and Strominger~\citep{Giddings:1988cx}.)

\subsection{Top form field strength}\label{sec:top}

The basic idea for connecting higher-form fields with the cosmological
constant is via \emph{top forms}, that is, $(D-1)$-form gauge fields
with $D$-form field strengths, in a spacetime of $D$ dimensions.
See Ref.~\citep{Carroll:2017gqo}, which reviews many of the essentials.
For simplicity, let's restrict to the $D=4$ case of parochial interest
for our own universe. We posit the existence of a three-form gauge
field $A_{\mu\nu\rho}$ with field strength $F_{\mu\nu\rho\sigma}=({\rm d}A)_{\mu\nu\rho\sigma}=4\nabla_{[\mu}A_{\nu\rho\sigma]}$.
We take our action to be GR plus whatever matter is present in the
theory, as in Eq.~\eqref{eq:SEH}, plus the following action for the
new higher-form gauge field:
\begin{equation}
\begin{aligned}S_{F} & =-\frac{1}{2}\int_{{\cal M}}F\wedge\star F+\int_{\partial{\cal M}}A\wedge\star F=\int{\rm d}^{4}x\,\sqrt{-\det g}\left({\cal L}_{F}+{\cal L}_{\partial}\right).\\
{\cal L}_{F} & =-\frac{1}{48}F_{\mu\nu\rho\sigma}F^{\mu\nu\rho\sigma}\\
{\cal L}_{\partial} & =\frac{1}{6}\nabla_{\mu}(F^{\mu\nu\rho\sigma}A_{\nu\rho\sigma}).
\end{aligned}
\label{eq:SF}
\end{equation}
The reason for the inclusion of the boundary term ${\cal L}_{\partial}$
will become apparent momentarily. The equation of motion for $A$
is ${\rm d}\star F=0$, i.e.,
\begin{equation}
\nabla_{\mu}F^{\mu\nu\rho\sigma}=0,\label{eq:eomF}
\end{equation}
for which, after dualizing $F$ via
\begin{equation}
F_{\mu\nu\rho\sigma}=\theta\,\epsilon_{\mu\nu\rho\sigma},\label{eq:Fsol}
\end{equation}
we have $\nabla_{\mu}\theta=0$. The upshot is that, on shell, $F_{\mu\nu\rho\sigma}$
looks like a constant term in the action. As shown by Ref.~\citep{Duncan:1989ug},
the variation of just the first term in Eq.~\eqref{eq:SF} is
\begin{equation}
\delta\left(\frac{1}{2}\int_{{\cal M}}F\wedge\star F\right)=\int_{{\cal M}}\delta A\wedge{\rm d}\star F+\int_{\partial{\cal M}}\delta A\wedge\star F,
\end{equation}
while the variation of the boundary term is
\begin{equation}
\delta\left(\int_{\partial{\cal M}}A\wedge\star F\right)=\int_{\partial{\cal M}}\left[A\wedge\delta(\star{\rm d}A)+\delta A\wedge\star F\right],
\end{equation}
so the equation of motion in Eq.~\eqref{eq:eomF} is generated by
a well-defined variational principle on the full action in Eq.~\eqref{eq:SF}
provided we fix $\star{\rm d}A$ on the boundary. That is precisely
what we want, since it means that our boundary conditions amount to
just fixing $\theta$. 

What about the Einstein equations? We have
\begin{equation}
R_{\mu\nu}-\frac{1}{2}Rg_{\mu\nu}+\Lambda g_{\mu\nu}-8\pi G\left(\frac{1}{6}F_{\mu\alpha\beta\gamma}F_{\nu}^{\;\;\alpha\beta\gamma}-\frac{1}{48}g_{\mu\nu}F_{\alpha\beta\gamma\delta}F^{\alpha\beta\gamma\delta}\right)=8\pi GT_{\mu\nu}.
\end{equation}
Plugging in our solution in Eq.~\eqref{eq:Fsol}, with $\theta=\text{constant}$,
yields
\begin{equation}
R_{\mu\nu}-\frac{1}{2}Rg_{\mu\nu}+\Lambda g_{\mu\nu}+4\pi G\theta^{2}g_{\mu\nu}=8\pi GT_{\mu\nu},
\end{equation}
meaning that our four-form field acts as a cosmological constant term,
with value $+4\pi G\theta^{2}$. Aside from adding this term, the
four-form field is completely undetectable in the bulk spacetime:
it is proportional to a covariantly constant profile (the volume form
$\epsilon_{\mu\nu\rho\sigma}$) and therefore has no spatial structure.

At the level of the action, the solution in Eq.~\eqref{eq:Fsol} yields
the on-shell Lagrangians
\begin{equation}
{\cal L}_{F}=\frac{1}{2}\theta^{2}\qquad{\rm and}\qquad{\cal L}_{\partial}=-\theta^{2},
\end{equation}
so $S_{F}$ contributes a net value of $+4\pi G\theta^{2}$ to the
cosmological constant (which we recall from Eq.~\eqref{eq:SEH} appears
in the action as $-\int{\rm d}^{D}x\sqrt{-\det g}\,\Lambda/8\pi G$).
Without the boundary term, the effective contribution to cosmological
constant in the on-shell action would have been $-4\pi G\theta^{2}$,
strangely opposite in sign to that predicted by the equations of motion.
Confusion surrounding this sign issue was a source of consternation
in the Euclidean quantum gravity literature~\citep{Hawking:1984hk,Duff:1989ah}.

The cosmological constant has thus been transmuted from a dynamical
problem\textemdash concerning the vacuum energy, divergent within
quantum field theory, associated with loops of virtual particles\textemdash to
one of boundary conditions, at least for $\Lambda<0$, since an arbitrary
negative cosmological constant can be classically cancelled by an
appropriate choice of our solution's flux $\theta$, whose value is
a boundary condition on $\partial{\cal M}$. See Refs.~\citep{Bousso:2000xa,Weinberg:1988cp}
for difficulties in using this approach to truly solve the cosmological
constant problem.

\subsection{Unimodular gravity}

As a final attempt to address the cosmological constant, we turn to
the case of \emph{unimodular gravity}~\citep{Einstein:1919gv,vanderBij:1981ym,Buchmuller:1988yn,Henneaux:1989zc,Ellis:2010uc}.
The idea here is to modify, at a deep level, what is actually dynamical
in the gravitational field. Specifically, rather than letting the
full metric $g_{\mu\nu}$ be dynamical and subject to variation in
the Einstein\textendash Hilbert action, one lets only the trace-free
part of $g_{\mu\nu}$ vary, while holding $|\det g|=1$, making the
metric a unimodular matrix. We actually saw hints of this idea back
in Sec.~\ref{sec:twofold}, when we gauge-fixed to hold $\sqrt{-\det g}=\text{constant}$.\footnote{Indeed, the mode associated with $\sqrt{-\det g}$ is known to cause the Euclidean action for gravity to fail to be positive definite under a standard Wick rotation; this conformal factor must therefore be treated carefully in the gravitational path integral~\cite{Gibbons:1978ac}.}
Via Jacobi's formula for the determinant of a matrix, this means that
when we vary $\delta g_{\mu\nu}$, we must hold $g^{\mu\nu}\delta g_{\mu\nu}=0$.
A convenient way to do this is to introduce a Lagrange multiplier
field. One obtains the trace-free Einstein equations, in four dimensions
given by
\begin{equation}
R_{\mu\nu}-\frac{1}{4}Rg_{\mu\nu}=8\pi G\left(T_{\mu\nu}-\frac{1}{4}T_{\rho}^{\;\;\rho}g_{\mu\nu}\right).\label{eq:Eintracefree}
\end{equation}
A drawback is that, while in the standard Einstein equations the conservation
of energy-momentum $\nabla_{\mu}T^{\mu\nu}=0$ is enforced by the
contracted Bianchi identity $\nabla_{\mu}R^{\mu\nu}=\nabla^{\nu}R/2$,
in unimodular gravity energy-momentum conservation must be imposed
as a separate constraint. Taking the divergence of Eq.~\eqref{eq:Eintracefree},
we obtain $\nabla_{\mu}R=-8\pi G\nabla_{\mu}T_{\nu}^{\;\;\nu}$, so
$R+8\pi GT_{\mu}^{\;\;\mu}$ is some integration constant, which we
can call $4\Lambda_{{\rm int}}$ and which upon substitution back
into Eq.~\eqref{eq:Eintracefree} yields
\begin{equation}
R_{\mu\nu}-\frac{1}{2}Rg_{\mu\nu}+\Lambda_{{\rm int}}g_{\mu\nu}=8\pi GT_{\mu\nu}.
\end{equation}
The cosmological constant appearing in the Einstein equations is no
longer the dynamical one generated by the vacuum energy, but rather
an unspecified integration constant. This situation is reminiscent
of what we saw in the context of four-forms in Sec.~\ref{sec:top}.

An immediate problem of unimodular gravity is that holding $|\det g|=1$
is not fully diffeomorphism invariant, but only invariant under volume-preserving
diffeomorphisms. A way to cure this issue is via another application
of four-forms. One writes
\begin{equation}
S=\int{\rm d}^{4}x\sqrt{-\det g}\left[\frac{1}{16\pi G}(R-2\Lambda)+{\cal L}_{{\rm m}}\right]+\int\lambda\left(\sqrt{-\det g}\,{\rm d}^{4}x-{\rm d}A\right)
\end{equation}
for $A$ a three-form gauge field. Varying with respect to the Lagrange
multiplier field $\lambda$ gives us $F_{\mu\nu\rho\sigma}=\epsilon_{\mu\nu\rho\sigma}$,
while the equation of motion for $A$ yields $\nabla_{\mu}\lambda=0$
so that $\lambda$ is a constant. Finally, varying with respect to
$g_{\mu\nu}$ gives us the standard Einstein equation,
\begin{equation}
R_{\mu\nu}-\frac{1}{2}Rg_{\mu\nu}+(\Lambda-8\pi G\lambda)g_{\mu\nu}=8\pi GT_{\mu\nu}.\label{eq:Einmod}
\end{equation}
Taking the trace, we obtain $4(\Lambda-8\pi G\lambda)=R+8\pi GT_{\mu}^{\;\;\mu}$,
so we can eliminate the cosmological constant from Eq.~\eqref{eq:Einmod},
giving us back the traceless equations of unimodular gravity in Eq.~\eqref{eq:Eintracefree}.
That is, the freedom in $\lambda$ allowed us to again convert the
physical cosmological constant into an integration constant. Open
questions include, of course, whether such a model can be realistically
realized in an underlying theory of quantum gravity, whether a mechanism
exists to ensure that the effective cosmological constant is small,
and whether the apparent small cosmological constant we observe in
our universe can be obtained.

\section{Complex Geometry}

Let us now briefly review some complex geometry, where the ordinarily
real coordinates of a spacetime manifold are upgraded to be complex.
There are several reasons for considering complex coordinates, including
the fundamental role that analytic continuation can play in GR in
discovering or understanding spacetime geometries (e.g., as we saw
in the case of the Milne slicing in Chapter~\ref{chap:thermo} or
as we will see in the bubble of nothing construction in Chapter~\ref{chap:misc}),
the importance of Wick rotation in understanding the quantum theory
and path integral, and the fact that complex geometry forms a natural
language for describing supersymmetric spacetimes and string theory.

While the subject of complex geometry is vast and could be a course
of its own, here we will mostly follow Ref.~\cite{BBS} to introduce
some of the key concepts. A general \emph{complex Riemannian manifold}
can be described in terms of some complex coordinates $(z^{\mu},\bar{z}^{\bar{\mu}})$,
with metric
\begin{equation}
{\rm d}s^{2}=g_{\mu\nu}{\rm d}z^{\mu}{\rm d}z^{\nu}+g_{\mu\bar{\nu}}{\rm d}z^{\mu}{\rm d}\bar{z}^{\bar{\nu}}+g_{\bar{\mu}\nu}{\rm d}\bar{z}^{\bar{\mu}}{\rm d}z^{\nu}+g_{\bar{\mu}\bar{\nu}}{\rm d}\bar{z}^{\bar{\mu}}{\rm d}\bar{z}^{\bar{\nu}}.
\end{equation}
If we demand that the metric itself be real, while the coordinates
are allowed to remain complex, then $(g_{\bar{\mu}\bar{\nu}})^{*}=g_{\mu\nu}$
and $(g_{\mu\bar{\nu}})^{*}=g_{\bar{\mu}\nu}$. We say that a complex
Riemannian manifold is \emph{Hermitian} if $g_{\mu\nu}=g_{\bar{\mu}\bar{\nu}}=0$.
For an ordinary Riemannian manifold, the \emph{de~Rham cohomology
group} comprises equivalence classes of closed $p$-forms on the manifold,
modulo exact forms. Similarly, for a complex manifold, one defines
the \emph{Dolbeault cohomology group} $H_{\bar{\partial}}^{p,q}$
as equivalence classes (modulo exact forms) of $(p,q)$-forms that
are closed under the $\bar{z}$-derivative $\bar{\partial}={\rm d}\bar{z}^{\mu}\partial_{\bar{z}^{\mu}}$.
Here, by $(p,q)$-form, we mean an object that behaves as a $p$-form
in terms of $z$ coordinates and a $q$-form in terms of $\bar{z}$.
One defines the \emph{Hodge number} as $h^{p,q}={\rm dim}(H_{\bar{\partial}}^{p,q})$.

Given a Hermitian manifold, one can define the \emph{Kähler form},
\begin{equation}
J=i\,g_{\mu\bar{\nu}}\,{\rm d}z^{\mu}\wedge{\rm d}\bar{z}^{\bar{\nu}}.
\end{equation}
A \emph{Kähler manifold}~\citep{Kahler:1933} is one on which this
form is closed, ${\rm d}J=0$, which means that the metric can be
locally written in terms of the derivatives of a \emph{Kähler potential
}${\cal K}(z,\bar{z})$ for which $J=i\,\partial\bar{\partial}{\cal K}$,
\begin{equation}
g_{\mu\bar{\nu}}=\partial_{z^{\mu}}\partial_{\bar{z}^{\bar{\nu}}}{\cal K}(z,\bar{z}).
\end{equation}
Defining the \emph{Ricci form} ${\cal R}=i\,R_{\mu\bar{\nu}}\,{\rm d}z^{\mu}\wedge{\rm d}\bar{z}^{\bar{\nu}}$,
one has that ${\rm d}{\cal R}$ goes like the torsion on a Hermitian
manifold, which vanishes if the manifold is Kähler. The Dolbeault
cohomology class of ${\cal R}/2\pi$ is called the \emph{first Chern
class }$c_{1}$.

A compact Kähler manifold with $c_{1}=0$ (i.e., the Ricci form is
exact) is called a \emph{Calabi\textendash Yau manifold}~\citep{Calabi:1954,Yau:1978cfy}.
A celebrated result is that a Calabi\textendash Yau manifold always
admits a Ricci-flat Kähler metric~\citep{Yau:1978cfy}. Recalling
our discussion of tangent spaces and fiber bundles in Sec.~\ref{sec:geo},
given a point $p$ on a Riemannian manifold ${\cal M}$, one can take
a vector in $T_{p}{\cal M}$ and parallel-transport it around a closed
loop. In general, you will wind up with a different vector than the
one you started with (try this on a globe, for example), so this process
defines a map from $T_{p}{\cal M}$ to itself, for each loop through
$p$. Since these infinitesimal vectors add, this map is linear, and
since one can go around the loop backwards, the map is invertible.
The set of all such linear transformations, from parallel transport
around all loops, defines the \emph{holonomy group}. For a real manifold
of dimension $n$, the holonomy group is clearly $\subset{\rm O}(n)$
(and $\subset{\rm SO}(n)$ if the manifold is orientable), and if
the subset is strict, we say that the manifold has \emph{special holonomy}.
For Kähler manifolds, complexifying means that the holonomy group
is $\subset{\rm U}(n)\subset{\rm O}(2n)$. A Calabi\textendash Yau
manifold can be defined as a Kähler manifold with special holonomy
${\rm SU}(n)$. Calabi\textendash Yau manifolds play a starring role
in superstring theory, where one can use them to compactify from ten
dimensions down to four while preserving some supersymmetry~\citep{Candelas:1985en,Gepner:1987qi,Bershadsky:1993cx}.

\part{Other Special Topics}\label{chap:misc}

We now turn to a series of GR constructions\textemdash spacetimes,
formalism, modified theories, and more\textemdash all of which are
good to know about as a working theoretical physicist, but that don't
fit neatly into previous sections. This collection of ideas will include
black hole solutions beyond the Schwarzschild, Kerr, Reissner\textendash Nordström,
and Kerr\textendash Newman black holes we reviewed in Sec.~\ref{sec:metrics}.
Some of these will take us outside of $D=4$ dimensions and/or involve
the addition of massless scalar fields to our black hole solutions,
such as arise in string theory or under compactification. We will
even witness the destruction of spacetime itself. Additionally, we
will develop tools for dealing with black hole perturbations and characterizing
metrics by symmetry.

\section{Gravity in Three Dimensions}

Let us now look at lower-dimensional gravity, specifically, in $D=3$
(i.e., $2+1$) spacetime dimensions. Gravity will be qualitatively
different here. 

\subsection{Weyl tensor and conformal flatness in general $D$}\label{sec:conformal}

An immediate reason for the different behavior of GR in $D=3$ dimensions
can be understood on Newtonian terms. A long-range force falls off
like $1/r^{D-2}$, and thus corresponds to a potential $\propto1/r^{D-3}$.
But in $D=3$ dimensions, the force goes like $1/r$, and so the potential
diverges logarithmically at large distance. We might therefore expect
gravity to not have a well-defined long-range force in $D=3$, which
we can also anticipate by computing the \emph{Weyl tensor},
\begin{equation}
\!\!C_{\mu\nu\rho\sigma}=R_{\mu\nu\rho\sigma}+\frac{1}{D-2}\left(R_{\mu\sigma}g_{\nu\rho}-R_{\mu\rho}g_{\nu\sigma}+R_{\nu\rho}g_{\mu\sigma}-R_{\nu\sigma}g_{\mu\rho}\right)+\frac{1}{(D-1)(D-2)}R\left(g_{\mu\rho}g_{\nu\sigma}-g_{\mu\sigma}g_{\nu\rho}\right).\!\!
\end{equation}
The Weyl tensor is the Riemann curvature with its traces subtracted.
It has the same symmetries as Riemann, but additionally $g^{\mu\rho}C_{\mu\nu\rho\sigma}=0$.
Now, the Riemann tensor has $D^{2}(D^{2}-1)/12$ independent components,
while the Ricci tensor has $D(D+1)/2$. So the Weyl tensor has
\begin{equation}
\text{components in Weyl tensor}=\frac{D^{2}(D^{2}-1)}{12}-\frac{D(D+1)}{2}=\frac{(D+2)(D+1)D(D-3)}{12}.\label{eq:numcomp}
\end{equation}
Substituting the definition of the Riemann tensor in terms of the
metric and its derivatives, one indeed finds that the Weyl tensor
algebraically identically vanishes in $D=3$ dimensions. One can think
of the Weyl tensor as carrying the propagating gravitational wave:
it is free of $T_{\mu\nu}$ but nonetheless changes the metric. No
such object exists in three dimensions. Another way to see this is
by counting the number of free parameters in a symmetric, transverse,
traceless matrix describing a gravitational wave:
\begin{equation}
\frac{(D-1)(D-2)}{2}-1=\frac{D(D-3)}{2}.
\end{equation}
But unlike in $D=2$, in $D=3$ the Ricci scalar is not a total derivative,
so the theory is still a local, bulk description of physics. It's
just trivial in the absence of a source. 

In $D\geq4$ dimensions, Weyl flatness (i.e., the condition $C_{\mu\nu\rho\sigma}=0$)
is a necessary and sufficient condition for \emph{conformal flatness},
i.e., the metric $g_{\mu\nu}=\Omega^{2}(x)\eta_{\mu\nu}$ for some
conformal factor $\Omega$, a result known as the \emph{Weyl\textendash Schouten
theorem}~\citep{Weyltheorem,Schoutentheorem}. The reason why conformal
flatness implies Weyl flatness is relatively immediate. Under a conformal
transformation of the form $\widetilde{g}_{\mu\nu}=\Omega^{2}g_{\mu\nu}$,
one has~\citep{Sean}
\begin{equation}
\begin{aligned}\widetilde{R}_{\;\;\sigma\mu\nu}^{\rho} & =R_{\;\;\sigma\mu\nu}^{\rho}-2\left(\delta_{[\mu}^{\rho}\delta_{\nu]}^{\alpha}\delta_{\sigma}^{\beta}-g_{\sigma[\mu}^{\vphantom{{\alpha}}}\delta_{\nu]}^{\alpha}g^{\rho\beta}\right)\Omega^{-1}\nabla_{\alpha}\nabla_{\beta}\Omega\\
 & \qquad+2\left(2\delta_{[\mu}^{\rho}\delta_{\nu]}^{\alpha}\delta_{\sigma}^{\beta}-2g_{\sigma[\mu}^{\vphantom{{\alpha}}}\delta_{\nu]}^{\alpha}g^{\rho\beta}+g_{\sigma[\mu}^{\vphantom{{\alpha}}}\delta_{\nu]}^{\rho}g^{\alpha\beta}\right)\Omega^{-2}\nabla_{\alpha}\Omega\nabla_{\beta}\Omega\\
\widetilde{R}_{\mu\nu} & =R_{\mu\nu}-(D-2)\Omega^{-1}\nabla_{\mu}\nabla_{\nu}\Omega-g_{\mu\nu}\Omega^{-1}\Box\Omega\\
 & \qquad+2(D-2)\Omega^{-2}\nabla_{\mu}\Omega\nabla_{\nu}\Omega-(D-3)g_{\mu\nu}\Omega^{-2}(\nabla\Omega)^{2}\\
\widetilde{R} & =\Omega^{-2}R-2(D-1)\Omega^{-3}\Box\Omega-(D-1)(D-4)\Omega^{-4}(\nabla\Omega)^{2},
\end{aligned}
\label{eq:conformal}
\end{equation}
so when the dust settles, one finds that the Weyl tensor is remarkably
invariant,
\begin{equation}
\widetilde{C}_{\;\;\nu\rho\sigma}^{\mu}=C_{\;\;\nu\rho\sigma}^{\mu}.
\end{equation}
The reverse direction is less trivial, but it relies on defining the
\emph{Weyl\textendash Schouten tensor},
\begin{equation}
S_{\mu\nu}=\frac{2}{D-2}R_{\mu\nu}-\frac{1}{(D-1)(D-2)}Rg_{\mu\nu},
\end{equation}
so
\begin{equation}
C_{\mu\nu\rho\sigma}=R_{\mu\nu\rho\sigma}-\frac{1}{2}(S_{\mu\rho}g_{\nu\sigma}-S_{\mu\sigma}g_{\nu\rho}+S_{\nu\sigma}g_{\mu\rho}-S_{\nu\rho}g_{\mu\sigma}).\label{eq:CRS}
\end{equation}
The Bianchi identities imply
\begin{equation}
\nabla^{\mu}C_{\mu\nu\rho\sigma}=\frac{D-3}{2}(\nabla_{\rho}S_{\nu\sigma}-\nabla_{\sigma}S_{\nu\rho}),\label{eq:div}
\end{equation}
and under a conformal transformation,
\begin{equation}
\widetilde{S}_{\mu\nu}=S_{\mu\nu}-2\Omega^{-1}\nabla_{\mu}\nabla_{\nu}\Omega+4\Omega^{-2}\nabla_{\mu}\Omega\nabla_{\nu}\Omega-\Omega^{-2}(\nabla\Omega)^{2}g_{\mu\nu}.\label{eq:Seq}
\end{equation}
If we are in a Weyl flat spacetime with $D\geq4$, then Eq.~\eqref{eq:div}
implies that $\nabla_{[\rho}S_{\sigma]\mu}=0$, and one can show using
Frobenius's theorem that there exists a solution to Eq.~\eqref{eq:Seq}
where the left-hand side is zero. For the conformally transformed
metric, we then have $\widetilde{R}_{\mu\nu\rho\sigma}=0$ by Eq.~\eqref{eq:CRS},
which means it is locally flat. In $D=3$, however, the divergence
of the Weyl tensor trivializes in Eq.~\eqref{eq:div}, so we must
seek a different condition. There, one can show that the necessary
and sufficient condition is the vanishing of the Cotton tensor, 
\begin{equation}
C_{\mu\nu\rho}=\nabla_{\rho}R_{\mu\nu}-\nabla_{\nu}R_{\mu\rho}+\frac{1}{2(D-1)}\left(g_{\mu\rho}\nabla_{\nu}R-g_{\mu\nu}\nabla_{\rho}R\right).
\end{equation}

While we're on the subject of conformal transformations, it's worth
mentioning how the Lagrangian transforms for a massless scalar coupled
to gravity, with some nontrivial coupling $\xi R\phi^{2}$~\citep{Chernikov:1968zm},
\begin{equation}
{\cal L}=-\frac{1}{2}\xi R\phi^{2}-\frac{1}{2}(\nabla\phi)^{2},\label{eq:conformalscalar}
\end{equation}
Under a conformal transformation, $\widetilde{\nabla}_{\mu}\phi=\nabla_{\mu}\phi=\partial_{\mu}\phi$,
but $\phi$ itself must transform as $\widetilde{\phi}=\Omega^{(2-D)/2}\phi$.
Then with Eq.~\eqref{eq:conformal}, the Lagrangian becomes
\begin{equation}
\!\!\!\begin{aligned}\sqrt{-\det\tilde{g}}\,{\cal L}[\tilde{g},\tilde{\phi}] & =\sqrt{-\det g}\,\Omega^{D}\Bigl\{-\frac{1}{2}\xi\Omega^{2-D}\phi^{2}\left[\Omega^{-2}R-2(D-1)\Omega^{-3}\Box\Omega-(D-1)(D-4)\Omega^{-4}(\nabla\Omega)^{2}\right]\\
 & \qquad\qquad\qquad\;\;\;\;\;-\frac{1}{2}\Omega^{-2}g^{\mu\nu}\nabla_{\mu}(\Omega^{(2-D)/2}\phi)\nabla_{\nu}(\Omega^{(2-D)/2}\phi)\Bigr\}\\
 & =\sqrt{-\det g}\,\biggl\{-\frac{1}{2}\xi\phi^{2}R-\frac{1}{2}(\nabla\phi)^{2}+\left[(D-1)\xi-\frac{D-2}{4}\right]\Omega^{-1}\phi^{2}\Box\Omega\\
 & \qquad\qquad\qquad+\frac{D-4}{2}\left[(D-1)\xi-\frac{D-2}{4}\right]\Omega^{-2}\phi^{2}(\nabla\Omega)^{2}\biggr\},
\end{aligned}
\!\!\!\!\!\!
\end{equation}
where we used that $\Omega^{-1}\phi\nabla_{\mu}\phi\nabla^{\mu}\Omega=\frac{1}{2}\Omega^{-2}\phi^{2}(\nabla\Omega)^{2}-\frac{1}{2}\Omega^{-1}\phi^{2}\Box\Omega+\text{total derivative.}$
We therefore see that if $\xi=\frac{D-2}{4(D-1)}$, the Lagrangian
is invariant under a Weyl transformation of the metric: this theory
is known as the \emph{conformally coupled scalar}, and is an example
of a \emph{scalar-tensor theory} of gravity. There are many other
scalar-tensor theories that have been explored in the literature:
massless dilatons in string theory, Brans\textendash Dicke, etc.~\citep{fujii2003scalar}.

\subsection{BTZ black hole}\label{sec:BTZ}

So how can we build something nontrivial in $D=3$? If we have a negative
cosmological constant, we have the ${\rm AdS}_{3}$ solution,
\begin{equation}
{\rm d}s^{2}=-\left(1+\frac{r^{2}}{L^{2}}\right){\rm d}t^{2}+\frac{{\rm d}r^{2}}{1+\frac{r^{2}}{L^{2}}}+r^{2}{\rm d}\phi^{2},
\end{equation}
which satisfies the Einstein equation with $\Lambda=-1/L^{2}$. But
surprisingly, there is a black hole solution in the presence of a
negative cosmological constant\textemdash the \emph{BTZ black hole}\textemdash discovered
by Ba\~nados, Teitelboim, and Zanelli in 1992~\citep{Banados:1992wn}:
\begin{equation}
{\rm d}s^{2}=-\frac{(r^{2}-r_{+}^{2})(r^{2}-r_{-}^{2})}{L^{2}r^{2}}{\rm d}t^{2}+\frac{L^{2}r^{2}{\rm d}r^{2}}{(r^{2}-r_{+}^{2})(r^{2}-r_{-}^{2})}+r^{2}\left({\rm d}\phi-\frac{r_{+}r_{-}}{Lr^{2}}{\rm d}t\right)^{2}.\label{eq:BTZ}
\end{equation}
This object has mass and angular momentum given by $M=(r_{+}^{2}+r_{-}^{2})/L^{2}$
and $J=2r_{+}r_{-}/L$.

Since the Weyl tensor vanishes, all information about a spacetime
in $D=3$ is contained in its global topology and in its local Ricci
tensor $R_{\mu\nu}$, and thus in the matter sources. Here, our only
source is the negative cosmological constant, so $R_{\mu\nu}=-2g_{\mu\nu}/L^{2}$,
and the BTZ black hole spacetime is locally equivalent to ${\rm AdS_{3}}$.
In fact, we can obtain the BTZ as an orbifold of (the universal cover
of) ${\rm AdS}_{3}$~\citep{Banados:1992gq}. Let's develop intuition
for how this can work in a straightforward construction. Start by
defining ${\rm AdS}_{3}$ as an embedding in $\mathbb{R}^{2,2}$,
with flat metric
\begin{equation}
{\rm d}s^{2}=-{\rm d}u^{2}-{\rm d}v^{2}+{\rm d}y^{2}+{\rm d}z^{2}\label{eq:22met}
\end{equation}
restricted to the hyperboloid where 
\begin{equation}
-u^{2}-v^{2}+y^{2}+z^{2}=-L^{2}.\label{eq:hyperboloid}
\end{equation}
In the region $r>r_{+}$, let
\begin{equation}
\begin{aligned}A_{\pm}(r) & =L^{2}\frac{r^{2}-r_{\pm}^{2}}{r_{+}^{2}-r_{-}^{2}}\\
x_{\pm} & =\pm\left(\frac{r_{\pm}}{L}\phi-\frac{r_{\mp}}{L^{2}}t\right)
\end{aligned}
\end{equation}
and let
\begin{equation}
\begin{aligned}u & =\sqrt{A_{-}}\cosh x_{+}, & y & =\sqrt{A_{-}}\sinh x_{+},\\
v & =\sqrt{A_{+}}\sinh x_{-}, & z & =\sqrt{A_{+}}\cosh x_{-},
\end{aligned}
\end{equation}
so that
\begin{equation}
\begin{aligned}-u^{2}+y^{2} & =-A_{-}\\
-v^{2}+z^{2} & =A_{+}\\
-u^{2}-v^{2}+y^{2}+z^{2} & =A_{+}-A_{-}=-L^{2},
\end{aligned}
\end{equation}
and the hyperboloid constraint in Eq.~\eqref{eq:hyperboloid} is automatically
satisfied. Then the $\mathbb{R}^{2,2}$ metric in Eq.~\eqref{eq:22met}
reduces precisely to the BTZ metric in Eq.~\eqref{eq:BTZ}, and we
have the BTZ spacetime upon compactifying via the identification $\phi\sim\phi+2\pi$.

Let us consider the non-spinning BTZ black hole, so $r_{-}=0$ and
$r_{+}^{2}=ML^{2}$. In $L=1$ units,
\begin{equation}
{\rm d}s^{2}=-(r^{2}-M){\rm d}t^{2}+\frac{{\rm d}r^{2}}{r^{2}-M}+r^{2}{\rm d}\phi^{2}.
\end{equation}
We see that if $M=-1$, this reduces to ${\rm AdS}_{3}$ spacetime.
A bona fide BTZ black hole, with a real event horizon, corresponds
to $M>0$. What about $-1<M<0$? Define $\alpha=\sqrt{-M}\in(0,1)$,
and write $\rho=r/\alpha$, $\tau=\alpha t$, and $\varphi=\alpha\phi$:
\begin{equation}
{\rm d}s^{2}=-(1+\rho^{2}){\rm d}\tau^{2}+\frac{{\rm d}\rho^{2}}{1+\rho^{2}}+\rho^{2}{\rm d}\varphi^{2}.\label{eq:deficit}
\end{equation}
This is precisely the ${\rm AdS}_{3}$ metric, but now the angular
identification has changed to $\varphi\sim\varphi+2\pi\alpha$. We
have a conical deficit angle:
\begin{equation}
\Delta\varphi=2\pi(1-\alpha).
\end{equation}
In these units, this corresponds to a point particle with mass equal
to $\Delta\varphi/\pi$, which one can check by computing the Ricci
curvature for a delta-function distribution in the energy-momentum
tensor. Once $\Delta\varphi=2\pi$, at $\alpha=0$ (when $M\rightarrow0^{-})$
we have overclosed our three-dimensional ${\rm AdS}$ universe, leading
to the BTZ black hole we have seen when $M>0$.

\subsection{Gott time machine}

The conical deficit we found in Sec.~\ref{sec:BTZ} associated with
point masses has interesting implications for causality in $2+1$
dimensions, as shown by the construction of Gott~\citep{Gott:1990zr}.
In fact, one can think of the $D=3$ point-mass solution as precisely
the same as a $D=4$ cosmic string. The translational symmetry along
the third spatial dimension means that gravity behaves as effectively
$(2+1)$-dimensional around a cosmic string in $D=4$.\footnote{Recall the same sort of scenario from electrodynamics: a charged wire in $D=4$ is the same as a point charge in $D=3$, and a charged plane in $D=4$ is effectively a point charge in $D=2$.}
Taking the ${\rm AdS}$ scale large is the same as expanding at small
$\rho$ in Eq.~\eqref{eq:deficit}, in terms of which we have
\begin{equation}
{\rm d}s^{2}=-{\rm d}\tau^{2}+{\rm d}\rho^{2}+\rho^{2}{\rm d}\varphi^{2},
\end{equation}
and define $\alpha=1-4\mu$. Two of these solutions, with strings
(point masses) at $(x,y)=(0,\pm d)$ can be glued together on the
$y=0$ surface, which represents a slice of Minkowski space. Then
giving the strings at $y=\pm d$ a boost in the $\mp x$ direction\textemdash which
does not jeopardize the gluing\textemdash one can show that the angular
deficit allows one to construct closed timelike curves encircling
the pairs of strings, provided the boost has Lorentz factor $\gamma>\csc4\pi\mu$. 

\subsection{Gödel universe}

The fact that the two cosmic strings needed to be boosted past each
other while in close proximity suggests that somehow a version of
frame-dragging\textemdash not strictly the right language, since the
Weyl tensor vanishes, but rather a global topological version of it
in which the conical deficit plays the key role\textemdash is important
for building causal pathologies in $D=3$ dimensions. It therefore
makes sense to imagine putting in a bunch of point masses and spinning
the whole system. That is in effect what the \emph{Gödel universe}
asks: what happens to spinning dust in three dimensions~\citep{Godel:1949ga}?

Let $u^{\mu}=(\partial_{t})^{\mu}$. Then the Einstein equations for
a pressureless dust in $D=3$ dimensions, with density scaling with
the cosmological constant, are given by
\begin{equation}
R_{\mu\nu}-\frac{1}{2}Rg_{\mu\nu}-\frac{1}{L^{2}}g_{\mu\nu}=\frac{2}{L^{2}}u_{\mu}u_{\nu}.\label{eq:eingodel}
\end{equation}
One can show that the following is a solution:
\begin{equation}
{\rm d}s^{2}=-{\rm d}t^{2}+\frac{4L^{2}}{r}{\rm d}t\,{\rm d}\phi+\frac{L^{3}}{2r^{2}(L+r)}{\rm d}r^{2}+\frac{2L^{3}}{r^{2}}(r-L){\rm d}\phi^{2}.
\end{equation}
From the ${\rm d}t\,{\rm d}\phi$ term, we see that this solution
carries angular momentum. Moreover, it possesses closed timelike curves
in the region $r<L$, as one can see by looking at a circular path
of constant $(t,r)$, where the ${\rm d}\phi^{2}$ term goes negative.
In fact, the homogeneity of the Gödel universe\textemdash it is in
a way akin to an FLRW solution, in that its energy-momentum tensor
in Eq.~\eqref{eq:eingodel} is homogeneous and stationary\textemdash means
that there is a closed timelike curve through every single point in
the spacetime! This maximally acausal situation is known as a \emph{totally
vicious }spacetime.

See Ref.~\citep{Remmen:2018oqw} for many generalizations of the
Gödel universe.

\section{Compactification}

We now turn our attention to the reduction of gravity in higher dimensions
to a four-dimensional effective theory, where we will find several
interesting applications.

\subsection{Kaluza\textendash Klein reduction and Einstein\textendash Maxwell\textendash dilaton
gravity}\label{sec:KK}

String theory~\citep{BBS} is predicated on reducing a theory that
lives in a large number of dimensions (10, 11, or 26, depending on
the version of the theory) down to four dimensions via \emph{compactification},
where one takes a spacetime given by a product (or possibly warped
product) topology ${\cal M}\cong K\times\mathbb{R}^{3,1}$, where
$K$ is some compact spatial manifold.\footnote{Of course, the noncompact dimensions can also take on more general geometries than Minkowski space.}
The geometry of this manifold\textemdash along with possible fluxes
of fields threading the manifold\textemdash specifies the low-energy
laws of physics. The fundamental reason for this is that what appear
to be purely gravitational modes in higher dimensions can become gauge
fields or other types of matter in lower dimensions.

The first foray into this set of ideas happened very early, with the
work of Kaluza and Klein in the 1920s~\citep{Kaluza:1921tu,Klein:1926fj}.
Let us consider pure Einstein gravity in $D=5$ dimensions, with the
action
\begin{equation}
S=\frac{1}{2\kappa_{5}^{2}}\int{\rm d}^{4}x\,{\rm d}y\sqrt{-\det G}\,^{(5)}R,\label{eq:S5}
\end{equation}
where $^{(5)}R$ is the five-dimensional Ricci scalar, $\kappa_{5}$
the five-dimensional gravitational coupling, and $G_{AB}$ the five-dimensional
metric, which we $(4+1)$-decompose into components following the
construction reviewed in Ref.~\citep{Porfyriadis:2021zfb},
\begin{equation}
G_{AB}=\left(\begin{array}{cc}
\mathring{g}_{\mu\nu}+2\Phi^{2}A_{\mu}A_{\nu} & \sqrt{2}\Phi^{2}A_{\nu}\\
\sqrt{2}\Phi^{2}A_{\mu} & \Phi^{2}
\end{array}\right).\label{eq:Gdecomp}
\end{equation}
We then take the $y$ direction to be compact, with the identification
$y\sim y+L$, forming Minkowski space times a circle as our background
spacetime. Any fluctuations of fields in the $y$ direction will add
mass from the perspective of the four-dimensional effective theory,
so we ignore those modes in order to focus on the low-energy action;
taking all fields to be $y$-independent and performing the integral
in $y$, Eq.~\eqref{eq:S5} becomes
\begin{equation}
S=\frac{L}{2\kappa_{5}^{2}}\int{\rm d}^{4}x\,\sqrt{-\det\mathring{g}}\left(\Phi\mathring{R}-\frac{1}{2}\Phi^{3}F_{\mu\nu}F^{\mu\nu}\right),
\end{equation}
where $F_{\mu\nu}$ is the field strength associated with $A_{\mu}$
in Eq.~\eqref{eq:Gdecomp}. The four-dimensional theory has electromagnetism!
Its gauge field is created by modes of the metric $G_{y\mu}$ in the
five-dimensional theory. The new four-dimensional gravitational constant
will be $\kappa^{2}=\kappa_{5}^{2}/L$, which we set to $1/2$. Doing
a conformal transformation as in Eq.~\eqref{eq:conformal} to define
a new metric $g_{\mu\nu}=\Phi\mathring{g}_{\mu\nu}$ and writing $\Phi=e^{-2\phi/\sqrt{3}}$
for a field $\phi$ called the \emph{dilaton}, we have the Einstein\textendash Maxwell\textendash dilaton
theory,
\begin{equation}
S=\int{\rm d}^{4}x\,\sqrt{-\det g}\left(R-2\nabla_{\mu}\phi\nabla^{\mu}\phi-\frac{1}{2}e^{-2\lambda\phi}F_{\mu\nu}F^{\mu\nu}\right),\label{eq:EMD}
\end{equation}
with dilaton coupling $\lambda=\sqrt{3}$. Now, as we know from our
discussion of field redefinitions in Sec.~\ref{sec:fieldbases}, the
choice to do further conformal transformations of the metric does
not affect any physical observable. This choice is called the conformal
frame, and the frame in Eq.~\eqref{eq:EMD}, where the Ricci scalar
appears with no prefactor, is known as \emph{Einstein frame}. Another
canonical choice is \emph{string frame}, also known as \emph{Jordan
frame}, where we define $\widetilde{g}_{\mu\nu}=e^{2\lambda\phi}g_{\mu\nu}$,
which makes the dilaton prefactor homogeneous. After implementing
this final conformal transformation and then dropping the tilde, we
have
\begin{equation}
S=\int{\rm d}^{4}x\,\sqrt{-\det g}e^{-2\lambda\phi}\left[R+2(3\lambda^{2}-1)\nabla_{\mu}\phi\nabla^{\mu}\phi-\frac{1}{2}F_{\mu\nu}F^{\mu\nu}\right].\label{eq:EMD2}
\end{equation}
In string theory, matter usually minimally couples to the string frame
metric. The Einstein\textendash Maxwell\textendash dilaton action
shows up as the low-energy limit of the heterotic string, with dilaton
coupling $\lambda=1$.

\subsection{GHS black hole}\label{sec:GHS}

Since the Einstein\textendash Maxwell\textendash dilaton action in
Eq.~\eqref{eq:EMD2} appears in both the Kaluza\textendash Klein and
string contexts, its solutions are worthy of study. A natural first
question is what kinds of black holes it admits under its equations
of motion,
\begin{equation}
\begin{alignedat}{1}R_{\mu\nu}-\frac{1}{2}Rg_{\mu\nu}-F_{\mu\rho}F_{\nu}^{\;\;\rho}+\frac{1}{4}g_{\mu\nu}F_{\rho\sigma}F^{\rho\sigma}-2(1-\lambda^{2})\nabla_{\mu}\phi\nabla_{\nu}\phi\\
\qquad+(1+\lambda^{2})g_{\mu\nu}\nabla_{\rho}\phi\nabla^{\rho}\phi+2\lambda(\nabla_{\mu}\nabla_{\nu}\phi-g_{\mu\nu}\Box\phi) & =0\\
\nabla_{\mu}F^{\mu\nu}-2\lambda F^{\mu\nu}\nabla_{\mu}\phi & =0\\
2(3\lambda^{2}-1)\Box\phi+\lambda\left[R-2(3\lambda^{2}-1)\nabla_{\mu}\phi\nabla^{\mu}\phi-\frac{1}{2}F_{\mu\nu}F^{\mu\nu}\right] & =0.
\end{alignedat}
\end{equation}
Schwarzschild is clearly still allowed, but what about charged black
holes? The massless scalar changes the situation qualitatively. The
charged black hole solutions in Einstein\textendash Maxwell\textendash dilaton
gravity were found by Garfinkle, Horowitz, and Strominger in 1991~\citep{GHS}
(see also Refs.~\citep{Gibbons:1982ih,Gibbons:1987ps,Porfyriadis:2021zfb,Porfyriadis:2023qqo,Rakhmanov:1993yd,Turimov:2021uej,Yazadjiev:2000sa,Gurses:1995fw,Nozawa:2020wet}
for related work and generalizations):
\begin{equation}
{\rm d}s^{2}=-\left(1-\frac{r_{+}}{r}\right)\left(1-\frac{r_{-}}{r}\right)^{\frac{1-3\lambda^{2}}{1+\lambda^{2}}}{\rm d}t^{2}+\frac{{\rm d}r^{2}}{\left(1-\frac{r_{+}}{r}\right)\left(1-\frac{r_{-}}{r}\right)}+r^{2}{\rm d}\Omega^{2},
\end{equation}
where we parameterize the two-sphere with coordinates $(\theta,\varphi)$.
Here, we are writing the magnetic solution,
\begin{equation}
F=\sqrt{\frac{2r_{+}r_{-}}{1+\lambda^{2}}}\sin\theta\,{\rm d}\theta\wedge{\rm d}\varphi,
\end{equation}
with dilaton profile
\begin{equation}
\phi=\phi_{0}-\frac{\lambda}{1+\lambda^{2}}\log\left(1-\frac{r_{-}}{r}\right).
\end{equation}
Note how this solution behaves in Einstein frame. While in string
frame the horizon exists for $|\lambda|<1$ and has an area of $4\pi r_{+}^{2}$,
the Einstein-frame area is multiplied by a factor of $e^{-2\lambda\phi(r_{+})}=e^{-2\lambda\phi_{0}}\left[1-(r_{-}/r_{+})\right]^{2\lambda^{2}/(1+\lambda^{2})}$.
Remarkably, the extremal GHS black hole in Einstein frame is a pointlike
object, with zero area! Despite this, the string-frame horizon is
of finite size even at extremality, and it exhibits the universal
${\rm AdS}_{2}$-type behavior of extremal horizons~\citep{Porfyriadis:2021zfb}.

\subsection{Bubble of nothing}

The \emph{Kaluza\textendash Klein vacuum} discussed in Sec.~\ref{sec:KK},
comprising four-dimensional Minkowski spacetime times a circular compact
dimension, turns out to possess a dramatic instability called a \emph{bubble
of nothing}. Discovered by Witten in Ref.~\citep{Witten:1981gj},
the basic idea can be understood in classical GR terms as an interesting
dynamical solution whose asymptotics are the Kaluza\textendash Klein
vacuum. 

\begin{figure}
\begin{centering}
\includegraphics[width=1\textwidth]{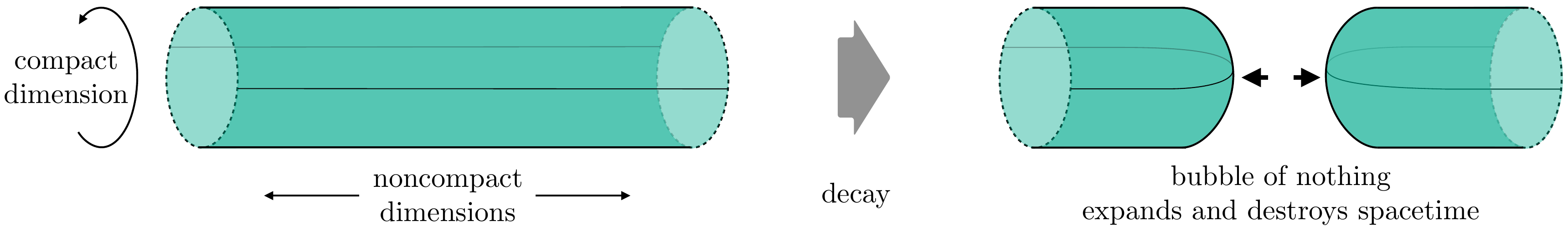}
\par\end{centering}
\caption{Illustration of snapshots at fixed time of the bubble of nothing decay
of the Kaluza\textendash Klein vacuum, with two noncompact spatial
dimensions suppressed.\label{fig:BON}}

\end{figure}

Consider first the metric of a five-dimensional Schwarzschild black
hole,
\begin{equation}
{\rm d}s^{2}=-\left(1-\frac{R^{2}}{r^{2}}\right){\rm d}t^{2}+\frac{{\rm d}r^{2}}{1-\frac{R^{2}}{r^{2}}}+r^{2}{\rm d}\Omega_{3}^{2},
\end{equation}
which solves the Einstein equations in vacuum, $R_{\mu\nu}=0$. Since
the Einstein equations are analytic in the variables, they behave
nicely under Wick rotation. In particular, we can send $t\rightarrow i\phi$,
so that we have the fully Euclidean solution,
\begin{equation}
{\rm d}s^{2}=\frac{{\rm d}r^{2}}{1-\frac{R^{2}}{r^{2}}}+r^{2}{\rm d}\Omega_{3}^{2}+\left(1-\frac{R^{2}}{r^{2}}\right){\rm d}\phi^{2}.
\end{equation}
Now, we can view the three-sphere itself as comprising two space and
one time dimension by a second Wick rotation. In particular, writing
${\rm d}\Omega_{3}^{2}={\rm d}\theta^{2}+\sin^{2}\theta\,{\rm d}\Omega_{2}^{2}$
and sending $\theta\rightarrow\frac{\pi}{2}+i\psi$, we have
\begin{equation}
{\rm d}s^{2}=\frac{{\rm d}r^{2}}{1-\frac{R^{2}}{r^{2}}}-r^{2}{\rm d}\psi^{2}+r^{2}\cosh^{2}\psi\,{\rm d}\Omega_{2}^{2}+\left(1-\frac{R^{2}}{r^{2}}\right){\rm d}\phi^{2},\label{eq:bubble}
\end{equation}
which is also a solution to the five-dimensional Lorentzian Einstein
equations. We make the identification $\phi\sim\phi+2\pi R$, so that
$R$ is the Kaluza\textendash Klein radius. There are no singularities
or incomplete geodesics in this geometry, and the surface at $r=R$
is merely a coordinate singularity. This solution describes a geometry
that is asymptotically $\mathbb{R}^{3,1}\times S^{1}$ at large $r$.
We can see this as follows. As $r\rightarrow\infty$, the factors
of $1-\frac{R^{2}}{r^{2}}$ go to $1$, so slices in the $(r,\psi)$
plane go to
\begin{equation}
{\rm d}s^{2}\rightarrow-r^{2}{\rm d}\psi^{2}+{\rm d}r^{2},
\end{equation}
which we recognize as Rindler space from Eq.~\eqref{eq:Rindler},
which is just a description of Minkowski space in the Rindler wedge
$x^{2}-t^{2}>0$, where $x=r\cosh\psi$ and $t=r\sinh\psi$. In Eq.~\eqref{eq:bubble},
we have $r>R$ instead of $r>0$, and so the wedge of Minkowski described
here has $x^{2}-t^{2}>R^{2}$. That is, from the four-dimensional
perspective, this geometry is missing a sphere of radius $r(t)=\sqrt{R^{2}+t^{2}}$:
a bubble of nothing, in the interior of which there is no spacetime.
The circumference of the compact dimension is $2\pi R\sqrt{1-(R/r)^{2}}$,
so that the geometry is indeed the ordinary Kaluza\textendash Klein
vacuum at large $r$, but at $r=R$ the compact dimension smoothly
caps off, with no singularity; see Fig.~\ref{fig:BON}. Via a path
integral analysis, one can show that indeed the Kaluza\textendash Klein
vacuum is nonperturbatively unstable to decay to this solution, though
the details are beyond the scope of this course. But the fact that
the classical dynamical bubble of nothing solution itself can be simply
found as we have seen here, via a double analytic continuation of
the five-dimensional black hole as shown in Ref.~\citep{Witten:1981gj},
is a beautiful example of ingenuity in generating new solutions in
GR.

\subsection{Taub\textendash NUT and KK monopoles}

Finally, we introduce the \emph{Taub\textendash NUT solution}, where
NUT stands for Newman, Unti, and Tamburino~\citep{Taub:1950ez,Newman:1963yy};
see the book by Griffiths and Podolský~\citep{griffiths2009exact},
which provides an in-depth discussion of this and many other spacetime
geometries. The Taub\textendash NUT solution can be thought of as
a one-parameter extension of the Schwarzschild metric in Eq.~\eqref{eq:Schwarzschild},
\begin{equation}
\begin{aligned}{\rm d}s^{2} & =-f(r)\left({\rm d}\bar{t}-2l\cos\theta\,{\rm d}\phi\right)^{2}+\frac{{\rm d}r^{2}}{f(r)}+(r^{2}+l^{2}){\rm d}\Omega_{2}^{2}\\
f(r) & =\frac{r^{2}-2mr-l^{2}}{r^{2}+l^{2}},
\end{aligned}
\end{equation}
where $l$ is the NUT parameter. This is a solution of the vacuum
Einstein equations. The coordinate singularity known as the Misner
string~\citep{Misner:1963fr} at $\theta=0$ and $\pi$ can be cured
at $\theta=0$ by defining $t=\bar{t}-2l\phi$:
\begin{equation}
{\rm d}s^{2}=-f(r)\left[{\rm d}t+4l\sin^{2}(\theta/2){\rm d}\phi\right]^{2}+\frac{{\rm d}r^{2}}{f(r)}+(r^{2}+l^{2}){\rm d}\Omega_{2}^{2}.
\end{equation}
However, making this change has forced time to be periodic, resulting
in the formation of closed timelike curves. The modern treatment of
Taub\textendash NUT is often to leave time non-periodic, and deal
with the string as a physical defect, in essence, a rotating cosmic
string, forming a gravitational version of a magnetic monopole~\citep{Durka:2019ajz}.
In the region $r<r_{-}$ or $r>r_{+}$, (in the so-called NUT region),
for $r_{\pm}$ the two roots of $f(r)$, the solution is stationary,
while in between, $r$ becomes timelike and the solution is dynamical
(in the Taub region). See Ref.~\citep{griffiths2009exact} for details.
Interestingly, the solution has no curvature singularities anywhere,
so we can extend $r$ to $-\infty$.

Like the Majumdar\textendash Papapetrou solution describing multiple
extremal Reissner\textendash Nordström black holes in Eq.~\eqref{eq:MP},
we can write a multi-centered Taub\textendash NUT solution. Euclideanizing
this solution, we have centers at $\vec{r}=\vec{r}_{i}$, where $\vec{r}=(x^{1},x^{2},x^{3})$,
with the geometry~\citep{Hawking:1976jb,Gibbons:1979xm,Sen:1997js}
\begin{equation}
{\rm d}s_{{\rm TN}}^{2}=U^{-1}\left({\rm d}y+\vec{\omega}\cdot{\rm d}\vec{r}\right)^{2}+U{\rm d}\vec{r}^{2}
\end{equation}
where
\begin{equation}
\begin{aligned}U & =1+\sum_{i=1}^{n}U_{i}, & U_{i} & =\frac{4m}{|\vec{r}-\vec{r}_{i}|},\\
\vec{\omega} & =\sum_{i=1}^{n}\vec{\omega}_{i}, & \vec{\nabla}\times\vec{\omega}_{i} & =\vec{\nabla}U_{i}.
\end{aligned}
\end{equation}
Making $y$ compact on a circle, we then have a $D$-dimensional Kaluza\textendash Klein
monopole solution,
\begin{equation}
{\rm d}s^{2}=-{\rm d}t^{2}+\sum_{j=5}^{D-1}{\rm d}z_{j}^{2}+{\rm d}s_{{\rm TN}}^{2},
\end{equation}
where the Taub\textendash NUT centers look like the locations of magnetic
monopoles under the ${\rm U}(1)$ generated in the $(D-1)$-dimensional
space via Kaluza\textendash Klein reduction. As a result, the Taub\textendash NUT
solution appears often in string theory contexts~\citep{Sen:1997js,Gross:1983hb}.

\section{Gravity in Two Dimensions}

Let's now explore the extreme lower limit of dimension number, where
gravity becomes not simply non-propagating, as in $D=3$, but a theory
for which the action is purely topological. In $D=2$ spacetime dimensions,
the Ricci scalar itself is the topological invariant that appears
in the Chern\textendash Gauss\textendash Bonnet theorem, as we saw
in Eq.~\eqref{eq:GBXD},
\begin{equation}
\frac{1}{4\pi}\int_{{\cal M}}{\rm d}^{2}x\sqrt{|\det g|}\,R=\chi({\cal M}),
\end{equation}
which equals $2-2n$ for a closed orientable Euclidean manifold with
$n$ handles. This simplicity of the theory suggests that models of
gravity can be exactly solvable theories in two dimensions, in the
sense that the quantum mechanical path integral can be computed analytically.
Despite this simplicity, analytical tractability makes two-dimensional
gravity an interesting toy model for understanding features of quantum
gravity in a controlled way. To make things more interesting, we can
upgrade from pure gravity to a scalar-tensor theory slightly reminiscent
of Eq.~\eqref{eq:conformalscalar}. The principal example of such
a model\textemdash which indeed is exactly soluble\textemdash is called
\emph{Jackiw\textendash Teitelboim (JT) gravity~}\citep{Jackiw:1984je,Teitelboim:1983ux}
(see Ref.~\citep{Mertens:2022irh} for a review):
\begin{equation}
S=\frac{1}{16\pi G}\left[\int{\rm d}^{2}x\sqrt{-\det g}\,\Phi(R+2)+2\int_{\partial{\cal M}}{\rm d}t\sqrt{|\det h|}\Phi(K-1)\right],\label{eq:SJT}
\end{equation}
where we have added a dynamical dilaton field $\Phi$, a cosmological
constant fixed to $\Lambda=-1$, and a GHY-type boundary term. The
variation of the dilaton fixes $R=-2$, so the spacetime is locally
diffeomorphic to ${\rm AdS}_{2}$. We can therefore adopt Poincaré
patch coordinates,
\begin{equation}
{\rm d}s^{2}=\frac{1}{Z^{2}}(-{\rm d}T^{2}+{\rm d}Z^{2}),\label{eq:AdS2JT}
\end{equation}
where the dynamics are now encoded in our timelike boundary cutoff
$(T,Z)=(F(t),Z(t))$ for some functions $F$ and $Z$, where we choose
$F'>0$ to maintain the right orientation. Letting the boundary metric
be $h_{tt}=-1/\epsilon^{2}$ on an $\epsilon$-regulated boundary
(near the true boundary at $Z=\epsilon=0$), the metric in Eq.~\eqref{eq:AdS2JT}
gives $Z^{2}=\epsilon^{2}(F'{}^{2}-Z'{}^{2})$, so as we approach
the boundary at $\epsilon\rightarrow0$, we should have $Z=\epsilon Z_{1}(t)+\epsilon^{2}Z_{2}(t)+\cdots$,
so $Z=\epsilon F'+O(\epsilon^{3})$. The unit spatial normal is
\begin{equation}
n^{\mu}=-\frac{Z}{\sqrt{F'{}^{2}-Z'{}^{2}}}(Z'\partial_{T}+F'\partial_{Z}),
\end{equation}
and so the extrinsic curvature is
\begin{equation}
K=\nabla_{\mu}n^{\mu}=\frac{1}{\sqrt{-\det g}}\partial_{\mu}(\sqrt{-\det g}\,n^{\mu})=-\frac{Z}{F'}\frac{{\rm d}}{{\rm d}t}\left(\frac{Z'}{\sqrt{F'{}^{2}-Z'{}^{2}}}\right)+\frac{F'}{\sqrt{F'{}^{2}-Z'{}^{2}}},
\end{equation}
where we used $\partial_{T}=(F')^{-1}{\rm d}/{\rm d}t$. Plugging
in our expression for $F'{}^{2}-Z'{}^{2}$, we have
\begin{equation}
K=1-\epsilon^{2}\{F,t\},
\end{equation}
where $\{\cdot\}$ defines the \emph{Schwarzian derivative},
\begin{equation}
\{F,t\}=\frac{F'''(t)}{F'(t)}-\frac{3}{2}\left(\frac{F''(t)}{F'(t)}\right)^{2}.
\end{equation}
Taking $\Phi=\phi_{0}/\epsilon$ and plugging everything into the
JT action in Eq.~\eqref{eq:SJT}, we have an effective theory of the
boundary graviton in $(0+1)$ dimensions\textemdash the boundary reparameterization
$F(t)$\textemdash governed by the Schwarzian action,
\begin{equation}
S=-\frac{\phi_{0}}{8\pi G}\int{\rm d}t\,\{F,t\}.
\end{equation}
Due to the ${\rm AdS}_{2}$ geometries that show up in the near-horizon
regions of extremal black holes, which we discussed in Sec.~\ref{sec:nearhorizon},
the Schwarzian mode is relevant for the quantum mechanical description
of certain modes near the horizon of cool black holes~\citep{Almheiri:2014cka,Jensen:2016pah,Maldacena:2016upp,Saad:2019lba,Iliesiu:2020qvm}.

Another model of two-dimensional gravity is that of Callan, Giddings,
Harvey, and Strominger~\citep{Callan:1992rs}. The \emph{CGHS model}
has an action given by 
\begin{equation}
S=\frac{1}{2\pi}\int{\rm d}^{2}x\sqrt{-\det g}\left[\left\{ e^{-2\phi}\left[R+4(\nabla\phi)^{2}+4\lambda^{2}\right]\right\} -\frac{1}{2}(\nabla f)^{2}\right],
\end{equation}
where $\phi$ is a dilaton and one thinks of $f$ as a matter field.
The cosmological constant is $-2\lambda^{2}$. The CGHS model is classically
integrable, in that its equations can be solved exactly, but unlike
JT gravity its quantum path integral has not been analytically solved.
The CGHS model possesses black hole solutions, which we can write
in lightcone coordinates as
\begin{equation}
{\rm d}s^{2}=-\left(\frac{M}{\lambda}-\lambda^{2}uv\right)^{-1}{\rm d}u\,{\rm d}v,\qquad e^{-2\phi}=\frac{M}{\lambda}-\lambda^{2}uv,\qquad f=0.
\end{equation}

\section{Black Hole Perturbations}

Let us move back to four dimensions and develop the theory of perturbations
to black holes. Classic work on this topic was done by Regge and Wheeler~\citep{Regge:1957td}
and Zerilli~\citep{Zerilli:1970se,Zerilli:1974ai} for the parity-odd
and -even modes of Schwarzschild black holes, respectively. 

\subsection{Tidal Love numbers}

A reason to study the perturbation theory of gravitational systems
is its astrophysical relevance: measuring how a system responds to
tidal deformation can tell us about its composition, which is useful
for, e.g., neutron stars~\citep{Hinderer:2007mb}. The mathematical
description of this response is encoded in the \emph{tidal Love numbers~}\citep{Love},
reviewed in Ref.~\citep{Cardoso:2017cfl}. Taking some static, spherically
symmetric background metric,
\begin{equation}
\bar{g}_{\mu\nu}{\rm d}x^{\mu}{\rm d}x^{\nu}=-e^{\Gamma}{\rm d}t^{2}+e^{\Lambda_{g}}{\rm d}r^{2}+r^{2}{\rm d}\Omega^{2},
\end{equation}
where $\Gamma$ and $\Lambda_{g}$ are functions of $r$, and defining
the perturbed metric $g_{\mu\nu}=\bar{g}_{\mu\nu}+h_{\mu\nu}$ as
in Chapter~\ref{chap:amps}, we can write the perturbations in Regge\textendash Wheeler\textendash Zerilli
gauge as 
\begin{equation}
h_{\mu\nu}^{{\rm even}}{\rm d}x^{\mu}{\rm d}x^{\nu}=\left[e^{\Gamma}H_{0}^{\ell m}(t,r){\rm d}t^{2}+2H_{1}^{\ell m}(t,r){\rm d}t\,{\rm d}r+e^{\Lambda_{g}}H_{2}^{\ell m}(t,r){\rm d}r^{2}+K^{\ell m}(t,r){\rm d}\Omega^{2}\right]Y^{\ell m}(\theta,\phi)
\end{equation}
or
\begin{equation}
h_{\mu\nu}^{{\rm odd}}{\rm d}x^{\mu}{\rm d}x^{\nu}=2h_{0}^{\ell m}(t,r){\rm d}t\left[S_{\theta}^{\ell m}(\theta,\phi){\rm d}\theta+S_{\phi}^{\ell m}(\theta,\phi){\rm d}\phi\right]+2h_{1}^{\ell m}(t,r){\rm d}r\left[S_{\theta}^{\ell m}(\theta,\phi){\rm d}\theta+S_{\phi}^{\ell m}(\theta,\phi){\rm d}\phi\right]\label{eq:hodd}
\end{equation}
for the even and odd parts, where $S_{\theta}^{\ell m}=-\csc\theta\,\partial_{\phi}Y^{\ell m}$
and $S_{\phi}^{\ell m}=\sin\theta\,\partial_{\theta}Y^{\ell m}$,
and $Y^{\ell m}(\theta,\phi)$ are the spherical harmonics. The gauge
field has the perturbation
\begin{equation}
\begin{aligned}\delta A_{\mu}{\rm d}x^{\mu} & =\frac{u_{1}^{\ell m}(t,r){\rm d}t+u_{2}^{\ell m}(t,r)e^{-\Gamma}{\rm d}r}{r}Y^{\ell m}\\
 & \qquad+\frac{u_{3}^{\ell m}(t,r)\left(\partial_{\theta}Y^{\ell m}{\rm d}\theta+\partial_{\phi}Y^{\ell m}{\rm d}\phi\right)+u_{4}^{\ell m}\left(S_{\theta}^{\ell m}{\rm d}\theta+S_{\phi}^{\ell m}{\rm d}\phi\right)}{\ell(\ell+1)}.
\end{aligned}
\end{equation}
Then we impose a tidal force at infinity: a perturbative boundary
condition that violates asymptotic flatness, scaling with some positive
power of $r$. Solving the Einstein\textendash Maxwell equations,
one computes the multipole moments, so that the full solution looks
like the following as $r\rightarrow\infty$:
\begin{equation}
g_{tt}=-1+\frac{2M}{r}+\sum_{\ell\geq2}\left[\frac{2}{r^{\ell+1}}\left(M_{\ell}Y^{\ell0}+\cdots\right)+r^{\ell}\left({\cal E}_{\ell}Y^{\ell0}+\cdots\right)\right],
\end{equation}
where ellipses denote subleading terms in the large-$r$ expansion.
The so-called electric tidal Love numbers are then just given by the
ratio of the tidal response $M_{\ell}$ to the tidal forces ${\cal E}_{\ell}$,
in units of the mass:
\begin{equation}
k_{\ell}^{E}=\frac{M_{\ell}}{M^{2\ell+1}{\cal E}_{\ell}}.
\end{equation}
Similarly, writing
\begin{equation}
g_{t\phi}=-\frac{2J}{r}\sin^{2}\theta+\sum_{\ell\geq2}\left[\frac{2}{r^{\ell}}\left(\frac{S_{\ell}}{\ell}S_{\phi}^{\ell0}+\cdots\right)-r^{\ell+1}\left({\cal B}_{\ell}S_{\phi}^{\ell0}+\cdots\right)\right],
\end{equation}
the magnetic tidal Love numbers are
\begin{equation}
k_{\ell}^{B}=\frac{S_{\ell}}{(\ell+1)M^{2\ell+1}{\cal B}_{\ell}}.
\end{equation}
Here, by ``electric'' we mean modes that pick up a sign $(-1)^{\ell}$
under parity inversion, while ``magnetic'' denotes modes that transform
by $(-1)^{\ell+1}$. In the literature, these two types are sometimes
called ``polar'' and ``axial,'' respectively. A striking feature
of four-dimensional Reissner\textendash Nordström black holes is that
their static tidal Love numbers vanish~\citep{Cardoso:2017cfl,Binnington:2009bb},
meaning that black holes are in some sense extremely stiff objects,
refusing to deform under tidal forces at linear order. This fact also
holds for Kerr~\citep{Charalambous:2021mea,Ivanov:2022qqt}, for
the conservative part of the tidal response.\footnote{Love numbers can be viewed as Wilson coefficients of the worldline effective theory of the black hole, where one integrates out the geometry on scales associated with the horizon size and treats the tidal response as corresponding to a higher-derivative operator in the curvature. The unnatural-looking vanishing of black hole Love numbers has been attributed to a hidden symmetry of the perturbative equations of motion~\cite{Charalambous:2021kcz}.}

\subsection{Dynamical perturbations}

While actually solving for the photon and graviton perturbations exactly
is extremely difficult, in the near-horizon, near-extremal case, we
can do so elegantly. The setup is Bertotti\textendash Robinson space,
which we discussed in Sec.~\ref{sec:nearhorizon}. It's worth presenting
this example in full, since it will give a nice self-contained calculation
involving photon-graviton mixing, which we discussed in Sec.~\ref{sec:mixing}.
We'll consider just the axial modes here, since the polar-mode calculation
is qualitatively similar. Defining $z=1/\rho$ for the metric in Eq.~\eqref{eq:BR},
an ${\rm AdS}_{2}\times S^{2}$ geometry where both factors have scale
$M$, let us consider the parity-odd perturbation in Eq.~\eqref{eq:hodd}
with $m=0$ (i.e., axially symmetric) and time dependence $\propto e^{i\omega t}$:
\begin{equation}
\begin{aligned}h_{\mu\nu}{\rm d}x^{\mu}{\rm d}x^{\nu} & =2\left[h_{0}(z){\rm d}t\,{\rm d}\phi+h_{1}(z){\rm d}z\,{\rm d}\phi\right]e^{i\omega t}\sin\theta\,\frac{{\rm d}}{{\rm d}\theta}P_{\ell}(\cos\theta)\\
\delta A_{\mu}{\rm d}x^{\mu} & =\left\{ \left[u_{1}(z){\rm d}t+u_{2}(z){\rm d}z\right]P_{\ell}(\cos\theta)+\left[u_{3}(z){\rm d}\theta+u_{4}(z)\sin\theta\,{\rm d}\phi\right]\,\frac{{\rm d}}{{\rm d}\theta}P_{\ell}(\cos\theta)\right\} e^{i\omega t}.
\end{aligned}
\end{equation}
Imposing the Einstein\textendash Maxwell equations on the perturbations,
one finds that $u_{2}(z)=u_{1}'(z)/i\omega$ and $u_{3}(z)=u_{1}(z)/i\omega$,
after which $u_{1}$ is pure gauge. Further, $h_{0}(z)=h_{1}'(z)/i\omega$,
so we are left with the modes $h_{1}(z)$ for the graviton and $u_{4}(z)$
for the photon. The remaining Einstein\textendash Maxwell equations
comprise a set of coupled second-order differential equations~\citep{mynotes},
\begin{equation}
\left(\frac{{\rm d}^{2}}{{\rm d}z^{2}}+\omega^{2}\right){\bf x}=\frac{1}{z^{2}}{\bf A}{\bf x},
\end{equation}
where
\begin{equation}
{\bf x}=\left(\begin{array}{c}
h_{1}(z)\\
\sqrt{8\pi G}M\omega u_{4}(z)
\end{array}\right)\qquad{\rm and}\qquad{\bf A}=\left(\begin{array}{cc}
(\ell+2)(\ell-1) & 2\sqrt{2}i\\
-\sqrt{2}i(\ell+2)(\ell-1) & \ell^{2}+\ell+4
\end{array}\right).
\end{equation}
We can clearly see that the photon and graviton modes mix, since ${\bf A}$
is not diagonal. Diagonalizing by defining
\begin{equation}
{\bf y}=\frac{1}{\sqrt{2}(2\ell+1)}\left(\begin{array}{c}
(\ell-1)[i(\ell+2)h_{1}(z)+\sqrt{16\pi G}M\omega u_{4}(z)]\\
(\ell+2)[-i(\ell-1)h_{1}(z)+\sqrt{16\pi G}M\omega u_{4}(z)]
\end{array}\right),
\end{equation}
we find a set of decoupled mode equations,
\begin{equation}
\begin{aligned}y_{1}''(z)+\omega^{2}y_{1}(z) & =\frac{\ell(\ell-1)}{z^{2}}y_{1}(z)\\
y_{2}''(z)+\omega^{2}y_{2}(z) & =\frac{(\ell+1)(\ell+2)}{z^{2}}y_{2}(z),
\end{aligned}
\end{equation}
each of which is a time-independent Schrödinger equation with a $1/z^{2}$
potential\textemdash i.e., conformal quantum mechanics\textemdash which
has many peculiar properties in the attractive case~\citep{Essin:2006sic}.
Here, the couplings $g/z^{2}$ appearing on the right-hand side correspond
to modes satisfying $(\Box-\mu^{2})y=0$, where $\Box$ is the ${\rm AdS}_{2}$
d'Alembertian and the effective mass of the mode is $\sqrt{g}/M$.
In holographic language, in terms of dual operators on the ${\rm AdS}$
boundary, the conformal weights $h$ satisfy $g=h(h-1)$, so $h=\ell,\ell+2$~\citep{Witten:1998qj}.
The general solutions are of the form~\citep{Porfyriadis:2021zfb}
\begin{equation}
y(z)=\sqrt{\omega z}\left[c_{+}H_{h-\frac{1}{2}}^{+}(\omega z)+c_{-}H_{h-\frac{1}{2}}^{-}(\omega z)\right],
\end{equation}
for $H_{n}^{\pm}(z)=J_{n}(z)\pm iY_{n}(z)$ the Hankel functions,
corresponding to outgoing and ingoing solutions, where $J_{n}$ (respectively,
$Y_{n}$) is the Bessel function of the first (second) kind. See further
discussion in Ref.~\citep{Porfyriadis:2021zfb}, where after finding
the analogous ${\rm AdS}_{2}\times S^{2}$ geometry in the Einstein\textendash Maxwell\textendash dilaton
system as a near-horizon limit of the GHS black hole from Sec.~\ref{sec:GHS},
we solved the much more complicated system of coupled graviton, photon,
and dilaton perturbations.

Of course, this is a very simple background geometry, with an exact
product manifold and an infinite ${\rm AdS}_{2}$ throat. In more
realistic scenarios where a black hole is perturbed, like a black
hole just after merger that is settling down to a Kerr solution, the
perturbation leaks energy across the horizon or out to infinity in
the form of gravitational radiation. This absorptive part of the wave
equation is effectively an imaginary part of the frequency, where
the solution goes like $e^{-\Gamma t}e^{i\omega t}=e^{i(\omega+i\Gamma)t}$.
Rather than a true normal mode, the oscillations of a realistic black
hole are therefore called \emph{quasinormal modes}~\citep{Berti:2009kk,Konoplya:2011qq},
and for Kerr they can be computed using the Teukolsky equation~\citep{Teukolsky:1973ha}.

The proof of the nonlinear stability of subextremal Kerr black holes
has been achieved as the result of a massive mathematical effort~\citep{Dafermos:2021cbw,Georgi,Hintz:2026ami}.
However, extremal black holes are much more delicate, and indeed are
subject to the \emph{Aretakis instability}~\citep{Aretakis:2012ei},
the power-law growth of derivatives of perturbations along the horizon.
In fact, the stationary solutions themselves are endangered in EFT.
Under the addition of higher-derivative terms of the types we discussed
in Chapter~\ref{chap:EFT}, we have found that extremal Kerr\textendash Newman
black holes acquire tidal force singularities on their horizons~\citep{Horowitz:2023xyl,Horowitz:2024dch}.
This effect can also be generated by massive fields coupled to Einstein\textendash Maxwell,
like the axion~\citep{Horowitz:2026fzc}, or by nonspherical asymptotic
boundary conditions~\citep{Horowitz:2022mly}. Extremal black holes
are subtle and interesting!

\section{Newman\textendash Penrose Formalism and Petrov Classification}

Now that we have introduced the Weyl tensor in Sec.~\ref{sec:conformal},
we can introduce some further useful technology: the \emph{Newman\textendash Penrose
formalism}~\citep{Newman:1961qr}, reviewed in Ref.~\citep{Amsel:2009ev}.
We define a \emph{tetrad}, a set of four null vectors $\ell$, $n$,
$m$, and $m^{*}$ (with $\ell$ and $n$ real and $m$ complex) satisfying
\begin{equation}
\ell^{\mu}n_{\mu}=-m^{\mu}m_{\mu}^{*}=-1\qquad\text{and}\qquad\ell^{\mu}m_{\mu}=n^{\mu}m_{\mu}=\ell^{2}=n^{2}=m^{2}=0.
\end{equation}
We can then decompose the metric along these null vectors, which effectively
act as a coordinate basis,
\begin{equation}
g_{\mu\nu}=-\ell_{\mu}n_{\nu}-n_{\mu}\ell_{\nu}+m_{\mu}m_{\nu}^{*}+m_{\mu}^{*}m_{\nu}.
\end{equation}
Then the Newman\textendash Penrose \emph{Weyl scalars }are components
of the Weyl tensor within this basis:
\begin{equation}
\begin{aligned}\psi_{0} & =C_{\mu\nu\rho\sigma}\ell^{\mu}m^{\nu}\ell^{\rho}m^{\sigma}\\
\psi_{1} & =C_{\mu\nu\rho\sigma}\ell^{\mu}n^{\nu}\ell^{\rho}m^{\sigma}\\
\psi_{2} & =\frac{1}{2}C_{\mu\nu\rho\sigma}(\ell^{\mu}n^{\nu}\ell^{\rho}n^{\sigma}-\ell^{\mu}n^{\nu}m^{\rho}m^{*\sigma})\\
\psi_{3} & =-C_{\mu\nu\rho\sigma}\ell^{\mu}n^{\nu}n^{\rho}m^{*\sigma}\\
\psi_{4} & =C_{\mu\nu\rho\sigma}n^{\mu}m^{*\nu}n^{\rho}m^{*\sigma}.
\end{aligned}
\label{eq:NPpsi}
\end{equation}
In $D=4$, Eq.~\eqref{eq:numcomp} tells us that there are 10 independent
real components of the Weyl tensor, which Eq.~\eqref{eq:NPpsi} repackages
into five complex scalars. In vacuum, keeping track of the evolution
of the Newman\textendash Penrose Weyl scalars accounts for the full
dynamics of a solution~\citep{Chandrasekhar1983,Frolov}. How this
can be done in the linearized case around Kerr was found by Teukolsky~\citep{Teukolsky:1973ha}.

The Newman\textendash Penrose formalism also allows us to succinctly
state the \emph{Petrov classification}~\citep{Petrov}, which characterizes
algebraic properties of the spacetime at a given point. Specifically,
the Petrov classification enumerates the degeneracies in the principal
null directions, which are null vectors orthogonal, in various senses,
to the Weyl tensor, e.g., that there exists null $k$ for which $k^{\beta}k^{\gamma}k_{[\sigma}C_{\alpha]\beta\gamma[\delta}k_{\rho]}=0$
(type I) or $k^{\mu}C_{\mu\nu\rho\sigma}=0$ (type N). But this is
all easier to state using the Newman\textendash Penrose Weyl scalars,
for which we have:
\begin{equation}
\begin{aligned}\text{Petrov type} & \qquad & \text{NP scalar conditions}\\
\text{I} &  & \psi_{0}=0\phantom{{.}}\\
\text{II} &  & \psi_{0}=\psi_{1}=0\phantom{{.}}\\
\text{D} &  & \psi_{0}=\psi_{1}=\psi_{3}=\psi_{4}=0\phantom{{.}}\\
\text{III} &  & \psi_{0}=\psi_{1}=\psi_{2}=0\phantom{{.}}\\
\text{N} &  & \psi_{0}=\psi_{1}=\psi_{2}=\psi_{3}=0\phantom{{.}}\\
\text{O} &  & \psi_{0}=\psi_{1}=\psi_{2}=\psi_{3}=\psi_{4}=0.
\end{aligned}
\label{eq:Petrov}
\end{equation}
The vanishing conditions are to be understood as meaning that a given
spacetime is of the specified Petrov type provided there exists some
frame in which the prescribed Weyl scalars vanish, since these are
not in general gauge-invariant objects, depending as they do on the
choice of the null tetrad; one labels the spacetime as the most algebraically
special type attainable of the conditions in Eq.~\eqref{eq:Petrov}.
Type O regions are conformally flat. Type D includes the standard
black hole solutions (Schwarzschild, Reissner\textendash Nordström,
Kerr, and Kerr\textendash Newman). Type N is associated with far-field,
transverse gravitational radiation.

\unnumberedpart{Afterword and Further Reading}

In these lectures, we have covered a wide array of ideas in theoretical
physics pertaining to gravity: geodesics and singularity theorems,
the mechanics and thermodynamics of black holes, gravitational entropy
and energy, perturbative gravity and graviton amplitudes, GR as an
EFT, differential forms, and many other special topics. Of course,
there are many subjects of research in gravity that are also very
interesting and important to study that were not able to be included
here. The organizing principle of these lectures has been mostly to
adhere to topics that can be understood through the lens of classical
GR, in its varied manifestations ranging from black hole solutions
to tree-level scattering amplitudes. Gravity-related topics not covered
in detail here, but definitely worth knowing about, include (in no
particular order): eikonal resummation of gravity amplitudes~\citep{Amati:1987wq},
supergravity~\citep{Wess:1992cp}, more about quantum field theory
in curved spacetime (Bogoliubov transformations, etc.~\citep{Bogolyubov:1958km,Parker:1969au}),
generalized symmetries~\citep{Bhardwaj:2023kri,Cheung:2024ypq},
algebraic topology~\citep{tachikawa2024algebraic}, gravitational
waves~\citep{Maggiore:2007ulw}, warp bubble solutions~\citep{Alcubierre:1994tu},
singularity models (e.g., Kasner and Mixmaster~\citep{griffiths2009exact}),
the dilaton proof of the four-dimensional $a$-theorem~\citep{Komargodski:2011vj},
gravitational anomalies in particle physics~\citep{Alvarez-Gaume:1983ihn},
historical tests of GR~\citep{Will:2014kxa} (light bending by the
sun, the precession of Mercury, Shapiro time delay, the Pound\textendash Rebka
experiment, etc.), basics of cosmology and the Friedmann\textendash Lemaître\textendash Robertson\textendash Walker
solution~\citep{Sean}, inflation~\citep{Baumann:2009ds,Ellis:2023wic,Remmen:2013eja,Remmen:2014mia,Cheung:2007st,Freytsis:2022aho},
the Tolman\textendash Oppenheimer\textendash Volkoff equation governing
self-gravitating fluids~\citep{Tolman:1939jz,Oppenheimer:1939ne,Remmen:2021tyj},
instantons and phase transitions~\citep{Coleman:1980aw,Hawking:1981fz,Hawking:1982dh,Brown:1987dd,Brown:1988kg},
twistors~\citep{Penrose:1972ia}, gravitational decoherence~\citep{Bao:2017who,Bao:2019ghe,Carney:2023nzz},
black hole microstate counting~\citep{Strominger:1996sh}, extra
dimensions~\citep{Arkani-Hamed:1998jmv,Randall:1999ee,Montero:2022prj},
massive gravity~\citep{Cheung:2016yqr,Arkani-Hamed:2002bjr,deRham:2010ik,deRham:2010kj,Nicolis:2008in},
and more.

There are many excellent GR textbooks available that serve different
purposes, several of which have been referenced in these lectures.
Carroll~\citep{Sean} is exceptionally pedagogically clear, with
modern notation and a broad range of topics; the venerable tome of
Misner, Thorne, and Wheeler~\citep{MTW} provides a massive trove
of knowledge, with a slightly more astrophysical bent; and Wald~\citep{Wald}
gives a more advanced treatment for the professional relativist, with
a high level of mathematical rigor. See also the classic GR books
of Hawking and Ellis~\citep{Hawking:1973uf}, Weinberg~\citep{Weinberg:1972kfs},
and Chandrasekhar~\citep{Chandrasekhar1983}, as well as lecture
notes by Tong~\citep{TongNotes}. See Thorne~\citep{Thorne:1994xa}
for an excellent popular history of GR through the twentieth century,
particularly the theory of black holes. Griffiths and Podolský~\citep{griffiths2009exact}
is an encyclopedic source for details of many exact solutions. The
reviews of Elvang and Huang~\citep{Elvang:2013cua} and Cheung~\citep{Cheung:2017pzi}
are valuable as introductions to the vast field of the modern scattering
amplitudes program. Strominger's lectures~\citep{Strominger:2017zoo}
provide a clear introduction to BMS symmetries and related topics.
Donoghue~\citep{Donoghue:1995cz} and Burgess~\citep{Burgess:2003jk}
provide useful reviews of the EFT of gravity, Hinterbichler~\citep{Hinterbichler:2011tt}
gives a nice description of both massive and massless perturbative
gravity, and the papers of Adams et al.~\citep{Adams:2006sv} and
Remmen and Rodd~\citep{Remmen:2019cyz} include self-contained explanations
of many of the methods of the positivity bounds program. See Cheung
and Remmen~\citep{Cheung:2016say,Cheung:2017kzx} for useful field
bases for perturbative gravity. These lectures have also cited Becker,
Becker, and Schwarz~\citep{BBS} for string theory; the books by
Polchinski~\citep{Polchinski:1998rq,Polchinski:1998rr} and Green,
Schwarz, and Witten~\citep{Green:1987sp,Green:1987mn} are of course
invaluable as well. For quantum theory, see, e.g., Srednicki~\citep{SrednickiQFT}
or Weinberg~\citep{WeinbergQFT,WeinbergQFT2}, among many classic
options.

Calculations in GR often involve much more complicated objects than
can be dealt with via pen-and-paper calculation, but that can nonetheless
be treated analytically using \texttt{Mathematica}. For calculations
in gravitational perturbation theory or symbolic tensor manipulations
and covariant derivatives of general tensors, the \texttt{xAct} package~\citep{xActWebsite}
is extremely useful. Using replacement rules, one can even adapt this
package to the calculation of Feynman diagrams. In cases where explicit
functions of the coordinates need to be input as components, e.g.,
in verifying solutions to the Einstein equations or converting them
into explicit differential equations for some ansatz, one can use
the associated \texttt{xCoba} package, though this comes with a formidable
learning curve. For explicit component-wise computation of covariant
derivatives and curvature tensors for a given metric, the \texttt{GREATER2}
package~\citep{GREATER2} is very user-friendly, though it does not
support symbolic index manipulation.

For graduate students using these notes, I hope you have enjoyed this
course, and that it has inspired you and broadened your horizons as
you pursue your physics education. There's an exciting universe of
ideas to explore\textemdash in gravity and beyond\textemdash and,
with any luck, these notes have helped you get ready to contribute
to the grand human endeavor that is theoretical physics.

\bigskip

\noindent\emph{Acknowledgments:\smallskip} 

\noindent I thank Aidan Chatwin-Davies, Cliff Cheung, Dario Francia,
Gary Horowitz, and Achilleas Porfyriadis for conversations. This work
was supported at Harvard University by the U.S. Department of Energy
(DE-SC/0007870), by the Simons Foundation (602883), by the Simons
Collaboration on Celestial Holography, and by the Simons Investigator
in Physics Award (MP-SIP-0001737). Support for these lectures was
provided by the Hertz Foundation and the Galileo Galilei Institute.
These lectures were 100\% human-written.

\stopcontents[chapters]
%\clearpage
\phantomsection
\addcontentsline{toc}{part}{References}

\makeatletter
\begin{center}
  \normalfont\Large\bfseries
  \vphantom{1}\\
  References\\
  \par
  \begingroup
    \baselineskip26\p@
    \let\addcontentsline\@gobblethree
    \bib@device{\textwidth}{245.5\p@}
  \endgroup
  \par
\end{center}
\nobreak\@nobreaktrue
\addvspace{19\p@}
\def\bibsection{}
\makeatother

\twocolumngrid
\newpage

\bibliographystyle{utphys-modified}
\bibliography{GR}

\end{document}